\pdfoutput=1
\documentclass[acmsmall,screen,nonacm]{acmart}

\usepackage{booktabs}
\usepackage{multirow}
\usepackage{tikz}
\usetikzlibrary{arrows.meta,positioning,fit,calc,shapes.geometric,backgrounds,matrix}
\usepackage{pgfplots}
\pgfplotsset{compat=1.18}
\usepackage{amsmath}
\usepackage{listings}
\usepackage[capitalize,nameinlink]{cleveref}
\usepackage{pgfplots}
\pgfplotsset{compat=1.18}
\usepgfplotslibrary{groupplots}
\usetikzlibrary{patterns}

\makeatletter
\newcommand{\pndef}[2]{\expandafter\gdef\csname pn@#1\endcsname{#2}}
\newcommand{\pn}[1]{\ifcsname pn@#1\endcsname\csname pn@#1\endcsname\else
  \@latex@warning{Number key `#1' undefined}\textbf{\textcolor{red}{??#1}}\fi}
\makeatother
\newcommand{\pending}[1]{\textcolor{orange}{[pending: #1]}}

\providecommand{\pending}[1]{\textcolor{orange}{\textbf{[pending]}}}

\pndef{cov.autovesk.llvm-slp.gold2.ok}{647}
\pndef{cov.autovesk.llvm-slp.gold2.total}{647}
\pndef{cov.autovesk.llvm-slp.gold2.unsup}{0}
\pndef{cov.autovesk.llvm-slp.gold512.ok}{647}
\pndef{cov.autovesk.llvm-slp.gold512.total}{647}
\pndef{cov.autovesk.llvm-slp.gold512.unsup}{0}
\pndef{cov.autovesk.llvm-slp.epyc2.ok}{647}
\pndef{cov.autovesk.llvm-slp.epyc2.total}{647}
\pndef{cov.autovesk.llvm-slp.epyc2.unsup}{0}
\pndef{cov.autovesk.llvm-slp-loopsrc.gold2.ok}{647}
\pndef{cov.autovesk.llvm-slp-loopsrc.gold2.total}{647}
\pndef{cov.autovesk.llvm-slp-loopsrc.gold2.unsup}{0}
\pndef{cov.autovesk.llvm-slp-loopsrc.gold512.ok}{647}
\pndef{cov.autovesk.llvm-slp-loopsrc.gold512.total}{647}
\pndef{cov.autovesk.llvm-slp-loopsrc.gold512.unsup}{0}
\pndef{cov.autovesk.llvm-slp-loopsrc.epyc2.ok}{647}
\pndef{cov.autovesk.llvm-slp-loopsrc.epyc2.total}{647}
\pndef{cov.autovesk.llvm-slp-loopsrc.epyc2.unsup}{0}
\pndef{cov.autovesk.autovesk.gold2.ok}{647}
\pndef{cov.autovesk.autovesk.gold2.total}{647}
\pndef{cov.autovesk.autovesk.gold2.unsup}{0}
\pndef{cov.autovesk.autovesk.gold512.ok}{647}
\pndef{cov.autovesk.autovesk.gold512.total}{647}
\pndef{cov.autovesk.autovesk.gold512.unsup}{0}
\pndef{cov.autovesk.autovesk.epyc2.ok}{647}
\pndef{cov.autovesk.autovesk.epyc2.total}{647}
\pndef{cov.autovesk.autovesk.epyc2.unsup}{0}
\pndef{cov.autovesk.autovesk-ilp.gold2.ok}{647}
\pndef{cov.autovesk.autovesk-ilp.gold2.total}{647}
\pndef{cov.autovesk.autovesk-ilp.gold2.unsup}{0}
\pndef{cov.autovesk.autovesk-ilp.gold512.ok}{647}
\pndef{cov.autovesk.autovesk-ilp.gold512.total}{647}
\pndef{cov.autovesk.autovesk-ilp.gold512.unsup}{0}
\pndef{cov.autovesk.autovesk-ilp.epyc2.ok}{647}
\pndef{cov.autovesk.autovesk-ilp.epyc2.total}{647}
\pndef{cov.autovesk.autovesk-ilp.epyc2.unsup}{0}
\pndef{cov.autovesk.autovesk-tti.gold2.ok}{647}
\pndef{cov.autovesk.autovesk-tti.gold2.total}{647}
\pndef{cov.autovesk.autovesk-tti.gold2.unsup}{0}
\pndef{cov.autovesk.autovesk-tti.gold512.ok}{647}
\pndef{cov.autovesk.autovesk-tti.gold512.total}{647}
\pndef{cov.autovesk.autovesk-tti.gold512.unsup}{0}
\pndef{cov.autovesk.autovesk-tti.epyc2.ok}{647}
\pndef{cov.autovesk.autovesk-tti.epyc2.total}{647}
\pndef{cov.autovesk.autovesk-tti.epyc2.unsup}{0}
\pndef{cov.autovesk.autovesk-dp.gold2.ok}{647}
\pndef{cov.autovesk.autovesk-dp.gold2.total}{647}
\pndef{cov.autovesk.autovesk-dp.gold2.unsup}{0}
\pndef{cov.autovesk.autovesk-dp.gold512.ok}{647}
\pndef{cov.autovesk.autovesk-dp.gold512.total}{647}
\pndef{cov.autovesk.autovesk-dp.gold512.unsup}{0}
\pndef{cov.autovesk.autovesk-dp.epyc2.ok}{647}
\pndef{cov.autovesk.autovesk-dp.epyc2.total}{647}
\pndef{cov.autovesk.autovesk-dp.epyc2.unsup}{0}
\pndef{cov.autovesk.goslp.gold2.ok}{647}
\pndef{cov.autovesk.goslp.gold2.total}{647}
\pndef{cov.autovesk.goslp.gold2.unsup}{0}
\pndef{cov.autovesk.goslp.gold512.ok}{647}
\pndef{cov.autovesk.goslp.gold512.total}{647}
\pndef{cov.autovesk.goslp.gold512.unsup}{0}
\pndef{cov.autovesk.goslp.epyc2.ok}{647}
\pndef{cov.autovesk.goslp.epyc2.total}{647}
\pndef{cov.autovesk.goslp.epyc2.unsup}{0}
\pndef{cov.autovesk.goslp-positional.gold2.ok}{647}
\pndef{cov.autovesk.goslp-positional.gold2.total}{647}
\pndef{cov.autovesk.goslp-positional.gold2.unsup}{0}
\pndef{cov.autovesk.goslp-positional.gold512.ok}{647}
\pndef{cov.autovesk.goslp-positional.gold512.total}{647}
\pndef{cov.autovesk.goslp-positional.gold512.unsup}{0}
\pndef{cov.autovesk.goslp-positional.epyc2.ok}{647}
\pndef{cov.autovesk.goslp-positional.epyc2.total}{647}
\pndef{cov.autovesk.goslp-positional.epyc2.unsup}{0}
\pndef{cov.autovesk.vegen.gold2.ok}{647}
\pndef{cov.autovesk.vegen.gold2.total}{647}
\pndef{cov.autovesk.vegen.gold2.unsup}{0}
\pndef{cov.autovesk.vegen.gold512.ok}{647}
\pndef{cov.autovesk.vegen.gold512.total}{647}
\pndef{cov.autovesk.vegen.gold512.unsup}{0}
\pndef{cov.autovesk.vegen.epyc2.ok}{647}
\pndef{cov.autovesk.vegen.epyc2.total}{647}
\pndef{cov.autovesk.vegen.epyc2.unsup}{0}
\pndef{cov.autovesk.vegen-nolv.gold2.ok}{647}
\pndef{cov.autovesk.vegen-nolv.gold2.total}{647}
\pndef{cov.autovesk.vegen-nolv.gold2.unsup}{0}
\pndef{cov.autovesk.vegen-nolv.gold512.ok}{647}
\pndef{cov.autovesk.vegen-nolv.gold512.total}{647}
\pndef{cov.autovesk.vegen-nolv.gold512.unsup}{0}
\pndef{cov.autovesk.vegen-nolv.epyc2.ok}{647}
\pndef{cov.autovesk.vegen-nolv.epyc2.total}{647}
\pndef{cov.autovesk.vegen-nolv.epyc2.unsup}{0}
\pndef{cov.vegen.llvm-slp.gold2.ok}{37}
\pndef{cov.vegen.llvm-slp.gold2.total}{37}
\pndef{cov.vegen.llvm-slp.gold2.unsup}{0}
\pndef{cov.vegen.llvm-slp.gold512.ok}{37}
\pndef{cov.vegen.llvm-slp.gold512.total}{37}
\pndef{cov.vegen.llvm-slp.gold512.unsup}{0}
\pndef{cov.vegen.llvm-slp.epyc2.ok}{37}
\pndef{cov.vegen.llvm-slp.epyc2.total}{37}
\pndef{cov.vegen.llvm-slp.epyc2.unsup}{0}
\pndef{cov.vegen.autovesk.gold2.ok}{35}
\pndef{cov.vegen.autovesk.gold2.total}{37}
\pndef{cov.vegen.autovesk.gold2.unsup}{2}
\pndef{cov.vegen.autovesk.gold512.ok}{35}
\pndef{cov.vegen.autovesk.gold512.total}{37}
\pndef{cov.vegen.autovesk.gold512.unsup}{2}
\pndef{cov.vegen.autovesk.epyc2.ok}{35}
\pndef{cov.vegen.autovesk.epyc2.total}{37}
\pndef{cov.vegen.autovesk.epyc2.unsup}{2}
\pndef{cov.vegen.autovesk-ilp.gold2.ok}{35}
\pndef{cov.vegen.autovesk-ilp.gold2.total}{37}
\pndef{cov.vegen.autovesk-ilp.gold2.unsup}{2}
\pndef{cov.vegen.autovesk-ilp.gold512.ok}{35}
\pndef{cov.vegen.autovesk-ilp.gold512.total}{37}
\pndef{cov.vegen.autovesk-ilp.gold512.unsup}{2}
\pndef{cov.vegen.autovesk-ilp.epyc2.ok}{35}
\pndef{cov.vegen.autovesk-ilp.epyc2.total}{37}
\pndef{cov.vegen.autovesk-ilp.epyc2.unsup}{2}
\pndef{cov.vegen.autovesk-tti.gold2.ok}{35}
\pndef{cov.vegen.autovesk-tti.gold2.total}{37}
\pndef{cov.vegen.autovesk-tti.gold2.unsup}{2}
\pndef{cov.vegen.autovesk-tti.gold512.ok}{35}
\pndef{cov.vegen.autovesk-tti.gold512.total}{37}
\pndef{cov.vegen.autovesk-tti.gold512.unsup}{2}
\pndef{cov.vegen.autovesk-tti.epyc2.ok}{35}
\pndef{cov.vegen.autovesk-tti.epyc2.total}{37}
\pndef{cov.vegen.autovesk-tti.epyc2.unsup}{2}
\pndef{cov.vegen.autovesk-dp.gold2.ok}{35}
\pndef{cov.vegen.autovesk-dp.gold2.total}{37}
\pndef{cov.vegen.autovesk-dp.gold2.unsup}{2}
\pndef{cov.vegen.autovesk-dp.gold512.ok}{35}
\pndef{cov.vegen.autovesk-dp.gold512.total}{37}
\pndef{cov.vegen.autovesk-dp.gold512.unsup}{2}
\pndef{cov.vegen.autovesk-dp.epyc2.ok}{35}
\pndef{cov.vegen.autovesk-dp.epyc2.total}{37}
\pndef{cov.vegen.autovesk-dp.epyc2.unsup}{2}
\pndef{cov.vegen.goslp.gold2.ok}{37}
\pndef{cov.vegen.goslp.gold2.total}{37}
\pndef{cov.vegen.goslp.gold2.unsup}{0}
\pndef{cov.vegen.goslp.gold512.ok}{37}
\pndef{cov.vegen.goslp.gold512.total}{37}
\pndef{cov.vegen.goslp.gold512.unsup}{0}
\pndef{cov.vegen.goslp.epyc2.ok}{37}
\pndef{cov.vegen.goslp.epyc2.total}{37}
\pndef{cov.vegen.goslp.epyc2.unsup}{0}
\pndef{cov.vegen.goslp-positional.gold2.ok}{37}
\pndef{cov.vegen.goslp-positional.gold2.total}{37}
\pndef{cov.vegen.goslp-positional.gold2.unsup}{0}
\pndef{cov.vegen.goslp-positional.gold512.ok}{37}
\pndef{cov.vegen.goslp-positional.gold512.total}{37}
\pndef{cov.vegen.goslp-positional.gold512.unsup}{0}
\pndef{cov.vegen.goslp-positional.epyc2.ok}{37}
\pndef{cov.vegen.goslp-positional.epyc2.total}{37}
\pndef{cov.vegen.goslp-positional.epyc2.unsup}{0}
\pndef{cov.vegen.vegen.gold2.ok}{37}
\pndef{cov.vegen.vegen.gold2.total}{37}
\pndef{cov.vegen.vegen.gold2.unsup}{0}
\pndef{cov.vegen.vegen.gold512.ok}{36}
\pndef{cov.vegen.vegen.gold512.total}{37}
\pndef{cov.vegen.vegen.gold512.unsup}{1}
\pndef{cov.vegen.vegen.epyc2.ok}{37}
\pndef{cov.vegen.vegen.epyc2.total}{37}
\pndef{cov.vegen.vegen.epyc2.unsup}{0}
\pndef{cov.vegen.vegen-nolv.gold2.ok}{37}
\pndef{cov.vegen.vegen-nolv.gold2.total}{37}
\pndef{cov.vegen.vegen-nolv.gold2.unsup}{0}
\pndef{cov.vegen.vegen-nolv.gold512.ok}{36}
\pndef{cov.vegen.vegen-nolv.gold512.total}{37}
\pndef{cov.vegen.vegen-nolv.gold512.unsup}{1}
\pndef{cov.vegen.vegen-nolv.epyc2.ok}{37}
\pndef{cov.vegen.vegen-nolv.epyc2.total}{37}
\pndef{cov.vegen.vegen-nolv.epyc2.unsup}{0}
\pndef{cov.nas.llvm-slp.gold2.ok}{7}
\pndef{cov.nas.llvm-slp.gold2.total}{7}
\pndef{cov.nas.llvm-slp.gold2.unsup}{0}
\pndef{cov.nas.llvm-slp.gold512.ok}{7}
\pndef{cov.nas.llvm-slp.gold512.total}{7}
\pndef{cov.nas.llvm-slp.gold512.unsup}{0}
\pndef{cov.nas.llvm-slp.epyc2.ok}{7}
\pndef{cov.nas.llvm-slp.epyc2.total}{7}
\pndef{cov.nas.llvm-slp.epyc2.unsup}{0}
\pndef{cov.nas.autovesk.gold2.ok}{7}
\pndef{cov.nas.autovesk.gold2.total}{7}
\pndef{cov.nas.autovesk.gold2.unsup}{0}
\pndef{cov.nas.autovesk.gold512.ok}{7}
\pndef{cov.nas.autovesk.gold512.total}{7}
\pndef{cov.nas.autovesk.gold512.unsup}{0}
\pndef{cov.nas.autovesk.epyc2.ok}{7}
\pndef{cov.nas.autovesk.epyc2.total}{7}
\pndef{cov.nas.autovesk.epyc2.unsup}{0}
\pndef{cov.nas.autovesk-ilp.gold2.ok}{7}
\pndef{cov.nas.autovesk-ilp.gold2.total}{7}
\pndef{cov.nas.autovesk-ilp.gold2.unsup}{0}
\pndef{cov.nas.autovesk-ilp.gold512.ok}{7}
\pndef{cov.nas.autovesk-ilp.gold512.total}{7}
\pndef{cov.nas.autovesk-ilp.gold512.unsup}{0}
\pndef{cov.nas.autovesk-ilp.epyc2.ok}{7}
\pndef{cov.nas.autovesk-ilp.epyc2.total}{7}
\pndef{cov.nas.autovesk-ilp.epyc2.unsup}{0}
\pndef{cov.nas.autovesk-tti.gold2.ok}{7}
\pndef{cov.nas.autovesk-tti.gold2.total}{7}
\pndef{cov.nas.autovesk-tti.gold2.unsup}{0}
\pndef{cov.nas.autovesk-tti.gold512.ok}{7}
\pndef{cov.nas.autovesk-tti.gold512.total}{7}
\pndef{cov.nas.autovesk-tti.gold512.unsup}{0}
\pndef{cov.nas.autovesk-tti.epyc2.ok}{7}
\pndef{cov.nas.autovesk-tti.epyc2.total}{7}
\pndef{cov.nas.autovesk-tti.epyc2.unsup}{0}
\pndef{cov.nas.autovesk-dp.gold2.ok}{7}
\pndef{cov.nas.autovesk-dp.gold2.total}{7}
\pndef{cov.nas.autovesk-dp.gold2.unsup}{0}
\pndef{cov.nas.autovesk-dp.gold512.ok}{7}
\pndef{cov.nas.autovesk-dp.gold512.total}{7}
\pndef{cov.nas.autovesk-dp.gold512.unsup}{0}
\pndef{cov.nas.autovesk-dp.epyc2.ok}{7}
\pndef{cov.nas.autovesk-dp.epyc2.total}{7}
\pndef{cov.nas.autovesk-dp.epyc2.unsup}{0}
\pndef{cov.nas.goslp.gold2.ok}{7}
\pndef{cov.nas.goslp.gold2.total}{7}
\pndef{cov.nas.goslp.gold2.unsup}{0}
\pndef{cov.nas.goslp.gold512.ok}{7}
\pndef{cov.nas.goslp.gold512.total}{7}
\pndef{cov.nas.goslp.gold512.unsup}{0}
\pndef{cov.nas.goslp.epyc2.ok}{7}
\pndef{cov.nas.goslp.epyc2.total}{7}
\pndef{cov.nas.goslp.epyc2.unsup}{0}
\pndef{cov.nas.goslp-positional.gold2.ok}{7}
\pndef{cov.nas.goslp-positional.gold2.total}{7}
\pndef{cov.nas.goslp-positional.gold2.unsup}{0}
\pndef{cov.nas.goslp-positional.gold512.ok}{7}
\pndef{cov.nas.goslp-positional.gold512.total}{7}
\pndef{cov.nas.goslp-positional.gold512.unsup}{0}
\pndef{cov.nas.goslp-positional.epyc2.ok}{7}
\pndef{cov.nas.goslp-positional.epyc2.total}{7}
\pndef{cov.nas.goslp-positional.epyc2.unsup}{0}
\pndef{cov.nas.vegen.gold2.ok}{7}
\pndef{cov.nas.vegen.gold2.total}{7}
\pndef{cov.nas.vegen.gold2.unsup}{0}
\pndef{cov.nas.vegen.gold512.ok}{7}
\pndef{cov.nas.vegen.gold512.total}{7}
\pndef{cov.nas.vegen.gold512.unsup}{0}
\pndef{cov.nas.vegen.epyc2.ok}{7}
\pndef{cov.nas.vegen.epyc2.total}{7}
\pndef{cov.nas.vegen.epyc2.unsup}{0}
\pndef{cov.nas.vegen-nolv.gold2.ok}{7}
\pndef{cov.nas.vegen-nolv.gold2.total}{7}
\pndef{cov.nas.vegen-nolv.gold2.unsup}{0}
\pndef{cov.nas.vegen-nolv.gold512.ok}{7}
\pndef{cov.nas.vegen-nolv.gold512.total}{7}
\pndef{cov.nas.vegen-nolv.gold512.unsup}{0}
\pndef{cov.nas.vegen-nolv.epyc2.ok}{7}
\pndef{cov.nas.vegen-nolv.epyc2.total}{7}
\pndef{cov.nas.vegen-nolv.epyc2.unsup}{0}
\pndef{cov.nas.autovesk.unsplit.unsup}{7}
\pndef{ctime.autovesk.scalar.median}{0.17}
\pndef{ctime.autovesk.scalar.max}{0.68}
\pndef{ctime.autovesk.scalar.n}{1{,}941}
\pndef{ctime.autovesk.llvm-slp.median}{0.17}
\pndef{ctime.autovesk.llvm-slp.max}{0.66}
\pndef{ctime.autovesk.llvm-slp.n}{1{,}941}
\pndef{ctime.autovesk.llvm-slp-loopsrc.median}{0.22}
\pndef{ctime.autovesk.llvm-slp-loopsrc.max}{0.58}
\pndef{ctime.autovesk.llvm-slp-loopsrc.n}{1{,}941}
\pndef{ctime.autovesk.autovesk.median}{0.60}
\pndef{ctime.autovesk.autovesk.max}{1.44}
\pndef{ctime.autovesk.autovesk.n}{1{,}941}
\pndef{ctime.autovesk.autovesk-ilp.median}{0.58}
\pndef{ctime.autovesk.autovesk-ilp.max}{1.53}
\pndef{ctime.autovesk.autovesk-ilp.n}{1{,}941}
\pndef{ctime.autovesk.autovesk-tti.median}{0.57}
\pndef{ctime.autovesk.autovesk-tti.max}{1.51}
\pndef{ctime.autovesk.autovesk-tti.n}{1{,}941}
\pndef{ctime.autovesk.autovesk-dp.median}{0.57}
\pndef{ctime.autovesk.autovesk-dp.max}{1.50}
\pndef{ctime.autovesk.autovesk-dp.n}{1{,}941}
\pndef{ctime.autovesk.goslp.median}{--}
\pndef{ctime.autovesk.goslp.max}{--}
\pndef{ctime.autovesk.goslp.n}{--}
\pndef{ctime.autovesk.goslp-positional.median}{--}
\pndef{ctime.autovesk.goslp-positional.max}{--}
\pndef{ctime.autovesk.goslp-positional.n}{--}
\pndef{ctime.autovesk.vegen.median}{1.92}
\pndef{ctime.autovesk.vegen.max}{685}
\pndef{ctime.autovesk.vegen.n}{1{,}941}
\pndef{ctime.autovesk.vegen-nolv.median}{1.98}
\pndef{ctime.autovesk.vegen-nolv.max}{684}
\pndef{ctime.autovesk.vegen-nolv.n}{1{,}941}
\pndef{ctime.vegen.scalar.median}{0.14}
\pndef{ctime.vegen.scalar.max}{0.52}
\pndef{ctime.vegen.scalar.n}{111}
\pndef{ctime.vegen.llvm-slp.median}{0.15}
\pndef{ctime.vegen.llvm-slp.max}{0.53}
\pndef{ctime.vegen.llvm-slp.n}{111}
\pndef{ctime.vegen.autovesk.median}{0.45}
\pndef{ctime.vegen.autovesk.max}{0.69}
\pndef{ctime.vegen.autovesk.n}{105}
\pndef{ctime.vegen.autovesk-ilp.median}{0.44}
\pndef{ctime.vegen.autovesk-ilp.max}{0.74}
\pndef{ctime.vegen.autovesk-ilp.n}{105}
\pndef{ctime.vegen.autovesk-tti.median}{0.43}
\pndef{ctime.vegen.autovesk-tti.max}{0.66}
\pndef{ctime.vegen.autovesk-tti.n}{105}
\pndef{ctime.vegen.autovesk-dp.median}{0.42}
\pndef{ctime.vegen.autovesk-dp.max}{0.70}
\pndef{ctime.vegen.autovesk-dp.n}{105}
\pndef{ctime.vegen.goslp.median}{--}
\pndef{ctime.vegen.goslp.max}{--}
\pndef{ctime.vegen.goslp.n}{--}
\pndef{ctime.vegen.goslp-positional.median}{--}
\pndef{ctime.vegen.goslp-positional.max}{--}
\pndef{ctime.vegen.goslp-positional.n}{--}
\pndef{ctime.vegen.vegen.median}{0.91}
\pndef{ctime.vegen.vegen.max}{2{,}038}
\pndef{ctime.vegen.vegen.n}{110}
\pndef{ctime.vegen.vegen-nolv.median}{0.91}
\pndef{ctime.vegen.vegen-nolv.max}{2{,}044}
\pndef{ctime.vegen.vegen-nolv.n}{110}
\pndef{ctime.nas.scalar.median}{3.06}
\pndef{ctime.nas.scalar.max}{5.35}
\pndef{ctime.nas.scalar.n}{21}
\pndef{ctime.nas.llvm-slp.median}{3.19}
\pndef{ctime.nas.llvm-slp.max}{6.16}
\pndef{ctime.nas.llvm-slp.n}{21}
\pndef{ctime.nas.autovesk.median}{4.59}
\pndef{ctime.nas.autovesk.max}{8.32}
\pndef{ctime.nas.autovesk.n}{21}
\pndef{ctime.nas.autovesk-ilp.median}{4.59}
\pndef{ctime.nas.autovesk-ilp.max}{8.25}
\pndef{ctime.nas.autovesk-ilp.n}{21}
\pndef{ctime.nas.autovesk-tti.median}{4.09}
\pndef{ctime.nas.autovesk-tti.max}{7.22}
\pndef{ctime.nas.autovesk-tti.n}{21}
\pndef{ctime.nas.autovesk-dp.median}{3.85}
\pndef{ctime.nas.autovesk-dp.max}{6.91}
\pndef{ctime.nas.autovesk-dp.n}{21}
\pndef{ctime.nas.goslp.median}{7.80}
\pndef{ctime.nas.goslp.max}{208}
\pndef{ctime.nas.goslp.n}{21}
\pndef{ctime.nas.goslp-positional.median}{3.68}
\pndef{ctime.nas.goslp-positional.max}{11.2}
\pndef{ctime.nas.goslp-positional.n}{21}
\pndef{ctime.nas.vegen.median}{19.5}
\pndef{ctime.nas.vegen.max}{273}
\pndef{ctime.nas.vegen.n}{21}
\pndef{ctime.nas.vegen-nolv.median}{18.0}
\pndef{ctime.nas.vegen-nolv.max}{247}
\pndef{ctime.nas.vegen-nolv.n}{21}
\pndef{ctime.nassplit.scalar.median}{3.89}
\pndef{ctime.nassplit.scalar.max}{6.52}
\pndef{ctime.nassplit.scalar.n}{21}
\pndef{ctime.nassplit.llvm-slp.median}{4.30}
\pndef{ctime.nassplit.llvm-slp.max}{6.89}
\pndef{ctime.nassplit.llvm-slp.n}{21}
\pndef{ctime.nassplit.vegen.median}{21.2}
\pndef{ctime.nassplit.vegen.max}{612}
\pndef{ctime.nassplit.vegen.n}{21}
\pndef{ctime.nassplit.vegen-nolv.median}{19.2}
\pndef{ctime.nassplit.vegen-nolv.max}{568}
\pndef{ctime.nassplit.vegen-nolv.n}{21}
\pndef{ctime.vegen.vegen.timedout}{1}
\pndef{ctime.vegen.vegen.limit}{3{,}600}
\pndef{ctime.vegen.vegen.maxincl}{$>$3{,}600}
\pndef{grp.red.n}{257}
\pndef{grp.rest.n}{390}
\pndef{grp.avset.n}{647}
\pndef{grp.vegen.n}{37}
\pndef{grp.nas.n}{7}
\pndef{sc.red.gold2.llvm-slp}{4.48}
\pndef{sc.red.gold2.llvm-slp.n}{257}
\pndef{rel.red.gold2.llvm-slp-loopsrc}{0.63}
\pndef{rel.red.gold2.llvm-slp-loopsrc.n}{257}
\pndef{rel.red.gold2.llvm-slp-loopsrc.lo}{0.48}
\pndef{rel.red.gold2.llvm-slp-loopsrc.hi}{0.83}
\pndef{rel.red.gold2.llvm-slp-loopsrc.win}{36}
\pndef{rel.red.gold2.llvm-slp-loopsrc.tie}{62}
\pndef{rel.red.gold2.llvm-slp-loopsrc.loss}{159}
\pndef{sc.red.gold2.llvm-slp-loopsrc}{2.83}
\pndef{sc.red.gold2.llvm-slp-loopsrc.n}{257}
\pndef{rel.red.gold2.autovesk}{1.03}
\pndef{rel.red.gold2.autovesk.n}{257}
\pndef{rel.red.gold2.autovesk.lo}{0.99}
\pndef{rel.red.gold2.autovesk.hi}{1.08}
\pndef{rel.red.gold2.autovesk.win}{83}
\pndef{rel.red.gold2.autovesk.tie}{145}
\pndef{rel.red.gold2.autovesk.loss}{29}
\pndef{sc.red.gold2.autovesk}{4.62}
\pndef{sc.red.gold2.autovesk.n}{257}
\pndef{rel.red.gold2.autovesk-ilp}{1.03}
\pndef{rel.red.gold2.autovesk-ilp.n}{257}
\pndef{rel.red.gold2.autovesk-ilp.lo}{1.00}
\pndef{rel.red.gold2.autovesk-ilp.hi}{1.08}
\pndef{rel.red.gold2.autovesk-ilp.win}{81}
\pndef{rel.red.gold2.autovesk-ilp.tie}{151}
\pndef{rel.red.gold2.autovesk-ilp.loss}{25}
\pndef{sc.red.gold2.autovesk-ilp}{4.64}
\pndef{sc.red.gold2.autovesk-ilp.n}{257}
\pndef{rel.red.gold2.autovesk-tti}{1.03}
\pndef{rel.red.gold2.autovesk-tti.n}{257}
\pndef{rel.red.gold2.autovesk-tti.lo}{0.99}
\pndef{rel.red.gold2.autovesk-tti.hi}{1.07}
\pndef{rel.red.gold2.autovesk-tti.win}{84}
\pndef{rel.red.gold2.autovesk-tti.tie}{142}
\pndef{rel.red.gold2.autovesk-tti.loss}{31}
\pndef{sc.red.gold2.autovesk-tti}{4.61}
\pndef{sc.red.gold2.autovesk-tti.n}{257}
\pndef{rel.red.gold2.autovesk-dp}{1.04}
\pndef{rel.red.gold2.autovesk-dp.n}{257}
\pndef{rel.red.gold2.autovesk-dp.lo}{1.00}
\pndef{rel.red.gold2.autovesk-dp.hi}{1.08}
\pndef{rel.red.gold2.autovesk-dp.win}{81}
\pndef{rel.red.gold2.autovesk-dp.tie}{154}
\pndef{rel.red.gold2.autovesk-dp.loss}{22}
\pndef{sc.red.gold2.autovesk-dp}{4.64}
\pndef{sc.red.gold2.autovesk-dp.n}{257}
\pndef{rel.red.gold2.vegen}{0.24}
\pndef{rel.red.gold2.vegen.n}{257}
\pndef{rel.red.gold2.vegen.lo}{0.20}
\pndef{rel.red.gold2.vegen.hi}{0.27}
\pndef{rel.red.gold2.vegen.win}{2}
\pndef{rel.red.gold2.vegen.tie}{3}
\pndef{rel.red.gold2.vegen.loss}{252}
\pndef{sc.red.gold2.vegen}{1.00}
\pndef{sc.red.gold2.vegen.n}{257}
\pndef{rel.red.gold2.vegen-nolv}{0.24}
\pndef{rel.red.gold2.vegen-nolv.n}{257}
\pndef{rel.red.gold2.vegen-nolv.lo}{0.20}
\pndef{rel.red.gold2.vegen-nolv.hi}{0.27}
\pndef{rel.red.gold2.vegen-nolv.win}{2}
\pndef{rel.red.gold2.vegen-nolv.tie}{3}
\pndef{rel.red.gold2.vegen-nolv.loss}{252}
\pndef{sc.red.gold2.vegen-nolv}{1.00}
\pndef{sc.red.gold2.vegen-nolv.n}{257}
\pndef{rel.red.gold2.goslp}{0.24}
\pndef{rel.red.gold2.goslp.n}{257}
\pndef{rel.red.gold2.goslp.lo}{0.20}
\pndef{rel.red.gold2.goslp.hi}{0.29}
\pndef{rel.red.gold2.goslp.win}{0}
\pndef{rel.red.gold2.goslp.tie}{0}
\pndef{rel.red.gold2.goslp.loss}{257}
\pndef{sc.red.gold2.goslp}{1.05}
\pndef{sc.red.gold2.goslp.n}{257}
\pndef{rel.red.gold2.goslp-positional}{0.24}
\pndef{rel.red.gold2.goslp-positional.n}{257}
\pndef{rel.red.gold2.goslp-positional.lo}{0.20}
\pndef{rel.red.gold2.goslp-positional.hi}{0.29}
\pndef{rel.red.gold2.goslp-positional.win}{1}
\pndef{rel.red.gold2.goslp-positional.tie}{0}
\pndef{rel.red.gold2.goslp-positional.loss}{256}
\pndef{sc.red.gold2.goslp-positional}{1.05}
\pndef{sc.red.gold2.goslp-positional.n}{257}
\pndef{sc.red.gold512.llvm-slp}{5.02}
\pndef{sc.red.gold512.llvm-slp.n}{257}
\pndef{rel.red.gold512.llvm-slp-loopsrc}{0.59}
\pndef{rel.red.gold512.llvm-slp-loopsrc.n}{257}
\pndef{rel.red.gold512.llvm-slp-loopsrc.lo}{0.44}
\pndef{rel.red.gold512.llvm-slp-loopsrc.hi}{0.78}
\pndef{rel.red.gold512.llvm-slp-loopsrc.win}{25}
\pndef{rel.red.gold512.llvm-slp-loopsrc.tie}{68}
\pndef{rel.red.gold512.llvm-slp-loopsrc.loss}{164}
\pndef{sc.red.gold512.llvm-slp-loopsrc}{2.97}
\pndef{sc.red.gold512.llvm-slp-loopsrc.n}{257}
\pndef{rel.red.gold512.autovesk}{1.07}
\pndef{rel.red.gold512.autovesk.n}{257}
\pndef{rel.red.gold512.autovesk.lo}{1.03}
\pndef{rel.red.gold512.autovesk.hi}{1.13}
\pndef{rel.red.gold512.autovesk.win}{103}
\pndef{rel.red.gold512.autovesk.tie}{123}
\pndef{rel.red.gold512.autovesk.loss}{31}
\pndef{sc.red.gold512.autovesk}{5.36}
\pndef{sc.red.gold512.autovesk.n}{257}
\pndef{rel.red.gold512.autovesk-ilp}{1.07}
\pndef{rel.red.gold512.autovesk-ilp.n}{257}
\pndef{rel.red.gold512.autovesk-ilp.lo}{1.03}
\pndef{rel.red.gold512.autovesk-ilp.hi}{1.13}
\pndef{rel.red.gold512.autovesk-ilp.win}{108}
\pndef{rel.red.gold512.autovesk-ilp.tie}{125}
\pndef{rel.red.gold512.autovesk-ilp.loss}{24}
\pndef{sc.red.gold512.autovesk-ilp}{5.37}
\pndef{sc.red.gold512.autovesk-ilp.n}{257}
\pndef{rel.red.gold512.autovesk-tti}{1.06}
\pndef{rel.red.gold512.autovesk-tti.n}{257}
\pndef{rel.red.gold512.autovesk-tti.lo}{1.02}
\pndef{rel.red.gold512.autovesk-tti.hi}{1.12}
\pndef{rel.red.gold512.autovesk-tti.win}{100}
\pndef{rel.red.gold512.autovesk-tti.tie}{125}
\pndef{rel.red.gold512.autovesk-tti.loss}{32}
\pndef{sc.red.gold512.autovesk-tti}{5.32}
\pndef{sc.red.gold512.autovesk-tti.n}{257}
\pndef{rel.red.gold512.autovesk-dp}{1.07}
\pndef{rel.red.gold512.autovesk-dp.n}{257}
\pndef{rel.red.gold512.autovesk-dp.lo}{1.03}
\pndef{rel.red.gold512.autovesk-dp.hi}{1.13}
\pndef{rel.red.gold512.autovesk-dp.win}{110}
\pndef{rel.red.gold512.autovesk-dp.tie}{125}
\pndef{rel.red.gold512.autovesk-dp.loss}{22}
\pndef{sc.red.gold512.autovesk-dp}{5.39}
\pndef{sc.red.gold512.autovesk-dp.n}{257}
\pndef{rel.red.gold512.vegen}{0.22}
\pndef{rel.red.gold512.vegen.n}{257}
\pndef{rel.red.gold512.vegen.lo}{0.18}
\pndef{rel.red.gold512.vegen.hi}{0.26}
\pndef{rel.red.gold512.vegen.win}{0}
\pndef{rel.red.gold512.vegen.tie}{0}
\pndef{rel.red.gold512.vegen.loss}{257}
\pndef{sc.red.gold512.vegen}{1.00}
\pndef{sc.red.gold512.vegen.n}{257}
\pndef{rel.red.gold512.vegen-nolv}{0.22}
\pndef{rel.red.gold512.vegen-nolv.n}{257}
\pndef{rel.red.gold512.vegen-nolv.lo}{0.18}
\pndef{rel.red.gold512.vegen-nolv.hi}{0.26}
\pndef{rel.red.gold512.vegen-nolv.win}{0}
\pndef{rel.red.gold512.vegen-nolv.tie}{2}
\pndef{rel.red.gold512.vegen-nolv.loss}{255}
\pndef{sc.red.gold512.vegen-nolv}{1.00}
\pndef{sc.red.gold512.vegen-nolv.n}{257}
\pndef{rel.red.gold512.goslp}{0.22}
\pndef{rel.red.gold512.goslp.n}{257}
\pndef{rel.red.gold512.goslp.lo}{0.19}
\pndef{rel.red.gold512.goslp.hi}{0.27}
\pndef{rel.red.gold512.goslp.win}{0}
\pndef{rel.red.gold512.goslp.tie}{0}
\pndef{rel.red.gold512.goslp.loss}{257}
\pndef{sc.red.gold512.goslp}{1.05}
\pndef{sc.red.gold512.goslp.n}{257}
\pndef{rel.red.gold512.goslp-positional}{0.22}
\pndef{rel.red.gold512.goslp-positional.n}{257}
\pndef{rel.red.gold512.goslp-positional.lo}{0.19}
\pndef{rel.red.gold512.goslp-positional.hi}{0.27}
\pndef{rel.red.gold512.goslp-positional.win}{0}
\pndef{rel.red.gold512.goslp-positional.tie}{0}
\pndef{rel.red.gold512.goslp-positional.loss}{257}
\pndef{sc.red.gold512.goslp-positional}{1.05}
\pndef{sc.red.gold512.goslp-positional.n}{257}
\pndef{sc.red.zen2.llvm-slp}{4.85}
\pndef{sc.red.zen2.llvm-slp.n}{257}
\pndef{rel.red.zen2.llvm-slp-loopsrc}{0.69}
\pndef{rel.red.zen2.llvm-slp-loopsrc.n}{257}
\pndef{rel.red.zen2.llvm-slp-loopsrc.lo}{0.56}
\pndef{rel.red.zen2.llvm-slp-loopsrc.hi}{0.84}
\pndef{rel.red.zen2.llvm-slp-loopsrc.win}{22}
\pndef{rel.red.zen2.llvm-slp-loopsrc.tie}{83}
\pndef{rel.red.zen2.llvm-slp-loopsrc.loss}{152}
\pndef{sc.red.zen2.llvm-slp-loopsrc}{3.36}
\pndef{sc.red.zen2.llvm-slp-loopsrc.n}{257}
\pndef{rel.red.zen2.autovesk}{1.01}
\pndef{rel.red.zen2.autovesk.n}{257}
\pndef{rel.red.zen2.autovesk.lo}{0.98}
\pndef{rel.red.zen2.autovesk.hi}{1.06}
\pndef{rel.red.zen2.autovesk.win}{68}
\pndef{rel.red.zen2.autovesk.tie}{144}
\pndef{rel.red.zen2.autovesk.loss}{45}
\pndef{sc.red.zen2.autovesk}{4.92}
\pndef{sc.red.zen2.autovesk.n}{257}
\pndef{rel.red.zen2.autovesk-ilp}{1.01}
\pndef{rel.red.zen2.autovesk-ilp.n}{257}
\pndef{rel.red.zen2.autovesk-ilp.lo}{0.97}
\pndef{rel.red.zen2.autovesk-ilp.hi}{1.06}
\pndef{rel.red.zen2.autovesk-ilp.win}{61}
\pndef{rel.red.zen2.autovesk-ilp.tie}{151}
\pndef{rel.red.zen2.autovesk-ilp.loss}{45}
\pndef{sc.red.zen2.autovesk-ilp}{4.91}
\pndef{sc.red.zen2.autovesk-ilp.n}{257}
\pndef{rel.red.zen2.autovesk-tti}{1.01}
\pndef{rel.red.zen2.autovesk-tti.n}{257}
\pndef{rel.red.zen2.autovesk-tti.lo}{0.98}
\pndef{rel.red.zen2.autovesk-tti.hi}{1.05}
\pndef{rel.red.zen2.autovesk-tti.win}{64}
\pndef{rel.red.zen2.autovesk-tti.tie}{146}
\pndef{rel.red.zen2.autovesk-tti.loss}{47}
\pndef{sc.red.zen2.autovesk-tti}{4.91}
\pndef{sc.red.zen2.autovesk-tti.n}{257}
\pndef{rel.red.zen2.autovesk-dp}{1.02}
\pndef{rel.red.zen2.autovesk-dp.n}{257}
\pndef{rel.red.zen2.autovesk-dp.lo}{0.99}
\pndef{rel.red.zen2.autovesk-dp.hi}{1.06}
\pndef{rel.red.zen2.autovesk-dp.win}{61}
\pndef{rel.red.zen2.autovesk-dp.tie}{161}
\pndef{rel.red.zen2.autovesk-dp.loss}{35}
\pndef{sc.red.zen2.autovesk-dp}{4.94}
\pndef{sc.red.zen2.autovesk-dp.n}{257}
\pndef{rel.red.zen2.vegen}{0.21}
\pndef{rel.red.zen2.vegen.n}{257}
\pndef{rel.red.zen2.vegen.lo}{0.18}
\pndef{rel.red.zen2.vegen.hi}{0.24}
\pndef{rel.red.zen2.vegen.win}{0}
\pndef{rel.red.zen2.vegen.tie}{5}
\pndef{rel.red.zen2.vegen.loss}{252}
\pndef{sc.red.zen2.vegen}{1.00}
\pndef{sc.red.zen2.vegen.n}{257}
\pndef{rel.red.zen2.vegen-nolv}{0.21}
\pndef{rel.red.zen2.vegen-nolv.n}{257}
\pndef{rel.red.zen2.vegen-nolv.lo}{0.18}
\pndef{rel.red.zen2.vegen-nolv.hi}{0.24}
\pndef{rel.red.zen2.vegen-nolv.win}{2}
\pndef{rel.red.zen2.vegen-nolv.tie}{2}
\pndef{rel.red.zen2.vegen-nolv.loss}{253}
\pndef{sc.red.zen2.vegen-nolv}{1.00}
\pndef{sc.red.zen2.vegen-nolv.n}{257}
\pndef{rel.red.zen2.goslp}{0.23}
\pndef{rel.red.zen2.goslp.n}{257}
\pndef{rel.red.zen2.goslp.lo}{0.18}
\pndef{rel.red.zen2.goslp.hi}{0.29}
\pndef{rel.red.zen2.goslp.win}{2}
\pndef{rel.red.zen2.goslp.tie}{4}
\pndef{rel.red.zen2.goslp.loss}{251}
\pndef{sc.red.zen2.goslp}{1.11}
\pndef{sc.red.zen2.goslp.n}{257}
\pndef{rel.red.zen2.goslp-positional}{--}
\pndef{rel.red.zen2.goslp-positional.n}{--}
\pndef{rel.red.zen2.goslp-positional.lo}{--}
\pndef{rel.red.zen2.goslp-positional.hi}{--}
\pndef{rel.red.zen2.goslp-positional.win}{--}
\pndef{rel.red.zen2.goslp-positional.tie}{--}
\pndef{rel.red.zen2.goslp-positional.loss}{--}
\pndef{sc.red.zen2.goslp-positional}{--}
\pndef{sc.red.zen2.goslp-positional.n}{--}
\pndef{sc.red.zen5.llvm-slp}{3.69}
\pndef{sc.red.zen5.llvm-slp.n}{257}
\pndef{rel.red.zen5.llvm-slp-loopsrc}{0.70}
\pndef{rel.red.zen5.llvm-slp-loopsrc.n}{257}
\pndef{rel.red.zen5.llvm-slp-loopsrc.lo}{0.56}
\pndef{rel.red.zen5.llvm-slp-loopsrc.hi}{0.89}
\pndef{rel.red.zen5.llvm-slp-loopsrc.win}{30}
\pndef{rel.red.zen5.llvm-slp-loopsrc.tie}{97}
\pndef{rel.red.zen5.llvm-slp-loopsrc.loss}{130}
\pndef{sc.red.zen5.llvm-slp-loopsrc}{2.58}
\pndef{sc.red.zen5.llvm-slp-loopsrc.n}{257}
\pndef{rel.red.zen5.autovesk}{1.01}
\pndef{rel.red.zen5.autovesk.n}{257}
\pndef{rel.red.zen5.autovesk.lo}{0.98}
\pndef{rel.red.zen5.autovesk.hi}{1.04}
\pndef{rel.red.zen5.autovesk.win}{44}
\pndef{rel.red.zen5.autovesk.tie}{191}
\pndef{rel.red.zen5.autovesk.loss}{22}
\pndef{sc.red.zen5.autovesk}{3.72}
\pndef{sc.red.zen5.autovesk.n}{257}
\pndef{rel.red.zen5.autovesk-ilp}{1.01}
\pndef{rel.red.zen5.autovesk-ilp.n}{257}
\pndef{rel.red.zen5.autovesk-ilp.lo}{0.99}
\pndef{rel.red.zen5.autovesk-ilp.hi}{1.03}
\pndef{rel.red.zen5.autovesk-ilp.win}{46}
\pndef{rel.red.zen5.autovesk-ilp.tie}{187}
\pndef{rel.red.zen5.autovesk-ilp.loss}{24}
\pndef{sc.red.zen5.autovesk-ilp}{3.71}
\pndef{sc.red.zen5.autovesk-ilp.n}{257}
\pndef{rel.red.zen5.autovesk-tti}{1.01}
\pndef{rel.red.zen5.autovesk-tti.n}{257}
\pndef{rel.red.zen5.autovesk-tti.lo}{0.99}
\pndef{rel.red.zen5.autovesk-tti.hi}{1.03}
\pndef{rel.red.zen5.autovesk-tti.win}{39}
\pndef{rel.red.zen5.autovesk-tti.tie}{200}
\pndef{rel.red.zen5.autovesk-tti.loss}{18}
\pndef{sc.red.zen5.autovesk-tti}{3.72}
\pndef{sc.red.zen5.autovesk-tti.n}{257}
\pndef{rel.red.zen5.autovesk-dp}{1.01}
\pndef{rel.red.zen5.autovesk-dp.n}{257}
\pndef{rel.red.zen5.autovesk-dp.lo}{0.99}
\pndef{rel.red.zen5.autovesk-dp.hi}{1.04}
\pndef{rel.red.zen5.autovesk-dp.win}{41}
\pndef{rel.red.zen5.autovesk-dp.tie}{200}
\pndef{rel.red.zen5.autovesk-dp.loss}{16}
\pndef{sc.red.zen5.autovesk-dp}{3.72}
\pndef{sc.red.zen5.autovesk-dp.n}{257}
\pndef{rel.red.zen5.vegen}{0.27}
\pndef{rel.red.zen5.vegen.n}{257}
\pndef{rel.red.zen5.vegen.lo}{0.24}
\pndef{rel.red.zen5.vegen.hi}{0.30}
\pndef{rel.red.zen5.vegen.win}{0}
\pndef{rel.red.zen5.vegen.tie}{12}
\pndef{rel.red.zen5.vegen.loss}{245}
\pndef{sc.red.zen5.vegen}{1.00}
\pndef{sc.red.zen5.vegen.n}{257}
\pndef{rel.red.zen5.vegen-nolv}{0.27}
\pndef{rel.red.zen5.vegen-nolv.n}{257}
\pndef{rel.red.zen5.vegen-nolv.lo}{0.24}
\pndef{rel.red.zen5.vegen-nolv.hi}{0.30}
\pndef{rel.red.zen5.vegen-nolv.win}{6}
\pndef{rel.red.zen5.vegen-nolv.tie}{6}
\pndef{rel.red.zen5.vegen-nolv.loss}{245}
\pndef{sc.red.zen5.vegen-nolv}{1.00}
\pndef{sc.red.zen5.vegen-nolv.n}{257}
\pndef{rel.red.zen5.goslp}{0.31}
\pndef{rel.red.zen5.goslp.n}{257}
\pndef{rel.red.zen5.goslp.lo}{0.25}
\pndef{rel.red.zen5.goslp.hi}{0.38}
\pndef{rel.red.zen5.goslp.win}{4}
\pndef{rel.red.zen5.goslp.tie}{7}
\pndef{rel.red.zen5.goslp.loss}{246}
\pndef{sc.red.zen5.goslp}{1.14}
\pndef{sc.red.zen5.goslp.n}{257}
\pndef{rel.red.zen5.goslp-positional}{0.31}
\pndef{rel.red.zen5.goslp-positional.n}{257}
\pndef{rel.red.zen5.goslp-positional.lo}{0.25}
\pndef{rel.red.zen5.goslp-positional.hi}{0.38}
\pndef{rel.red.zen5.goslp-positional.win}{4}
\pndef{rel.red.zen5.goslp-positional.tie}{7}
\pndef{rel.red.zen5.goslp-positional.loss}{246}
\pndef{sc.red.zen5.goslp-positional}{1.14}
\pndef{sc.red.zen5.goslp-positional.n}{257}
\pndef{sc.rest.gold2.llvm-slp}{2.19}
\pndef{sc.rest.gold2.llvm-slp.n}{390}
\pndef{rel.rest.gold2.llvm-slp-loopsrc}{0.62}
\pndef{rel.rest.gold2.llvm-slp-loopsrc.n}{390}
\pndef{rel.rest.gold2.llvm-slp-loopsrc.lo}{0.50}
\pndef{rel.rest.gold2.llvm-slp-loopsrc.hi}{0.76}
\pndef{rel.rest.gold2.llvm-slp-loopsrc.win}{9}
\pndef{rel.rest.gold2.llvm-slp-loopsrc.tie}{150}
\pndef{rel.rest.gold2.llvm-slp-loopsrc.loss}{231}
\pndef{sc.rest.gold2.llvm-slp-loopsrc}{1.35}
\pndef{sc.rest.gold2.llvm-slp-loopsrc.n}{390}
\pndef{rel.rest.gold2.autovesk}{1.01}
\pndef{rel.rest.gold2.autovesk.n}{390}
\pndef{rel.rest.gold2.autovesk.lo}{0.97}
\pndef{rel.rest.gold2.autovesk.hi}{1.07}
\pndef{rel.rest.gold2.autovesk.win}{67}
\pndef{rel.rest.gold2.autovesk.tie}{246}
\pndef{rel.rest.gold2.autovesk.loss}{77}
\pndef{sc.rest.gold2.autovesk}{2.21}
\pndef{sc.rest.gold2.autovesk.n}{390}
\pndef{rel.rest.gold2.autovesk-ilp}{1.02}
\pndef{rel.rest.gold2.autovesk-ilp.n}{390}
\pndef{rel.rest.gold2.autovesk-ilp.lo}{0.98}
\pndef{rel.rest.gold2.autovesk-ilp.hi}{1.07}
\pndef{rel.rest.gold2.autovesk-ilp.win}{70}
\pndef{rel.rest.gold2.autovesk-ilp.tie}{263}
\pndef{rel.rest.gold2.autovesk-ilp.loss}{57}
\pndef{sc.rest.gold2.autovesk-ilp}{2.23}
\pndef{sc.rest.gold2.autovesk-ilp.n}{390}
\pndef{rel.rest.gold2.autovesk-tti}{1.01}
\pndef{rel.rest.gold2.autovesk-tti.n}{390}
\pndef{rel.rest.gold2.autovesk-tti.lo}{0.97}
\pndef{rel.rest.gold2.autovesk-tti.hi}{1.07}
\pndef{rel.rest.gold2.autovesk-tti.win}{68}
\pndef{rel.rest.gold2.autovesk-tti.tie}{249}
\pndef{rel.rest.gold2.autovesk-tti.loss}{73}
\pndef{sc.rest.gold2.autovesk-tti}{2.21}
\pndef{sc.rest.gold2.autovesk-tti.n}{390}
\pndef{rel.rest.gold2.autovesk-dp}{1.02}
\pndef{rel.rest.gold2.autovesk-dp.n}{390}
\pndef{rel.rest.gold2.autovesk-dp.lo}{0.98}
\pndef{rel.rest.gold2.autovesk-dp.hi}{1.08}
\pndef{rel.rest.gold2.autovesk-dp.win}{69}
\pndef{rel.rest.gold2.autovesk-dp.tie}{288}
\pndef{rel.rest.gold2.autovesk-dp.loss}{33}
\pndef{sc.rest.gold2.autovesk-dp}{2.24}
\pndef{sc.rest.gold2.autovesk-dp.n}{390}
\pndef{rel.rest.gold2.vegen}{0.92}
\pndef{rel.rest.gold2.vegen.n}{390}
\pndef{rel.rest.gold2.vegen.lo}{0.89}
\pndef{rel.rest.gold2.vegen.hi}{0.95}
\pndef{rel.rest.gold2.vegen.win}{19}
\pndef{rel.rest.gold2.vegen.tie}{168}
\pndef{rel.rest.gold2.vegen.loss}{203}
\pndef{sc.rest.gold2.vegen}{1.99}
\pndef{sc.rest.gold2.vegen.n}{390}
\pndef{rel.rest.gold2.vegen-nolv}{0.92}
\pndef{rel.rest.gold2.vegen-nolv.n}{390}
\pndef{rel.rest.gold2.vegen-nolv.lo}{0.89}
\pndef{rel.rest.gold2.vegen-nolv.hi}{0.96}
\pndef{rel.rest.gold2.vegen-nolv.win}{20}
\pndef{rel.rest.gold2.vegen-nolv.tie}{169}
\pndef{rel.rest.gold2.vegen-nolv.loss}{201}
\pndef{sc.rest.gold2.vegen-nolv}{2.00}
\pndef{sc.rest.gold2.vegen-nolv.n}{390}
\pndef{rel.rest.gold2.goslp}{0.99}
\pndef{rel.rest.gold2.goslp.n}{390}
\pndef{rel.rest.gold2.goslp.lo}{0.97}
\pndef{rel.rest.gold2.goslp.hi}{1.02}
\pndef{rel.rest.gold2.goslp.win}{52}
\pndef{rel.rest.gold2.goslp.tie}{268}
\pndef{rel.rest.gold2.goslp.loss}{70}
\pndef{sc.rest.gold2.goslp}{2.16}
\pndef{sc.rest.gold2.goslp.n}{390}
\pndef{rel.rest.gold2.goslp-positional}{0.95}
\pndef{rel.rest.gold2.goslp-positional.n}{390}
\pndef{rel.rest.gold2.goslp-positional.lo}{0.90}
\pndef{rel.rest.gold2.goslp-positional.hi}{1.00}
\pndef{rel.rest.gold2.goslp-positional.win}{56}
\pndef{rel.rest.gold2.goslp-positional.tie}{176}
\pndef{rel.rest.gold2.goslp-positional.loss}{158}
\pndef{sc.rest.gold2.goslp-positional}{2.06}
\pndef{sc.rest.gold2.goslp-positional.n}{390}
\pndef{sc.rest.gold512.llvm-slp}{2.47}
\pndef{sc.rest.gold512.llvm-slp.n}{390}
\pndef{rel.rest.gold512.llvm-slp-loopsrc}{0.63}
\pndef{rel.rest.gold512.llvm-slp-loopsrc.n}{390}
\pndef{rel.rest.gold512.llvm-slp-loopsrc.lo}{0.50}
\pndef{rel.rest.gold512.llvm-slp-loopsrc.hi}{0.78}
\pndef{rel.rest.gold512.llvm-slp-loopsrc.win}{25}
\pndef{rel.rest.gold512.llvm-slp-loopsrc.tie}{134}
\pndef{rel.rest.gold512.llvm-slp-loopsrc.loss}{231}
\pndef{sc.rest.gold512.llvm-slp-loopsrc}{1.55}
\pndef{sc.rest.gold512.llvm-slp-loopsrc.n}{390}
\pndef{rel.rest.gold512.autovesk}{0.99}
\pndef{rel.rest.gold512.autovesk.n}{390}
\pndef{rel.rest.gold512.autovesk.lo}{0.97}
\pndef{rel.rest.gold512.autovesk.hi}{1.01}
\pndef{rel.rest.gold512.autovesk.win}{57}
\pndef{rel.rest.gold512.autovesk.tie}{253}
\pndef{rel.rest.gold512.autovesk.loss}{80}
\pndef{sc.rest.gold512.autovesk}{2.44}
\pndef{sc.rest.gold512.autovesk.n}{390}
\pndef{rel.rest.gold512.autovesk-ilp}{0.96}
\pndef{rel.rest.gold512.autovesk-ilp.n}{390}
\pndef{rel.rest.gold512.autovesk-ilp.lo}{0.93}
\pndef{rel.rest.gold512.autovesk-ilp.hi}{1.00}
\pndef{rel.rest.gold512.autovesk-ilp.win}{60}
\pndef{rel.rest.gold512.autovesk-ilp.tie}{202}
\pndef{rel.rest.gold512.autovesk-ilp.loss}{128}
\pndef{sc.rest.gold512.autovesk-ilp}{2.38}
\pndef{sc.rest.gold512.autovesk-ilp.n}{390}
\pndef{rel.rest.gold512.autovesk-tti}{0.97}
\pndef{rel.rest.gold512.autovesk-tti.n}{390}
\pndef{rel.rest.gold512.autovesk-tti.lo}{0.94}
\pndef{rel.rest.gold512.autovesk-tti.hi}{1.00}
\pndef{rel.rest.gold512.autovesk-tti.win}{53}
\pndef{rel.rest.gold512.autovesk-tti.tie}{230}
\pndef{rel.rest.gold512.autovesk-tti.loss}{107}
\pndef{sc.rest.gold512.autovesk-tti}{2.40}
\pndef{sc.rest.gold512.autovesk-tti.n}{390}
\pndef{rel.rest.gold512.autovesk-dp}{1.00}
\pndef{rel.rest.gold512.autovesk-dp.n}{390}
\pndef{rel.rest.gold512.autovesk-dp.lo}{0.98}
\pndef{rel.rest.gold512.autovesk-dp.hi}{1.03}
\pndef{rel.rest.gold512.autovesk-dp.win}{60}
\pndef{rel.rest.gold512.autovesk-dp.tie}{261}
\pndef{rel.rest.gold512.autovesk-dp.loss}{69}
\pndef{sc.rest.gold512.autovesk-dp}{2.47}
\pndef{sc.rest.gold512.autovesk-dp.n}{390}
\pndef{rel.rest.gold512.vegen}{0.90}
\pndef{rel.rest.gold512.vegen.n}{390}
\pndef{rel.rest.gold512.vegen.lo}{0.86}
\pndef{rel.rest.gold512.vegen.hi}{0.94}
\pndef{rel.rest.gold512.vegen.win}{15}
\pndef{rel.rest.gold512.vegen.tie}{170}
\pndef{rel.rest.gold512.vegen.loss}{205}
\pndef{sc.rest.gold512.vegen}{2.21}
\pndef{sc.rest.gold512.vegen.n}{390}
\pndef{rel.rest.gold512.vegen-nolv}{0.91}
\pndef{rel.rest.gold512.vegen-nolv.n}{390}
\pndef{rel.rest.gold512.vegen-nolv.lo}{0.87}
\pndef{rel.rest.gold512.vegen-nolv.hi}{0.94}
\pndef{rel.rest.gold512.vegen-nolv.win}{18}
\pndef{rel.rest.gold512.vegen-nolv.tie}{174}
\pndef{rel.rest.gold512.vegen-nolv.loss}{198}
\pndef{sc.rest.gold512.vegen-nolv}{2.22}
\pndef{sc.rest.gold512.vegen-nolv.n}{390}
\pndef{rel.rest.gold512.goslp}{1.00}
\pndef{rel.rest.gold512.goslp.n}{390}
\pndef{rel.rest.gold512.goslp.lo}{0.99}
\pndef{rel.rest.gold512.goslp.hi}{1.02}
\pndef{rel.rest.gold512.goslp.win}{59}
\pndef{rel.rest.gold512.goslp.tie}{264}
\pndef{rel.rest.gold512.goslp.loss}{67}
\pndef{sc.rest.gold512.goslp}{2.43}
\pndef{sc.rest.gold512.goslp.n}{390}
\pndef{rel.rest.gold512.goslp-positional}{0.94}
\pndef{rel.rest.gold512.goslp-positional.n}{390}
\pndef{rel.rest.gold512.goslp-positional.lo}{0.88}
\pndef{rel.rest.gold512.goslp-positional.hi}{1.00}
\pndef{rel.rest.gold512.goslp-positional.win}{55}
\pndef{rel.rest.gold512.goslp-positional.tie}{171}
\pndef{rel.rest.gold512.goslp-positional.loss}{164}
\pndef{sc.rest.gold512.goslp-positional}{2.27}
\pndef{sc.rest.gold512.goslp-positional.n}{390}
\pndef{sc.rest.zen2.llvm-slp}{2.16}
\pndef{sc.rest.zen2.llvm-slp.n}{390}
\pndef{rel.rest.zen2.llvm-slp-loopsrc}{0.61}
\pndef{rel.rest.zen2.llvm-slp-loopsrc.n}{390}
\pndef{rel.rest.zen2.llvm-slp-loopsrc.lo}{0.47}
\pndef{rel.rest.zen2.llvm-slp-loopsrc.hi}{0.78}
\pndef{rel.rest.zen2.llvm-slp-loopsrc.win}{27}
\pndef{rel.rest.zen2.llvm-slp-loopsrc.tie}{153}
\pndef{rel.rest.zen2.llvm-slp-loopsrc.loss}{210}
\pndef{sc.rest.zen2.llvm-slp-loopsrc}{1.31}
\pndef{sc.rest.zen2.llvm-slp-loopsrc.n}{390}
\pndef{rel.rest.zen2.autovesk}{1.02}
\pndef{rel.rest.zen2.autovesk.n}{390}
\pndef{rel.rest.zen2.autovesk.lo}{1.00}
\pndef{rel.rest.zen2.autovesk.hi}{1.05}
\pndef{rel.rest.zen2.autovesk.win}{102}
\pndef{rel.rest.zen2.autovesk.tie}{251}
\pndef{rel.rest.zen2.autovesk.loss}{37}
\pndef{sc.rest.zen2.autovesk}{2.21}
\pndef{sc.rest.zen2.autovesk.n}{390}
\pndef{rel.rest.zen2.autovesk-ilp}{1.02}
\pndef{rel.rest.zen2.autovesk-ilp.n}{390}
\pndef{rel.rest.zen2.autovesk-ilp.lo}{0.99}
\pndef{rel.rest.zen2.autovesk-ilp.hi}{1.05}
\pndef{rel.rest.zen2.autovesk-ilp.win}{99}
\pndef{rel.rest.zen2.autovesk-ilp.tie}{253}
\pndef{rel.rest.zen2.autovesk-ilp.loss}{38}
\pndef{sc.rest.zen2.autovesk-ilp}{2.20}
\pndef{sc.rest.zen2.autovesk-ilp.n}{390}
\pndef{rel.rest.zen2.autovesk-tti}{1.02}
\pndef{rel.rest.zen2.autovesk-tti.n}{390}
\pndef{rel.rest.zen2.autovesk-tti.lo}{0.99}
\pndef{rel.rest.zen2.autovesk-tti.hi}{1.05}
\pndef{rel.rest.zen2.autovesk-tti.win}{97}
\pndef{rel.rest.zen2.autovesk-tti.tie}{254}
\pndef{rel.rest.zen2.autovesk-tti.loss}{39}
\pndef{sc.rest.zen2.autovesk-tti}{2.20}
\pndef{sc.rest.zen2.autovesk-tti.n}{390}
\pndef{rel.rest.zen2.autovesk-dp}{1.01}
\pndef{rel.rest.zen2.autovesk-dp.n}{390}
\pndef{rel.rest.zen2.autovesk-dp.lo}{0.99}
\pndef{rel.rest.zen2.autovesk-dp.hi}{1.05}
\pndef{rel.rest.zen2.autovesk-dp.win}{85}
\pndef{rel.rest.zen2.autovesk-dp.tie}{266}
\pndef{rel.rest.zen2.autovesk-dp.loss}{39}
\pndef{sc.rest.zen2.autovesk-dp}{2.19}
\pndef{sc.rest.zen2.autovesk-dp.n}{390}
\pndef{rel.rest.zen2.vegen}{0.93}
\pndef{rel.rest.zen2.vegen.n}{390}
\pndef{rel.rest.zen2.vegen.lo}{0.89}
\pndef{rel.rest.zen2.vegen.hi}{0.98}
\pndef{rel.rest.zen2.vegen.win}{28}
\pndef{rel.rest.zen2.vegen.tie}{191}
\pndef{rel.rest.zen2.vegen.loss}{171}
\pndef{sc.rest.zen2.vegen}{2.02}
\pndef{sc.rest.zen2.vegen.n}{390}
\pndef{rel.rest.zen2.vegen-nolv}{0.93}
\pndef{rel.rest.zen2.vegen-nolv.n}{390}
\pndef{rel.rest.zen2.vegen-nolv.lo}{0.88}
\pndef{rel.rest.zen2.vegen-nolv.hi}{0.97}
\pndef{rel.rest.zen2.vegen-nolv.win}{25}
\pndef{rel.rest.zen2.vegen-nolv.tie}{195}
\pndef{rel.rest.zen2.vegen-nolv.loss}{170}
\pndef{sc.rest.zen2.vegen-nolv}{2.02}
\pndef{sc.rest.zen2.vegen-nolv.n}{390}
\pndef{rel.rest.zen2.goslp}{1.01}
\pndef{rel.rest.zen2.goslp.n}{390}
\pndef{rel.rest.zen2.goslp.lo}{0.99}
\pndef{rel.rest.zen2.goslp.hi}{1.04}
\pndef{rel.rest.zen2.goslp.win}{87}
\pndef{rel.rest.zen2.goslp.tie}{248}
\pndef{rel.rest.zen2.goslp.loss}{55}
\pndef{sc.rest.zen2.goslp}{2.19}
\pndef{sc.rest.zen2.goslp.n}{390}
\pndef{rel.rest.zen2.goslp-positional}{--}
\pndef{rel.rest.zen2.goslp-positional.n}{--}
\pndef{rel.rest.zen2.goslp-positional.lo}{--}
\pndef{rel.rest.zen2.goslp-positional.hi}{--}
\pndef{rel.rest.zen2.goslp-positional.win}{--}
\pndef{rel.rest.zen2.goslp-positional.tie}{--}
\pndef{rel.rest.zen2.goslp-positional.loss}{--}
\pndef{sc.rest.zen2.goslp-positional}{--}
\pndef{sc.rest.zen2.goslp-positional.n}{--}
\pndef{sc.rest.zen5.llvm-slp}{2.62}
\pndef{sc.rest.zen5.llvm-slp.n}{390}
\pndef{rel.rest.zen5.llvm-slp-loopsrc}{0.56}
\pndef{rel.rest.zen5.llvm-slp-loopsrc.n}{390}
\pndef{rel.rest.zen5.llvm-slp-loopsrc.lo}{0.43}
\pndef{rel.rest.zen5.llvm-slp-loopsrc.hi}{0.75}
\pndef{rel.rest.zen5.llvm-slp-loopsrc.win}{25}
\pndef{rel.rest.zen5.llvm-slp-loopsrc.tie}{149}
\pndef{rel.rest.zen5.llvm-slp-loopsrc.loss}{216}
\pndef{sc.rest.zen5.llvm-slp-loopsrc}{1.47}
\pndef{sc.rest.zen5.llvm-slp-loopsrc.n}{390}
\pndef{rel.rest.zen5.autovesk}{1.00}
\pndef{rel.rest.zen5.autovesk.n}{390}
\pndef{rel.rest.zen5.autovesk.lo}{0.98}
\pndef{rel.rest.zen5.autovesk.hi}{1.02}
\pndef{rel.rest.zen5.autovesk.win}{60}
\pndef{rel.rest.zen5.autovesk.tie}{255}
\pndef{rel.rest.zen5.autovesk.loss}{75}
\pndef{sc.rest.zen5.autovesk}{2.62}
\pndef{sc.rest.zen5.autovesk.n}{390}
\pndef{rel.rest.zen5.autovesk-ilp}{1.00}
\pndef{rel.rest.zen5.autovesk-ilp.n}{390}
\pndef{rel.rest.zen5.autovesk-ilp.lo}{0.98}
\pndef{rel.rest.zen5.autovesk-ilp.hi}{1.02}
\pndef{rel.rest.zen5.autovesk-ilp.win}{60}
\pndef{rel.rest.zen5.autovesk-ilp.tie}{258}
\pndef{rel.rest.zen5.autovesk-ilp.loss}{72}
\pndef{sc.rest.zen5.autovesk-ilp}{2.63}
\pndef{sc.rest.zen5.autovesk-ilp.n}{390}
\pndef{rel.rest.zen5.autovesk-tti}{1.00}
\pndef{rel.rest.zen5.autovesk-tti.n}{390}
\pndef{rel.rest.zen5.autovesk-tti.lo}{0.98}
\pndef{rel.rest.zen5.autovesk-tti.hi}{1.01}
\pndef{rel.rest.zen5.autovesk-tti.win}{51}
\pndef{rel.rest.zen5.autovesk-tti.tie}{256}
\pndef{rel.rest.zen5.autovesk-tti.loss}{83}
\pndef{sc.rest.zen5.autovesk-tti}{2.60}
\pndef{sc.rest.zen5.autovesk-tti.n}{390}
\pndef{rel.rest.zen5.autovesk-dp}{1.00}
\pndef{rel.rest.zen5.autovesk-dp.n}{390}
\pndef{rel.rest.zen5.autovesk-dp.lo}{0.98}
\pndef{rel.rest.zen5.autovesk-dp.hi}{1.02}
\pndef{rel.rest.zen5.autovesk-dp.win}{52}
\pndef{rel.rest.zen5.autovesk-dp.tie}{274}
\pndef{rel.rest.zen5.autovesk-dp.loss}{64}
\pndef{sc.rest.zen5.autovesk-dp}{2.62}
\pndef{sc.rest.zen5.autovesk-dp.n}{390}
\pndef{rel.rest.zen5.vegen}{0.89}
\pndef{rel.rest.zen5.vegen.n}{390}
\pndef{rel.rest.zen5.vegen.lo}{0.85}
\pndef{rel.rest.zen5.vegen.hi}{0.93}
\pndef{rel.rest.zen5.vegen.win}{19}
\pndef{rel.rest.zen5.vegen.tie}{113}
\pndef{rel.rest.zen5.vegen.loss}{258}
\pndef{sc.rest.zen5.vegen}{2.32}
\pndef{sc.rest.zen5.vegen.n}{390}
\pndef{rel.rest.zen5.vegen-nolv}{0.89}
\pndef{rel.rest.zen5.vegen-nolv.n}{390}
\pndef{rel.rest.zen5.vegen-nolv.lo}{0.85}
\pndef{rel.rest.zen5.vegen-nolv.hi}{0.93}
\pndef{rel.rest.zen5.vegen-nolv.win}{16}
\pndef{rel.rest.zen5.vegen-nolv.tie}{117}
\pndef{rel.rest.zen5.vegen-nolv.loss}{257}
\pndef{sc.rest.zen5.vegen-nolv}{2.32}
\pndef{sc.rest.zen5.vegen-nolv.n}{390}
\pndef{rel.rest.zen5.goslp}{0.98}
\pndef{rel.rest.zen5.goslp.n}{390}
\pndef{rel.rest.zen5.goslp.lo}{0.96}
\pndef{rel.rest.zen5.goslp.hi}{1.01}
\pndef{rel.rest.zen5.goslp.win}{58}
\pndef{rel.rest.zen5.goslp.tie}{215}
\pndef{rel.rest.zen5.goslp.loss}{117}
\pndef{sc.rest.zen5.goslp}{2.57}
\pndef{sc.rest.zen5.goslp.n}{390}
\pndef{rel.rest.zen5.goslp-positional}{0.94}
\pndef{rel.rest.zen5.goslp-positional.n}{390}
\pndef{rel.rest.zen5.goslp-positional.lo}{0.89}
\pndef{rel.rest.zen5.goslp-positional.hi}{0.99}
\pndef{rel.rest.zen5.goslp-positional.win}{58}
\pndef{rel.rest.zen5.goslp-positional.tie}{135}
\pndef{rel.rest.zen5.goslp-positional.loss}{197}
\pndef{sc.rest.zen5.goslp-positional}{2.45}
\pndef{sc.rest.zen5.goslp-positional.n}{390}
\pndef{sc.avset.gold2.llvm-slp}{2.91}
\pndef{sc.avset.gold2.llvm-slp.n}{647}
\pndef{rel.avset.gold2.llvm-slp-loopsrc}{0.62}
\pndef{rel.avset.gold2.llvm-slp-loopsrc.n}{647}
\pndef{rel.avset.gold2.llvm-slp-loopsrc.lo}{0.52}
\pndef{rel.avset.gold2.llvm-slp-loopsrc.hi}{0.74}
\pndef{rel.avset.gold2.llvm-slp-loopsrc.win}{45}
\pndef{rel.avset.gold2.llvm-slp-loopsrc.tie}{212}
\pndef{rel.avset.gold2.llvm-slp-loopsrc.loss}{390}
\pndef{sc.avset.gold2.llvm-slp-loopsrc}{1.81}
\pndef{sc.avset.gold2.llvm-slp-loopsrc.n}{647}
\pndef{rel.avset.gold2.autovesk}{1.02}
\pndef{rel.avset.gold2.autovesk.n}{647}
\pndef{rel.avset.gold2.autovesk.lo}{0.99}
\pndef{rel.avset.gold2.autovesk.hi}{1.06}
\pndef{rel.avset.gold2.autovesk.win}{150}
\pndef{rel.avset.gold2.autovesk.tie}{391}
\pndef{rel.avset.gold2.autovesk.loss}{106}
\pndef{sc.avset.gold2.autovesk}{2.96}
\pndef{sc.avset.gold2.autovesk.n}{647}
\pndef{rel.avset.gold2.autovesk-ilp}{1.03}
\pndef{rel.avset.gold2.autovesk-ilp.n}{647}
\pndef{rel.avset.gold2.autovesk-ilp.lo}{0.99}
\pndef{rel.avset.gold2.autovesk-ilp.hi}{1.06}
\pndef{rel.avset.gold2.autovesk-ilp.win}{151}
\pndef{rel.avset.gold2.autovesk-ilp.tie}{414}
\pndef{rel.avset.gold2.autovesk-ilp.loss}{82}
\pndef{sc.avset.gold2.autovesk-ilp}{2.98}
\pndef{sc.avset.gold2.autovesk-ilp.n}{647}
\pndef{rel.avset.gold2.autovesk-tti}{1.02}
\pndef{rel.avset.gold2.autovesk-tti.n}{647}
\pndef{rel.avset.gold2.autovesk-tti.lo}{0.99}
\pndef{rel.avset.gold2.autovesk-tti.hi}{1.06}
\pndef{rel.avset.gold2.autovesk-tti.win}{152}
\pndef{rel.avset.gold2.autovesk-tti.tie}{391}
\pndef{rel.avset.gold2.autovesk-tti.loss}{104}
\pndef{sc.avset.gold2.autovesk-tti}{2.96}
\pndef{sc.avset.gold2.autovesk-tti.n}{647}
\pndef{rel.avset.gold2.autovesk-dp}{1.03}
\pndef{rel.avset.gold2.autovesk-dp.n}{647}
\pndef{rel.avset.gold2.autovesk-dp.lo}{1.00}
\pndef{rel.avset.gold2.autovesk-dp.hi}{1.06}
\pndef{rel.avset.gold2.autovesk-dp.win}{150}
\pndef{rel.avset.gold2.autovesk-dp.tie}{442}
\pndef{rel.avset.gold2.autovesk-dp.loss}{55}
\pndef{sc.avset.gold2.autovesk-dp}{2.99}
\pndef{sc.avset.gold2.autovesk-dp.n}{647}
\pndef{rel.avset.gold2.vegen}{0.54}
\pndef{rel.avset.gold2.vegen.n}{647}
\pndef{rel.avset.gold2.vegen.lo}{0.40}
\pndef{rel.avset.gold2.vegen.hi}{0.71}
\pndef{rel.avset.gold2.vegen.win}{21}
\pndef{rel.avset.gold2.vegen.tie}{171}
\pndef{rel.avset.gold2.vegen.loss}{455}
\pndef{sc.avset.gold2.vegen}{1.52}
\pndef{sc.avset.gold2.vegen.n}{647}
\pndef{rel.avset.gold2.vegen-nolv}{0.54}
\pndef{rel.avset.gold2.vegen-nolv.n}{647}
\pndef{rel.avset.gold2.vegen-nolv.lo}{0.39}
\pndef{rel.avset.gold2.vegen-nolv.hi}{0.71}
\pndef{rel.avset.gold2.vegen-nolv.win}{22}
\pndef{rel.avset.gold2.vegen-nolv.tie}{172}
\pndef{rel.avset.gold2.vegen-nolv.loss}{453}
\pndef{sc.avset.gold2.vegen-nolv}{1.52}
\pndef{sc.avset.gold2.vegen-nolv.n}{647}
\pndef{rel.avset.gold2.goslp}{0.57}
\pndef{rel.avset.gold2.goslp.n}{647}
\pndef{rel.avset.gold2.goslp.lo}{0.41}
\pndef{rel.avset.gold2.goslp.hi}{0.77}
\pndef{rel.avset.gold2.goslp.win}{52}
\pndef{rel.avset.gold2.goslp.tie}{268}
\pndef{rel.avset.gold2.goslp.loss}{327}
\pndef{sc.avset.gold2.goslp}{1.62}
\pndef{sc.avset.gold2.goslp.n}{647}
\pndef{rel.avset.gold2.goslp-positional}{0.55}
\pndef{rel.avset.gold2.goslp-positional.n}{647}
\pndef{rel.avset.gold2.goslp-positional.lo}{0.40}
\pndef{rel.avset.gold2.goslp-positional.hi}{0.74}
\pndef{rel.avset.gold2.goslp-positional.win}{57}
\pndef{rel.avset.gold2.goslp-positional.tie}{176}
\pndef{rel.avset.gold2.goslp-positional.loss}{414}
\pndef{sc.avset.gold2.goslp-positional}{1.58}
\pndef{sc.avset.gold2.goslp-positional.n}{647}
\pndef{sc.avset.gold512.llvm-slp}{3.28}
\pndef{sc.avset.gold512.llvm-slp.n}{647}
\pndef{rel.avset.gold512.llvm-slp-loopsrc}{0.61}
\pndef{rel.avset.gold512.llvm-slp-loopsrc.n}{647}
\pndef{rel.avset.gold512.llvm-slp-loopsrc.lo}{0.52}
\pndef{rel.avset.gold512.llvm-slp-loopsrc.hi}{0.73}
\pndef{rel.avset.gold512.llvm-slp-loopsrc.win}{50}
\pndef{rel.avset.gold512.llvm-slp-loopsrc.tie}{202}
\pndef{rel.avset.gold512.llvm-slp-loopsrc.loss}{395}
\pndef{sc.avset.gold512.llvm-slp-loopsrc}{2.01}
\pndef{sc.avset.gold512.llvm-slp-loopsrc.n}{647}
\pndef{rel.avset.gold512.autovesk}{1.02}
\pndef{rel.avset.gold512.autovesk.n}{647}
\pndef{rel.avset.gold512.autovesk.lo}{0.99}
\pndef{rel.avset.gold512.autovesk.hi}{1.05}
\pndef{rel.avset.gold512.autovesk.win}{160}
\pndef{rel.avset.gold512.autovesk.tie}{376}
\pndef{rel.avset.gold512.autovesk.loss}{111}
\pndef{sc.avset.gold512.autovesk}{3.34}
\pndef{sc.avset.gold512.autovesk.n}{647}
\pndef{rel.avset.gold512.autovesk-ilp}{1.00}
\pndef{rel.avset.gold512.autovesk-ilp.n}{647}
\pndef{rel.avset.gold512.autovesk-ilp.lo}{0.97}
\pndef{rel.avset.gold512.autovesk-ilp.hi}{1.04}
\pndef{rel.avset.gold512.autovesk-ilp.win}{168}
\pndef{rel.avset.gold512.autovesk-ilp.tie}{327}
\pndef{rel.avset.gold512.autovesk-ilp.loss}{152}
\pndef{sc.avset.gold512.autovesk-ilp}{3.29}
\pndef{sc.avset.gold512.autovesk-ilp.n}{647}
\pndef{rel.avset.gold512.autovesk-tti}{1.00}
\pndef{rel.avset.gold512.autovesk-tti.n}{647}
\pndef{rel.avset.gold512.autovesk-tti.lo}{0.97}
\pndef{rel.avset.gold512.autovesk-tti.hi}{1.04}
\pndef{rel.avset.gold512.autovesk-tti.win}{153}
\pndef{rel.avset.gold512.autovesk-tti.tie}{355}
\pndef{rel.avset.gold512.autovesk-tti.loss}{139}
\pndef{sc.avset.gold512.autovesk-tti}{3.29}
\pndef{sc.avset.gold512.autovesk-tti.n}{647}
\pndef{rel.avset.gold512.autovesk-dp}{1.03}
\pndef{rel.avset.gold512.autovesk-dp.n}{647}
\pndef{rel.avset.gold512.autovesk-dp.lo}{1.00}
\pndef{rel.avset.gold512.autovesk-dp.hi}{1.06}
\pndef{rel.avset.gold512.autovesk-dp.win}{170}
\pndef{rel.avset.gold512.autovesk-dp.tie}{386}
\pndef{rel.avset.gold512.autovesk-dp.loss}{91}
\pndef{sc.avset.gold512.autovesk-dp}{3.37}
\pndef{sc.avset.gold512.autovesk-dp.n}{647}
\pndef{rel.avset.gold512.vegen}{0.51}
\pndef{rel.avset.gold512.vegen.n}{647}
\pndef{rel.avset.gold512.vegen.lo}{0.37}
\pndef{rel.avset.gold512.vegen.hi}{0.70}
\pndef{rel.avset.gold512.vegen.win}{15}
\pndef{rel.avset.gold512.vegen.tie}{170}
\pndef{rel.avset.gold512.vegen.loss}{462}
\pndef{sc.avset.gold512.vegen}{1.61}
\pndef{sc.avset.gold512.vegen.n}{647}
\pndef{rel.avset.gold512.vegen-nolv}{0.52}
\pndef{rel.avset.gold512.vegen-nolv.n}{647}
\pndef{rel.avset.gold512.vegen-nolv.lo}{0.37}
\pndef{rel.avset.gold512.vegen-nolv.hi}{0.70}
\pndef{rel.avset.gold512.vegen-nolv.win}{18}
\pndef{rel.avset.gold512.vegen-nolv.tie}{176}
\pndef{rel.avset.gold512.vegen-nolv.loss}{453}
\pndef{sc.avset.gold512.vegen-nolv}{1.62}
\pndef{sc.avset.gold512.vegen-nolv.n}{647}
\pndef{rel.avset.gold512.goslp}{0.55}
\pndef{rel.avset.gold512.goslp.n}{647}
\pndef{rel.avset.gold512.goslp.lo}{0.39}
\pndef{rel.avset.gold512.goslp.hi}{0.77}
\pndef{rel.avset.gold512.goslp.win}{59}
\pndef{rel.avset.gold512.goslp.tie}{264}
\pndef{rel.avset.gold512.goslp.loss}{324}
\pndef{sc.avset.gold512.goslp}{1.74}
\pndef{sc.avset.gold512.goslp.n}{647}
\pndef{rel.avset.gold512.goslp-positional}{0.53}
\pndef{rel.avset.gold512.goslp-positional.n}{647}
\pndef{rel.avset.gold512.goslp-positional.lo}{0.39}
\pndef{rel.avset.gold512.goslp-positional.hi}{0.73}
\pndef{rel.avset.gold512.goslp-positional.win}{55}
\pndef{rel.avset.gold512.goslp-positional.tie}{171}
\pndef{rel.avset.gold512.goslp-positional.loss}{421}
\pndef{sc.avset.gold512.goslp-positional}{1.67}
\pndef{sc.avset.gold512.goslp-positional.n}{647}
\pndef{sc.avset.zen2.llvm-slp}{2.98}
\pndef{sc.avset.zen2.llvm-slp.n}{647}
\pndef{rel.avset.zen2.llvm-slp-loopsrc}{0.64}
\pndef{rel.avset.zen2.llvm-slp-loopsrc.n}{647}
\pndef{rel.avset.zen2.llvm-slp-loopsrc.lo}{0.54}
\pndef{rel.avset.zen2.llvm-slp-loopsrc.hi}{0.76}
\pndef{rel.avset.zen2.llvm-slp-loopsrc.win}{49}
\pndef{rel.avset.zen2.llvm-slp-loopsrc.tie}{236}
\pndef{rel.avset.zen2.llvm-slp-loopsrc.loss}{362}
\pndef{sc.avset.zen2.llvm-slp-loopsrc}{1.90}
\pndef{sc.avset.zen2.llvm-slp-loopsrc.n}{647}
\pndef{rel.avset.zen2.autovesk}{1.02}
\pndef{rel.avset.zen2.autovesk.n}{647}
\pndef{rel.avset.zen2.autovesk.lo}{1.00}
\pndef{rel.avset.zen2.autovesk.hi}{1.05}
\pndef{rel.avset.zen2.autovesk.win}{170}
\pndef{rel.avset.zen2.autovesk.tie}{395}
\pndef{rel.avset.zen2.autovesk.loss}{82}
\pndef{sc.avset.zen2.autovesk}{3.03}
\pndef{sc.avset.zen2.autovesk.n}{647}
\pndef{rel.avset.zen2.autovesk-ilp}{1.02}
\pndef{rel.avset.zen2.autovesk-ilp.n}{647}
\pndef{rel.avset.zen2.autovesk-ilp.lo}{0.99}
\pndef{rel.avset.zen2.autovesk-ilp.hi}{1.04}
\pndef{rel.avset.zen2.autovesk-ilp.win}{160}
\pndef{rel.avset.zen2.autovesk-ilp.tie}{404}
\pndef{rel.avset.zen2.autovesk-ilp.loss}{83}
\pndef{sc.avset.zen2.autovesk-ilp}{3.03}
\pndef{sc.avset.zen2.autovesk-ilp.n}{647}
\pndef{rel.avset.zen2.autovesk-tti}{1.02}
\pndef{rel.avset.zen2.autovesk-tti.n}{647}
\pndef{rel.avset.zen2.autovesk-tti.lo}{1.00}
\pndef{rel.avset.zen2.autovesk-tti.hi}{1.04}
\pndef{rel.avset.zen2.autovesk-tti.win}{161}
\pndef{rel.avset.zen2.autovesk-tti.tie}{400}
\pndef{rel.avset.zen2.autovesk-tti.loss}{86}
\pndef{sc.avset.zen2.autovesk-tti}{3.03}
\pndef{sc.avset.zen2.autovesk-tti.n}{647}
\pndef{rel.avset.zen2.autovesk-dp}{1.02}
\pndef{rel.avset.zen2.autovesk-dp.n}{647}
\pndef{rel.avset.zen2.autovesk-dp.lo}{0.99}
\pndef{rel.avset.zen2.autovesk-dp.hi}{1.04}
\pndef{rel.avset.zen2.autovesk-dp.win}{146}
\pndef{rel.avset.zen2.autovesk-dp.tie}{427}
\pndef{rel.avset.zen2.autovesk-dp.loss}{74}
\pndef{sc.avset.zen2.autovesk-dp}{3.02}
\pndef{sc.avset.zen2.autovesk-dp.n}{647}
\pndef{rel.avset.zen2.vegen}{0.51}
\pndef{rel.avset.zen2.vegen.n}{647}
\pndef{rel.avset.zen2.vegen.lo}{0.36}
\pndef{rel.avset.zen2.vegen.hi}{0.71}
\pndef{rel.avset.zen2.vegen.win}{28}
\pndef{rel.avset.zen2.vegen.tie}{196}
\pndef{rel.avset.zen2.vegen.loss}{423}
\pndef{sc.avset.zen2.vegen}{1.53}
\pndef{sc.avset.zen2.vegen.n}{647}
\pndef{rel.avset.zen2.vegen-nolv}{0.51}
\pndef{rel.avset.zen2.vegen-nolv.n}{647}
\pndef{rel.avset.zen2.vegen-nolv.lo}{0.36}
\pndef{rel.avset.zen2.vegen-nolv.hi}{0.71}
\pndef{rel.avset.zen2.vegen-nolv.win}{27}
\pndef{rel.avset.zen2.vegen-nolv.tie}{197}
\pndef{rel.avset.zen2.vegen-nolv.loss}{423}
\pndef{sc.avset.zen2.vegen-nolv}{1.53}
\pndef{sc.avset.zen2.vegen-nolv.n}{647}
\pndef{rel.avset.zen2.goslp}{0.56}
\pndef{rel.avset.zen2.goslp.n}{647}
\pndef{rel.avset.zen2.goslp.lo}{0.39}
\pndef{rel.avset.zen2.goslp.hi}{0.78}
\pndef{rel.avset.zen2.goslp.win}{89}
\pndef{rel.avset.zen2.goslp.tie}{252}
\pndef{rel.avset.zen2.goslp.loss}{306}
\pndef{sc.avset.zen2.goslp}{1.67}
\pndef{sc.avset.zen2.goslp.n}{647}
\pndef{rel.avset.zen2.goslp-positional}{--}
\pndef{rel.avset.zen2.goslp-positional.n}{--}
\pndef{rel.avset.zen2.goslp-positional.lo}{--}
\pndef{rel.avset.zen2.goslp-positional.hi}{--}
\pndef{rel.avset.zen2.goslp-positional.win}{--}
\pndef{rel.avset.zen2.goslp-positional.tie}{--}
\pndef{rel.avset.zen2.goslp-positional.loss}{--}
\pndef{sc.avset.zen2.goslp-positional}{--}
\pndef{sc.avset.zen2.goslp-positional.n}{--}
\pndef{sc.avset.zen5.llvm-slp}{3.00}
\pndef{sc.avset.zen5.llvm-slp.n}{647}
\pndef{rel.avset.zen5.llvm-slp-loopsrc}{0.61}
\pndef{rel.avset.zen5.llvm-slp-loopsrc.n}{647}
\pndef{rel.avset.zen5.llvm-slp-loopsrc.lo}{0.50}
\pndef{rel.avset.zen5.llvm-slp-loopsrc.hi}{0.74}
\pndef{rel.avset.zen5.llvm-slp-loopsrc.win}{55}
\pndef{rel.avset.zen5.llvm-slp-loopsrc.tie}{246}
\pndef{rel.avset.zen5.llvm-slp-loopsrc.loss}{346}
\pndef{sc.avset.zen5.llvm-slp-loopsrc}{1.84}
\pndef{sc.avset.zen5.llvm-slp-loopsrc.n}{647}
\pndef{rel.avset.zen5.autovesk}{1.00}
\pndef{rel.avset.zen5.autovesk.n}{647}
\pndef{rel.avset.zen5.autovesk.lo}{0.99}
\pndef{rel.avset.zen5.autovesk.hi}{1.02}
\pndef{rel.avset.zen5.autovesk.win}{104}
\pndef{rel.avset.zen5.autovesk.tie}{446}
\pndef{rel.avset.zen5.autovesk.loss}{97}
\pndef{sc.avset.zen5.autovesk}{3.01}
\pndef{sc.avset.zen5.autovesk.n}{647}
\pndef{rel.avset.zen5.autovesk-ilp}{1.00}
\pndef{rel.avset.zen5.autovesk-ilp.n}{647}
\pndef{rel.avset.zen5.autovesk-ilp.lo}{0.99}
\pndef{rel.avset.zen5.autovesk-ilp.hi}{1.02}
\pndef{rel.avset.zen5.autovesk-ilp.win}{106}
\pndef{rel.avset.zen5.autovesk-ilp.tie}{445}
\pndef{rel.avset.zen5.autovesk-ilp.loss}{96}
\pndef{sc.avset.zen5.autovesk-ilp}{3.01}
\pndef{sc.avset.zen5.autovesk-ilp.n}{647}
\pndef{rel.avset.zen5.autovesk-tti}{1.00}
\pndef{rel.avset.zen5.autovesk-tti.n}{647}
\pndef{rel.avset.zen5.autovesk-tti.lo}{0.99}
\pndef{rel.avset.zen5.autovesk-tti.hi}{1.01}
\pndef{rel.avset.zen5.autovesk-tti.win}{90}
\pndef{rel.avset.zen5.autovesk-tti.tie}{456}
\pndef{rel.avset.zen5.autovesk-tti.loss}{101}
\pndef{sc.avset.zen5.autovesk-tti}{3.00}
\pndef{sc.avset.zen5.autovesk-tti.n}{647}
\pndef{rel.avset.zen5.autovesk-dp}{1.00}
\pndef{rel.avset.zen5.autovesk-dp.n}{647}
\pndef{rel.avset.zen5.autovesk-dp.lo}{0.99}
\pndef{rel.avset.zen5.autovesk-dp.hi}{1.02}
\pndef{rel.avset.zen5.autovesk-dp.win}{93}
\pndef{rel.avset.zen5.autovesk-dp.tie}{474}
\pndef{rel.avset.zen5.autovesk-dp.loss}{80}
\pndef{sc.avset.zen5.autovesk-dp}{3.01}
\pndef{sc.avset.zen5.autovesk-dp.n}{647}
\pndef{rel.avset.zen5.vegen}{0.55}
\pndef{rel.avset.zen5.vegen.n}{647}
\pndef{rel.avset.zen5.vegen.lo}{0.43}
\pndef{rel.avset.zen5.vegen.hi}{0.71}
\pndef{rel.avset.zen5.vegen.win}{19}
\pndef{rel.avset.zen5.vegen.tie}{125}
\pndef{rel.avset.zen5.vegen.loss}{503}
\pndef{sc.avset.zen5.vegen}{1.66}
\pndef{sc.avset.zen5.vegen.n}{647}
\pndef{rel.avset.zen5.vegen-nolv}{0.55}
\pndef{rel.avset.zen5.vegen-nolv.n}{647}
\pndef{rel.avset.zen5.vegen-nolv.lo}{0.43}
\pndef{rel.avset.zen5.vegen-nolv.hi}{0.71}
\pndef{rel.avset.zen5.vegen-nolv.win}{22}
\pndef{rel.avset.zen5.vegen-nolv.tie}{123}
\pndef{rel.avset.zen5.vegen-nolv.loss}{502}
\pndef{sc.avset.zen5.vegen-nolv}{1.66}
\pndef{sc.avset.zen5.vegen-nolv.n}{647}
\pndef{rel.avset.zen5.goslp}{0.62}
\pndef{rel.avset.zen5.goslp.n}{647}
\pndef{rel.avset.zen5.goslp.lo}{0.48}
\pndef{rel.avset.zen5.goslp.hi}{0.80}
\pndef{rel.avset.zen5.goslp.win}{62}
\pndef{rel.avset.zen5.goslp.tie}{222}
\pndef{rel.avset.zen5.goslp.loss}{363}
\pndef{sc.avset.zen5.goslp}{1.86}
\pndef{sc.avset.zen5.goslp.n}{647}
\pndef{rel.avset.zen5.goslp-positional}{0.60}
\pndef{rel.avset.zen5.goslp-positional.n}{647}
\pndef{rel.avset.zen5.goslp-positional.lo}{0.46}
\pndef{rel.avset.zen5.goslp-positional.hi}{0.78}
\pndef{rel.avset.zen5.goslp-positional.win}{62}
\pndef{rel.avset.zen5.goslp-positional.tie}{142}
\pndef{rel.avset.zen5.goslp-positional.loss}{443}
\pndef{sc.avset.zen5.goslp-positional}{1.81}
\pndef{sc.avset.zen5.goslp-positional.n}{647}
\pndef{sc.vegen.gold2.llvm-slp}{2.05}
\pndef{sc.vegen.gold2.llvm-slp.n}{37}
\pndef{rel.vegen.gold2.autovesk}{0.89}
\pndef{rel.vegen.gold2.autovesk.n}{35}
\pndef{rel.vegen.gold2.autovesk.lo}{0.76}
\pndef{rel.vegen.gold2.autovesk.hi}{1.01}
\pndef{rel.vegen.gold2.autovesk.win}{9}
\pndef{rel.vegen.gold2.autovesk.tie}{8}
\pndef{rel.vegen.gold2.autovesk.loss}{18}
\pndef{sc.vegen.gold2.autovesk}{1.83}
\pndef{sc.vegen.gold2.autovesk.n}{35}
\pndef{rel.vegen.gold2.autovesk-ilp}{0.87}
\pndef{rel.vegen.gold2.autovesk-ilp.n}{35}
\pndef{rel.vegen.gold2.autovesk-ilp.lo}{0.71}
\pndef{rel.vegen.gold2.autovesk-ilp.hi}{1.03}
\pndef{rel.vegen.gold2.autovesk-ilp.win}{9}
\pndef{rel.vegen.gold2.autovesk-ilp.tie}{16}
\pndef{rel.vegen.gold2.autovesk-ilp.loss}{10}
\pndef{sc.vegen.gold2.autovesk-ilp}{1.80}
\pndef{sc.vegen.gold2.autovesk-ilp.n}{35}
\pndef{rel.vegen.gold2.autovesk-tti}{0.90}
\pndef{rel.vegen.gold2.autovesk-tti.n}{35}
\pndef{rel.vegen.gold2.autovesk-tti.lo}{0.78}
\pndef{rel.vegen.gold2.autovesk-tti.hi}{1.03}
\pndef{rel.vegen.gold2.autovesk-tti.win}{10}
\pndef{rel.vegen.gold2.autovesk-tti.tie}{7}
\pndef{rel.vegen.gold2.autovesk-tti.loss}{18}
\pndef{sc.vegen.gold2.autovesk-tti}{1.86}
\pndef{sc.vegen.gold2.autovesk-tti.n}{35}
\pndef{rel.vegen.gold2.autovesk-dp}{0.89}
\pndef{rel.vegen.gold2.autovesk-dp.n}{35}
\pndef{rel.vegen.gold2.autovesk-dp.lo}{0.77}
\pndef{rel.vegen.gold2.autovesk-dp.hi}{1.02}
\pndef{rel.vegen.gold2.autovesk-dp.win}{5}
\pndef{rel.vegen.gold2.autovesk-dp.tie}{21}
\pndef{rel.vegen.gold2.autovesk-dp.loss}{9}
\pndef{sc.vegen.gold2.autovesk-dp}{1.85}
\pndef{sc.vegen.gold2.autovesk-dp.n}{35}
\pndef{rel.vegen.gold2.vegen}{0.81}
\pndef{rel.vegen.gold2.vegen.n}{37}
\pndef{rel.vegen.gold2.vegen.lo}{0.66}
\pndef{rel.vegen.gold2.vegen.hi}{0.97}
\pndef{rel.vegen.gold2.vegen.win}{7}
\pndef{rel.vegen.gold2.vegen.tie}{10}
\pndef{rel.vegen.gold2.vegen.loss}{20}
\pndef{sc.vegen.gold2.vegen}{1.64}
\pndef{sc.vegen.gold2.vegen.n}{37}
\pndef{rel.vegen.gold2.vegen-nolv}{0.81}
\pndef{rel.vegen.gold2.vegen-nolv.n}{37}
\pndef{rel.vegen.gold2.vegen-nolv.lo}{0.66}
\pndef{rel.vegen.gold2.vegen-nolv.hi}{0.97}
\pndef{rel.vegen.gold2.vegen-nolv.win}{5}
\pndef{rel.vegen.gold2.vegen-nolv.tie}{18}
\pndef{rel.vegen.gold2.vegen-nolv.loss}{14}
\pndef{sc.vegen.gold2.vegen-nolv}{1.64}
\pndef{sc.vegen.gold2.vegen-nolv.n}{37}
\pndef{rel.vegen.gold2.goslp}{0.69}
\pndef{rel.vegen.gold2.goslp.n}{37}
\pndef{rel.vegen.gold2.goslp.lo}{0.56}
\pndef{rel.vegen.gold2.goslp.hi}{0.84}
\pndef{rel.vegen.gold2.goslp.win}{6}
\pndef{rel.vegen.gold2.goslp.tie}{5}
\pndef{rel.vegen.gold2.goslp.loss}{26}
\pndef{sc.vegen.gold2.goslp}{1.40}
\pndef{sc.vegen.gold2.goslp.n}{37}
\pndef{rel.vegen.gold2.goslp-positional}{0.70}
\pndef{rel.vegen.gold2.goslp-positional.n}{37}
\pndef{rel.vegen.gold2.goslp-positional.lo}{0.55}
\pndef{rel.vegen.gold2.goslp-positional.hi}{0.84}
\pndef{rel.vegen.gold2.goslp-positional.win}{6}
\pndef{rel.vegen.gold2.goslp-positional.tie}{7}
\pndef{rel.vegen.gold2.goslp-positional.loss}{24}
\pndef{sc.vegen.gold2.goslp-positional}{1.43}
\pndef{sc.vegen.gold2.goslp-positional.n}{37}
\pndef{sc.vegen.gold512.llvm-slp}{2.01}
\pndef{sc.vegen.gold512.llvm-slp.n}{37}
\pndef{rel.vegen.gold512.autovesk}{0.95}
\pndef{rel.vegen.gold512.autovesk.n}{35}
\pndef{rel.vegen.gold512.autovesk.lo}{0.83}
\pndef{rel.vegen.gold512.autovesk.hi}{1.10}
\pndef{rel.vegen.gold512.autovesk.win}{9}
\pndef{rel.vegen.gold512.autovesk.tie}{1}
\pndef{rel.vegen.gold512.autovesk.loss}{25}
\pndef{sc.vegen.gold512.autovesk}{1.95}
\pndef{sc.vegen.gold512.autovesk.n}{35}
\pndef{rel.vegen.gold512.autovesk-ilp}{0.92}
\pndef{rel.vegen.gold512.autovesk-ilp.n}{35}
\pndef{rel.vegen.gold512.autovesk-ilp.lo}{0.76}
\pndef{rel.vegen.gold512.autovesk-ilp.hi}{1.08}
\pndef{rel.vegen.gold512.autovesk-ilp.win}{11}
\pndef{rel.vegen.gold512.autovesk-ilp.tie}{6}
\pndef{rel.vegen.gold512.autovesk-ilp.loss}{18}
\pndef{sc.vegen.gold512.autovesk-ilp}{1.88}
\pndef{sc.vegen.gold512.autovesk-ilp.n}{35}
\pndef{rel.vegen.gold512.autovesk-tti}{0.95}
\pndef{rel.vegen.gold512.autovesk-tti.n}{35}
\pndef{rel.vegen.gold512.autovesk-tti.lo}{0.83}
\pndef{rel.vegen.gold512.autovesk-tti.hi}{1.09}
\pndef{rel.vegen.gold512.autovesk-tti.win}{9}
\pndef{rel.vegen.gold512.autovesk-tti.tie}{4}
\pndef{rel.vegen.gold512.autovesk-tti.loss}{22}
\pndef{sc.vegen.gold512.autovesk-tti}{1.94}
\pndef{sc.vegen.gold512.autovesk-tti.n}{35}
\pndef{rel.vegen.gold512.autovesk-dp}{0.98}
\pndef{rel.vegen.gold512.autovesk-dp.n}{35}
\pndef{rel.vegen.gold512.autovesk-dp.lo}{0.86}
\pndef{rel.vegen.gold512.autovesk-dp.hi}{1.12}
\pndef{rel.vegen.gold512.autovesk-dp.win}{9}
\pndef{rel.vegen.gold512.autovesk-dp.tie}{6}
\pndef{rel.vegen.gold512.autovesk-dp.loss}{20}
\pndef{sc.vegen.gold512.autovesk-dp}{2.00}
\pndef{sc.vegen.gold512.autovesk-dp.n}{35}
\pndef{rel.vegen.gold512.vegen}{0.96}
\pndef{rel.vegen.gold512.vegen.n}{36}
\pndef{rel.vegen.gold512.vegen.lo}{0.84}
\pndef{rel.vegen.gold512.vegen.hi}{1.09}
\pndef{rel.vegen.gold512.vegen.win}{9}
\pndef{rel.vegen.gold512.vegen.tie}{12}
\pndef{rel.vegen.gold512.vegen.loss}{15}
\pndef{sc.vegen.gold512.vegen}{1.91}
\pndef{sc.vegen.gold512.vegen.n}{36}
\pndef{rel.vegen.gold512.vegen-nolv}{1.00}
\pndef{rel.vegen.gold512.vegen-nolv.n}{36}
\pndef{rel.vegen.gold512.vegen-nolv.lo}{0.88}
\pndef{rel.vegen.gold512.vegen-nolv.hi}{1.15}
\pndef{rel.vegen.gold512.vegen-nolv.win}{10}
\pndef{rel.vegen.gold512.vegen-nolv.tie}{18}
\pndef{rel.vegen.gold512.vegen-nolv.loss}{8}
\pndef{sc.vegen.gold512.vegen-nolv}{1.99}
\pndef{sc.vegen.gold512.vegen-nolv.n}{36}
\pndef{rel.vegen.gold512.goslp}{0.71}
\pndef{rel.vegen.gold512.goslp.n}{37}
\pndef{rel.vegen.gold512.goslp.lo}{0.56}
\pndef{rel.vegen.gold512.goslp.hi}{0.85}
\pndef{rel.vegen.gold512.goslp.win}{4}
\pndef{rel.vegen.gold512.goslp.tie}{6}
\pndef{rel.vegen.gold512.goslp.loss}{27}
\pndef{sc.vegen.gold512.goslp}{1.41}
\pndef{sc.vegen.gold512.goslp.n}{37}
\pndef{rel.vegen.gold512.goslp-positional}{0.71}
\pndef{rel.vegen.gold512.goslp-positional.n}{37}
\pndef{rel.vegen.gold512.goslp-positional.lo}{0.57}
\pndef{rel.vegen.gold512.goslp-positional.hi}{0.85}
\pndef{rel.vegen.gold512.goslp-positional.win}{5}
\pndef{rel.vegen.gold512.goslp-positional.tie}{6}
\pndef{rel.vegen.gold512.goslp-positional.loss}{26}
\pndef{sc.vegen.gold512.goslp-positional}{1.43}
\pndef{sc.vegen.gold512.goslp-positional.n}{37}
\pndef{sc.vegen.zen2.llvm-slp}{2.48}
\pndef{sc.vegen.zen2.llvm-slp.n}{37}
\pndef{rel.vegen.zen2.autovesk}{0.90}
\pndef{rel.vegen.zen2.autovesk.n}{35}
\pndef{rel.vegen.zen2.autovesk.lo}{0.78}
\pndef{rel.vegen.zen2.autovesk.hi}{1.03}
\pndef{rel.vegen.zen2.autovesk.win}{13}
\pndef{rel.vegen.zen2.autovesk.tie}{9}
\pndef{rel.vegen.zen2.autovesk.loss}{13}
\pndef{sc.vegen.zen2.autovesk}{2.26}
\pndef{sc.vegen.zen2.autovesk.n}{35}
\pndef{rel.vegen.zen2.autovesk-ilp}{0.77}
\pndef{rel.vegen.zen2.autovesk-ilp.n}{35}
\pndef{rel.vegen.zen2.autovesk-ilp.lo}{0.59}
\pndef{rel.vegen.zen2.autovesk-ilp.hi}{0.96}
\pndef{rel.vegen.zen2.autovesk-ilp.win}{6}
\pndef{rel.vegen.zen2.autovesk-ilp.tie}{17}
\pndef{rel.vegen.zen2.autovesk-ilp.loss}{12}
\pndef{sc.vegen.zen2.autovesk-ilp}{1.94}
\pndef{sc.vegen.zen2.autovesk-ilp.n}{35}
\pndef{rel.vegen.zen2.autovesk-tti}{0.93}
\pndef{rel.vegen.zen2.autovesk-tti.n}{35}
\pndef{rel.vegen.zen2.autovesk-tti.lo}{0.81}
\pndef{rel.vegen.zen2.autovesk-tti.hi}{1.06}
\pndef{rel.vegen.zen2.autovesk-tti.win}{12}
\pndef{rel.vegen.zen2.autovesk-tti.tie}{11}
\pndef{rel.vegen.zen2.autovesk-tti.loss}{12}
\pndef{sc.vegen.zen2.autovesk-tti}{2.33}
\pndef{sc.vegen.zen2.autovesk-tti.n}{35}
\pndef{rel.vegen.zen2.autovesk-dp}{0.87}
\pndef{rel.vegen.zen2.autovesk-dp.n}{35}
\pndef{rel.vegen.zen2.autovesk-dp.lo}{0.75}
\pndef{rel.vegen.zen2.autovesk-dp.hi}{1.00}
\pndef{rel.vegen.zen2.autovesk-dp.win}{6}
\pndef{rel.vegen.zen2.autovesk-dp.tie}{16}
\pndef{rel.vegen.zen2.autovesk-dp.loss}{13}
\pndef{sc.vegen.zen2.autovesk-dp}{2.18}
\pndef{sc.vegen.zen2.autovesk-dp.n}{35}
\pndef{rel.vegen.zen2.vegen}{0.83}
\pndef{rel.vegen.zen2.vegen.n}{37}
\pndef{rel.vegen.zen2.vegen.lo}{0.68}
\pndef{rel.vegen.zen2.vegen.hi}{1.00}
\pndef{rel.vegen.zen2.vegen.win}{8}
\pndef{rel.vegen.zen2.vegen.tie}{12}
\pndef{rel.vegen.zen2.vegen.loss}{17}
\pndef{sc.vegen.zen2.vegen}{2.07}
\pndef{sc.vegen.zen2.vegen.n}{37}
\pndef{rel.vegen.zen2.vegen-nolv}{0.81}
\pndef{rel.vegen.zen2.vegen-nolv.n}{37}
\pndef{rel.vegen.zen2.vegen-nolv.lo}{0.66}
\pndef{rel.vegen.zen2.vegen-nolv.hi}{0.97}
\pndef{rel.vegen.zen2.vegen-nolv.win}{6}
\pndef{rel.vegen.zen2.vegen-nolv.tie}{18}
\pndef{rel.vegen.zen2.vegen-nolv.loss}{13}
\pndef{sc.vegen.zen2.vegen-nolv}{2.03}
\pndef{sc.vegen.zen2.vegen-nolv.n}{37}
\pndef{rel.vegen.zen2.goslp}{0.63}
\pndef{rel.vegen.zen2.goslp.n}{37}
\pndef{rel.vegen.zen2.goslp.lo}{0.49}
\pndef{rel.vegen.zen2.goslp.hi}{0.81}
\pndef{rel.vegen.zen2.goslp.win}{8}
\pndef{rel.vegen.zen2.goslp.tie}{7}
\pndef{rel.vegen.zen2.goslp.loss}{22}
\pndef{sc.vegen.zen2.goslp}{1.59}
\pndef{sc.vegen.zen2.goslp.n}{37}
\pndef{rel.vegen.zen2.goslp-positional}{--}
\pndef{rel.vegen.zen2.goslp-positional.n}{--}
\pndef{rel.vegen.zen2.goslp-positional.lo}{--}
\pndef{rel.vegen.zen2.goslp-positional.hi}{--}
\pndef{rel.vegen.zen2.goslp-positional.win}{--}
\pndef{rel.vegen.zen2.goslp-positional.tie}{--}
\pndef{rel.vegen.zen2.goslp-positional.loss}{--}
\pndef{sc.vegen.zen2.goslp-positional}{--}
\pndef{sc.vegen.zen2.goslp-positional.n}{--}
\pndef{sc.vegen.zen5.llvm-slp}{2.33}
\pndef{sc.vegen.zen5.llvm-slp.n}{37}
\pndef{rel.vegen.zen5.autovesk}{0.94}
\pndef{rel.vegen.zen5.autovesk.n}{35}
\pndef{rel.vegen.zen5.autovesk.lo}{0.83}
\pndef{rel.vegen.zen5.autovesk.hi}{1.07}
\pndef{rel.vegen.zen5.autovesk.win}{5}
\pndef{rel.vegen.zen5.autovesk.tie}{20}
\pndef{rel.vegen.zen5.autovesk.loss}{10}
\pndef{sc.vegen.zen5.autovesk}{2.19}
\pndef{sc.vegen.zen5.autovesk.n}{35}
\pndef{rel.vegen.zen5.autovesk-ilp}{0.93}
\pndef{rel.vegen.zen5.autovesk-ilp.n}{35}
\pndef{rel.vegen.zen5.autovesk-ilp.lo}{0.79}
\pndef{rel.vegen.zen5.autovesk-ilp.hi}{1.09}
\pndef{rel.vegen.zen5.autovesk-ilp.win}{5}
\pndef{rel.vegen.zen5.autovesk-ilp.tie}{21}
\pndef{rel.vegen.zen5.autovesk-ilp.loss}{9}
\pndef{sc.vegen.zen5.autovesk-ilp}{2.16}
\pndef{sc.vegen.zen5.autovesk-ilp.n}{35}
\pndef{rel.vegen.zen5.autovesk-tti}{0.95}
\pndef{rel.vegen.zen5.autovesk-tti.n}{35}
\pndef{rel.vegen.zen5.autovesk-tti.lo}{0.83}
\pndef{rel.vegen.zen5.autovesk-tti.hi}{1.07}
\pndef{rel.vegen.zen5.autovesk-tti.win}{4}
\pndef{rel.vegen.zen5.autovesk-tti.tie}{21}
\pndef{rel.vegen.zen5.autovesk-tti.loss}{10}
\pndef{sc.vegen.zen5.autovesk-tti}{2.20}
\pndef{sc.vegen.zen5.autovesk-tti.n}{35}
\pndef{rel.vegen.zen5.autovesk-dp}{0.93}
\pndef{rel.vegen.zen5.autovesk-dp.n}{35}
\pndef{rel.vegen.zen5.autovesk-dp.lo}{0.81}
\pndef{rel.vegen.zen5.autovesk-dp.hi}{1.06}
\pndef{rel.vegen.zen5.autovesk-dp.win}{3}
\pndef{rel.vegen.zen5.autovesk-dp.tie}{22}
\pndef{rel.vegen.zen5.autovesk-dp.loss}{10}
\pndef{sc.vegen.zen5.autovesk-dp}{2.16}
\pndef{sc.vegen.zen5.autovesk-dp.n}{35}
\pndef{rel.vegen.zen5.vegen}{0.84}
\pndef{rel.vegen.zen5.vegen.n}{37}
\pndef{rel.vegen.zen5.vegen.lo}{0.69}
\pndef{rel.vegen.zen5.vegen.hi}{0.99}
\pndef{rel.vegen.zen5.vegen.win}{3}
\pndef{rel.vegen.zen5.vegen.tie}{24}
\pndef{rel.vegen.zen5.vegen.loss}{10}
\pndef{sc.vegen.zen5.vegen}{1.95}
\pndef{sc.vegen.zen5.vegen.n}{37}
\pndef{rel.vegen.zen5.vegen-nolv}{0.82}
\pndef{rel.vegen.zen5.vegen-nolv.n}{37}
\pndef{rel.vegen.zen5.vegen-nolv.lo}{0.67}
\pndef{rel.vegen.zen5.vegen-nolv.hi}{0.97}
\pndef{rel.vegen.zen5.vegen-nolv.win}{3}
\pndef{rel.vegen.zen5.vegen-nolv.tie}{21}
\pndef{rel.vegen.zen5.vegen-nolv.loss}{13}
\pndef{sc.vegen.zen5.vegen-nolv}{1.89}
\pndef{sc.vegen.zen5.vegen-nolv.n}{37}
\pndef{rel.vegen.zen5.goslp}{0.67}
\pndef{rel.vegen.zen5.goslp.n}{37}
\pndef{rel.vegen.zen5.goslp.lo}{0.51}
\pndef{rel.vegen.zen5.goslp.hi}{0.85}
\pndef{rel.vegen.zen5.goslp.win}{6}
\pndef{rel.vegen.zen5.goslp.tie}{11}
\pndef{rel.vegen.zen5.goslp.loss}{20}
\pndef{sc.vegen.zen5.goslp}{1.55}
\pndef{sc.vegen.zen5.goslp.n}{37}
\pndef{rel.vegen.zen5.goslp-positional}{0.68}
\pndef{rel.vegen.zen5.goslp-positional.n}{37}
\pndef{rel.vegen.zen5.goslp-positional.lo}{0.52}
\pndef{rel.vegen.zen5.goslp-positional.hi}{0.86}
\pndef{rel.vegen.zen5.goslp-positional.win}{6}
\pndef{rel.vegen.zen5.goslp-positional.tie}{12}
\pndef{rel.vegen.zen5.goslp-positional.loss}{19}
\pndef{sc.vegen.zen5.goslp-positional}{1.58}
\pndef{sc.vegen.zen5.goslp-positional.n}{37}
\pndef{sc.nas.gold2.llvm-slp}{1.11}
\pndef{sc.nas.gold2.llvm-slp.n}{7}
\pndef{rel.nas.gold2.autovesk}{0.99}
\pndef{rel.nas.gold2.autovesk.n}{7}
\pndef{rel.nas.gold2.autovesk.lo}{0.96}
\pndef{rel.nas.gold2.autovesk.hi}{1.01}
\pndef{rel.nas.gold2.autovesk.win}{0}
\pndef{rel.nas.gold2.autovesk.tie}{6}
\pndef{rel.nas.gold2.autovesk.loss}{1}
\pndef{sc.nas.gold2.autovesk}{1.09}
\pndef{sc.nas.gold2.autovesk.n}{7}
\pndef{rel.nas.gold2.autovesk-ilp}{0.99}
\pndef{rel.nas.gold2.autovesk-ilp.n}{7}
\pndef{rel.nas.gold2.autovesk-ilp.lo}{0.96}
\pndef{rel.nas.gold2.autovesk-ilp.hi}{1.02}
\pndef{rel.nas.gold2.autovesk-ilp.win}{0}
\pndef{rel.nas.gold2.autovesk-ilp.tie}{6}
\pndef{rel.nas.gold2.autovesk-ilp.loss}{1}
\pndef{sc.nas.gold2.autovesk-ilp}{1.10}
\pndef{sc.nas.gold2.autovesk-ilp.n}{7}
\pndef{rel.nas.gold2.autovesk-tti}{1.00}
\pndef{rel.nas.gold2.autovesk-tti.n}{7}
\pndef{rel.nas.gold2.autovesk-tti.lo}{1.00}
\pndef{rel.nas.gold2.autovesk-tti.hi}{1.01}
\pndef{rel.nas.gold2.autovesk-tti.win}{0}
\pndef{rel.nas.gold2.autovesk-tti.tie}{7}
\pndef{rel.nas.gold2.autovesk-tti.loss}{0}
\pndef{sc.nas.gold2.autovesk-tti}{1.11}
\pndef{sc.nas.gold2.autovesk-tti.n}{7}
\pndef{rel.nas.gold2.autovesk-dp}{1.00}
\pndef{rel.nas.gold2.autovesk-dp.n}{7}
\pndef{rel.nas.gold2.autovesk-dp.lo}{0.99}
\pndef{rel.nas.gold2.autovesk-dp.hi}{1.00}
\pndef{rel.nas.gold2.autovesk-dp.win}{0}
\pndef{rel.nas.gold2.autovesk-dp.tie}{7}
\pndef{rel.nas.gold2.autovesk-dp.loss}{0}
\pndef{sc.nas.gold2.autovesk-dp}{1.10}
\pndef{sc.nas.gold2.autovesk-dp.n}{7}
\pndef{rel.nas.gold2.vegen}{0.99}
\pndef{rel.nas.gold2.vegen.n}{7}
\pndef{rel.nas.gold2.vegen.lo}{0.96}
\pndef{rel.nas.gold2.vegen.hi}{1.00}
\pndef{rel.nas.gold2.vegen.win}{0}
\pndef{rel.nas.gold2.vegen.tie}{6}
\pndef{rel.nas.gold2.vegen.loss}{1}
\pndef{sc.nas.gold2.vegen}{1.08}
\pndef{sc.nas.gold2.vegen.n}{7}
\pndef{rel.nas.gold2.vegen-nolv}{0.95}
\pndef{rel.nas.gold2.vegen-nolv.n}{7}
\pndef{rel.nas.gold2.vegen-nolv.lo}{0.91}
\pndef{rel.nas.gold2.vegen-nolv.hi}{1.00}
\pndef{rel.nas.gold2.vegen-nolv.win}{1}
\pndef{rel.nas.gold2.vegen-nolv.tie}{3}
\pndef{rel.nas.gold2.vegen-nolv.loss}{3}
\pndef{sc.nas.gold2.vegen-nolv}{1.04}
\pndef{sc.nas.gold2.vegen-nolv.n}{7}
\pndef{rel.nas.gold2.goslp}{0.98}
\pndef{rel.nas.gold2.goslp.n}{7}
\pndef{rel.nas.gold2.goslp.lo}{0.95}
\pndef{rel.nas.gold2.goslp.hi}{1.00}
\pndef{rel.nas.gold2.goslp.win}{0}
\pndef{rel.nas.gold2.goslp.tie}{6}
\pndef{rel.nas.gold2.goslp.loss}{1}
\pndef{sc.nas.gold2.goslp}{1.09}
\pndef{sc.nas.gold2.goslp.n}{7}
\pndef{rel.nas.gold2.goslp-positional}{1.01}
\pndef{rel.nas.gold2.goslp-positional.n}{3}
\pndef{rel.nas.gold2.goslp-positional.lo}{1.00}
\pndef{rel.nas.gold2.goslp-positional.hi}{1.01}
\pndef{rel.nas.gold2.goslp-positional.win}{0}
\pndef{rel.nas.gold2.goslp-positional.tie}{3}
\pndef{rel.nas.gold2.goslp-positional.loss}{0}
\pndef{sc.nas.gold2.goslp-positional}{1.08}
\pndef{sc.nas.gold2.goslp-positional.n}{3}
\pndef{sc.nas.gold512.llvm-slp}{1.00}
\pndef{sc.nas.gold512.llvm-slp.n}{7}
\pndef{rel.nas.gold512.autovesk}{0.99}
\pndef{rel.nas.gold512.autovesk.n}{7}
\pndef{rel.nas.gold512.autovesk.lo}{0.96}
\pndef{rel.nas.gold512.autovesk.hi}{1.01}
\pndef{rel.nas.gold512.autovesk.win}{0}
\pndef{rel.nas.gold512.autovesk.tie}{6}
\pndef{rel.nas.gold512.autovesk.loss}{1}
\pndef{sc.nas.gold512.autovesk}{1.01}
\pndef{sc.nas.gold512.autovesk.n}{7}
\pndef{rel.nas.gold512.autovesk-ilp}{1.01}
\pndef{rel.nas.gold512.autovesk-ilp.n}{7}
\pndef{rel.nas.gold512.autovesk-ilp.lo}{1.00}
\pndef{rel.nas.gold512.autovesk-ilp.hi}{1.02}
\pndef{rel.nas.gold512.autovesk-ilp.win}{1}
\pndef{rel.nas.gold512.autovesk-ilp.tie}{6}
\pndef{rel.nas.gold512.autovesk-ilp.loss}{0}
\pndef{sc.nas.gold512.autovesk-ilp}{1.02}
\pndef{sc.nas.gold512.autovesk-ilp.n}{7}
\pndef{rel.nas.gold512.autovesk-tti}{1.00}
\pndef{rel.nas.gold512.autovesk-tti.n}{7}
\pndef{rel.nas.gold512.autovesk-tti.lo}{0.99}
\pndef{rel.nas.gold512.autovesk-tti.hi}{1.01}
\pndef{rel.nas.gold512.autovesk-tti.win}{0}
\pndef{rel.nas.gold512.autovesk-tti.tie}{7}
\pndef{rel.nas.gold512.autovesk-tti.loss}{0}
\pndef{sc.nas.gold512.autovesk-tti}{1.02}
\pndef{sc.nas.gold512.autovesk-tti.n}{7}
\pndef{rel.nas.gold512.autovesk-dp}{1.01}
\pndef{rel.nas.gold512.autovesk-dp.n}{7}
\pndef{rel.nas.gold512.autovesk-dp.lo}{1.00}
\pndef{rel.nas.gold512.autovesk-dp.hi}{1.02}
\pndef{rel.nas.gold512.autovesk-dp.win}{0}
\pndef{rel.nas.gold512.autovesk-dp.tie}{7}
\pndef{rel.nas.gold512.autovesk-dp.loss}{0}
\pndef{sc.nas.gold512.autovesk-dp}{1.03}
\pndef{sc.nas.gold512.autovesk-dp.n}{7}
\pndef{rel.nas.gold512.vegen}{1.00}
\pndef{rel.nas.gold512.vegen.n}{7}
\pndef{rel.nas.gold512.vegen.lo}{0.98}
\pndef{rel.nas.gold512.vegen.hi}{1.01}
\pndef{rel.nas.gold512.vegen.win}{0}
\pndef{rel.nas.gold512.vegen.tie}{6}
\pndef{rel.nas.gold512.vegen.loss}{1}
\pndef{sc.nas.gold512.vegen}{1.00}
\pndef{sc.nas.gold512.vegen.n}{7}
\pndef{rel.nas.gold512.vegen-nolv}{1.02}
\pndef{rel.nas.gold512.vegen-nolv.n}{7}
\pndef{rel.nas.gold512.vegen-nolv.lo}{0.92}
\pndef{rel.nas.gold512.vegen-nolv.hi}{1.15}
\pndef{rel.nas.gold512.vegen-nolv.win}{2}
\pndef{rel.nas.gold512.vegen-nolv.tie}{3}
\pndef{rel.nas.gold512.vegen-nolv.loss}{2}
\pndef{sc.nas.gold512.vegen-nolv}{1.02}
\pndef{sc.nas.gold512.vegen-nolv.n}{7}
\pndef{rel.nas.gold512.goslp}{1.01}
\pndef{rel.nas.gold512.goslp.n}{7}
\pndef{rel.nas.gold512.goslp.lo}{1.00}
\pndef{rel.nas.gold512.goslp.hi}{1.01}
\pndef{rel.nas.gold512.goslp.win}{0}
\pndef{rel.nas.gold512.goslp.tie}{7}
\pndef{rel.nas.gold512.goslp.loss}{0}
\pndef{sc.nas.gold512.goslp}{1.01}
\pndef{sc.nas.gold512.goslp.n}{7}
\pndef{rel.nas.gold512.goslp-positional}{1.02}
\pndef{rel.nas.gold512.goslp-positional.n}{3}
\pndef{rel.nas.gold512.goslp-positional.lo}{1.00}
\pndef{rel.nas.gold512.goslp-positional.hi}{1.04}
\pndef{rel.nas.gold512.goslp-positional.win}{0}
\pndef{rel.nas.gold512.goslp-positional.tie}{3}
\pndef{rel.nas.gold512.goslp-positional.loss}{0}
\pndef{sc.nas.gold512.goslp-positional}{0.98}
\pndef{sc.nas.gold512.goslp-positional.n}{3}
\pndef{sc.nas.zen2.llvm-slp}{1.18}
\pndef{sc.nas.zen2.llvm-slp.n}{7}
\pndef{rel.nas.zen2.autovesk}{1.00}
\pndef{rel.nas.zen2.autovesk.n}{7}
\pndef{rel.nas.zen2.autovesk.lo}{1.00}
\pndef{rel.nas.zen2.autovesk.hi}{1.01}
\pndef{rel.nas.zen2.autovesk.win}{0}
\pndef{rel.nas.zen2.autovesk.tie}{7}
\pndef{rel.nas.zen2.autovesk.loss}{0}
\pndef{sc.nas.zen2.autovesk}{1.18}
\pndef{sc.nas.zen2.autovesk.n}{7}
\pndef{rel.nas.zen2.autovesk-ilp}{1.02}
\pndef{rel.nas.zen2.autovesk-ilp.n}{7}
\pndef{rel.nas.zen2.autovesk-ilp.lo}{1.00}
\pndef{rel.nas.zen2.autovesk-ilp.hi}{1.05}
\pndef{rel.nas.zen2.autovesk-ilp.win}{1}
\pndef{rel.nas.zen2.autovesk-ilp.tie}{6}
\pndef{rel.nas.zen2.autovesk-ilp.loss}{0}
\pndef{sc.nas.zen2.autovesk-ilp}{1.20}
\pndef{sc.nas.zen2.autovesk-ilp.n}{7}
\pndef{rel.nas.zen2.autovesk-tti}{1.00}
\pndef{rel.nas.zen2.autovesk-tti.n}{7}
\pndef{rel.nas.zen2.autovesk-tti.lo}{1.00}
\pndef{rel.nas.zen2.autovesk-tti.hi}{1.01}
\pndef{rel.nas.zen2.autovesk-tti.win}{0}
\pndef{rel.nas.zen2.autovesk-tti.tie}{7}
\pndef{rel.nas.zen2.autovesk-tti.loss}{0}
\pndef{sc.nas.zen2.autovesk-tti}{1.18}
\pndef{sc.nas.zen2.autovesk-tti.n}{7}
\pndef{rel.nas.zen2.autovesk-dp}{1.01}
\pndef{rel.nas.zen2.autovesk-dp.n}{7}
\pndef{rel.nas.zen2.autovesk-dp.lo}{1.00}
\pndef{rel.nas.zen2.autovesk-dp.hi}{1.03}
\pndef{rel.nas.zen2.autovesk-dp.win}{1}
\pndef{rel.nas.zen2.autovesk-dp.tie}{6}
\pndef{rel.nas.zen2.autovesk-dp.loss}{0}
\pndef{sc.nas.zen2.autovesk-dp}{1.19}
\pndef{sc.nas.zen2.autovesk-dp.n}{7}
\pndef{rel.nas.zen2.vegen}{0.98}
\pndef{rel.nas.zen2.vegen.n}{7}
\pndef{rel.nas.zen2.vegen.lo}{0.94}
\pndef{rel.nas.zen2.vegen.hi}{1.01}
\pndef{rel.nas.zen2.vegen.win}{0}
\pndef{rel.nas.zen2.vegen.tie}{6}
\pndef{rel.nas.zen2.vegen.loss}{1}
\pndef{sc.nas.zen2.vegen}{1.16}
\pndef{sc.nas.zen2.vegen.n}{7}
\pndef{rel.nas.zen2.vegen-nolv}{0.86}
\pndef{rel.nas.zen2.vegen-nolv.n}{7}
\pndef{rel.nas.zen2.vegen-nolv.lo}{0.74}
\pndef{rel.nas.zen2.vegen-nolv.hi}{0.97}
\pndef{rel.nas.zen2.vegen-nolv.win}{0}
\pndef{rel.nas.zen2.vegen-nolv.tie}{3}
\pndef{rel.nas.zen2.vegen-nolv.loss}{4}
\pndef{sc.nas.zen2.vegen-nolv}{1.02}
\pndef{sc.nas.zen2.vegen-nolv.n}{7}
\pndef{rel.nas.zen2.goslp}{1.01}
\pndef{rel.nas.zen2.goslp.n}{7}
\pndef{rel.nas.zen2.goslp.lo}{0.99}
\pndef{rel.nas.zen2.goslp.hi}{1.03}
\pndef{rel.nas.zen2.goslp.win}{1}
\pndef{rel.nas.zen2.goslp.tie}{6}
\pndef{rel.nas.zen2.goslp.loss}{0}
\pndef{sc.nas.zen2.goslp}{1.19}
\pndef{sc.nas.zen2.goslp.n}{7}
\pndef{rel.nas.zen2.goslp-positional}{1.01}
\pndef{rel.nas.zen2.goslp-positional.n}{3}
\pndef{rel.nas.zen2.goslp-positional.lo}{1.00}
\pndef{rel.nas.zen2.goslp-positional.hi}{1.02}
\pndef{rel.nas.zen2.goslp-positional.win}{0}
\pndef{rel.nas.zen2.goslp-positional.tie}{3}
\pndef{rel.nas.zen2.goslp-positional.loss}{0}
\pndef{sc.nas.zen2.goslp-positional}{1.14}
\pndef{sc.nas.zen2.goslp-positional.n}{3}
\pndef{sc.nas.zen5.llvm-slp}{1.23}
\pndef{sc.nas.zen5.llvm-slp.n}{7}
\pndef{rel.nas.zen5.autovesk}{1.03}
\pndef{rel.nas.zen5.autovesk.n}{7}
\pndef{rel.nas.zen5.autovesk.lo}{1.00}
\pndef{rel.nas.zen5.autovesk.hi}{1.10}
\pndef{rel.nas.zen5.autovesk.win}{1}
\pndef{rel.nas.zen5.autovesk.tie}{6}
\pndef{rel.nas.zen5.autovesk.loss}{0}
\pndef{sc.nas.zen5.autovesk}{1.22}
\pndef{sc.nas.zen5.autovesk.n}{7}
\pndef{rel.nas.zen5.autovesk-ilp}{1.03}
\pndef{rel.nas.zen5.autovesk-ilp.n}{7}
\pndef{rel.nas.zen5.autovesk-ilp.lo}{0.99}
\pndef{rel.nas.zen5.autovesk-ilp.hi}{1.12}
\pndef{rel.nas.zen5.autovesk-ilp.win}{1}
\pndef{rel.nas.zen5.autovesk-ilp.tie}{6}
\pndef{rel.nas.zen5.autovesk-ilp.loss}{0}
\pndef{sc.nas.zen5.autovesk-ilp}{1.22}
\pndef{sc.nas.zen5.autovesk-ilp.n}{7}
\pndef{rel.nas.zen5.autovesk-tti}{1.03}
\pndef{rel.nas.zen5.autovesk-tti.n}{7}
\pndef{rel.nas.zen5.autovesk-tti.lo}{1.00}
\pndef{rel.nas.zen5.autovesk-tti.hi}{1.09}
\pndef{rel.nas.zen5.autovesk-tti.win}{1}
\pndef{rel.nas.zen5.autovesk-tti.tie}{6}
\pndef{rel.nas.zen5.autovesk-tti.loss}{0}
\pndef{sc.nas.zen5.autovesk-tti}{1.22}
\pndef{sc.nas.zen5.autovesk-tti.n}{7}
\pndef{rel.nas.zen5.autovesk-dp}{1.03}
\pndef{rel.nas.zen5.autovesk-dp.n}{7}
\pndef{rel.nas.zen5.autovesk-dp.lo}{1.00}
\pndef{rel.nas.zen5.autovesk-dp.hi}{1.10}
\pndef{rel.nas.zen5.autovesk-dp.win}{1}
\pndef{rel.nas.zen5.autovesk-dp.tie}{6}
\pndef{rel.nas.zen5.autovesk-dp.loss}{0}
\pndef{sc.nas.zen5.autovesk-dp}{1.22}
\pndef{sc.nas.zen5.autovesk-dp.n}{7}
\pndef{rel.nas.zen5.vegen}{0.99}
\pndef{rel.nas.zen5.vegen.n}{7}
\pndef{rel.nas.zen5.vegen.lo}{0.96}
\pndef{rel.nas.zen5.vegen.hi}{1.01}
\pndef{rel.nas.zen5.vegen.win}{0}
\pndef{rel.nas.zen5.vegen.tie}{6}
\pndef{rel.nas.zen5.vegen.loss}{1}
\pndef{sc.nas.zen5.vegen}{1.21}
\pndef{sc.nas.zen5.vegen.n}{7}
\pndef{rel.nas.zen5.vegen-nolv}{0.83}
\pndef{rel.nas.zen5.vegen-nolv.n}{7}
\pndef{rel.nas.zen5.vegen-nolv.lo}{0.72}
\pndef{rel.nas.zen5.vegen-nolv.hi}{0.92}
\pndef{rel.nas.zen5.vegen-nolv.win}{0}
\pndef{rel.nas.zen5.vegen-nolv.tie}{1}
\pndef{rel.nas.zen5.vegen-nolv.loss}{6}
\pndef{sc.nas.zen5.vegen-nolv}{1.02}
\pndef{sc.nas.zen5.vegen-nolv.n}{7}
\pndef{rel.nas.zen5.goslp}{1.00}
\pndef{rel.nas.zen5.goslp.n}{7}
\pndef{rel.nas.zen5.goslp.lo}{0.99}
\pndef{rel.nas.zen5.goslp.hi}{1.01}
\pndef{rel.nas.zen5.goslp.win}{0}
\pndef{rel.nas.zen5.goslp.tie}{7}
\pndef{rel.nas.zen5.goslp.loss}{0}
\pndef{sc.nas.zen5.goslp}{1.23}
\pndef{sc.nas.zen5.goslp.n}{7}
\pndef{rel.nas.zen5.goslp-positional}{1.00}
\pndef{rel.nas.zen5.goslp-positional.n}{7}
\pndef{rel.nas.zen5.goslp-positional.lo}{0.99}
\pndef{rel.nas.zen5.goslp-positional.hi}{1.02}
\pndef{rel.nas.zen5.goslp-positional.win}{1}
\pndef{rel.nas.zen5.goslp-positional.tie}{6}
\pndef{rel.nas.zen5.goslp-positional.loss}{0}
\pndef{sc.nas.zen5.goslp-positional}{1.23}
\pndef{sc.nas.zen5.goslp-positional.n}{7}
\pndef{pub.vegen.pairs}{97}
\pndef{pub.vegen.paperabove11}{61}
\pndef{pub.vegen.caughtup}{46}
\pndef{pub.vegen.below1}{60}
\pndef{pub.vegen.atleast11}{16}
\pndef{pub.vegen.pairs.gold2}{32}
\pndef{pub.vegen.paperabove11.gold2}{20}
\pndef{pub.vegen.caughtup.gold2}{16}
\pndef{pub.vegen.below1.gold2}{20}
\pndef{pub.vegen.atleast11.gold2}{4}
\pndef{pub.vegen.pairs.gold512}{33}
\pndef{pub.vegen.paperabove11.gold512}{21}
\pndef{pub.vegen.caughtup.gold512}{14}
\pndef{pub.vegen.below1.gold512}{19}
\pndef{pub.vegen.atleast11.gold512}{7}
\pndef{pub.vegen.pairs.epyc2}{32}
\pndef{pub.vegen.paperabove11.epyc2}{20}
\pndef{pub.vegen.caughtup.epyc2}{16}
\pndef{pub.vegen.below1.epyc2}{21}
\pndef{pub.vegen.atleast11.epyc2}{5}
\pndef{pub.vegen.caughtup.asmd}{48}
\pndef{pub.vegen.pairs.zen5}{32}
\pndef{pub.vegen.caughtup.zen5}{19}
\pndef{pub.vegen.below1.zen5}{20}
\pndef{pub.vegen.atleast11.zen5}{1}
\pndef{pub.vegen.idct4.paper.avx2}{3.00}
\pndef{pub.vegen.idct4.paper.avx512}{3.04}
\pndef{pub.vegen.idct4.gold2}{0.25}
\pndef{pub.vegen.idct4.gold2.vsscalar}{1.10}
\pndef{pub.vegen.idct4.gold2.slpscalar}{4.49}
\pndef{pub.vegen.idct4.gold512}{0.41}
\pndef{pub.vegen.idct4.gold512.vsscalar}{1.13}
\pndef{pub.vegen.idct4.gold512.slpscalar}{2.78}
\pndef{pub.vegen.idct4.zen2}{0.22}
\pndef{pub.vegen.idct4.zen2.vsscalar}{1.58}
\pndef{pub.vegen.idct4.zen2.slpscalar}{7.23}
\pndef{pub.vegen.idct4.zen5}{0.20}
\pndef{pub.vegen.idct4.zen5.vsscalar}{1.45}
\pndef{pub.vegen.idct4.zen5.slpscalar}{7.41}
\pndef{pub.vegen.idct8.paper.avx2}{1.43}
\pndef{pub.vegen.idct8.paper.avx512}{1.86}
\pndef{pub.vegen.idct8.gold2}{0.65}
\pndef{pub.vegen.idct8.gold2.vsscalar}{2.37}
\pndef{pub.vegen.idct8.gold2.slpscalar}{3.64}
\pndef{pub.vegen.idct8.gold512}{0.65}
\pndef{pub.vegen.idct8.gold512.vsscalar}{2.63}
\pndef{pub.vegen.idct8.gold512.slpscalar}{4.04}
\pndef{pub.vegen.idct8.zen2}{0.95}
\pndef{pub.vegen.idct8.zen2.vsscalar}{3.38}
\pndef{pub.vegen.idct8.zen2.slpscalar}{3.55}
\pndef{pub.vegen.idct8.zen5}{0.73}
\pndef{pub.vegen.idct8.zen5.vsscalar}{3.45}
\pndef{pub.vegen.idct8.zen5.slpscalar}{4.72}
\pndef{pub.vegen.chroma.paper.avx2}{1.97}
\pndef{pub.vegen.chroma.paper.avx512}{2.07}
\pndef{pub.vegen.chroma.gold2}{0.90}
\pndef{pub.vegen.chroma.gold2.vsscalar}{3.16}
\pndef{pub.vegen.chroma.gold2.slpscalar}{3.50}
\pndef{pub.vegen.chroma.gold512}{0.84}
\pndef{pub.vegen.chroma.gold512.vsscalar}{2.51}
\pndef{pub.vegen.chroma.gold512.slpscalar}{2.98}
\pndef{pub.vegen.chroma.zen2}{1.30}
\pndef{pub.vegen.chroma.zen2.vsscalar}{4.93}
\pndef{pub.vegen.chroma.zen2.slpscalar}{3.81}
\pndef{pub.vegen.chroma.zen5}{1.01}
\pndef{pub.vegen.chroma.zen5.vsscalar}{6.29}
\pndef{pub.vegen.chroma.zen5.slpscalar}{6.25}
\pndef{pub.vegen.sbc-analyze-4.paper.avx2}{1.96}
\pndef{pub.vegen.sbc-analyze-4.paper.avx512}{2.17}
\pndef{pub.vegen.sbc-analyze-4.gold2}{0.68}
\pndef{pub.vegen.sbc-analyze-4.gold2.vsscalar}{0.89}
\pndef{pub.vegen.sbc-analyze-4.gold2.slpscalar}{1.32}
\pndef{pub.vegen.sbc-analyze-4.gold512}{0.89}
\pndef{pub.vegen.sbc-analyze-4.gold512.vsscalar}{0.96}
\pndef{pub.vegen.sbc-analyze-4.gold512.slpscalar}{1.07}
\pndef{pub.vegen.sbc-analyze-4.zen2}{0.72}
\pndef{pub.vegen.sbc-analyze-4.zen2.vsscalar}{1.25}
\pndef{pub.vegen.sbc-analyze-4.zen2.slpscalar}{1.73}
\pndef{pub.vegen.sbc-analyze-4.zen5}{0.70}
\pndef{pub.vegen.sbc-analyze-4.zen5.vsscalar}{1.18}
\pndef{pub.vegen.sbc-analyze-4.zen5.slpscalar}{1.69}
\pndef{pub.vegen.fft4.paper.avx2}{2.00}
\pndef{pub.vegen.fft4.paper.avx512}{1.42}
\pndef{pub.vegen.fft4.gold2}{1.12}
\pndef{pub.vegen.fft4.gold2.vsscalar}{1.50}
\pndef{pub.vegen.fft4.gold2.slpscalar}{1.34}
\pndef{pub.vegen.fft4.gold512}{1.15}
\pndef{pub.vegen.fft4.gold512.vsscalar}{1.50}
\pndef{pub.vegen.fft4.gold512.slpscalar}{1.30}
\pndef{pub.vegen.fft4.zen2}{0.89}
\pndef{pub.vegen.fft4.zen2.vsscalar}{1.47}
\pndef{pub.vegen.fft4.zen2.slpscalar}{1.65}
\pndef{pub.vegen.fft4.zen5}{1.00}
\pndef{pub.vegen.fft4.zen5.vsscalar}{1.24}
\pndef{pub.vegen.fft4.zen5.slpscalar}{1.24}
\pndef{pub.vegen.fft8.paper.avx2}{1.37}
\pndef{pub.vegen.fft8.paper.avx512}{1.27}
\pndef{pub.vegen.fft8.gold2}{0.90}
\pndef{pub.vegen.fft8.gold2.vsscalar}{1.07}
\pndef{pub.vegen.fft8.gold2.slpscalar}{1.19}
\pndef{pub.vegen.fft8.gold512}{1.13}
\pndef{pub.vegen.fft8.gold512.vsscalar}{1.07}
\pndef{pub.vegen.fft8.gold512.slpscalar}{0.95}
\pndef{pub.vegen.fft8.zen2}{1.09}
\pndef{pub.vegen.fft8.zen2.vsscalar}{1.37}
\pndef{pub.vegen.fft8.zen2.slpscalar}{1.26}
\pndef{pub.vegen.fft8.zen5}{0.98}
\pndef{pub.vegen.fft8.zen5.vsscalar}{1.36}
\pndef{pub.vegen.fft8.zen5.slpscalar}{1.38}
\pndef{pub.vegen.pmaddwd.paper.avx2}{4.20}
\pndef{pub.vegen.pmaddwd.paper.avx512}{4.20}
\pndef{pub.vegen.pmaddwd.gold2}{0.09}
\pndef{pub.vegen.pmaddwd.gold2.vsscalar}{0.58}
\pndef{pub.vegen.pmaddwd.gold2.slpscalar}{6.28}
\pndef{pub.vegen.pmaddwd.gold512}{1.03}
\pndef{pub.vegen.pmaddwd.gold512.vsscalar}{9.66}
\pndef{pub.vegen.pmaddwd.gold512.slpscalar}{9.36}
\pndef{pub.vegen.pmaddwd.zen2}{0.11}
\pndef{pub.vegen.pmaddwd.zen2.vsscalar}{0.90}
\pndef{pub.vegen.pmaddwd.zen2.slpscalar}{8.49}
\pndef{pub.vegen.pmaddwd.zen5}{0.10}
\pndef{pub.vegen.pmaddwd.zen5.vsscalar}{1.02}
\pndef{pub.vegen.pmaddwd.zen5.slpscalar}{9.86}
\pndef{pub.vegen.pmaddubs.paper.avx2}{16.80}
\pndef{pub.vegen.pmaddubs.paper.avx512}{16.80}
\pndef{pub.vegen.pmaddubs.gold2}{0.15}
\pndef{pub.vegen.pmaddubs.gold2.vsscalar}{2.45}
\pndef{pub.vegen.pmaddubs.gold2.slpscalar}{16.34}
\pndef{pub.vegen.pmaddubs.gold512}{0.22}
\pndef{pub.vegen.pmaddubs.gold512.vsscalar}{4.67}
\pndef{pub.vegen.pmaddubs.gold512.slpscalar}{20.89}
\pndef{pub.vegen.pmaddubs.zen2}{0.17}
\pndef{pub.vegen.pmaddubs.zen2.vsscalar}{4.41}
\pndef{pub.vegen.pmaddubs.zen2.slpscalar}{26.28}
\pndef{pub.vegen.pmaddubs.zen5}{0.20}
\pndef{pub.vegen.pmaddubs.zen5.vsscalar}{5.81}
\pndef{pub.vegen.pmaddubs.zen5.slpscalar}{28.42}
\pndef{pub.vegen.hadd-i16.paper.avx2}{2.90}
\pndef{pub.vegen.hadd-i16.paper.avx512}{2.90}
\pndef{pub.vegen.hadd-i16.gold2}{0.78}
\pndef{pub.vegen.hadd-i16.gold2.vsscalar}{3.05}
\pndef{pub.vegen.hadd-i16.gold2.slpscalar}{3.93}
\pndef{pub.vegen.hadd-i16.gold512}{2.02}
\pndef{pub.vegen.hadd-i16.gold512.vsscalar}{2.99}
\pndef{pub.vegen.hadd-i16.gold512.slpscalar}{1.48}
\pndef{pub.vegen.hadd-i16.zen2}{1.00}
\pndef{pub.vegen.hadd-i16.zen2.vsscalar}{4.07}
\pndef{pub.vegen.hadd-i16.zen2.slpscalar}{4.09}
\pndef{pub.vegen.hadd-i16.zen5}{1.00}
\pndef{pub.vegen.hadd-i16.zen5.vsscalar}{3.48}
\pndef{pub.vegen.hadd-i16.zen5.slpscalar}{3.48}
\pndef{pub.vegen.hsub-i16.paper.avx2}{4.90}
\pndef{pub.vegen.hsub-i16.paper.avx512}{4.90}
\pndef{pub.vegen.hsub-i16.gold2}{0.88}
\pndef{pub.vegen.hsub-i16.gold2.vsscalar}{3.05}
\pndef{pub.vegen.hsub-i16.gold2.slpscalar}{3.46}
\pndef{pub.vegen.hsub-i16.gold512}{1.67}
\pndef{pub.vegen.hsub-i16.gold512.vsscalar}{3.00}
\pndef{pub.vegen.hsub-i16.gold512.slpscalar}{1.80}
\pndef{pub.vegen.hsub-i16.zen2}{0.73}
\pndef{pub.vegen.hsub-i16.zen2.vsscalar}{2.77}
\pndef{pub.vegen.hsub-i16.zen2.slpscalar}{3.80}
\pndef{pub.vegen.hsub-i16.zen5}{0.86}
\pndef{pub.vegen.hsub-i16.zen5.vsscalar}{2.99}
\pndef{pub.vegen.hsub-i16.zen5.slpscalar}{3.48}
\pndef{pub.vegen.dot16x1x16.paper.avx2}{--}
\pndef{pub.vegen.dot16x1x16.paper.avx512}{5.00}
\pndef{pub.vegen.dot16x1x16.gold2}{1.00}
\pndef{pub.vegen.dot16x1x16.gold2.vsscalar}{1.61}
\pndef{pub.vegen.dot16x1x16.gold2.slpscalar}{1.61}
\pndef{pub.vegen.dot16x1x16.gold512}{1.00}
\pndef{pub.vegen.dot16x1x16.gold512.vsscalar}{3.54}
\pndef{pub.vegen.dot16x1x16.gold512.slpscalar}{3.54}
\pndef{pub.vegen.dot16x1x16.zen2}{1.00}
\pndef{pub.vegen.dot16x1x16.zen2.vsscalar}{3.12}
\pndef{pub.vegen.dot16x1x16.zen2.slpscalar}{3.10}
\pndef{pub.vegen.dot16x1x16.zen5}{1.00}
\pndef{pub.vegen.dot16x1x16.zen5.vsscalar}{3.73}
\pndef{pub.vegen.dot16x1x16.zen5.slpscalar}{3.73}
\pndef{pub.vegen.dotprod-int16x16.paper.avx2}{1.60}
\pndef{pub.vegen.dotprod-int16x16.paper.avx512}{2.50}
\pndef{pub.vegen.dotprod-int16x16.gold2}{0.90}
\pndef{pub.vegen.dotprod-int16x16.gold2.vsscalar}{2.83}
\pndef{pub.vegen.dotprod-int16x16.gold2.slpscalar}{3.15}
\pndef{pub.vegen.dotprod-int16x16.gold512}{1.00}
\pndef{pub.vegen.dotprod-int16x16.gold512.vsscalar}{3.16}
\pndef{pub.vegen.dotprod-int16x16.gold512.slpscalar}{3.16}
\pndef{pub.vegen.dotprod-int16x16.zen2}{1.15}
\pndef{pub.vegen.dotprod-int16x16.zen2.vsscalar}{4.72}
\pndef{pub.vegen.dotprod-int16x16.zen2.slpscalar}{4.12}
\pndef{pub.vegen.dotprod-int16x16.zen5}{1.00}
\pndef{pub.vegen.dotprod-int16x16.zen5.vsscalar}{3.58}
\pndef{pub.vegen.dotprod-int16x16.zen5.slpscalar}{3.58}
\pndef{pub.vegen.dotprod-int32x8.paper.avx2}{1.50}
\pndef{pub.vegen.dotprod-int32x8.paper.avx512}{1.70}
\pndef{pub.vegen.dotprod-int32x8.gold2}{1.43}
\pndef{pub.vegen.dotprod-int32x8.gold2.vsscalar}{1.72}
\pndef{pub.vegen.dotprod-int32x8.gold2.slpscalar}{1.21}
\pndef{pub.vegen.dotprod-int32x8.gold512}{1.12}
\pndef{pub.vegen.dotprod-int32x8.gold512.vsscalar}{1.93}
\pndef{pub.vegen.dotprod-int32x8.gold512.slpscalar}{1.71}
\pndef{pub.vegen.dotprod-int32x8.zen2}{1.31}
\pndef{pub.vegen.dotprod-int32x8.zen2.vsscalar}{2.50}
\pndef{pub.vegen.dotprod-int32x8.zen2.slpscalar}{1.90}
\pndef{pub.vegen.dotprod-int32x8.zen5}{1.16}
\pndef{pub.vegen.dotprod-int32x8.zen5.vsscalar}{1.85}
\pndef{pub.vegen.dotprod-int32x8.zen5.slpscalar}{1.59}
\pndef{pub.vegen.dotprod-int8x32.paper.avx2}{1.10}
\pndef{pub.vegen.dotprod-int8x32.paper.avx512}{0.70}
\pndef{pub.vegen.dotprod-int8x32.gold2}{1.00}
\pndef{pub.vegen.dotprod-int8x32.gold2.vsscalar}{1.30}
\pndef{pub.vegen.dotprod-int8x32.gold2.slpscalar}{1.30}
\pndef{pub.vegen.dotprod-int8x32.gold512}{1.02}
\pndef{pub.vegen.dotprod-int8x32.gold512.vsscalar}{1.69}
\pndef{pub.vegen.dotprod-int8x32.gold512.slpscalar}{1.67}
\pndef{pub.vegen.dotprod-int8x32.zen2}{1.00}
\pndef{pub.vegen.dotprod-int8x32.zen2.vsscalar}{2.48}
\pndef{pub.vegen.dotprod-int8x32.zen2.slpscalar}{2.48}
\pndef{pub.vegen.dotprod-int8x32.zen5}{1.00}
\pndef{pub.vegen.dotprod-int8x32.zen5.vsscalar}{3.21}
\pndef{pub.vegen.dotprod-int8x32.zen5.slpscalar}{3.21}
\pndef{pub.vegen.dotprod-uint8x32.paper.avx2}{2.00}
\pndef{pub.vegen.dotprod-uint8x32.paper.avx512}{2.20}
\pndef{pub.vegen.dotprod-uint8x32.gold2}{1.00}
\pndef{pub.vegen.dotprod-uint8x32.gold2.vsscalar}{1.31}
\pndef{pub.vegen.dotprod-uint8x32.gold2.slpscalar}{1.31}
\pndef{pub.vegen.dotprod-uint8x32.gold512}{1.00}
\pndef{pub.vegen.dotprod-uint8x32.gold512.vsscalar}{1.71}
\pndef{pub.vegen.dotprod-uint8x32.gold512.slpscalar}{1.71}
\pndef{pub.vegen.dotprod-uint8x32.zen2}{1.00}
\pndef{pub.vegen.dotprod-uint8x32.zen2.vsscalar}{2.04}
\pndef{pub.vegen.dotprod-uint8x32.zen2.slpscalar}{2.04}
\pndef{pub.vegen.dotprod-uint8x32.zen5}{1.00}
\pndef{pub.vegen.dotprod-uint8x32.zen5.vsscalar}{2.37}
\pndef{pub.vegen.dotprod-uint8x32.zen5.slpscalar}{2.37}
\pndef{pub.vegen.cmul.paper.avx2}{1.27}
\pndef{pub.vegen.cmul.paper.avx512}{1.27}
\pndef{pub.vegen.cmul.gold2}{1.00}
\pndef{pub.vegen.cmul.gold2.vsscalar}{1.00}
\pndef{pub.vegen.cmul.gold2.slpscalar}{1.00}
\pndef{pub.vegen.cmul.gold512}{0.90}
\pndef{pub.vegen.cmul.gold512.vsscalar}{1.12}
\pndef{pub.vegen.cmul.gold512.slpscalar}{1.25}
\pndef{pub.vegen.cmul.zen2}{0.86}
\pndef{pub.vegen.cmul.zen2.vsscalar}{1.01}
\pndef{pub.vegen.cmul.zen2.slpscalar}{1.18}
\pndef{pub.vegen.cmul.zen5}{0.86}
\pndef{pub.vegen.cmul.zen5.vsscalar}{1.00}
\pndef{pub.vegen.cmul.zen5.slpscalar}{1.16}
\pndef{pub.goslp.bt.paper}{1.22}
\pndef{pub.goslp.cg.paper}{1.03}
\pndef{pub.goslp.ep.paper}{1.00}
\pndef{pub.goslp.ft.paper}{0.97}
\pndef{pub.goslp.lu.paper}{1.05}
\pndef{pub.goslp.mg.paper}{1.00}
\pndef{pub.goslp.sp.paper}{1.03}
\pndef{pub.goslp.geo.paper}{1.04}
\pndef{pub.goslp.geo.paper.fine}{1.0407}
\pndef{pub.goslp.geo.paper.stated}{1.0407}
\pndef{pub.goslp.bt.gold2}{0.99}
\pndef{pub.goslp.cg.gold2}{1.00}
\pndef{pub.goslp.ep.gold2}{0.99}
\pndef{pub.goslp.ft.gold2}{0.89}
\pndef{pub.goslp.lu.gold2}{0.98}
\pndef{pub.goslp.mg.gold2}{1.00}
\pndef{pub.goslp.sp.gold2}{1.00}
\pndef{pub.goslp.geo.gold2}{0.98}
\pndef{pub.goslp.geo.gold2.fine}{0.9790}
\pndef{pub.goslp.bt.gold512}{1.01}
\pndef{pub.goslp.cg.gold512}{1.00}
\pndef{pub.goslp.ep.gold512}{0.98}
\pndef{pub.goslp.ft.gold512}{0.99}
\pndef{pub.goslp.lu.gold512}{1.02}
\pndef{pub.goslp.mg.gold512}{1.01}
\pndef{pub.goslp.sp.gold512}{1.01}
\pndef{pub.goslp.geo.gold512}{1.01}
\pndef{pub.goslp.geo.gold512.fine}{1.0052}
\pndef{pub.goslp.bt.zen2}{1.07}
\pndef{pub.goslp.cg.zen2}{0.99}
\pndef{pub.goslp.ep.zen2}{1.02}
\pndef{pub.goslp.ft.zen2}{1.00}
\pndef{pub.goslp.lu.zen2}{0.99}
\pndef{pub.goslp.mg.zen2}{1.00}
\pndef{pub.goslp.sp.zen2}{1.00}
\pndef{pub.goslp.geo.zen2}{1.01}
\pndef{pub.goslp.geo.zen2.fine}{1.0091}
\pndef{pub.goslp.bt.zen5}{0.98}
\pndef{pub.goslp.cg.zen5}{0.99}
\pndef{pub.goslp.ep.zen5}{0.99}
\pndef{pub.goslp.ft.zen5}{1.00}
\pndef{pub.goslp.lu.zen5}{1.03}
\pndef{pub.goslp.mg.zen5}{1.01}
\pndef{pub.goslp.sp.zen5}{1.01}
\pndef{pub.goslp.geo.zen5}{1.00}
\pndef{pub.goslp.geo.zen5.fine}{1.0005}
\pndef{pat.n1-1.gold2.llvm-slp-loopsrc}{0.84}
\pndef{pat.n1-1.gold2.autovesk}{0.97}
\pndef{pat.n1-1.gold2.autovesk-ilp}{0.97}
\pndef{pat.n1-1.gold2.autovesk-tti}{0.97}
\pndef{pat.n1-1.gold2.autovesk-dp}{0.98}
\pndef{pat.n1-1.gold2.goslp}{0.22}
\pndef{pat.n1-1.gold2.goslp-positional}{0.22}
\pndef{pat.n1-1.gold2.vegen}{0.22}
\pndef{pat.n1-1.gold2.llvm-slp.sc}{4.98}
\pndef{pat.n1-1.gold512.llvm-slp-loopsrc}{0.82}
\pndef{pat.n1-1.gold512.autovesk}{1.01}
\pndef{pat.n1-1.gold512.autovesk-ilp}{1.01}
\pndef{pat.n1-1.gold512.autovesk-tti}{1.01}
\pndef{pat.n1-1.gold512.autovesk-dp}{1.01}
\pndef{pat.n1-1.gold512.goslp}{0.20}
\pndef{pat.n1-1.gold512.goslp-positional}{0.20}
\pndef{pat.n1-1.gold512.vegen}{0.20}
\pndef{pat.n1-1.gold512.llvm-slp.sc}{5.65}
\pndef{pat.n1-1.zen2.llvm-slp-loopsrc}{0.88}
\pndef{pat.n1-1.zen2.autovesk}{1.01}
\pndef{pat.n1-1.zen2.autovesk-ilp}{1.00}
\pndef{pat.n1-1.zen2.autovesk-tti}{1.00}
\pndef{pat.n1-1.zen2.autovesk-dp}{1.00}
\pndef{pat.n1-1.zen2.goslp}{0.19}
\pndef{pat.n1-1.zen2.goslp-positional}{--}
\pndef{pat.n1-1.zen2.vegen}{0.19}
\pndef{pat.n1-1.zen2.llvm-slp.sc}{5.23}
\pndef{pat.n1-1.zen5.llvm-slp-loopsrc}{0.90}
\pndef{pat.n1-1.zen5.autovesk}{1.00}
\pndef{pat.n1-1.zen5.autovesk-ilp}{1.00}
\pndef{pat.n1-1.zen5.autovesk-tti}{1.00}
\pndef{pat.n1-1.zen5.autovesk-dp}{1.00}
\pndef{pat.n1-1.zen5.goslp}{0.28}
\pndef{pat.n1-1.zen5.goslp-positional}{0.28}
\pndef{pat.n1-1.zen5.vegen}{0.27}
\pndef{pat.n1-1.zen5.llvm-slp.sc}{3.64}
\pndef{pat.nn-1.gold2.llvm-slp-loopsrc}{1.00}
\pndef{pat.nn-1.gold2.autovesk}{1.05}
\pndef{pat.nn-1.gold2.autovesk-ilp}{1.05}
\pndef{pat.nn-1.gold2.autovesk-tti}{1.05}
\pndef{pat.nn-1.gold2.autovesk-dp}{1.05}
\pndef{pat.nn-1.gold2.goslp}{0.22}
\pndef{pat.nn-1.gold2.goslp-positional}{0.22}
\pndef{pat.nn-1.gold2.vegen}{0.20}
\pndef{pat.nn-1.gold2.llvm-slp.sc}{4.93}
\pndef{pat.nn-1.gold512.llvm-slp-loopsrc}{0.96}
\pndef{pat.nn-1.gold512.autovesk}{1.05}
\pndef{pat.nn-1.gold512.autovesk-ilp}{1.05}
\pndef{pat.nn-1.gold512.autovesk-tti}{1.05}
\pndef{pat.nn-1.gold512.autovesk-dp}{1.05}
\pndef{pat.nn-1.gold512.goslp}{0.18}
\pndef{pat.nn-1.gold512.goslp-positional}{0.18}
\pndef{pat.nn-1.gold512.vegen}{0.17}
\pndef{pat.nn-1.gold512.llvm-slp.sc}{6.37}
\pndef{pat.nn-1.zen2.llvm-slp-loopsrc}{0.94}
\pndef{pat.nn-1.zen2.autovesk}{0.98}
\pndef{pat.nn-1.zen2.autovesk-ilp}{0.99}
\pndef{pat.nn-1.zen2.autovesk-tti}{0.99}
\pndef{pat.nn-1.zen2.autovesk-dp}{0.99}
\pndef{pat.nn-1.zen2.goslp}{0.21}
\pndef{pat.nn-1.zen2.goslp-positional}{--}
\pndef{pat.nn-1.zen2.vegen}{0.17}
\pndef{pat.nn-1.zen2.llvm-slp.sc}{5.83}
\pndef{pat.nn-1.zen5.llvm-slp-loopsrc}{1.02}
\pndef{pat.nn-1.zen5.autovesk}{1.00}
\pndef{pat.nn-1.zen5.autovesk-ilp}{1.00}
\pndef{pat.nn-1.zen5.autovesk-tti}{1.00}
\pndef{pat.nn-1.zen5.autovesk-dp}{1.00}
\pndef{pat.nn-1.zen5.goslp}{0.29}
\pndef{pat.nn-1.zen5.goslp-positional}{0.29}
\pndef{pat.nn-1.zen5.vegen}{0.22}
\pndef{pat.nn-1.zen5.llvm-slp.sc}{4.44}
\pndef{pat.rn1-1.gold2.llvm-slp-loopsrc}{0.38}
\pndef{pat.rn1-1.gold2.autovesk}{1.06}
\pndef{pat.rn1-1.gold2.autovesk-ilp}{1.07}
\pndef{pat.rn1-1.gold2.autovesk-tti}{1.06}
\pndef{pat.rn1-1.gold2.autovesk-dp}{1.07}
\pndef{pat.rn1-1.gold2.goslp}{0.29}
\pndef{pat.rn1-1.gold2.goslp-positional}{0.29}
\pndef{pat.rn1-1.gold2.vegen}{0.29}
\pndef{pat.rn1-1.gold2.llvm-slp.sc}{3.69}
\pndef{pat.rn1-1.gold512.llvm-slp-loopsrc}{0.36}
\pndef{pat.rn1-1.gold512.autovesk}{1.18}
\pndef{pat.rn1-1.gold512.autovesk-ilp}{1.18}
\pndef{pat.rn1-1.gold512.autovesk-tti}{1.16}
\pndef{pat.rn1-1.gold512.autovesk-dp}{1.18}
\pndef{pat.rn1-1.gold512.goslp}{0.31}
\pndef{pat.rn1-1.gold512.goslp-positional}{0.31}
\pndef{pat.rn1-1.gold512.vegen}{0.31}
\pndef{pat.rn1-1.gold512.llvm-slp.sc}{3.44}
\pndef{pat.rn1-1.zen2.llvm-slp-loopsrc}{0.46}
\pndef{pat.rn1-1.zen2.autovesk}{1.04}
\pndef{pat.rn1-1.zen2.autovesk-ilp}{1.04}
\pndef{pat.rn1-1.zen2.autovesk-tti}{1.03}
\pndef{pat.rn1-1.zen2.autovesk-dp}{1.04}
\pndef{pat.rn1-1.zen2.goslp}{0.27}
\pndef{pat.rn1-1.zen2.goslp-positional}{--}
\pndef{pat.rn1-1.zen2.vegen}{0.27}
\pndef{pat.rn1-1.zen2.llvm-slp.sc}{3.72}
\pndef{pat.rn1-1.zen5.llvm-slp-loopsrc}{0.45}
\pndef{pat.rn1-1.zen5.autovesk}{1.03}
\pndef{pat.rn1-1.zen5.autovesk-ilp}{1.03}
\pndef{pat.rn1-1.zen5.autovesk-tti}{1.03}
\pndef{pat.rn1-1.zen5.autovesk-dp}{1.03}
\pndef{pat.rn1-1.zen5.goslp}{0.34}
\pndef{pat.rn1-1.zen5.goslp-positional}{0.33}
\pndef{pat.rn1-1.zen5.vegen}{0.33}
\pndef{pat.rn1-1.zen5.llvm-slp.sc}{2.99}
\pndef{pat.rnn-1.gold2.llvm-slp-loopsrc}{0.50}
\pndef{pat.rnn-1.gold2.autovesk}{1.05}
\pndef{pat.rnn-1.gold2.autovesk-ilp}{1.05}
\pndef{pat.rnn-1.gold2.autovesk-tti}{1.05}
\pndef{pat.rnn-1.gold2.autovesk-dp}{1.05}
\pndef{pat.rnn-1.gold2.goslp}{0.25}
\pndef{pat.rnn-1.gold2.goslp-positional}{0.25}
\pndef{pat.rnn-1.gold2.vegen}{0.23}
\pndef{pat.rnn-1.gold2.llvm-slp.sc}{4.52}
\pndef{pat.rnn-1.gold512.llvm-slp-loopsrc}{0.43}
\pndef{pat.rnn-1.gold512.autovesk}{1.04}
\pndef{pat.rnn-1.gold512.autovesk-ilp}{1.04}
\pndef{pat.rnn-1.gold512.autovesk-tti}{1.03}
\pndef{pat.rnn-1.gold512.autovesk-dp}{1.06}
\pndef{pat.rnn-1.gold512.goslp}{0.22}
\pndef{pat.rnn-1.gold512.goslp-positional}{0.22}
\pndef{pat.rnn-1.gold512.vegen}{0.21}
\pndef{pat.rnn-1.gold512.llvm-slp.sc}{5.23}
\pndef{pat.rnn-1.zen2.llvm-slp-loopsrc}{0.60}
\pndef{pat.rnn-1.zen2.autovesk}{1.03}
\pndef{pat.rnn-1.zen2.autovesk-ilp}{1.03}
\pndef{pat.rnn-1.zen2.autovesk-tti}{1.03}
\pndef{pat.rnn-1.zen2.autovesk-dp}{1.04}
\pndef{pat.rnn-1.zen2.goslp}{0.24}
\pndef{pat.rnn-1.zen2.goslp-positional}{--}
\pndef{pat.rnn-1.zen2.vegen}{0.20}
\pndef{pat.rnn-1.zen2.llvm-slp.sc}{4.96}
\pndef{pat.rnn-1.zen5.llvm-slp-loopsrc}{0.58}
\pndef{pat.rnn-1.zen5.autovesk}{1.00}
\pndef{pat.rnn-1.zen5.autovesk-ilp}{1.00}
\pndef{pat.rnn-1.zen5.autovesk-tti}{1.00}
\pndef{pat.rnn-1.zen5.autovesk-dp}{1.00}
\pndef{pat.rnn-1.zen5.goslp}{0.33}
\pndef{pat.rnn-1.zen5.goslp-positional}{0.33}
\pndef{pat.rnn-1.zen5.vegen}{0.26}
\pndef{pat.rnn-1.zen5.llvm-slp.sc}{3.90}
\pndef{pat.n1-n.gold2.llvm-slp-loopsrc}{0.99}
\pndef{pat.n1-n.gold2.autovesk}{0.99}
\pndef{pat.n1-n.gold2.autovesk-ilp}{1.00}
\pndef{pat.n1-n.gold2.autovesk-tti}{0.99}
\pndef{pat.n1-n.gold2.autovesk-dp}{1.00}
\pndef{pat.n1-n.gold2.goslp}{0.99}
\pndef{pat.n1-n.gold2.goslp-positional}{0.80}
\pndef{pat.n1-n.gold2.vegen}{0.92}
\pndef{pat.n1-n.gold2.llvm-slp.sc}{2.03}
\pndef{pat.n1-n.gold512.llvm-slp-loopsrc}{1.00}
\pndef{pat.n1-n.gold512.autovesk}{0.98}
\pndef{pat.n1-n.gold512.autovesk-ilp}{0.91}
\pndef{pat.n1-n.gold512.autovesk-tti}{0.98}
\pndef{pat.n1-n.gold512.autovesk-dp}{0.99}
\pndef{pat.n1-n.gold512.goslp}{0.98}
\pndef{pat.n1-n.gold512.goslp-positional}{0.75}
\pndef{pat.n1-n.gold512.vegen}{0.87}
\pndef{pat.n1-n.gold512.llvm-slp.sc}{2.43}
\pndef{pat.n1-n.zen2.llvm-slp-loopsrc}{0.99}
\pndef{pat.n1-n.zen2.autovesk}{1.00}
\pndef{pat.n1-n.zen2.autovesk-ilp}{0.99}
\pndef{pat.n1-n.zen2.autovesk-tti}{1.00}
\pndef{pat.n1-n.zen2.autovesk-dp}{0.99}
\pndef{pat.n1-n.zen2.goslp}{1.01}
\pndef{pat.n1-n.zen2.goslp-positional}{--}
\pndef{pat.n1-n.zen2.vegen}{0.95}
\pndef{pat.n1-n.zen2.llvm-slp.sc}{2.29}
\pndef{pat.n1-n.zen5.llvm-slp-loopsrc}{0.99}
\pndef{pat.n1-n.zen5.autovesk}{1.00}
\pndef{pat.n1-n.zen5.autovesk-ilp}{1.00}
\pndef{pat.n1-n.zen5.autovesk-tti}{0.99}
\pndef{pat.n1-n.zen5.autovesk-dp}{1.00}
\pndef{pat.n1-n.zen5.goslp}{0.99}
\pndef{pat.n1-n.zen5.goslp-positional}{0.82}
\pndef{pat.n1-n.zen5.vegen}{0.91}
\pndef{pat.n1-n.zen5.llvm-slp.sc}{2.81}
\pndef{pat.nn-n.gold2.llvm-slp-loopsrc}{0.99}
\pndef{pat.nn-n.gold2.autovesk}{1.00}
\pndef{pat.nn-n.gold2.autovesk-ilp}{1.00}
\pndef{pat.nn-n.gold2.autovesk-tti}{1.00}
\pndef{pat.nn-n.gold2.autovesk-dp}{1.00}
\pndef{pat.nn-n.gold2.goslp}{1.00}
\pndef{pat.nn-n.gold2.goslp-positional}{1.00}
\pndef{pat.nn-n.gold2.vegen}{0.90}
\pndef{pat.nn-n.gold2.llvm-slp.sc}{2.21}
\pndef{pat.nn-n.gold512.llvm-slp-loopsrc}{1.00}
\pndef{pat.nn-n.gold512.autovesk}{0.98}
\pndef{pat.nn-n.gold512.autovesk-ilp}{0.89}
\pndef{pat.nn-n.gold512.autovesk-tti}{0.98}
\pndef{pat.nn-n.gold512.autovesk-dp}{0.99}
\pndef{pat.nn-n.gold512.goslp}{1.00}
\pndef{pat.nn-n.gold512.goslp-positional}{1.00}
\pndef{pat.nn-n.gold512.vegen}{0.92}
\pndef{pat.nn-n.gold512.llvm-slp.sc}{2.55}
\pndef{pat.nn-n.zen2.llvm-slp-loopsrc}{1.01}
\pndef{pat.nn-n.zen2.autovesk}{1.03}
\pndef{pat.nn-n.zen2.autovesk-ilp}{1.02}
\pndef{pat.nn-n.zen2.autovesk-tti}{1.03}
\pndef{pat.nn-n.zen2.autovesk-dp}{1.02}
\pndef{pat.nn-n.zen2.goslp}{1.01}
\pndef{pat.nn-n.zen2.goslp-positional}{--}
\pndef{pat.nn-n.zen2.vegen}{0.95}
\pndef{pat.nn-n.zen2.llvm-slp.sc}{1.90}
\pndef{pat.nn-n.zen5.llvm-slp-loopsrc}{1.00}
\pndef{pat.nn-n.zen5.autovesk}{1.00}
\pndef{pat.nn-n.zen5.autovesk-ilp}{1.01}
\pndef{pat.nn-n.zen5.autovesk-tti}{1.00}
\pndef{pat.nn-n.zen5.autovesk-dp}{1.01}
\pndef{pat.nn-n.zen5.goslp}{0.97}
\pndef{pat.nn-n.zen5.goslp-positional}{0.98}
\pndef{pat.nn-n.zen5.vegen}{0.90}
\pndef{pat.nn-n.zen5.llvm-slp.sc}{2.40}
\pndef{pat.nn-rn.gold2.llvm-slp-loopsrc}{0.33}
\pndef{pat.nn-rn.gold2.autovesk}{0.94}
\pndef{pat.nn-rn.gold2.autovesk-ilp}{0.94}
\pndef{pat.nn-rn.gold2.autovesk-tti}{0.94}
\pndef{pat.nn-rn.gold2.autovesk-dp}{0.94}
\pndef{pat.nn-rn.gold2.goslp}{0.95}
\pndef{pat.nn-rn.gold2.goslp-positional}{0.95}
\pndef{pat.nn-rn.gold2.vegen}{0.90}
\pndef{pat.nn-rn.gold2.llvm-slp.sc}{3.00}
\pndef{pat.nn-rn.gold512.llvm-slp-loopsrc}{0.31}
\pndef{pat.nn-rn.gold512.autovesk}{1.00}
\pndef{pat.nn-rn.gold512.autovesk-ilp}{0.99}
\pndef{pat.nn-rn.gold512.autovesk-tti}{0.99}
\pndef{pat.nn-rn.gold512.autovesk-dp}{1.00}
\pndef{pat.nn-rn.gold512.goslp}{1.06}
\pndef{pat.nn-rn.gold512.goslp-positional}{1.05}
\pndef{pat.nn-rn.gold512.vegen}{0.95}
\pndef{pat.nn-rn.gold512.llvm-slp.sc}{3.22}
\pndef{pat.nn-rn.zen2.llvm-slp-loopsrc}{0.36}
\pndef{pat.nn-rn.zen2.autovesk}{0.96}
\pndef{pat.nn-rn.zen2.autovesk-ilp}{0.95}
\pndef{pat.nn-rn.zen2.autovesk-tti}{0.96}
\pndef{pat.nn-rn.zen2.autovesk-dp}{0.95}
\pndef{pat.nn-rn.zen2.goslp}{0.99}
\pndef{pat.nn-rn.zen2.goslp-positional}{--}
\pndef{pat.nn-rn.zen2.vegen}{0.91}
\pndef{pat.nn-rn.zen2.llvm-slp.sc}{2.73}
\pndef{pat.nn-rn.zen5.llvm-slp-loopsrc}{0.35}
\pndef{pat.nn-rn.zen5.autovesk}{0.94}
\pndef{pat.nn-rn.zen5.autovesk-ilp}{0.94}
\pndef{pat.nn-rn.zen5.autovesk-tti}{0.94}
\pndef{pat.nn-rn.zen5.autovesk-dp}{0.94}
\pndef{pat.nn-rn.zen5.goslp}{0.95}
\pndef{pat.nn-rn.zen5.goslp-positional}{0.95}
\pndef{pat.nn-rn.zen5.vegen}{0.88}
\pndef{pat.nn-rn.zen5.llvm-slp.sc}{3.39}
\pndef{pat.rn1-n.gold2.llvm-slp-loopsrc}{0.50}
\pndef{pat.rn1-n.gold2.autovesk}{0.97}
\pndef{pat.rn1-n.gold2.autovesk-ilp}{0.98}
\pndef{pat.rn1-n.gold2.autovesk-tti}{0.97}
\pndef{pat.rn1-n.gold2.autovesk-dp}{0.98}
\pndef{pat.rn1-n.gold2.goslp}{0.93}
\pndef{pat.rn1-n.gold2.goslp-positional}{0.88}
\pndef{pat.rn1-n.gold2.vegen}{0.83}
\pndef{pat.rn1-n.gold2.llvm-slp.sc}{2.19}
\pndef{pat.rn1-n.gold512.llvm-slp-loopsrc}{0.54}
\pndef{pat.rn1-n.gold512.autovesk}{0.94}
\pndef{pat.rn1-n.gold512.autovesk-ilp}{0.96}
\pndef{pat.rn1-n.gold512.autovesk-tti}{0.88}
\pndef{pat.rn1-n.gold512.autovesk-dp}{0.96}
\pndef{pat.rn1-n.gold512.goslp}{0.99}
\pndef{pat.rn1-n.gold512.goslp-positional}{0.88}
\pndef{pat.rn1-n.gold512.vegen}{0.79}
\pndef{pat.rn1-n.gold512.llvm-slp.sc}{2.44}
\pndef{pat.rn1-n.zen2.llvm-slp-loopsrc}{0.34}
\pndef{pat.rn1-n.zen2.autovesk}{1.01}
\pndef{pat.rn1-n.zen2.autovesk-ilp}{1.00}
\pndef{pat.rn1-n.zen2.autovesk-tti}{1.00}
\pndef{pat.rn1-n.zen2.autovesk-dp}{1.00}
\pndef{pat.rn1-n.zen2.goslp}{0.95}
\pndef{pat.rn1-n.zen2.goslp-positional}{--}
\pndef{pat.rn1-n.zen2.vegen}{0.78}
\pndef{pat.rn1-n.zen2.llvm-slp.sc}{2.51}
\pndef{pat.rn1-n.zen5.llvm-slp-loopsrc}{0.29}
\pndef{pat.rn1-n.zen5.autovesk}{1.01}
\pndef{pat.rn1-n.zen5.autovesk-ilp}{1.01}
\pndef{pat.rn1-n.zen5.autovesk-tti}{1.00}
\pndef{pat.rn1-n.zen5.autovesk-dp}{1.00}
\pndef{pat.rn1-n.zen5.goslp}{0.94}
\pndef{pat.rn1-n.zen5.goslp-positional}{0.85}
\pndef{pat.rn1-n.zen5.vegen}{0.75}
\pndef{pat.rn1-n.zen5.llvm-slp.sc}{2.73}
\pndef{pat.rnn-n.gold2.llvm-slp-loopsrc}{0.58}
\pndef{pat.rnn-n.gold2.autovesk}{0.95}
\pndef{pat.rnn-n.gold2.autovesk-ilp}{0.96}
\pndef{pat.rnn-n.gold2.autovesk-tti}{0.95}
\pndef{pat.rnn-n.gold2.autovesk-dp}{0.99}
\pndef{pat.rnn-n.gold2.goslp}{0.99}
\pndef{pat.rnn-n.gold2.goslp-positional}{0.99}
\pndef{pat.rnn-n.gold2.vegen}{0.97}
\pndef{pat.rnn-n.gold2.llvm-slp.sc}{2.20}
\pndef{pat.rnn-n.gold512.llvm-slp-loopsrc}{0.63}
\pndef{pat.rnn-n.gold512.autovesk}{0.96}
\pndef{pat.rnn-n.gold512.autovesk-ilp}{0.95}
\pndef{pat.rnn-n.gold512.autovesk-tti}{0.92}
\pndef{pat.rnn-n.gold512.autovesk-dp}{0.99}
\pndef{pat.rnn-n.gold512.goslp}{0.98}
\pndef{pat.rnn-n.gold512.goslp-positional}{0.99}
\pndef{pat.rnn-n.gold512.vegen}{0.98}
\pndef{pat.rnn-n.gold512.llvm-slp.sc}{2.41}
\pndef{pat.rnn-n.zen2.llvm-slp-loopsrc}{0.50}
\pndef{pat.rnn-n.zen2.autovesk}{1.01}
\pndef{pat.rnn-n.zen2.autovesk-ilp}{1.01}
\pndef{pat.rnn-n.zen2.autovesk-tti}{1.01}
\pndef{pat.rnn-n.zen2.autovesk-dp}{0.99}
\pndef{pat.rnn-n.zen2.goslp}{1.00}
\pndef{pat.rnn-n.zen2.goslp-positional}{--}
\pndef{pat.rnn-n.zen2.vegen}{1.01}
\pndef{pat.rnn-n.zen2.llvm-slp.sc}{2.06}
\pndef{pat.rnn-n.zen5.llvm-slp-loopsrc}{0.43}
\pndef{pat.rnn-n.zen5.autovesk}{0.98}
\pndef{pat.rnn-n.zen5.autovesk-ilp}{0.98}
\pndef{pat.rnn-n.zen5.autovesk-tti}{0.98}
\pndef{pat.rnn-n.zen5.autovesk-dp}{0.98}
\pndef{pat.rnn-n.zen5.goslp}{0.98}
\pndef{pat.rnn-n.zen5.goslp-positional}{0.98}
\pndef{pat.rnn-n.zen5.vegen}{0.97}
\pndef{pat.rnn-n.zen5.llvm-slp.sc}{2.53}
\pndef{pat.snsn-n.gold2.llvm-slp-loopsrc}{0.58}
\pndef{pat.snsn-n.gold2.autovesk}{1.21}
\pndef{pat.snsn-n.gold2.autovesk-ilp}{1.22}
\pndef{pat.snsn-n.gold2.autovesk-tti}{1.22}
\pndef{pat.snsn-n.gold2.autovesk-dp}{1.23}
\pndef{pat.snsn-n.gold2.goslp}{1.08}
\pndef{pat.snsn-n.gold2.goslp-positional}{1.09}
\pndef{pat.snsn-n.gold2.vegen}{1.00}
\pndef{pat.snsn-n.gold2.llvm-slp.sc}{1.79}
\pndef{pat.snsn-n.gold512.llvm-slp-loopsrc}{0.55}
\pndef{pat.snsn-n.gold512.autovesk}{1.07}
\pndef{pat.snsn-n.gold512.autovesk-ilp}{1.08}
\pndef{pat.snsn-n.gold512.autovesk-tti}{1.07}
\pndef{pat.snsn-n.gold512.autovesk-dp}{1.08}
\pndef{pat.snsn-n.gold512.goslp}{0.99}
\pndef{pat.snsn-n.gold512.goslp-positional}{0.99}
\pndef{pat.snsn-n.gold512.vegen}{0.89}
\pndef{pat.snsn-n.gold512.llvm-slp.sc}{2.07}
\pndef{pat.snsn-n.zen2.llvm-slp-loopsrc}{0.77}
\pndef{pat.snsn-n.zen2.autovesk}{1.14}
\pndef{pat.snsn-n.zen2.autovesk-ilp}{1.14}
\pndef{pat.snsn-n.zen2.autovesk-tti}{1.14}
\pndef{pat.snsn-n.zen2.autovesk-dp}{1.14}
\pndef{pat.snsn-n.zen2.goslp}{1.10}
\pndef{pat.snsn-n.zen2.goslp-positional}{--}
\pndef{pat.snsn-n.zen2.vegen}{1.00}
\pndef{pat.snsn-n.zen2.llvm-slp.sc}{1.71}
\pndef{pat.snsn-n.zen5.llvm-slp-loopsrc}{0.68}
\pndef{pat.snsn-n.zen5.autovesk}{1.05}
\pndef{pat.snsn-n.zen5.autovesk-ilp}{1.05}
\pndef{pat.snsn-n.zen5.autovesk-tti}{1.04}
\pndef{pat.snsn-n.zen5.autovesk-dp}{1.05}
\pndef{pat.snsn-n.zen5.goslp}{1.06}
\pndef{pat.snsn-n.zen5.goslp-positional}{1.06}
\pndef{pat.snsn-n.zen5.vegen}{0.93}
\pndef{pat.snsn-n.zen5.llvm-slp.sc}{2.15}
\pndef{nk.ka.gold2.autovesk}{0.95}
\pndef{nk.ka.gold2.autovesk-ilp}{0.98}
\pndef{nk.ka.gold2.autovesk-tti}{0.90}
\pndef{nk.ka.gold2.autovesk-dp}{1.00}
\pndef{nk.ka.gold2.goslp}{0.99}
\pndef{nk.ka.gold2.vegen}{1.00}
\pndef{nk.ka.gold512.autovesk}{0.85}
\pndef{nk.ka.gold512.autovesk-ilp}{0.85}
\pndef{nk.ka.gold512.autovesk-tti}{0.85}
\pndef{nk.ka.gold512.autovesk-dp}{0.85}
\pndef{nk.ka.gold512.goslp}{0.83}
\pndef{nk.ka.gold512.vegen}{0.81}
\pndef{nk.ka.zen2.autovesk}{0.61}
\pndef{nk.ka.zen2.autovesk-ilp}{0.62}
\pndef{nk.ka.zen2.autovesk-tti}{0.86}
\pndef{nk.ka.zen2.autovesk-dp}{0.62}
\pndef{nk.ka.zen2.goslp}{1.15}
\pndef{nk.ka.zen2.vegen}{0.89}
\pndef{nk.ka.zen5.autovesk}{1.00}
\pndef{nk.ka.zen5.autovesk-ilp}{0.86}
\pndef{nk.ka.zen5.autovesk-tti}{0.86}
\pndef{nk.ka.zen5.autovesk-dp}{1.00}
\pndef{nk.ka.zen5.goslp}{1.00}
\pndef{nk.ka.zen5.vegen}{0.86}
\pndef{nk.kb.gold2.autovesk}{0.90}
\pndef{nk.kb.gold2.autovesk-ilp}{0.91}
\pndef{nk.kb.gold2.autovesk-tti}{0.90}
\pndef{nk.kb.gold2.autovesk-dp}{0.90}
\pndef{nk.kb.gold2.goslp}{0.57}
\pndef{nk.kb.gold2.vegen}{0.56}
\pndef{nk.kb.gold512.autovesk}{0.85}
\pndef{nk.kb.gold512.autovesk-ilp}{0.86}
\pndef{nk.kb.gold512.autovesk-tti}{0.82}
\pndef{nk.kb.gold512.autovesk-dp}{0.86}
\pndef{nk.kb.gold512.goslp}{0.63}
\pndef{nk.kb.gold512.vegen}{0.63}
\pndef{nk.kb.zen2.autovesk}{1.00}
\pndef{nk.kb.zen2.autovesk-ilp}{0.98}
\pndef{nk.kb.zen2.autovesk-tti}{1.01}
\pndef{nk.kb.zen2.autovesk-dp}{1.01}
\pndef{nk.kb.zen2.goslp}{0.70}
\pndef{nk.kb.zen2.vegen}{0.80}
\pndef{nk.kb.zen5.autovesk}{1.00}
\pndef{nk.kb.zen5.autovesk-ilp}{1.00}
\pndef{nk.kb.zen5.autovesk-tti}{1.00}
\pndef{nk.kb.zen5.autovesk-dp}{1.00}
\pndef{nk.kb.zen5.goslp}{0.70}
\pndef{nk.kb.zen5.vegen}{0.82}
\pndef{nk.bcucof.gold2.autovesk}{1.55}
\pndef{nk.bcucof.gold2.autovesk-ilp}{1.78}
\pndef{nk.bcucof.gold2.autovesk-tti}{1.56}
\pndef{nk.bcucof.gold2.autovesk-dp}{1.57}
\pndef{nk.bcucof.gold2.goslp}{0.97}
\pndef{nk.bcucof.gold2.vegen}{1.20}
\pndef{nk.bcucof.gold512.autovesk}{1.23}
\pndef{nk.bcucof.gold512.autovesk-ilp}{1.63}
\pndef{nk.bcucof.gold512.autovesk-tti}{1.24}
\pndef{nk.bcucof.gold512.autovesk-dp}{1.25}
\pndef{nk.bcucof.gold512.goslp}{0.71}
\pndef{nk.bcucof.gold512.vegen}{1.08}
\pndef{nk.bcucof.zen2.autovesk}{1.34}
\pndef{nk.bcucof.zen2.autovesk-ilp}{1.84}
\pndef{nk.bcucof.zen2.autovesk-tti}{1.33}
\pndef{nk.bcucof.zen2.autovesk-dp}{1.31}
\pndef{nk.bcucof.zen2.goslp}{0.78}
\pndef{nk.bcucof.zen2.vegen}{1.11}
\pndef{nk.bcucof.zen5.autovesk}{1.68}
\pndef{nk.bcucof.zen5.autovesk-ilp}{2.16}
\pndef{nk.bcucof.zen5.autovesk-tti}{1.66}
\pndef{nk.bcucof.zen5.autovesk-dp}{1.66}
\pndef{nk.bcucof.zen5.goslp}{0.75}
\pndef{nk.bcucof.zen5.vegen}{1.15}
\pndef{nk.bcucofx2f.gold2.autovesk}{1.76}
\pndef{nk.bcucofx2f.gold2.autovesk-ilp}{2.01}
\pndef{nk.bcucofx2f.gold2.autovesk-tti}{1.76}
\pndef{nk.bcucofx2f.gold2.autovesk-dp}{1.55}
\pndef{nk.bcucofx2f.gold2.goslp}{1.32}
\pndef{nk.bcucofx2f.gold2.vegen}{0.89}
\pndef{nk.bcucofx2f.gold512.autovesk}{1.77}
\pndef{nk.bcucofx2f.gold512.autovesk-ilp}{2.11}
\pndef{nk.bcucofx2f.gold512.autovesk-tti}{1.77}
\pndef{nk.bcucofx2f.gold512.autovesk-dp}{1.86}
\pndef{nk.bcucofx2f.gold512.goslp}{2.06}
\pndef{nk.bcucofx2f.gold512.vegen}{1.12}
\pndef{nk.bcucofx2f.zen2.autovesk}{1.33}
\pndef{nk.bcucofx2f.zen2.autovesk-ilp}{1.88}
\pndef{nk.bcucofx2f.zen2.autovesk-tti}{1.33}
\pndef{nk.bcucofx2f.zen2.autovesk-dp}{1.13}
\pndef{nk.bcucofx2f.zen2.goslp}{1.23}
\pndef{nk.bcucofx2f.zen2.vegen}{0.80}
\pndef{nk.bcucofx2f.zen5.autovesk}{1.59}
\pndef{nk.bcucofx2f.zen5.autovesk-ilp}{2.38}
\pndef{nk.bcucofx2f.zen5.autovesk-tti}{1.58}
\pndef{nk.bcucofx2f.zen5.autovesk-dp}{1.47}
\pndef{nk.bcucofx2f.zen5.goslp}{1.27}
\pndef{nk.bcucofx2f.zen5.vegen}{0.87}
\pndef{nk.weight.gold2.autovesk}{1.55}
\pndef{nk.weight.gold2.autovesk-ilp}{1.60}
\pndef{nk.weight.gold2.autovesk-tti}{1.55}
\pndef{nk.weight.gold2.autovesk-dp}{1.57}
\pndef{nk.weight.gold2.goslp}{1.44}
\pndef{nk.weight.gold2.vegen}{1.54}
\pndef{nk.weight.gold512.autovesk}{1.11}
\pndef{nk.weight.gold512.autovesk-ilp}{1.12}
\pndef{nk.weight.gold512.autovesk-tti}{1.13}
\pndef{nk.weight.gold512.autovesk-dp}{1.12}
\pndef{nk.weight.gold512.goslp}{1.67}
\pndef{nk.weight.gold512.vegen}{1.50}
\pndef{nk.weight.zen2.autovesk}{1.26}
\pndef{nk.weight.zen2.autovesk-ilp}{1.25}
\pndef{nk.weight.zen2.autovesk-tti}{1.26}
\pndef{nk.weight.zen2.autovesk-dp}{1.26}
\pndef{nk.weight.zen2.goslp}{1.56}
\pndef{nk.weight.zen2.vegen}{1.58}
\pndef{nk.weight.zen5.autovesk}{1.22}
\pndef{nk.weight.zen5.autovesk-ilp}{1.17}
\pndef{nk.weight.zen5.autovesk-tti}{1.22}
\pndef{nk.weight.zen5.autovesk-dp}{1.22}
\pndef{nk.weight.zen5.goslp}{1.52}
\pndef{nk.weight.zen5.vegen}{1.39}
\pndef{nk.convolution8.gold2.autovesk}{0.80}
\pndef{nk.convolution8.gold2.autovesk-ilp}{1.07}
\pndef{nk.convolution8.gold2.autovesk-tti}{0.80}
\pndef{nk.convolution8.gold2.autovesk-dp}{0.72}
\pndef{nk.convolution8.gold2.goslp}{1.14}
\pndef{nk.convolution8.gold2.vegen}{0.87}
\pndef{nk.convolution8.gold512.autovesk}{0.63}
\pndef{nk.convolution8.gold512.autovesk-ilp}{1.07}
\pndef{nk.convolution8.gold512.autovesk-tti}{0.73}
\pndef{nk.convolution8.gold512.autovesk-dp}{0.71}
\pndef{nk.convolution8.gold512.goslp}{0.75}
\pndef{nk.convolution8.gold512.vegen}{0.70}
\pndef{nk.convolution8.zen2.autovesk}{0.88}
\pndef{nk.convolution8.zen2.autovesk-ilp}{1.18}
\pndef{nk.convolution8.zen2.autovesk-tti}{0.88}
\pndef{nk.convolution8.zen2.autovesk-dp}{0.80}
\pndef{nk.convolution8.zen2.goslp}{1.22}
\pndef{nk.convolution8.zen2.vegen}{0.91}
\pndef{nk.convolution8.zen5.autovesk}{0.82}
\pndef{nk.convolution8.zen5.autovesk-ilp}{1.26}
\pndef{nk.convolution8.zen5.autovesk-tti}{0.82}
\pndef{nk.convolution8.zen5.autovesk-dp}{0.76}
\pndef{nk.convolution8.zen5.goslp}{0.97}
\pndef{nk.convolution8.zen5.vegen}{0.75}
\pndef{nk.convolution16.gold2.autovesk}{1.61}
\pndef{nk.convolution16.gold2.autovesk-ilp}{1.61}
\pndef{nk.convolution16.gold2.autovesk-tti}{1.61}
\pndef{nk.convolution16.gold2.autovesk-dp}{1.45}
\pndef{nk.convolution16.gold2.goslp}{2.32}
\pndef{nk.convolution16.gold2.vegen}{1.45}
\pndef{nk.convolution16.gold512.autovesk}{0.79}
\pndef{nk.convolution16.gold512.autovesk-ilp}{0.79}
\pndef{nk.convolution16.gold512.autovesk-tti}{0.62}
\pndef{nk.convolution16.gold512.autovesk-dp}{0.77}
\pndef{nk.convolution16.gold512.goslp}{1.20}
\pndef{nk.convolution16.gold512.vegen}{0.98}
\pndef{nk.convolution16.zen2.autovesk}{1.39}
\pndef{nk.convolution16.zen2.autovesk-ilp}{1.39}
\pndef{nk.convolution16.zen2.autovesk-tti}{1.39}
\pndef{nk.convolution16.zen2.autovesk-dp}{1.27}
\pndef{nk.convolution16.zen2.goslp}{2.27}
\pndef{nk.convolution16.zen2.vegen}{1.53}
\pndef{nk.convolution16.zen5.autovesk}{1.47}
\pndef{nk.convolution16.zen5.autovesk-ilp}{1.47}
\pndef{nk.convolution16.zen5.autovesk-tti}{1.47}
\pndef{nk.convolution16.zen5.autovesk-dp}{1.33}
\pndef{nk.convolution16.zen5.goslp}{2.25}
\pndef{nk.convolution16.zen5.vegen}{1.76}
\pndef{abl.autovesk-ilp.red.gold2}{1.00}
\pndef{abl.autovesk-ilp.red.gold2.n}{257}
\pndef{abl.autovesk-ilp.red.gold2.lo}{1.00}
\pndef{abl.autovesk-ilp.red.gold2.hi}{1.01}
\pndef{abl.autovesk-ilp.red.gold2.win}{4}
\pndef{abl.autovesk-ilp.red.gold2.tie}{253}
\pndef{abl.autovesk-ilp.red.gold2.loss}{0}
\pndef{abl.autovesk-ilp.red.gold512}{1.00}
\pndef{abl.autovesk-ilp.red.gold512.n}{257}
\pndef{abl.autovesk-ilp.red.gold512.lo}{1.00}
\pndef{abl.autovesk-ilp.red.gold512.hi}{1.00}
\pndef{abl.autovesk-ilp.red.gold512.win}{7}
\pndef{abl.autovesk-ilp.red.gold512.tie}{248}
\pndef{abl.autovesk-ilp.red.gold512.loss}{2}
\pndef{abl.autovesk-ilp.red.zen2}{1.00}
\pndef{abl.autovesk-ilp.red.zen2.n}{257}
\pndef{abl.autovesk-ilp.red.zen2.lo}{1.00}
\pndef{abl.autovesk-ilp.red.zen2.hi}{1.00}
\pndef{abl.autovesk-ilp.red.zen2.win}{18}
\pndef{abl.autovesk-ilp.red.zen2.tie}{219}
\pndef{abl.autovesk-ilp.red.zen2.loss}{20}
\pndef{abl.autovesk-ilp.red.zen5}{1.00}
\pndef{abl.autovesk-ilp.red.zen5.n}{257}
\pndef{abl.autovesk-ilp.red.zen5.lo}{1.00}
\pndef{abl.autovesk-ilp.red.zen5.hi}{1.00}
\pndef{abl.autovesk-ilp.red.zen5.win}{0}
\pndef{abl.autovesk-ilp.red.zen5.tie}{256}
\pndef{abl.autovesk-ilp.red.zen5.loss}{1}
\pndef{abl.autovesk-ilp.rest.gold2}{1.01}
\pndef{abl.autovesk-ilp.rest.gold2.n}{390}
\pndef{abl.autovesk-ilp.rest.gold2.lo}{1.01}
\pndef{abl.autovesk-ilp.rest.gold2.hi}{1.01}
\pndef{abl.autovesk-ilp.rest.gold2.win}{25}
\pndef{abl.autovesk-ilp.rest.gold2.tie}{364}
\pndef{abl.autovesk-ilp.rest.gold2.loss}{1}
\pndef{abl.autovesk-ilp.rest.gold512}{0.97}
\pndef{abl.autovesk-ilp.rest.gold512.n}{390}
\pndef{abl.autovesk-ilp.rest.gold512.lo}{0.95}
\pndef{abl.autovesk-ilp.rest.gold512.hi}{1.00}
\pndef{abl.autovesk-ilp.rest.gold512.win}{30}
\pndef{abl.autovesk-ilp.rest.gold512.tie}{290}
\pndef{abl.autovesk-ilp.rest.gold512.loss}{70}
\pndef{abl.autovesk-ilp.rest.zen2}{1.00}
\pndef{abl.autovesk-ilp.rest.zen2.n}{390}
\pndef{abl.autovesk-ilp.rest.zen2.lo}{1.00}
\pndef{abl.autovesk-ilp.rest.zen2.hi}{1.00}
\pndef{abl.autovesk-ilp.rest.zen2.win}{11}
\pndef{abl.autovesk-ilp.rest.zen2.tie}{361}
\pndef{abl.autovesk-ilp.rest.zen2.loss}{18}
\pndef{abl.autovesk-ilp.rest.zen5}{1.00}
\pndef{abl.autovesk-ilp.rest.zen5.n}{390}
\pndef{abl.autovesk-ilp.rest.zen5.lo}{1.00}
\pndef{abl.autovesk-ilp.rest.zen5.hi}{1.01}
\pndef{abl.autovesk-ilp.rest.zen5.win}{16}
\pndef{abl.autovesk-ilp.rest.zen5.tie}{364}
\pndef{abl.autovesk-ilp.rest.zen5.loss}{10}
\pndef{abl.autovesk-ilp.avset.gold2}{1.01}
\pndef{abl.autovesk-ilp.avset.gold2.n}{647}
\pndef{abl.autovesk-ilp.avset.gold2.lo}{1.01}
\pndef{abl.autovesk-ilp.avset.gold2.hi}{1.01}
\pndef{abl.autovesk-ilp.avset.gold2.win}{29}
\pndef{abl.autovesk-ilp.avset.gold2.tie}{617}
\pndef{abl.autovesk-ilp.avset.gold2.loss}{1}
\pndef{abl.autovesk-ilp.avset.gold512}{0.98}
\pndef{abl.autovesk-ilp.avset.gold512.n}{647}
\pndef{abl.autovesk-ilp.avset.gold512.lo}{0.97}
\pndef{abl.autovesk-ilp.avset.gold512.hi}{1.00}
\pndef{abl.autovesk-ilp.avset.gold512.win}{37}
\pndef{abl.autovesk-ilp.avset.gold512.tie}{538}
\pndef{abl.autovesk-ilp.avset.gold512.loss}{72}
\pndef{abl.autovesk-ilp.avset.zen2}{1.00}
\pndef{abl.autovesk-ilp.avset.zen2.n}{647}
\pndef{abl.autovesk-ilp.avset.zen2.lo}{1.00}
\pndef{abl.autovesk-ilp.avset.zen2.hi}{1.00}
\pndef{abl.autovesk-ilp.avset.zen2.win}{29}
\pndef{abl.autovesk-ilp.avset.zen2.tie}{580}
\pndef{abl.autovesk-ilp.avset.zen2.loss}{38}
\pndef{abl.autovesk-ilp.avset.zen5}{1.00}
\pndef{abl.autovesk-ilp.avset.zen5.n}{647}
\pndef{abl.autovesk-ilp.avset.zen5.lo}{1.00}
\pndef{abl.autovesk-ilp.avset.zen5.hi}{1.01}
\pndef{abl.autovesk-ilp.avset.zen5.win}{16}
\pndef{abl.autovesk-ilp.avset.zen5.tie}{620}
\pndef{abl.autovesk-ilp.avset.zen5.loss}{11}
\pndef{abl.autovesk-ilp.vegen.gold2}{0.98}
\pndef{abl.autovesk-ilp.vegen.gold2.n}{35}
\pndef{abl.autovesk-ilp.vegen.gold2.lo}{0.91}
\pndef{abl.autovesk-ilp.vegen.gold2.hi}{1.05}
\pndef{abl.autovesk-ilp.vegen.gold2.win}{14}
\pndef{abl.autovesk-ilp.vegen.gold2.tie}{15}
\pndef{abl.autovesk-ilp.vegen.gold2.loss}{6}
\pndef{abl.autovesk-ilp.vegen.gold512}{0.97}
\pndef{abl.autovesk-ilp.vegen.gold512.n}{35}
\pndef{abl.autovesk-ilp.vegen.gold512.lo}{0.88}
\pndef{abl.autovesk-ilp.vegen.gold512.hi}{1.04}
\pndef{abl.autovesk-ilp.vegen.gold512.win}{11}
\pndef{abl.autovesk-ilp.vegen.gold512.tie}{17}
\pndef{abl.autovesk-ilp.vegen.gold512.loss}{7}
\pndef{abl.autovesk-ilp.vegen.zen2}{0.86}
\pndef{abl.autovesk-ilp.vegen.zen2.n}{35}
\pndef{abl.autovesk-ilp.vegen.zen2.lo}{0.73}
\pndef{abl.autovesk-ilp.vegen.zen2.hi}{0.97}
\pndef{abl.autovesk-ilp.vegen.zen2.win}{5}
\pndef{abl.autovesk-ilp.vegen.zen2.tie}{18}
\pndef{abl.autovesk-ilp.vegen.zen2.loss}{12}
\pndef{abl.autovesk-ilp.vegen.zen5}{0.99}
\pndef{abl.autovesk-ilp.vegen.zen5.n}{35}
\pndef{abl.autovesk-ilp.vegen.zen5.lo}{0.93}
\pndef{abl.autovesk-ilp.vegen.zen5.hi}{1.04}
\pndef{abl.autovesk-ilp.vegen.zen5.win}{5}
\pndef{abl.autovesk-ilp.vegen.zen5.tie}{26}
\pndef{abl.autovesk-ilp.vegen.zen5.loss}{4}
\pndef{abl.autovesk-ilp.nas.gold2}{1.00}
\pndef{abl.autovesk-ilp.nas.gold2.n}{7}
\pndef{abl.autovesk-ilp.nas.gold2.lo}{1.00}
\pndef{abl.autovesk-ilp.nas.gold2.hi}{1.01}
\pndef{abl.autovesk-ilp.nas.gold2.win}{0}
\pndef{abl.autovesk-ilp.nas.gold2.tie}{7}
\pndef{abl.autovesk-ilp.nas.gold2.loss}{0}
\pndef{abl.autovesk-ilp.nas.gold512}{1.01}
\pndef{abl.autovesk-ilp.nas.gold512.n}{7}
\pndef{abl.autovesk-ilp.nas.gold512.lo}{1.00}
\pndef{abl.autovesk-ilp.nas.gold512.hi}{1.01}
\pndef{abl.autovesk-ilp.nas.gold512.win}{0}
\pndef{abl.autovesk-ilp.nas.gold512.tie}{7}
\pndef{abl.autovesk-ilp.nas.gold512.loss}{0}
\pndef{abl.autovesk-ilp.nas.zen2}{1.02}
\pndef{abl.autovesk-ilp.nas.zen2.n}{7}
\pndef{abl.autovesk-ilp.nas.zen2.lo}{1.00}
\pndef{abl.autovesk-ilp.nas.zen2.hi}{1.04}
\pndef{abl.autovesk-ilp.nas.zen2.win}{1}
\pndef{abl.autovesk-ilp.nas.zen2.tie}{6}
\pndef{abl.autovesk-ilp.nas.zen2.loss}{0}
\pndef{abl.autovesk-ilp.nas.zen5}{1.01}
\pndef{abl.autovesk-ilp.nas.zen5.n}{7}
\pndef{abl.autovesk-ilp.nas.zen5.lo}{1.00}
\pndef{abl.autovesk-ilp.nas.zen5.hi}{1.02}
\pndef{abl.autovesk-ilp.nas.zen5.win}{0}
\pndef{abl.autovesk-ilp.nas.zen5.tie}{7}
\pndef{abl.autovesk-ilp.nas.zen5.loss}{0}
\pndef{abl.autovesk-tti.red.gold2}{1.00}
\pndef{abl.autovesk-tti.red.gold2.n}{257}
\pndef{abl.autovesk-tti.red.gold2.lo}{1.00}
\pndef{abl.autovesk-tti.red.gold2.hi}{1.00}
\pndef{abl.autovesk-tti.red.gold2.win}{3}
\pndef{abl.autovesk-tti.red.gold2.tie}{247}
\pndef{abl.autovesk-tti.red.gold2.loss}{7}
\pndef{abl.autovesk-tti.red.gold512}{0.99}
\pndef{abl.autovesk-tti.red.gold512.n}{257}
\pndef{abl.autovesk-tti.red.gold512.lo}{0.99}
\pndef{abl.autovesk-tti.red.gold512.hi}{1.00}
\pndef{abl.autovesk-tti.red.gold512.win}{3}
\pndef{abl.autovesk-tti.red.gold512.tie}{240}
\pndef{abl.autovesk-tti.red.gold512.loss}{14}
\pndef{abl.autovesk-tti.red.zen2}{1.00}
\pndef{abl.autovesk-tti.red.zen2.n}{257}
\pndef{abl.autovesk-tti.red.zen2.lo}{0.99}
\pndef{abl.autovesk-tti.red.zen2.hi}{1.00}
\pndef{abl.autovesk-tti.red.zen2.win}{14}
\pndef{abl.autovesk-tti.red.zen2.tie}{228}
\pndef{abl.autovesk-tti.red.zen2.loss}{15}
\pndef{abl.autovesk-tti.red.zen5}{1.00}
\pndef{abl.autovesk-tti.red.zen5.n}{257}
\pndef{abl.autovesk-tti.red.zen5.lo}{0.99}
\pndef{abl.autovesk-tti.red.zen5.hi}{1.00}
\pndef{abl.autovesk-tti.red.zen5.win}{6}
\pndef{abl.autovesk-tti.red.zen5.tie}{245}
\pndef{abl.autovesk-tti.red.zen5.loss}{6}
\pndef{abl.autovesk-tti.rest.gold2}{1.00}
\pndef{abl.autovesk-tti.rest.gold2.n}{390}
\pndef{abl.autovesk-tti.rest.gold2.lo}{1.00}
\pndef{abl.autovesk-tti.rest.gold2.hi}{1.00}
\pndef{abl.autovesk-tti.rest.gold2.win}{7}
\pndef{abl.autovesk-tti.rest.gold2.tie}{382}
\pndef{abl.autovesk-tti.rest.gold2.loss}{1}
\pndef{abl.autovesk-tti.rest.gold512}{0.98}
\pndef{abl.autovesk-tti.rest.gold512.n}{390}
\pndef{abl.autovesk-tti.rest.gold512.lo}{0.96}
\pndef{abl.autovesk-tti.rest.gold512.hi}{0.99}
\pndef{abl.autovesk-tti.rest.gold512.win}{9}
\pndef{abl.autovesk-tti.rest.gold512.tie}{327}
\pndef{abl.autovesk-tti.rest.gold512.loss}{54}
\pndef{abl.autovesk-tti.rest.zen2}{1.00}
\pndef{abl.autovesk-tti.rest.zen2.n}{390}
\pndef{abl.autovesk-tti.rest.zen2.lo}{1.00}
\pndef{abl.autovesk-tti.rest.zen2.hi}{1.00}
\pndef{abl.autovesk-tti.rest.zen2.win}{9}
\pndef{abl.autovesk-tti.rest.zen2.tie}{367}
\pndef{abl.autovesk-tti.rest.zen2.loss}{14}
\pndef{abl.autovesk-tti.rest.zen5}{1.00}
\pndef{abl.autovesk-tti.rest.zen5.n}{390}
\pndef{abl.autovesk-tti.rest.zen5.lo}{0.99}
\pndef{abl.autovesk-tti.rest.zen5.hi}{1.00}
\pndef{abl.autovesk-tti.rest.zen5.win}{3}
\pndef{abl.autovesk-tti.rest.zen5.tie}{372}
\pndef{abl.autovesk-tti.rest.zen5.loss}{15}
\pndef{abl.autovesk-tti.avset.gold2}{1.00}
\pndef{abl.autovesk-tti.avset.gold2.n}{647}
\pndef{abl.autovesk-tti.avset.gold2.lo}{1.00}
\pndef{abl.autovesk-tti.avset.gold2.hi}{1.00}
\pndef{abl.autovesk-tti.avset.gold2.win}{10}
\pndef{abl.autovesk-tti.avset.gold2.tie}{629}
\pndef{abl.autovesk-tti.avset.gold2.loss}{8}
\pndef{abl.autovesk-tti.avset.gold512}{0.98}
\pndef{abl.autovesk-tti.avset.gold512.n}{647}
\pndef{abl.autovesk-tti.avset.gold512.lo}{0.97}
\pndef{abl.autovesk-tti.avset.gold512.hi}{0.99}
\pndef{abl.autovesk-tti.avset.gold512.win}{12}
\pndef{abl.autovesk-tti.avset.gold512.tie}{567}
\pndef{abl.autovesk-tti.avset.gold512.loss}{68}
\pndef{abl.autovesk-tti.avset.zen2}{1.00}
\pndef{abl.autovesk-tti.avset.zen2.n}{647}
\pndef{abl.autovesk-tti.avset.zen2.lo}{1.00}
\pndef{abl.autovesk-tti.avset.zen2.hi}{1.00}
\pndef{abl.autovesk-tti.avset.zen2.win}{23}
\pndef{abl.autovesk-tti.avset.zen2.tie}{595}
\pndef{abl.autovesk-tti.avset.zen2.loss}{29}
\pndef{abl.autovesk-tti.avset.zen5}{1.00}
\pndef{abl.autovesk-tti.avset.zen5.n}{647}
\pndef{abl.autovesk-tti.avset.zen5.lo}{0.99}
\pndef{abl.autovesk-tti.avset.zen5.hi}{1.00}
\pndef{abl.autovesk-tti.avset.zen5.win}{9}
\pndef{abl.autovesk-tti.avset.zen5.tie}{617}
\pndef{abl.autovesk-tti.avset.zen5.loss}{21}
\pndef{abl.autovesk-tti.vegen.gold2}{1.01}
\pndef{abl.autovesk-tti.vegen.gold2.n}{35}
\pndef{abl.autovesk-tti.vegen.gold2.lo}{1.00}
\pndef{abl.autovesk-tti.vegen.gold2.hi}{1.03}
\pndef{abl.autovesk-tti.vegen.gold2.win}{4}
\pndef{abl.autovesk-tti.vegen.gold2.tie}{31}
\pndef{abl.autovesk-tti.vegen.gold2.loss}{0}
\pndef{abl.autovesk-tti.vegen.gold512}{1.00}
\pndef{abl.autovesk-tti.vegen.gold512.n}{35}
\pndef{abl.autovesk-tti.vegen.gold512.lo}{0.98}
\pndef{abl.autovesk-tti.vegen.gold512.hi}{1.02}
\pndef{abl.autovesk-tti.vegen.gold512.win}{5}
\pndef{abl.autovesk-tti.vegen.gold512.tie}{23}
\pndef{abl.autovesk-tti.vegen.gold512.loss}{7}
\pndef{abl.autovesk-tti.vegen.zen2}{1.03}
\pndef{abl.autovesk-tti.vegen.zen2.n}{35}
\pndef{abl.autovesk-tti.vegen.zen2.lo}{0.99}
\pndef{abl.autovesk-tti.vegen.zen2.hi}{1.09}
\pndef{abl.autovesk-tti.vegen.zen2.win}{3}
\pndef{abl.autovesk-tti.vegen.zen2.tie}{28}
\pndef{abl.autovesk-tti.vegen.zen2.loss}{4}
\pndef{abl.autovesk-tti.vegen.zen5}{1.00}
\pndef{abl.autovesk-tti.vegen.zen5.n}{35}
\pndef{abl.autovesk-tti.vegen.zen5.lo}{0.99}
\pndef{abl.autovesk-tti.vegen.zen5.hi}{1.03}
\pndef{abl.autovesk-tti.vegen.zen5.win}{1}
\pndef{abl.autovesk-tti.vegen.zen5.tie}{32}
\pndef{abl.autovesk-tti.vegen.zen5.loss}{2}
\pndef{abl.autovesk-tti.nas.gold2}{1.02}
\pndef{abl.autovesk-tti.nas.gold2.n}{7}
\pndef{abl.autovesk-tti.nas.gold2.lo}{1.00}
\pndef{abl.autovesk-tti.nas.gold2.hi}{1.05}
\pndef{abl.autovesk-tti.nas.gold2.win}{1}
\pndef{abl.autovesk-tti.nas.gold2.tie}{6}
\pndef{abl.autovesk-tti.nas.gold2.loss}{0}
\pndef{abl.autovesk-tti.nas.gold512}{1.00}
\pndef{abl.autovesk-tti.nas.gold512.n}{7}
\pndef{abl.autovesk-tti.nas.gold512.lo}{0.99}
\pndef{abl.autovesk-tti.nas.gold512.hi}{1.00}
\pndef{abl.autovesk-tti.nas.gold512.win}{0}
\pndef{abl.autovesk-tti.nas.gold512.tie}{7}
\pndef{abl.autovesk-tti.nas.gold512.loss}{0}
\pndef{abl.autovesk-tti.nas.zen2}{1.00}
\pndef{abl.autovesk-tti.nas.zen2.n}{7}
\pndef{abl.autovesk-tti.nas.zen2.lo}{1.00}
\pndef{abl.autovesk-tti.nas.zen2.hi}{1.00}
\pndef{abl.autovesk-tti.nas.zen2.win}{0}
\pndef{abl.autovesk-tti.nas.zen2.tie}{7}
\pndef{abl.autovesk-tti.nas.zen2.loss}{0}
\pndef{abl.autovesk-tti.nas.zen5}{1.00}
\pndef{abl.autovesk-tti.nas.zen5.n}{7}
\pndef{abl.autovesk-tti.nas.zen5.lo}{1.00}
\pndef{abl.autovesk-tti.nas.zen5.hi}{1.00}
\pndef{abl.autovesk-tti.nas.zen5.win}{0}
\pndef{abl.autovesk-tti.nas.zen5.tie}{7}
\pndef{abl.autovesk-tti.nas.zen5.loss}{0}
\pndef{abl.autovesk-dp.red.gold2}{1.00}
\pndef{abl.autovesk-dp.red.gold2.n}{257}
\pndef{abl.autovesk-dp.red.gold2.lo}{1.00}
\pndef{abl.autovesk-dp.red.gold2.hi}{1.01}
\pndef{abl.autovesk-dp.red.gold2.win}{8}
\pndef{abl.autovesk-dp.red.gold2.tie}{249}
\pndef{abl.autovesk-dp.red.gold2.loss}{0}
\pndef{abl.autovesk-dp.red.gold512}{1.01}
\pndef{abl.autovesk-dp.red.gold512.n}{257}
\pndef{abl.autovesk-dp.red.gold512.lo}{1.00}
\pndef{abl.autovesk-dp.red.gold512.hi}{1.01}
\pndef{abl.autovesk-dp.red.gold512.win}{18}
\pndef{abl.autovesk-dp.red.gold512.tie}{233}
\pndef{abl.autovesk-dp.red.gold512.loss}{6}
\pndef{abl.autovesk-dp.red.zen2}{1.00}
\pndef{abl.autovesk-dp.red.zen2.n}{257}
\pndef{abl.autovesk-dp.red.zen2.lo}{1.00}
\pndef{abl.autovesk-dp.red.zen2.hi}{1.01}
\pndef{abl.autovesk-dp.red.zen2.win}{18}
\pndef{abl.autovesk-dp.red.zen2.tie}{226}
\pndef{abl.autovesk-dp.red.zen2.loss}{13}
\pndef{abl.autovesk-dp.red.zen5}{1.00}
\pndef{abl.autovesk-dp.red.zen5.n}{257}
\pndef{abl.autovesk-dp.red.zen5.lo}{1.00}
\pndef{abl.autovesk-dp.red.zen5.hi}{1.01}
\pndef{abl.autovesk-dp.red.zen5.win}{9}
\pndef{abl.autovesk-dp.red.zen5.tie}{243}
\pndef{abl.autovesk-dp.red.zen5.loss}{5}
\pndef{abl.autovesk-dp.rest.gold2}{1.01}
\pndef{abl.autovesk-dp.rest.gold2.n}{390}
\pndef{abl.autovesk-dp.rest.gold2.lo}{1.01}
\pndef{abl.autovesk-dp.rest.gold2.hi}{1.02}
\pndef{abl.autovesk-dp.rest.gold2.win}{42}
\pndef{abl.autovesk-dp.rest.gold2.tie}{345}
\pndef{abl.autovesk-dp.rest.gold2.loss}{3}
\pndef{abl.autovesk-dp.rest.gold512}{1.01}
\pndef{abl.autovesk-dp.rest.gold512.n}{390}
\pndef{abl.autovesk-dp.rest.gold512.lo}{1.01}
\pndef{abl.autovesk-dp.rest.gold512.hi}{1.02}
\pndef{abl.autovesk-dp.rest.gold512.win}{43}
\pndef{abl.autovesk-dp.rest.gold512.tie}{334}
\pndef{abl.autovesk-dp.rest.gold512.loss}{13}
\pndef{abl.autovesk-dp.rest.zen2}{0.99}
\pndef{abl.autovesk-dp.rest.zen2.n}{390}
\pndef{abl.autovesk-dp.rest.zen2.lo}{0.99}
\pndef{abl.autovesk-dp.rest.zen2.hi}{1.00}
\pndef{abl.autovesk-dp.rest.zen2.win}{10}
\pndef{abl.autovesk-dp.rest.zen2.tie}{345}
\pndef{abl.autovesk-dp.rest.zen2.loss}{35}
\pndef{abl.autovesk-dp.rest.zen5}{1.00}
\pndef{abl.autovesk-dp.rest.zen5.n}{390}
\pndef{abl.autovesk-dp.rest.zen5.lo}{1.00}
\pndef{abl.autovesk-dp.rest.zen5.hi}{1.00}
\pndef{abl.autovesk-dp.rest.zen5.win}{15}
\pndef{abl.autovesk-dp.rest.zen5.tie}{356}
\pndef{abl.autovesk-dp.rest.zen5.loss}{19}
\pndef{abl.autovesk-dp.avset.gold2}{1.01}
\pndef{abl.autovesk-dp.avset.gold2.n}{647}
\pndef{abl.autovesk-dp.avset.gold2.lo}{1.00}
\pndef{abl.autovesk-dp.avset.gold2.hi}{1.02}
\pndef{abl.autovesk-dp.avset.gold2.win}{50}
\pndef{abl.autovesk-dp.avset.gold2.tie}{594}
\pndef{abl.autovesk-dp.avset.gold2.loss}{3}
\pndef{abl.autovesk-dp.avset.gold512}{1.01}
\pndef{abl.autovesk-dp.avset.gold512.n}{647}
\pndef{abl.autovesk-dp.avset.gold512.lo}{1.01}
\pndef{abl.autovesk-dp.avset.gold512.hi}{1.01}
\pndef{abl.autovesk-dp.avset.gold512.win}{61}
\pndef{abl.autovesk-dp.avset.gold512.tie}{567}
\pndef{abl.autovesk-dp.avset.gold512.loss}{19}
\pndef{abl.autovesk-dp.avset.zen2}{1.00}
\pndef{abl.autovesk-dp.avset.zen2.n}{647}
\pndef{abl.autovesk-dp.avset.zen2.lo}{0.99}
\pndef{abl.autovesk-dp.avset.zen2.hi}{1.00}
\pndef{abl.autovesk-dp.avset.zen2.win}{28}
\pndef{abl.autovesk-dp.avset.zen2.tie}{571}
\pndef{abl.autovesk-dp.avset.zen2.loss}{48}
\pndef{abl.autovesk-dp.avset.zen5}{1.00}
\pndef{abl.autovesk-dp.avset.zen5.n}{647}
\pndef{abl.autovesk-dp.avset.zen5.lo}{1.00}
\pndef{abl.autovesk-dp.avset.zen5.hi}{1.00}
\pndef{abl.autovesk-dp.avset.zen5.win}{24}
\pndef{abl.autovesk-dp.avset.zen5.tie}{599}
\pndef{abl.autovesk-dp.avset.zen5.loss}{24}
\pndef{abl.autovesk-dp.vegen.gold2}{1.01}
\pndef{abl.autovesk-dp.vegen.gold2.n}{35}
\pndef{abl.autovesk-dp.vegen.gold2.lo}{0.98}
\pndef{abl.autovesk-dp.vegen.gold2.hi}{1.04}
\pndef{abl.autovesk-dp.vegen.gold2.win}{9}
\pndef{abl.autovesk-dp.vegen.gold2.tie}{21}
\pndef{abl.autovesk-dp.vegen.gold2.loss}{5}
\pndef{abl.autovesk-dp.vegen.gold512}{1.03}
\pndef{abl.autovesk-dp.vegen.gold512.n}{35}
\pndef{abl.autovesk-dp.vegen.gold512.lo}{1.01}
\pndef{abl.autovesk-dp.vegen.gold512.hi}{1.05}
\pndef{abl.autovesk-dp.vegen.gold512.win}{8}
\pndef{abl.autovesk-dp.vegen.gold512.tie}{26}
\pndef{abl.autovesk-dp.vegen.gold512.loss}{1}
\pndef{abl.autovesk-dp.vegen.zen2}{0.96}
\pndef{abl.autovesk-dp.vegen.zen2.n}{35}
\pndef{abl.autovesk-dp.vegen.zen2.lo}{0.92}
\pndef{abl.autovesk-dp.vegen.zen2.hi}{1.00}
\pndef{abl.autovesk-dp.vegen.zen2.win}{5}
\pndef{abl.autovesk-dp.vegen.zen2.tie}{20}
\pndef{abl.autovesk-dp.vegen.zen2.loss}{10}
\pndef{abl.autovesk-dp.vegen.zen5}{0.99}
\pndef{abl.autovesk-dp.vegen.zen5.n}{35}
\pndef{abl.autovesk-dp.vegen.zen5.lo}{0.96}
\pndef{abl.autovesk-dp.vegen.zen5.hi}{1.01}
\pndef{abl.autovesk-dp.vegen.zen5.win}{1}
\pndef{abl.autovesk-dp.vegen.zen5.tie}{31}
\pndef{abl.autovesk-dp.vegen.zen5.loss}{3}
\pndef{abl.autovesk-dp.nas.gold2}{1.01}
\pndef{abl.autovesk-dp.nas.gold2.n}{7}
\pndef{abl.autovesk-dp.nas.gold2.lo}{0.99}
\pndef{abl.autovesk-dp.nas.gold2.hi}{1.05}
\pndef{abl.autovesk-dp.nas.gold2.win}{1}
\pndef{abl.autovesk-dp.nas.gold2.tie}{6}
\pndef{abl.autovesk-dp.nas.gold2.loss}{0}
\pndef{abl.autovesk-dp.nas.gold512}{1.00}
\pndef{abl.autovesk-dp.nas.gold512.n}{7}
\pndef{abl.autovesk-dp.nas.gold512.lo}{1.00}
\pndef{abl.autovesk-dp.nas.gold512.hi}{1.01}
\pndef{abl.autovesk-dp.nas.gold512.win}{0}
\pndef{abl.autovesk-dp.nas.gold512.tie}{7}
\pndef{abl.autovesk-dp.nas.gold512.loss}{0}
\pndef{abl.autovesk-dp.nas.zen2}{1.01}
\pndef{abl.autovesk-dp.nas.zen2.n}{7}
\pndef{abl.autovesk-dp.nas.zen2.lo}{1.00}
\pndef{abl.autovesk-dp.nas.zen2.hi}{1.02}
\pndef{abl.autovesk-dp.nas.zen2.win}{0}
\pndef{abl.autovesk-dp.nas.zen2.tie}{7}
\pndef{abl.autovesk-dp.nas.zen2.loss}{0}
\pndef{abl.autovesk-dp.nas.zen5}{1.00}
\pndef{abl.autovesk-dp.nas.zen5.n}{7}
\pndef{abl.autovesk-dp.nas.zen5.lo}{1.00}
\pndef{abl.autovesk-dp.nas.zen5.hi}{1.01}
\pndef{abl.autovesk-dp.nas.zen5.win}{0}
\pndef{abl.autovesk-dp.nas.zen5.tie}{7}
\pndef{abl.autovesk-dp.nas.zen5.loss}{0}
\pndef{ref.loopsrc.red.gold2.autovesk}{1.63}
\pndef{ref.loopsrc.red.gold2.autovesk.n}{257}
\pndef{ref.loopsrc.red.gold2.autovesk.lo}{1.24}
\pndef{ref.loopsrc.red.gold2.autovesk.hi}{2.16}
\pndef{ref.loopsrc.red.gold2.autovesk.win}{163}
\pndef{ref.loopsrc.red.gold2.autovesk.tie}{77}
\pndef{ref.loopsrc.red.gold2.autovesk.loss}{17}
\pndef{ref.loopsrc.red.gold512.autovesk}{1.81}
\pndef{ref.loopsrc.red.gold512.autovesk.n}{257}
\pndef{ref.loopsrc.red.gold512.autovesk.lo}{1.30}
\pndef{ref.loopsrc.red.gold512.autovesk.hi}{2.51}
\pndef{ref.loopsrc.red.gold512.autovesk.win}{184}
\pndef{ref.loopsrc.red.gold512.autovesk.tie}{57}
\pndef{ref.loopsrc.red.gold512.autovesk.loss}{16}
\pndef{ref.loopsrc.red.zen2.autovesk}{1.47}
\pndef{ref.loopsrc.red.zen2.autovesk.n}{257}
\pndef{ref.loopsrc.red.zen2.autovesk.lo}{1.17}
\pndef{ref.loopsrc.red.zen2.autovesk.hi}{1.82}
\pndef{ref.loopsrc.red.zen2.autovesk.win}{162}
\pndef{ref.loopsrc.red.zen2.autovesk.tie}{69}
\pndef{ref.loopsrc.red.zen2.autovesk.loss}{26}
\pndef{ref.loopsrc.red.zen5.autovesk}{1.44}
\pndef{ref.loopsrc.red.zen5.autovesk.n}{257}
\pndef{ref.loopsrc.red.zen5.autovesk.lo}{1.13}
\pndef{ref.loopsrc.red.zen5.autovesk.hi}{1.82}
\pndef{ref.loopsrc.red.zen5.autovesk.win}{133}
\pndef{ref.loopsrc.red.zen5.autovesk.tie}{98}
\pndef{ref.loopsrc.red.zen5.autovesk.loss}{26}
\pndef{ref.loopsrc.rest.gold2.autovesk}{1.63}
\pndef{ref.loopsrc.rest.gold2.autovesk.n}{390}
\pndef{ref.loopsrc.rest.gold2.autovesk.lo}{1.32}
\pndef{ref.loopsrc.rest.gold2.autovesk.hi}{2.03}
\pndef{ref.loopsrc.rest.gold2.autovesk.win}{229}
\pndef{ref.loopsrc.rest.gold2.autovesk.tie}{149}
\pndef{ref.loopsrc.rest.gold2.autovesk.loss}{12}
\pndef{ref.loopsrc.rest.gold512.autovesk}{1.57}
\pndef{ref.loopsrc.rest.gold512.autovesk.n}{390}
\pndef{ref.loopsrc.rest.gold512.autovesk.lo}{1.26}
\pndef{ref.loopsrc.rest.gold512.autovesk.hi}{2.00}
\pndef{ref.loopsrc.rest.gold512.autovesk.win}{223}
\pndef{ref.loopsrc.rest.gold512.autovesk.tie}{115}
\pndef{ref.loopsrc.rest.gold512.autovesk.loss}{52}
\pndef{ref.loopsrc.rest.zen2.autovesk}{1.69}
\pndef{ref.loopsrc.rest.zen2.autovesk.n}{390}
\pndef{ref.loopsrc.rest.zen2.autovesk.lo}{1.32}
\pndef{ref.loopsrc.rest.zen2.autovesk.hi}{2.13}
\pndef{ref.loopsrc.rest.zen2.autovesk.win}{238}
\pndef{ref.loopsrc.rest.zen2.autovesk.tie}{131}
\pndef{ref.loopsrc.rest.zen2.autovesk.loss}{21}
\pndef{ref.loopsrc.rest.zen5.autovesk}{1.78}
\pndef{ref.loopsrc.rest.zen5.autovesk.n}{390}
\pndef{ref.loopsrc.rest.zen5.autovesk.lo}{1.37}
\pndef{ref.loopsrc.rest.zen5.autovesk.hi}{2.34}
\pndef{ref.loopsrc.rest.zen5.autovesk.win}{246}
\pndef{ref.loopsrc.rest.zen5.autovesk.tie}{118}
\pndef{ref.loopsrc.rest.zen5.autovesk.loss}{26}
\pndef{ref.loopsrc.avset.gold2.autovesk}{1.63}
\pndef{ref.loopsrc.avset.gold2.autovesk.n}{647}
\pndef{ref.loopsrc.avset.gold2.autovesk.lo}{1.37}
\pndef{ref.loopsrc.avset.gold2.autovesk.hi}{1.92}
\pndef{ref.loopsrc.avset.gold2.autovesk.win}{392}
\pndef{ref.loopsrc.avset.gold2.autovesk.tie}{226}
\pndef{ref.loopsrc.avset.gold2.autovesk.loss}{29}
\pndef{ref.loopsrc.avset.gold512.autovesk}{1.66}
\pndef{ref.loopsrc.avset.gold512.autovesk.n}{647}
\pndef{ref.loopsrc.avset.gold512.autovesk.lo}{1.38}
\pndef{ref.loopsrc.avset.gold512.autovesk.hi}{2.04}
\pndef{ref.loopsrc.avset.gold512.autovesk.win}{407}
\pndef{ref.loopsrc.avset.gold512.autovesk.tie}{172}
\pndef{ref.loopsrc.avset.gold512.autovesk.loss}{68}
\pndef{ref.loopsrc.avset.zen2.autovesk}{1.60}
\pndef{ref.loopsrc.avset.zen2.autovesk.n}{647}
\pndef{ref.loopsrc.avset.zen2.autovesk.lo}{1.35}
\pndef{ref.loopsrc.avset.zen2.autovesk.hi}{1.90}
\pndef{ref.loopsrc.avset.zen2.autovesk.win}{400}
\pndef{ref.loopsrc.avset.zen2.autovesk.tie}{200}
\pndef{ref.loopsrc.avset.zen2.autovesk.loss}{47}
\pndef{ref.loopsrc.avset.zen5.autovesk}{1.64}
\pndef{ref.loopsrc.avset.zen5.autovesk.n}{647}
\pndef{ref.loopsrc.avset.zen5.autovesk.lo}{1.36}
\pndef{ref.loopsrc.avset.zen5.autovesk.hi}{1.98}
\pndef{ref.loopsrc.avset.zen5.autovesk.win}{379}
\pndef{ref.loopsrc.avset.zen5.autovesk.tie}{216}
\pndef{ref.loopsrc.avset.zen5.autovesk.loss}{52}
\pndef{abl.goslp.bcast.n}{128}
\pndef{abl.goslp.bcast.gold2.goslp}{0.96}
\pndef{abl.goslp.bcast.gold2.positional}{0.84}
\pndef{abl.goslp.bcast.gold2.ratio}{1.15}
\pndef{abl.goslp.bcast.gold2.ratio.n}{128}
\pndef{abl.goslp.bcast.gold512.goslp}{0.99}
\pndef{abl.goslp.bcast.gold512.positional}{0.81}
\pndef{abl.goslp.bcast.gold512.ratio}{1.22}
\pndef{abl.goslp.bcast.gold512.ratio.n}{128}
\pndef{abl.goslp.bcast.zen2.goslp}{0.98}
\pndef{abl.goslp.bcast.zen2.positional}{--}
\pndef{abl.goslp.bcast.zen2.ratio}{--}
\pndef{abl.goslp.bcast.zen2.ratio.n}{--}
\pndef{abl.goslp.bcast.zen5.goslp}{0.96}
\pndef{abl.goslp.bcast.zen5.positional}{0.83}
\pndef{abl.goslp.bcast.zen5.ratio}{1.16}
\pndef{abl.goslp.bcast.zen5.ratio.n}{128}
\pndef{abl.goslp.red.gold2.goslp}{0.24}
\pndef{abl.goslp.red.gold2.positional}{0.24}
\pndef{abl.goslp.red.gold2.ratio}{1.00}
\pndef{abl.goslp.red.gold2.ratio.n}{257}
\pndef{abl.goslp.red.gold512.goslp}{0.22}
\pndef{abl.goslp.red.gold512.positional}{0.22}
\pndef{abl.goslp.red.gold512.ratio}{1.00}
\pndef{abl.goslp.red.gold512.ratio.n}{257}
\pndef{abl.goslp.red.zen2.goslp}{0.23}
\pndef{abl.goslp.red.zen2.positional}{--}
\pndef{abl.goslp.red.zen2.ratio}{--}
\pndef{abl.goslp.red.zen2.ratio.n}{--}
\pndef{abl.goslp.red.zen5.goslp}{0.31}
\pndef{abl.goslp.red.zen5.positional}{0.31}
\pndef{abl.goslp.red.zen5.ratio}{1.00}
\pndef{abl.goslp.red.zen5.ratio.n}{257}
\pndef{abl.goslp.rest.gold2.goslp}{0.99}
\pndef{abl.goslp.rest.gold2.positional}{0.95}
\pndef{abl.goslp.rest.gold2.ratio}{1.05}
\pndef{abl.goslp.rest.gold2.ratio.n}{390}
\pndef{abl.goslp.rest.gold512.goslp}{1.00}
\pndef{abl.goslp.rest.gold512.positional}{0.94}
\pndef{abl.goslp.rest.gold512.ratio}{1.07}
\pndef{abl.goslp.rest.gold512.ratio.n}{390}
\pndef{abl.goslp.rest.zen2.goslp}{1.01}
\pndef{abl.goslp.rest.zen2.positional}{--}
\pndef{abl.goslp.rest.zen2.ratio}{--}
\pndef{abl.goslp.rest.zen2.ratio.n}{--}
\pndef{abl.goslp.rest.zen5.goslp}{0.98}
\pndef{abl.goslp.rest.zen5.positional}{0.94}
\pndef{abl.goslp.rest.zen5.ratio}{1.05}
\pndef{abl.goslp.rest.zen5.ratio.n}{390}
\pndef{abl.goslp.avset.gold2.goslp}{0.57}
\pndef{abl.goslp.avset.gold2.positional}{0.55}
\pndef{abl.goslp.avset.gold2.ratio}{1.03}
\pndef{abl.goslp.avset.gold2.ratio.n}{647}
\pndef{abl.goslp.avset.gold512.goslp}{0.55}
\pndef{abl.goslp.avset.gold512.positional}{0.53}
\pndef{abl.goslp.avset.gold512.ratio}{1.04}
\pndef{abl.goslp.avset.gold512.ratio.n}{647}
\pndef{abl.goslp.avset.zen2.goslp}{0.56}
\pndef{abl.goslp.avset.zen2.positional}{--}
\pndef{abl.goslp.avset.zen2.ratio}{--}
\pndef{abl.goslp.avset.zen2.ratio.n}{--}
\pndef{abl.goslp.avset.zen5.goslp}{0.62}
\pndef{abl.goslp.avset.zen5.positional}{0.60}
\pndef{abl.goslp.avset.zen5.ratio}{1.03}
\pndef{abl.goslp.avset.zen5.ratio.n}{647}
\pndef{abl.goslp.vegen.gold2.goslp}{0.69}
\pndef{abl.goslp.vegen.gold2.positional}{0.70}
\pndef{abl.goslp.vegen.gold2.ratio}{0.99}
\pndef{abl.goslp.vegen.gold2.ratio.n}{37}
\pndef{abl.goslp.vegen.gold512.goslp}{0.71}
\pndef{abl.goslp.vegen.gold512.positional}{0.71}
\pndef{abl.goslp.vegen.gold512.ratio}{0.99}
\pndef{abl.goslp.vegen.gold512.ratio.n}{37}
\pndef{abl.goslp.vegen.zen2.goslp}{0.63}
\pndef{abl.goslp.vegen.zen2.positional}{--}
\pndef{abl.goslp.vegen.zen2.ratio}{--}
\pndef{abl.goslp.vegen.zen2.ratio.n}{--}
\pndef{abl.goslp.vegen.zen5.goslp}{0.67}
\pndef{abl.goslp.vegen.zen5.positional}{0.68}
\pndef{abl.goslp.vegen.zen5.ratio}{0.98}
\pndef{abl.goslp.vegen.zen5.ratio.n}{37}
\pndef{abl.goslp.nas.gold2.goslp}{0.98}
\pndef{abl.goslp.nas.gold2.positional}{1.01}
\pndef{abl.goslp.nas.gold2.ratio}{0.99}
\pndef{abl.goslp.nas.gold2.ratio.n}{3}
\pndef{abl.goslp.nas.gold512.goslp}{1.01}
\pndef{abl.goslp.nas.gold512.positional}{1.02}
\pndef{abl.goslp.nas.gold512.ratio}{1.00}
\pndef{abl.goslp.nas.gold512.ratio.n}{3}
\pndef{abl.goslp.nas.zen2.goslp}{1.01}
\pndef{abl.goslp.nas.zen2.positional}{1.01}
\pndef{abl.goslp.nas.zen2.ratio}{1.01}
\pndef{abl.goslp.nas.zen2.ratio.n}{3}
\pndef{abl.goslp.nas.zen5.goslp}{1.00}
\pndef{abl.goslp.nas.zen5.positional}{1.00}
\pndef{abl.goslp.nas.zen5.ratio}{1.00}
\pndef{abl.goslp.nas.zen5.ratio.n}{7}
\pndef{hosts.rho.red.llvm-slp}{0.92}
\pndef{hosts.rho.red.llvm-slp.n}{257}
\pndef{hosts.rho.red.autovesk}{0.28}
\pndef{hosts.rho.red.autovesk.n}{257}
\pndef{hosts.rho.red.autovesk-ilp}{0.30}
\pndef{hosts.rho.red.autovesk-ilp.n}{257}
\pndef{hosts.rho.red.autovesk-tti}{0.24}
\pndef{hosts.rho.red.autovesk-tti.n}{257}
\pndef{hosts.rho.red.autovesk-dp}{0.20}
\pndef{hosts.rho.red.autovesk-dp.n}{257}
\pndef{hosts.rho.red.goslp}{0.95}
\pndef{hosts.rho.red.goslp.n}{257}
\pndef{hosts.rho.red.vegen}{0.92}
\pndef{hosts.rho.red.vegen.n}{257}
\pndef{hosts.rho.rel.red.autovesk}{0.28}
\pndef{hosts.rho.rel.red.autovesk.n}{257}
\pndef{hosts.rho.rel.red.goslp}{0.95}
\pndef{hosts.rho.rel.red.goslp.n}{257}
\pndef{hosts.rho.rel.red.vegen}{0.92}
\pndef{hosts.rho.rel.red.vegen.n}{257}
\pndef{hosts.rank.red.zen2.llvm-slp}{2}
\pndef{hosts.rank.red.zen2.autovesk}{1}
\pndef{hosts.rank.red.zen2.goslp}{3}
\pndef{hosts.rank.red.zen2.vegen}{4}
\pndef{hosts.rank.red.zen5.llvm-slp}{2}
\pndef{hosts.rank.red.zen5.autovesk}{1}
\pndef{hosts.rank.red.zen5.goslp}{3}
\pndef{hosts.rank.red.zen5.vegen}{4}
\pndef{hosts.rankchange.red}{0}
\pndef{hosts.rank.red.zen2.llvm-slp.nogoslp}{2}
\pndef{hosts.rank.red.zen2.autovesk.nogoslp}{1}
\pndef{hosts.rank.red.zen2.vegen.nogoslp}{3}
\pndef{hosts.rank.red.zen5.llvm-slp.nogoslp}{2}
\pndef{hosts.rank.red.zen5.autovesk.nogoslp}{1}
\pndef{hosts.rank.red.zen5.vegen.nogoslp}{3}
\pndef{hosts.rankchange.red.nogoslp}{0}
\pndef{hosts.rho.rest.llvm-slp}{0.73}
\pndef{hosts.rho.rest.llvm-slp.n}{390}
\pndef{hosts.rho.rest.autovesk}{0.42}
\pndef{hosts.rho.rest.autovesk.n}{390}
\pndef{hosts.rho.rest.autovesk-ilp}{0.41}
\pndef{hosts.rho.rest.autovesk-ilp.n}{390}
\pndef{hosts.rho.rest.autovesk-tti}{0.40}
\pndef{hosts.rho.rest.autovesk-tti.n}{390}
\pndef{hosts.rho.rest.autovesk-dp}{0.42}
\pndef{hosts.rho.rest.autovesk-dp.n}{390}
\pndef{hosts.rho.rest.goslp}{0.54}
\pndef{hosts.rho.rest.goslp.n}{390}
\pndef{hosts.rho.rest.vegen}{0.61}
\pndef{hosts.rho.rest.vegen.n}{390}
\pndef{hosts.rho.rel.rest.autovesk}{0.42}
\pndef{hosts.rho.rel.rest.autovesk.n}{390}
\pndef{hosts.rho.rel.rest.goslp}{0.54}
\pndef{hosts.rho.rel.rest.goslp.n}{390}
\pndef{hosts.rho.rel.rest.vegen}{0.61}
\pndef{hosts.rho.rel.rest.vegen.n}{390}
\pndef{hosts.rank.rest.zen2.llvm-slp}{3}
\pndef{hosts.rank.rest.zen2.autovesk}{1}
\pndef{hosts.rank.rest.zen2.goslp}{2}
\pndef{hosts.rank.rest.zen2.vegen}{4}
\pndef{hosts.rank.rest.zen5.llvm-slp}{1}
\pndef{hosts.rank.rest.zen5.autovesk}{2}
\pndef{hosts.rank.rest.zen5.goslp}{3}
\pndef{hosts.rank.rest.zen5.vegen}{4}
\pndef{hosts.rankchange.rest}{3}
\pndef{hosts.rank.rest.zen2.llvm-slp.nogoslp}{2}
\pndef{hosts.rank.rest.zen2.autovesk.nogoslp}{1}
\pndef{hosts.rank.rest.zen2.vegen.nogoslp}{3}
\pndef{hosts.rank.rest.zen5.llvm-slp.nogoslp}{1}
\pndef{hosts.rank.rest.zen5.autovesk.nogoslp}{2}
\pndef{hosts.rank.rest.zen5.vegen.nogoslp}{3}
\pndef{hosts.rankchange.rest.nogoslp}{2}
\pndef{hosts.rho.avset.llvm-slp}{0.88}
\pndef{hosts.rho.avset.llvm-slp.n}{647}
\pndef{hosts.rho.avset.autovesk}{0.36}
\pndef{hosts.rho.avset.autovesk.n}{647}
\pndef{hosts.rho.avset.autovesk-ilp}{0.36}
\pndef{hosts.rho.avset.autovesk-ilp.n}{647}
\pndef{hosts.rho.avset.autovesk-tti}{0.33}
\pndef{hosts.rho.avset.autovesk-tti.n}{647}
\pndef{hosts.rho.avset.autovesk-dp}{0.33}
\pndef{hosts.rho.avset.autovesk-dp.n}{647}
\pndef{hosts.rho.avset.goslp}{0.87}
\pndef{hosts.rho.avset.goslp.n}{647}
\pndef{hosts.rho.avset.vegen}{0.89}
\pndef{hosts.rho.avset.vegen.n}{647}
\pndef{hosts.rho.rel.avset.autovesk}{0.36}
\pndef{hosts.rho.rel.avset.autovesk.n}{647}
\pndef{hosts.rho.rel.avset.goslp}{0.87}
\pndef{hosts.rho.rel.avset.goslp.n}{647}
\pndef{hosts.rho.rel.avset.vegen}{0.89}
\pndef{hosts.rho.rel.avset.vegen.n}{647}
\pndef{hosts.rank.avset.zen2.llvm-slp}{2}
\pndef{hosts.rank.avset.zen2.autovesk}{1}
\pndef{hosts.rank.avset.zen2.goslp}{3}
\pndef{hosts.rank.avset.zen2.vegen}{4}
\pndef{hosts.rank.avset.zen5.llvm-slp}{2}
\pndef{hosts.rank.avset.zen5.autovesk}{1}
\pndef{hosts.rank.avset.zen5.goslp}{3}
\pndef{hosts.rank.avset.zen5.vegen}{4}
\pndef{hosts.rankchange.avset}{0}
\pndef{hosts.rank.avset.zen2.llvm-slp.nogoslp}{2}
\pndef{hosts.rank.avset.zen2.autovesk.nogoslp}{1}
\pndef{hosts.rank.avset.zen2.vegen.nogoslp}{3}
\pndef{hosts.rank.avset.zen5.llvm-slp.nogoslp}{2}
\pndef{hosts.rank.avset.zen5.autovesk.nogoslp}{1}
\pndef{hosts.rank.avset.zen5.vegen.nogoslp}{3}
\pndef{hosts.rankchange.avset.nogoslp}{0}
\pndef{hosts.rho.vegen.llvm-slp}{0.96}
\pndef{hosts.rho.vegen.llvm-slp.n}{37}
\pndef{hosts.rho.vegen.autovesk}{0.69}
\pndef{hosts.rho.vegen.autovesk.n}{35}
\pndef{hosts.rho.vegen.autovesk-ilp}{0.77}
\pndef{hosts.rho.vegen.autovesk-ilp.n}{35}
\pndef{hosts.rho.vegen.autovesk-tti}{0.66}
\pndef{hosts.rho.vegen.autovesk-tti.n}{35}
\pndef{hosts.rho.vegen.autovesk-dp}{0.63}
\pndef{hosts.rho.vegen.autovesk-dp.n}{35}
\pndef{hosts.rho.vegen.goslp}{0.96}
\pndef{hosts.rho.vegen.goslp.n}{37}
\pndef{hosts.rho.vegen.vegen}{0.73}
\pndef{hosts.rho.vegen.vegen.n}{37}
\pndef{hosts.rho.rel.vegen.autovesk}{0.69}
\pndef{hosts.rho.rel.vegen.autovesk.n}{35}
\pndef{hosts.rho.rel.vegen.goslp}{0.96}
\pndef{hosts.rho.rel.vegen.goslp.n}{37}
\pndef{hosts.rho.rel.vegen.vegen}{0.73}
\pndef{hosts.rho.rel.vegen.vegen.n}{37}
\pndef{hosts.rank.vegen.zen2.llvm-slp}{1}
\pndef{hosts.rank.vegen.zen2.autovesk}{2}
\pndef{hosts.rank.vegen.zen2.goslp}{4}
\pndef{hosts.rank.vegen.zen2.vegen}{3}
\pndef{hosts.rank.vegen.zen5.llvm-slp}{1}
\pndef{hosts.rank.vegen.zen5.autovesk}{2}
\pndef{hosts.rank.vegen.zen5.goslp}{4}
\pndef{hosts.rank.vegen.zen5.vegen}{3}
\pndef{hosts.rankchange.vegen}{0}
\pndef{hosts.rank.vegen.zen2.llvm-slp.nogoslp}{1}
\pndef{hosts.rank.vegen.zen2.autovesk.nogoslp}{2}
\pndef{hosts.rank.vegen.zen2.vegen.nogoslp}{3}
\pndef{hosts.rank.vegen.zen5.llvm-slp.nogoslp}{1}
\pndef{hosts.rank.vegen.zen5.autovesk.nogoslp}{2}
\pndef{hosts.rank.vegen.zen5.vegen.nogoslp}{3}
\pndef{hosts.rankchange.vegen.nogoslp}{0}
\pndef{hosts.rho.nas.llvm-slp}{0.96}
\pndef{hosts.rho.nas.llvm-slp.n}{7}
\pndef{hosts.rho.nas.autovesk}{-0.04}
\pndef{hosts.rho.nas.autovesk.n}{7}
\pndef{hosts.rho.nas.autovesk-ilp}{0.22}
\pndef{hosts.rho.nas.autovesk-ilp.n}{7}
\pndef{hosts.rho.nas.autovesk-tti}{0.12}
\pndef{hosts.rho.nas.autovesk-tti.n}{7}
\pndef{hosts.rho.nas.autovesk-dp}{0.47}
\pndef{hosts.rho.nas.autovesk-dp.n}{7}
\pndef{hosts.rho.nas.goslp}{-0.59}
\pndef{hosts.rho.nas.goslp.n}{7}
\pndef{hosts.rho.nas.vegen}{-0.07}
\pndef{hosts.rho.nas.vegen.n}{7}
\pndef{hosts.rho.rel.nas.autovesk}{-0.04}
\pndef{hosts.rho.rel.nas.autovesk.n}{7}
\pndef{hosts.rho.rel.nas.goslp}{-0.59}
\pndef{hosts.rho.rel.nas.goslp.n}{7}
\pndef{hosts.rho.rel.nas.vegen}{-0.07}
\pndef{hosts.rho.rel.nas.vegen.n}{7}
\pndef{hosts.rank.nas.zen2.llvm-slp}{3}
\pndef{hosts.rank.nas.zen2.autovesk}{2}
\pndef{hosts.rank.nas.zen2.goslp}{1}
\pndef{hosts.rank.nas.zen2.vegen}{4}
\pndef{hosts.rank.nas.zen5.llvm-slp}{3}
\pndef{hosts.rank.nas.zen5.autovesk}{1}
\pndef{hosts.rank.nas.zen5.goslp}{2}
\pndef{hosts.rank.nas.zen5.vegen}{4}
\pndef{hosts.rankchange.nas}{2}
\pndef{hosts.rank.nas.zen2.llvm-slp.nogoslp}{2}
\pndef{hosts.rank.nas.zen2.autovesk.nogoslp}{1}
\pndef{hosts.rank.nas.zen2.vegen.nogoslp}{3}
\pndef{hosts.rank.nas.zen5.llvm-slp.nogoslp}{2}
\pndef{hosts.rank.nas.zen5.autovesk.nogoslp}{1}
\pndef{hosts.rank.nas.zen5.vegen.nogoslp}{3}
\pndef{hosts.rankchange.nas.nogoslp}{0}
\pndef{ilp.goslp.nas.total}{462}
\pndef{ilp.goslp.nas.empty}{150}
\pndef{ilp.goslp.nas.nonempty}{312}
\pndef{ilp.goslp.nas.highs}{289}
\pndef{ilp.goslp.nas.gurobi}{17}
\pndef{ilp.goslp.nas.tlfeasible}{6}
\pndef{ilp.goslp.nas.emptybetter}{0}
\pndef{ilp.goslp.nas.other}{0}
\pndef{ilp.goslp.kernels.total}{--}
\pndef{ilp.avilp.xcheck.n}{1{,}699}
\pndef{ilp.avilp.xcheck.gurobiopt}{1{,}699}
\pndef{ilp.avilp.xcheck.builtinopt}{1{,}699}
\pndef{ilp.avilp.xcheck.equal}{1{,}699}
\pndef{ilp.avilp.xcheck.maxdiff}{0}
\pndef{ilp.avilp.xcheck.varsmin}{2}
\pndef{ilp.avilp.xcheck.varsmax}{3{,}482}
\pndef{ilp.avilp.xcheck.varsmedian}{192}
\pndef{ilp.avilp.xcheck.builtinsec}{0.264}
\pndef{ilp.avilp.xcheck.builtinmaxms}{3.1}
\pndef{ilp.avilp.xcheck.gurobisec}{6.65}
\pndef{ilp.avilp.xcheck.gurobimaxsec}{0.10}
\pndef{t600.units.changed}{1}
\pndef{t600.units.compared}{8}
\pndef{t600.bcucofx2f.obj60}{$-$211}
\pndef{t600.bcucofx2f.obj600}{$-$352}
\pndef{t600.bcucofx2f.packs60}{669}
\pndef{t600.bcucofx2f.packs600}{512}
\pndef{t600.bcucofx2f.gold2.ratio}{1.02}
\pndef{t600.bcucofx2f.gold2.ratio.iso}{0.99}
\pndef{t600.bcucofx2f.gold512.ratio}{1.07}
\pndef{t600.bcucofx2f.gold512.ratio.iso}{0.93}
\pndef{kv.abs-i16.gold2.autovesk}{1.13}
\pndef{kv.abs-i16.gold2.goslp}{1.16}
\pndef{kv.abs-i16.gold2.vegen}{0.99}
\pndef{kv.abs-i16.gold512.autovesk}{0.89}
\pndef{kv.abs-i16.gold512.goslp}{1.01}
\pndef{kv.abs-i16.gold512.vegen}{0.99}
\pndef{kv.abs-i16.zen2.autovesk}{1.01}
\pndef{kv.abs-i16.zen2.goslp}{1.00}
\pndef{kv.abs-i16.zen2.vegen}{1.00}
\pndef{kv.abs-i16.zen5.autovesk}{1.00}
\pndef{kv.abs-i16.zen5.goslp}{1.00}
\pndef{kv.abs-i16.zen5.vegen}{1.00}
\pndef{kv.abs-i32.gold2.autovesk}{1.13}
\pndef{kv.abs-i32.gold2.goslp}{1.15}
\pndef{kv.abs-i32.gold2.vegen}{1.00}
\pndef{kv.abs-i32.gold512.autovesk}{0.95}
\pndef{kv.abs-i32.gold512.goslp}{0.99}
\pndef{kv.abs-i32.gold512.vegen}{1.00}
\pndef{kv.abs-i32.zen2.autovesk}{1.00}
\pndef{kv.abs-i32.zen2.goslp}{1.00}
\pndef{kv.abs-i32.zen2.vegen}{1.00}
\pndef{kv.abs-i32.zen5.autovesk}{1.00}
\pndef{kv.abs-i32.zen5.goslp}{1.00}
\pndef{kv.abs-i32.zen5.vegen}{1.00}
\pndef{kv.abs-i8.gold2.autovesk}{1.00}
\pndef{kv.abs-i8.gold2.goslp}{0.99}
\pndef{kv.abs-i8.gold2.vegen}{1.10}
\pndef{kv.abs-i8.gold512.autovesk}{0.96}
\pndef{kv.abs-i8.gold512.goslp}{0.99}
\pndef{kv.abs-i8.gold512.vegen}{1.00}
\pndef{kv.abs-i8.zen2.autovesk}{1.23}
\pndef{kv.abs-i8.zen2.goslp}{0.98}
\pndef{kv.abs-i8.zen2.vegen}{1.00}
\pndef{kv.abs-i8.zen5.autovesk}{1.00}
\pndef{kv.abs-i8.zen5.goslp}{1.00}
\pndef{kv.abs-i8.zen5.vegen}{1.00}
\pndef{kv.abs-pd.gold2.autovesk}{1.05}
\pndef{kv.abs-pd.gold2.goslp}{1.17}
\pndef{kv.abs-pd.gold2.vegen}{0.96}
\pndef{kv.abs-pd.gold512.autovesk}{0.90}
\pndef{kv.abs-pd.gold512.goslp}{0.90}
\pndef{kv.abs-pd.gold512.vegen}{0.96}
\pndef{kv.abs-pd.zen2.autovesk}{0.87}
\pndef{kv.abs-pd.zen2.goslp}{1.00}
\pndef{kv.abs-pd.zen2.vegen}{0.95}
\pndef{kv.abs-pd.zen5.autovesk}{0.86}
\pndef{kv.abs-pd.zen5.goslp}{1.00}
\pndef{kv.abs-pd.zen5.vegen}{1.00}
\pndef{kv.abs-ps.gold2.autovesk}{1.26}
\pndef{kv.abs-ps.gold2.goslp}{1.13}
\pndef{kv.abs-ps.gold2.vegen}{0.65}
\pndef{kv.abs-ps.gold512.autovesk}{0.84}
\pndef{kv.abs-ps.gold512.goslp}{0.90}
\pndef{kv.abs-ps.gold512.vegen}{0.65}
\pndef{kv.abs-ps.zen2.autovesk}{1.05}
\pndef{kv.abs-ps.zen2.goslp}{0.86}
\pndef{kv.abs-ps.zen2.vegen}{0.63}
\pndef{kv.abs-ps.zen5.autovesk}{1.00}
\pndef{kv.abs-ps.zen5.goslp}{0.86}
\pndef{kv.abs-ps.zen5.vegen}{0.89}
\pndef{kv.chroma.gold2.autovesk}{--}
\pndef{kv.chroma.gold2.goslp}{0.38}
\pndef{kv.chroma.gold2.vegen}{0.90}
\pndef{kv.chroma.gold512.autovesk}{--}
\pndef{kv.chroma.gold512.goslp}{0.42}
\pndef{kv.chroma.gold512.vegen}{0.84}
\pndef{kv.chroma.zen2.autovesk}{--}
\pndef{kv.chroma.zen2.goslp}{0.38}
\pndef{kv.chroma.zen2.vegen}{1.30}
\pndef{kv.chroma.zen5.autovesk}{--}
\pndef{kv.chroma.zen5.goslp}{0.24}
\pndef{kv.chroma.zen5.vegen}{1.01}
\pndef{kv.chroma-const.gold2.autovesk}{1.37}
\pndef{kv.chroma-const.gold2.goslp}{1.54}
\pndef{kv.chroma-const.gold2.vegen}{0.36}
\pndef{kv.chroma-const.gold512.autovesk}{1.14}
\pndef{kv.chroma-const.gold512.goslp}{1.32}
\pndef{kv.chroma-const.gold512.vegen}{--}
\pndef{kv.chroma-const.zen2.autovesk}{1.44}
\pndef{kv.chroma-const.zen2.goslp}{1.78}
\pndef{kv.chroma-const.zen2.vegen}{0.49}
\pndef{kv.chroma-const.zen5.autovesk}{1.14}
\pndef{kv.chroma-const.zen5.goslp}{1.56}
\pndef{kv.chroma-const.zen5.vegen}{0.48}
\pndef{kv.cmul.gold2.autovesk}{0.77}
\pndef{kv.cmul.gold2.goslp}{0.82}
\pndef{kv.cmul.gold2.vegen}{1.00}
\pndef{kv.cmul.gold512.autovesk}{0.93}
\pndef{kv.cmul.gold512.goslp}{0.82}
\pndef{kv.cmul.gold512.vegen}{0.90}
\pndef{kv.cmul.zen2.autovesk}{1.16}
\pndef{kv.cmul.zen2.goslp}{1.11}
\pndef{kv.cmul.zen2.vegen}{0.86}
\pndef{kv.cmul.zen5.autovesk}{1.16}
\pndef{kv.cmul.zen5.goslp}{1.16}
\pndef{kv.cmul.zen5.vegen}{0.86}
\pndef{kv.dot16x1x16.gold2.autovesk}{0.76}
\pndef{kv.dot16x1x16.gold2.goslp}{1.00}
\pndef{kv.dot16x1x16.gold2.vegen}{1.00}
\pndef{kv.dot16x1x16.gold512.autovesk}{0.78}
\pndef{kv.dot16x1x16.gold512.goslp}{0.96}
\pndef{kv.dot16x1x16.gold512.vegen}{1.00}
\pndef{kv.dot16x1x16.zen2.autovesk}{0.42}
\pndef{kv.dot16x1x16.zen2.goslp}{1.00}
\pndef{kv.dot16x1x16.zen2.vegen}{1.00}
\pndef{kv.dot16x1x16.zen5.autovesk}{0.55}
\pndef{kv.dot16x1x16.zen5.goslp}{1.00}
\pndef{kv.dot16x1x16.zen5.vegen}{1.00}
\pndef{kv.dotprod-int16x16.gold2.autovesk}{0.75}
\pndef{kv.dotprod-int16x16.gold2.goslp}{0.27}
\pndef{kv.dotprod-int16x16.gold2.vegen}{0.90}
\pndef{kv.dotprod-int16x16.gold512.autovesk}{0.75}
\pndef{kv.dotprod-int16x16.gold512.goslp}{0.32}
\pndef{kv.dotprod-int16x16.gold512.vegen}{1.00}
\pndef{kv.dotprod-int16x16.zen2.autovesk}{0.76}
\pndef{kv.dotprod-int16x16.zen2.goslp}{0.25}
\pndef{kv.dotprod-int16x16.zen2.vegen}{1.15}
\pndef{kv.dotprod-int16x16.zen5.autovesk}{0.86}
\pndef{kv.dotprod-int16x16.zen5.goslp}{0.28}
\pndef{kv.dotprod-int16x16.zen5.vegen}{1.00}
\pndef{kv.dotprod-int32x8.gold2.autovesk}{0.97}
\pndef{kv.dotprod-int32x8.gold2.goslp}{0.59}
\pndef{kv.dotprod-int32x8.gold2.vegen}{1.43}
\pndef{kv.dotprod-int32x8.gold512.autovesk}{0.88}
\pndef{kv.dotprod-int32x8.gold512.goslp}{0.59}
\pndef{kv.dotprod-int32x8.gold512.vegen}{1.12}
\pndef{kv.dotprod-int32x8.zen2.autovesk}{0.98}
\pndef{kv.dotprod-int32x8.zen2.goslp}{0.53}
\pndef{kv.dotprod-int32x8.zen2.vegen}{1.31}
\pndef{kv.dotprod-int32x8.zen5.autovesk}{1.00}
\pndef{kv.dotprod-int32x8.zen5.goslp}{0.63}
\pndef{kv.dotprod-int32x8.zen5.vegen}{1.16}
\pndef{kv.dotprod-int8x32.gold2.autovesk}{0.91}
\pndef{kv.dotprod-int8x32.gold2.goslp}{0.77}
\pndef{kv.dotprod-int8x32.gold2.vegen}{1.00}
\pndef{kv.dotprod-int8x32.gold512.autovesk}{1.93}
\pndef{kv.dotprod-int8x32.gold512.goslp}{0.60}
\pndef{kv.dotprod-int8x32.gold512.vegen}{1.02}
\pndef{kv.dotprod-int8x32.zen2.autovesk}{0.61}
\pndef{kv.dotprod-int8x32.zen2.goslp}{0.40}
\pndef{kv.dotprod-int8x32.zen2.vegen}{1.00}
\pndef{kv.dotprod-int8x32.zen5.autovesk}{0.85}
\pndef{kv.dotprod-int8x32.zen5.goslp}{0.31}
\pndef{kv.dotprod-int8x32.zen5.vegen}{1.00}
\pndef{kv.dotprod-uint8x32.gold2.autovesk}{1.05}
\pndef{kv.dotprod-uint8x32.gold2.goslp}{0.77}
\pndef{kv.dotprod-uint8x32.gold2.vegen}{1.00}
\pndef{kv.dotprod-uint8x32.gold512.autovesk}{2.03}
\pndef{kv.dotprod-uint8x32.gold512.goslp}{0.59}
\pndef{kv.dotprod-uint8x32.gold512.vegen}{1.00}
\pndef{kv.dotprod-uint8x32.zen2.autovesk}{0.62}
\pndef{kv.dotprod-uint8x32.zen2.goslp}{0.49}
\pndef{kv.dotprod-uint8x32.zen2.vegen}{1.00}
\pndef{kv.dotprod-uint8x32.zen5.autovesk}{0.84}
\pndef{kv.dotprod-uint8x32.zen5.goslp}{0.42}
\pndef{kv.dotprod-uint8x32.zen5.vegen}{1.00}
\pndef{kv.fft4.gold2.autovesk}{0.71}
\pndef{kv.fft4.gold2.goslp}{0.97}
\pndef{kv.fft4.gold2.vegen}{1.12}
\pndef{kv.fft4.gold512.autovesk}{0.75}
\pndef{kv.fft4.gold512.goslp}{0.87}
\pndef{kv.fft4.gold512.vegen}{1.15}
\pndef{kv.fft4.zen2.autovesk}{0.62}
\pndef{kv.fft4.zen2.goslp}{0.78}
\pndef{kv.fft4.zen2.vegen}{0.89}
\pndef{kv.fft4.zen5.autovesk}{1.00}
\pndef{kv.fft4.zen5.goslp}{1.00}
\pndef{kv.fft4.zen5.vegen}{1.00}
\pndef{kv.fft8.gold2.autovesk}{0.66}
\pndef{kv.fft8.gold2.goslp}{0.91}
\pndef{kv.fft8.gold2.vegen}{0.90}
\pndef{kv.fft8.gold512.autovesk}{1.14}
\pndef{kv.fft8.gold512.goslp}{1.21}
\pndef{kv.fft8.gold512.vegen}{1.13}
\pndef{kv.fft8.zen2.autovesk}{0.46}
\pndef{kv.fft8.zen2.goslp}{1.26}
\pndef{kv.fft8.zen2.vegen}{1.09}
\pndef{kv.fft8.zen5.autovesk}{0.63}
\pndef{kv.fft8.zen5.goslp}{1.09}
\pndef{kv.fft8.zen5.vegen}{0.98}
\pndef{kv.g722-apply-qmf.gold2.autovesk}{1.13}
\pndef{kv.g722-apply-qmf.gold2.goslp}{0.98}
\pndef{kv.g722-apply-qmf.gold2.vegen}{0.80}
\pndef{kv.g722-apply-qmf.gold512.autovesk}{0.80}
\pndef{kv.g722-apply-qmf.gold512.goslp}{0.99}
\pndef{kv.g722-apply-qmf.gold512.vegen}{0.81}
\pndef{kv.g722-apply-qmf.zen2.autovesk}{1.29}
\pndef{kv.g722-apply-qmf.zen2.goslp}{1.22}
\pndef{kv.g722-apply-qmf.zen2.vegen}{0.46}
\pndef{kv.g722-apply-qmf.zen5.autovesk}{1.56}
\pndef{kv.g722-apply-qmf.zen5.goslp}{1.44}
\pndef{kv.g722-apply-qmf.zen5.vegen}{0.55}
\pndef{kv.hadd-i16.gold2.autovesk}{1.01}
\pndef{kv.hadd-i16.gold2.goslp}{0.38}
\pndef{kv.hadd-i16.gold2.vegen}{0.78}
\pndef{kv.hadd-i16.gold512.autovesk}{2.16}
\pndef{kv.hadd-i16.gold512.goslp}{0.85}
\pndef{kv.hadd-i16.gold512.vegen}{2.02}
\pndef{kv.hadd-i16.zen2.autovesk}{1.11}
\pndef{kv.hadd-i16.zen2.goslp}{0.31}
\pndef{kv.hadd-i16.zen2.vegen}{1.00}
\pndef{kv.hadd-i16.zen5.autovesk}{1.00}
\pndef{kv.hadd-i16.zen5.goslp}{0.34}
\pndef{kv.hadd-i16.zen5.vegen}{1.00}
\pndef{kv.hadd-i32.gold2.autovesk}{1.01}
\pndef{kv.hadd-i32.gold2.goslp}{0.60}
\pndef{kv.hadd-i32.gold2.vegen}{0.90}
\pndef{kv.hadd-i32.gold512.autovesk}{0.92}
\pndef{kv.hadd-i32.gold512.goslp}{0.61}
\pndef{kv.hadd-i32.gold512.vegen}{0.90}
\pndef{kv.hadd-i32.zen2.autovesk}{1.16}
\pndef{kv.hadd-i32.zen2.goslp}{0.50}
\pndef{kv.hadd-i32.zen2.vegen}{0.91}
\pndef{kv.hadd-i32.zen5.autovesk}{1.00}
\pndef{kv.hadd-i32.zen5.goslp}{0.64}
\pndef{kv.hadd-i32.zen5.vegen}{1.00}
\pndef{kv.hadd-pd.gold2.autovesk}{0.88}
\pndef{kv.hadd-pd.gold2.goslp}{0.71}
\pndef{kv.hadd-pd.gold2.vegen}{1.12}
\pndef{kv.hadd-pd.gold512.autovesk}{0.84}
\pndef{kv.hadd-pd.gold512.goslp}{0.89}
\pndef{kv.hadd-pd.gold512.vegen}{1.11}
\pndef{kv.hadd-pd.zen2.autovesk}{1.12}
\pndef{kv.hadd-pd.zen2.goslp}{0.66}
\pndef{kv.hadd-pd.zen2.vegen}{0.89}
\pndef{kv.hadd-pd.zen5.autovesk}{1.00}
\pndef{kv.hadd-pd.zen5.goslp}{0.86}
\pndef{kv.hadd-pd.zen5.vegen}{1.00}
\pndef{kv.hadd-ps.gold2.autovesk}{0.89}
\pndef{kv.hadd-ps.gold2.goslp}{0.61}
\pndef{kv.hadd-ps.gold2.vegen}{1.03}
\pndef{kv.hadd-ps.gold512.autovesk}{0.87}
\pndef{kv.hadd-ps.gold512.goslp}{0.62}
\pndef{kv.hadd-ps.gold512.vegen}{1.03}
\pndef{kv.hadd-ps.zen2.autovesk}{1.19}
\pndef{kv.hadd-ps.zen2.goslp}{0.50}
\pndef{kv.hadd-ps.zen2.vegen}{0.85}
\pndef{kv.hadd-ps.zen5.autovesk}{1.00}
\pndef{kv.hadd-ps.zen5.goslp}{0.67}
\pndef{kv.hadd-ps.zen5.vegen}{1.00}
\pndef{kv.hsub-i16.gold2.autovesk}{1.00}
\pndef{kv.hsub-i16.gold2.goslp}{0.45}
\pndef{kv.hsub-i16.gold2.vegen}{0.88}
\pndef{kv.hsub-i16.gold512.autovesk}{1.70}
\pndef{kv.hsub-i16.gold512.goslp}{0.62}
\pndef{kv.hsub-i16.gold512.vegen}{1.67}
\pndef{kv.hsub-i16.zen2.autovesk}{1.05}
\pndef{kv.hsub-i16.zen2.goslp}{0.21}
\pndef{kv.hsub-i16.zen2.vegen}{0.73}
\pndef{kv.hsub-i16.zen5.autovesk}{1.00}
\pndef{kv.hsub-i16.zen5.goslp}{0.31}
\pndef{kv.hsub-i16.zen5.vegen}{0.86}
\pndef{kv.hsub-i32.gold2.autovesk}{1.01}
\pndef{kv.hsub-i32.gold2.goslp}{0.50}
\pndef{kv.hsub-i32.gold2.vegen}{1.00}
\pndef{kv.hsub-i32.gold512.autovesk}{0.93}
\pndef{kv.hsub-i32.gold512.goslp}{0.51}
\pndef{kv.hsub-i32.gold512.vegen}{1.00}
\pndef{kv.hsub-i32.zen2.autovesk}{1.16}
\pndef{kv.hsub-i32.zen2.goslp}{0.36}
\pndef{kv.hsub-i32.zen2.vegen}{0.86}
\pndef{kv.hsub-i32.zen5.autovesk}{1.00}
\pndef{kv.hsub-i32.zen5.goslp}{0.53}
\pndef{kv.hsub-i32.zen5.vegen}{1.00}
\pndef{kv.hsub-pd.gold2.autovesk}{0.88}
\pndef{kv.hsub-pd.gold2.goslp}{0.70}
\pndef{kv.hsub-pd.gold2.vegen}{1.12}
\pndef{kv.hsub-pd.gold512.autovesk}{0.83}
\pndef{kv.hsub-pd.gold512.goslp}{0.90}
\pndef{kv.hsub-pd.gold512.vegen}{1.11}
\pndef{kv.hsub-pd.zen2.autovesk}{1.10}
\pndef{kv.hsub-pd.zen2.goslp}{0.66}
\pndef{kv.hsub-pd.zen2.vegen}{0.87}
\pndef{kv.hsub-pd.zen5.autovesk}{1.00}
\pndef{kv.hsub-pd.zen5.goslp}{0.86}
\pndef{kv.hsub-pd.zen5.vegen}{1.00}
\pndef{kv.hsub-ps.gold2.autovesk}{0.89}
\pndef{kv.hsub-ps.gold2.goslp}{0.51}
\pndef{kv.hsub-ps.gold2.vegen}{1.03}
\pndef{kv.hsub-ps.gold512.autovesk}{0.86}
\pndef{kv.hsub-ps.gold512.goslp}{0.51}
\pndef{kv.hsub-ps.gold512.vegen}{1.03}
\pndef{kv.hsub-ps.zen2.autovesk}{1.17}
\pndef{kv.hsub-ps.zen2.goslp}{0.38}
\pndef{kv.hsub-ps.zen2.vegen}{0.84}
\pndef{kv.hsub-ps.zen5.autovesk}{1.00}
\pndef{kv.hsub-ps.zen5.goslp}{0.49}
\pndef{kv.hsub-ps.zen5.vegen}{1.00}
\pndef{kv.idct4.gold2.autovesk}{0.59}
\pndef{kv.idct4.gold2.goslp}{0.53}
\pndef{kv.idct4.gold2.vegen}{0.25}
\pndef{kv.idct4.gold512.autovesk}{1.10}
\pndef{kv.idct4.gold512.goslp}{1.16}
\pndef{kv.idct4.gold512.vegen}{0.41}
\pndef{kv.idct4.zen2.autovesk}{0.49}
\pndef{kv.idct4.zen2.goslp}{0.62}
\pndef{kv.idct4.zen2.vegen}{0.22}
\pndef{kv.idct4.zen5.autovesk}{0.62}
\pndef{kv.idct4.zen5.goslp}{0.59}
\pndef{kv.idct4.zen5.vegen}{0.20}
\pndef{kv.idct8.gold2.autovesk}{0.65}
\pndef{kv.idct8.gold2.goslp}{0.79}
\pndef{kv.idct8.gold2.vegen}{0.65}
\pndef{kv.idct8.gold512.autovesk}{0.89}
\pndef{kv.idct8.gold512.goslp}{0.58}
\pndef{kv.idct8.gold512.vegen}{0.65}
\pndef{kv.idct8.zen2.autovesk}{1.02}
\pndef{kv.idct8.zen2.goslp}{0.89}
\pndef{kv.idct8.zen2.vegen}{0.95}
\pndef{kv.idct8.zen5.autovesk}{0.79}
\pndef{kv.idct8.zen5.goslp}{0.98}
\pndef{kv.idct8.zen5.vegen}{0.73}
\pndef{kv.idct8-partial.gold2.autovesk}{2.53}
\pndef{kv.idct8-partial.gold2.goslp}{2.42}
\pndef{kv.idct8-partial.gold2.vegen}{2.87}
\pndef{kv.idct8-partial.gold512.autovesk}{2.34}
\pndef{kv.idct8-partial.gold512.goslp}{2.27}
\pndef{kv.idct8-partial.gold512.vegen}{3.05}
\pndef{kv.idct8-partial.zen2.autovesk}{3.14}
\pndef{kv.idct8-partial.zen2.goslp}{3.24}
\pndef{kv.idct8-partial.zen2.vegen}{3.50}
\pndef{kv.idct8-partial.zen5.autovesk}{3.37}
\pndef{kv.idct8-partial.zen5.goslp}{3.49}
\pndef{kv.idct8-partial.zen5.vegen}{3.42}
\pndef{kv.idct-add.gold2.autovesk}{--}
\pndef{kv.idct-add.gold2.goslp}{1.01}
\pndef{kv.idct-add.gold2.vegen}{1.07}
\pndef{kv.idct-add.gold512.autovesk}{--}
\pndef{kv.idct-add.gold512.goslp}{1.05}
\pndef{kv.idct-add.gold512.vegen}{1.42}
\pndef{kv.idct-add.zen2.autovesk}{--}
\pndef{kv.idct-add.zen2.goslp}{1.06}
\pndef{kv.idct-add.zen2.vegen}{1.14}
\pndef{kv.idct-add.zen5.autovesk}{--}
\pndef{kv.idct-add.zen5.goslp}{1.07}
\pndef{kv.idct-add.zen5.vegen}{1.13}
\pndef{kv.max-pd.gold2.autovesk}{0.87}
\pndef{kv.max-pd.gold2.goslp}{0.90}
\pndef{kv.max-pd.gold2.vegen}{0.92}
\pndef{kv.max-pd.gold512.autovesk}{0.81}
\pndef{kv.max-pd.gold512.goslp}{0.90}
\pndef{kv.max-pd.gold512.vegen}{0.90}
\pndef{kv.max-pd.zen2.autovesk}{1.03}
\pndef{kv.max-pd.zen2.goslp}{1.00}
\pndef{kv.max-pd.zen2.vegen}{0.98}
\pndef{kv.max-pd.zen5.autovesk}{1.00}
\pndef{kv.max-pd.zen5.goslp}{1.00}
\pndef{kv.max-pd.zen5.vegen}{1.00}
\pndef{kv.max-ps.gold2.autovesk}{0.94}
\pndef{kv.max-ps.gold2.goslp}{0.84}
\pndef{kv.max-ps.gold2.vegen}{0.84}
\pndef{kv.max-ps.gold512.autovesk}{0.74}
\pndef{kv.max-ps.gold512.goslp}{0.92}
\pndef{kv.max-ps.gold512.vegen}{0.90}
\pndef{kv.max-ps.zen2.autovesk}{0.86}
\pndef{kv.max-ps.zen2.goslp}{1.16}
\pndef{kv.max-ps.zen2.vegen}{1.24}
\pndef{kv.max-ps.zen5.autovesk}{1.00}
\pndef{kv.max-ps.zen5.goslp}{1.00}
\pndef{kv.max-ps.zen5.vegen}{1.00}
\pndef{kv.min-pd.gold2.autovesk}{0.88}
\pndef{kv.min-pd.gold2.goslp}{0.94}
\pndef{kv.min-pd.gold2.vegen}{0.92}
\pndef{kv.min-pd.gold512.autovesk}{0.81}
\pndef{kv.min-pd.gold512.goslp}{0.93}
\pndef{kv.min-pd.gold512.vegen}{0.89}
\pndef{kv.min-pd.zen2.autovesk}{1.00}
\pndef{kv.min-pd.zen2.goslp}{1.02}
\pndef{kv.min-pd.zen2.vegen}{0.98}
\pndef{kv.min-pd.zen5.autovesk}{1.00}
\pndef{kv.min-pd.zen5.goslp}{1.00}
\pndef{kv.min-pd.zen5.vegen}{1.00}
\pndef{kv.min-ps.gold2.autovesk}{0.94}
\pndef{kv.min-ps.gold2.goslp}{0.87}
\pndef{kv.min-ps.gold2.vegen}{0.87}
\pndef{kv.min-ps.gold512.autovesk}{0.75}
\pndef{kv.min-ps.gold512.goslp}{0.92}
\pndef{kv.min-ps.gold512.vegen}{0.89}
\pndef{kv.min-ps.zen2.autovesk}{0.88}
\pndef{kv.min-ps.zen2.goslp}{1.18}
\pndef{kv.min-ps.zen2.vegen}{1.16}
\pndef{kv.min-ps.zen5.autovesk}{1.00}
\pndef{kv.min-ps.zen5.goslp}{1.00}
\pndef{kv.min-ps.zen5.vegen}{1.00}
\pndef{kv.mul-addsub-pd.gold2.autovesk}{1.00}
\pndef{kv.mul-addsub-pd.gold2.goslp}{0.89}
\pndef{kv.mul-addsub-pd.gold2.vegen}{0.91}
\pndef{kv.mul-addsub-pd.gold512.autovesk}{0.85}
\pndef{kv.mul-addsub-pd.gold512.goslp}{0.79}
\pndef{kv.mul-addsub-pd.gold512.vegen}{0.87}
\pndef{kv.mul-addsub-pd.zen2.autovesk}{1.00}
\pndef{kv.mul-addsub-pd.zen2.goslp}{0.70}
\pndef{kv.mul-addsub-pd.zen2.vegen}{1.01}
\pndef{kv.mul-addsub-pd.zen5.autovesk}{1.00}
\pndef{kv.mul-addsub-pd.zen5.goslp}{0.86}
\pndef{kv.mul-addsub-pd.zen5.vegen}{1.00}
\pndef{kv.mul-addsub-ps.gold2.autovesk}{0.99}
\pndef{kv.mul-addsub-ps.gold2.goslp}{0.61}
\pndef{kv.mul-addsub-ps.gold2.vegen}{0.91}
\pndef{kv.mul-addsub-ps.gold512.autovesk}{0.88}
\pndef{kv.mul-addsub-ps.gold512.goslp}{0.48}
\pndef{kv.mul-addsub-ps.gold512.vegen}{0.93}
\pndef{kv.mul-addsub-ps.zen2.autovesk}{1.00}
\pndef{kv.mul-addsub-ps.zen2.goslp}{0.52}
\pndef{kv.mul-addsub-ps.zen2.vegen}{1.02}
\pndef{kv.mul-addsub-ps.zen5.autovesk}{1.00}
\pndef{kv.mul-addsub-ps.zen5.goslp}{0.66}
\pndef{kv.mul-addsub-ps.zen5.vegen}{1.00}
\pndef{kv.pmaddubs.gold2.autovesk}{0.15}
\pndef{kv.pmaddubs.gold2.goslp}{0.07}
\pndef{kv.pmaddubs.gold2.vegen}{0.15}
\pndef{kv.pmaddubs.gold512.autovesk}{0.28}
\pndef{kv.pmaddubs.gold512.goslp}{0.06}
\pndef{kv.pmaddubs.gold512.vegen}{0.22}
\pndef{kv.pmaddubs.zen2.autovesk}{0.23}
\pndef{kv.pmaddubs.zen2.goslp}{0.04}
\pndef{kv.pmaddubs.zen2.vegen}{0.17}
\pndef{kv.pmaddubs.zen5.autovesk}{0.24}
\pndef{kv.pmaddubs.zen5.goslp}{0.04}
\pndef{kv.pmaddubs.zen5.vegen}{0.20}
\pndef{kv.pmaddwd.gold2.autovesk}{0.31}
\pndef{kv.pmaddwd.gold2.goslp}{0.13}
\pndef{kv.pmaddwd.gold2.vegen}{0.09}
\pndef{kv.pmaddwd.gold512.autovesk}{0.41}
\pndef{kv.pmaddwd.gold512.goslp}{0.12}
\pndef{kv.pmaddwd.gold512.vegen}{1.03}
\pndef{kv.pmaddwd.zen2.autovesk}{0.45}
\pndef{kv.pmaddwd.zen2.goslp}{0.12}
\pndef{kv.pmaddwd.zen2.vegen}{0.11}
\pndef{kv.pmaddwd.zen5.autovesk}{0.51}
\pndef{kv.pmaddwd.zen5.goslp}{0.10}
\pndef{kv.pmaddwd.zen5.vegen}{0.10}
\pndef{kv.sbc-analyze-4.gold2.autovesk}{1.48}
\pndef{kv.sbc-analyze-4.gold2.goslp}{0.75}
\pndef{kv.sbc-analyze-4.gold2.vegen}{0.68}
\pndef{kv.sbc-analyze-4.gold512.autovesk}{1.79}
\pndef{kv.sbc-analyze-4.gold512.goslp}{0.88}
\pndef{kv.sbc-analyze-4.gold512.vegen}{0.89}
\pndef{kv.sbc-analyze-4.zen2.autovesk}{0.90}
\pndef{kv.sbc-analyze-4.zen2.goslp}{0.57}
\pndef{kv.sbc-analyze-4.zen2.vegen}{0.72}
\pndef{kv.sbc-analyze-4.zen5.autovesk}{1.61}
\pndef{kv.sbc-analyze-4.zen5.goslp}{0.59}
\pndef{kv.sbc-analyze-4.zen5.vegen}{0.70}
\pndef{nassplit.bt.gold2}{1.07}
\pndef{nassplit.cg.gold2}{1.00}
\pndef{nassplit.ep.gold2}{1.01}
\pndef{nassplit.ft.gold2}{1.01}
\pndef{nassplit.lu.gold2}{1.00}
\pndef{nassplit.mg.gold2}{1.00}
\pndef{nassplit.sp.gold2}{1.00}
\pndef{nassplit.geo.gold2}{1.01}
\pndef{nassplit.geo.gold2.fine}{1.0109}
\pndef{nassplit.bt.gold512}{0.99}
\pndef{nassplit.cg.gold512}{1.01}
\pndef{nassplit.ep.gold512}{1.00}
\pndef{nassplit.ft.gold512}{0.92}
\pndef{nassplit.lu.gold512}{0.99}
\pndef{nassplit.mg.gold512}{1.00}
\pndef{nassplit.sp.gold512}{1.00}
\pndef{nassplit.geo.gold512}{0.99}
\pndef{nassplit.geo.gold512.fine}{0.9859}
\pndef{nassplit.bt.zen2}{1.09}
\pndef{nassplit.cg.zen2}{1.01}
\pndef{nassplit.ep.zen2}{1.00}
\pndef{nassplit.ft.zen2}{1.00}
\pndef{nassplit.lu.zen2}{0.99}
\pndef{nassplit.mg.zen2}{1.01}
\pndef{nassplit.sp.zen2}{1.01}
\pndef{nassplit.geo.zen2}{1.01}
\pndef{nassplit.geo.zen2.fine}{1.0141}
\pndef{nassplit.bt.zen5}{1.16}
\pndef{nassplit.cg.zen5}{1.05}
\pndef{nassplit.ep.zen5}{1.00}
\pndef{nassplit.ft.zen5}{1.00}
\pndef{nassplit.lu.zen5}{1.00}
\pndef{nassplit.mg.zen5}{0.97}
\pndef{nassplit.sp.zen5}{1.00}
\pndef{nassplit.geo.zen5}{1.03}
\pndef{nassplit.geo.zen5.fine}{1.0255}
\pndef{sc.nas.gold2.llvm-slp.max}{1.32}
\pndef{sc.nas.gold2.llvm-slp.max.prog}{FT}
\pndef{sc.nas.gold512.llvm-slp.max}{1.31}
\pndef{sc.nas.gold512.llvm-slp.max.prog}{MG}
\pndef{sc.nas.zen2.llvm-slp.max}{1.77}
\pndef{sc.nas.zen2.llvm-slp.max.prog}{MG}
\pndef{sc.nas.zen5.llvm-slp.max}{1.85}
\pndef{sc.nas.zen5.llvm-slp.max.prog}{MG}
\pndef{search.autovesk.seconds.median}{--}
\pndef{search.autovesk.seconds.max}{--}
\pndef{search.autovesk.configs.median}{--}
\pndef{search.autovesk.configs.max}{--}
\pndef{search.autovesk.budgethits}{--}
\pndef{vgv.vegen.gold2}{0.81}
\pndef{vgv.vegen.gold2.n}{37}
\pndef{vgv.vegen.gold512}{0.96}
\pndef{vgv.vegen.gold512.n}{36}
\pndef{vgv.vegen.zen2}{0.83}
\pndef{vgv.vegen.zen2.n}{37}
\pndef{vgv.vegen.zen5}{0.84}
\pndef{vgv.vegen.zen5.n}{37}
\pndef{vgv.vegen-k1.gold2}{0.73}
\pndef{vgv.vegen-k1.gold2.n}{37}
\pndef{vgv.vegen-k1.gold512}{0.90}
\pndef{vgv.vegen-k1.gold512.n}{36}
\pndef{vgv.vegen-k1.zen2}{0.75}
\pndef{vgv.vegen-k1.zen2.n}{37}
\pndef{vgv.vegen-k1.zen5}{0.79}
\pndef{vgv.vegen-k1.zen5.n}{37}
\pndef{vgv.vegen-k64.gold2}{0.82}
\pndef{vgv.vegen-k64.gold2.n}{37}
\pndef{vgv.vegen-k64.gold512}{0.97}
\pndef{vgv.vegen-k64.gold512.n}{36}
\pndef{vgv.vegen-k64.zen2}{0.83}
\pndef{vgv.vegen-k64.zen2.n}{37}
\pndef{vgv.vegen-k64.zen5}{0.84}
\pndef{vgv.vegen-k64.zen5.n}{37}
\pndef{vgv.vegen-aggr.gold2}{0.88}
\pndef{vgv.vegen-aggr.gold2.n}{37}
\pndef{vgv.vegen-aggr.gold512}{0.97}
\pndef{vgv.vegen-aggr.gold512.n}{36}
\pndef{vgv.vegen-aggr.zen2}{0.90}
\pndef{vgv.vegen-aggr.zen2.n}{37}
\pndef{vgv.vegen-aggr.zen5}{0.90}
\pndef{vgv.vegen-aggr.zen5.n}{37}
\pndef{vgv.vegen-m2020.gold2}{0.69}
\pndef{vgv.vegen-m2020.gold2.n}{37}
\pndef{vgv.vegen-m2020.gold512}{0.78}
\pndef{vgv.vegen-m2020.gold512.n}{37}
\pndef{vgv.vegen-m2020.zen2}{0.64}
\pndef{vgv.vegen-m2020.zen2.n}{37}
\pndef{vgv.vegen-m2020.zen5}{0.65}
\pndef{vgv.vegen-m2020.zen5.n}{37}
\pndef{vgv.vegen-nolv.gold2}{0.81}
\pndef{vgv.vegen-nolv.gold2.n}{37}
\pndef{vgv.vegen-nolv.gold512}{1.00}
\pndef{vgv.vegen-nolv.gold512.n}{36}
\pndef{vgv.vegen-nolv.zen2}{0.81}
\pndef{vgv.vegen-nolv.zen2.n}{37}
\pndef{vgv.vegen-nolv.zen5}{0.82}
\pndef{vgv.vegen-nolv.zen5.n}{37}
\pndef{nasft.gold2.goslp.median}{3.17}
\pndef{nasft.gold2.goslp.min}{3.13}
\pndef{nasft.gold2.goslp.max}{3.19}
\pndef{nasft.gold2.goslp.spread}{2}
\pndef{nasft.gold2.llvm-slp.median}{2.82}
\pndef{nasft.gold2.llvm-slp.min}{2.81}
\pndef{nasft.gold2.llvm-slp.max}{3.18}
\pndef{nasft.gold2.llvm-slp.spread}{13}
\pndef{nasft.gold2.scalar.median}{3.71}
\pndef{nasft.gold2.scalar.min}{3.71}
\pndef{nasft.gold2.scalar.max}{3.73}
\pndef{nasft.gold2.scalar.spread}{1}
\pndef{nasft.gold512.goslp.median}{3.32}
\pndef{nasft.gold512.goslp.min}{3.00}
\pndef{nasft.gold512.goslp.max}{3.35}
\pndef{nasft.gold512.goslp.spread}{11}
\pndef{nasft.gold512.llvm-slp.median}{3.30}
\pndef{nasft.gold512.llvm-slp.min}{2.98}
\pndef{nasft.gold512.llvm-slp.max}{3.35}
\pndef{nasft.gold512.llvm-slp.spread}{11}
\pndef{nasft.gold512.scalar.median}{3.73}
\pndef{nasft.gold512.scalar.min}{3.71}
\pndef{nasft.gold512.scalar.max}{3.74}
\pndef{nasft.gold512.scalar.spread}{1}
\pndef{nasft.zen2.goslp.median}{2.67}
\pndef{nasft.zen2.goslp.min}{2.65}
\pndef{nasft.zen2.goslp.max}{2.67}
\pndef{nasft.zen2.goslp.spread}{1}
\pndef{nasft.zen2.llvm-slp.median}{2.67}
\pndef{nasft.zen2.llvm-slp.min}{2.66}
\pndef{nasft.zen2.llvm-slp.max}{2.71}
\pndef{nasft.zen2.llvm-slp.spread}{2}
\pndef{nasft.zen2.scalar.median}{3.37}
\pndef{nasft.zen2.scalar.min}{3.34}
\pndef{nasft.zen2.scalar.max}{3.39}
\pndef{nasft.zen2.scalar.spread}{1}
\pndef{rel.nas.gold2.goslp.noft}{0.99}
\pndef{rel.nas.gold2.goslp.noft.n}{6}
\pndef{rel.nas.gold2.goslp-positional.noft}{1.01}
\pndef{rel.nas.gold2.goslp-positional.noft.n}{3}
\pndef{rel.nas.gold2.vegen.noft}{0.98}
\pndef{rel.nas.gold2.vegen.noft.n}{6}
\pndef{rel.nas.gold512.goslp.noft}{1.01}
\pndef{rel.nas.gold512.goslp.noft.n}{6}
\pndef{rel.nas.gold512.goslp-positional.noft}{1.02}
\pndef{rel.nas.gold512.goslp-positional.noft.n}{3}
\pndef{rel.nas.gold512.vegen.noft}{1.00}
\pndef{rel.nas.gold512.vegen.noft.n}{6}
\pndef{rel.nas.zen2.goslp.noft}{1.01}
\pndef{rel.nas.zen2.goslp.noft.n}{6}
\pndef{rel.nas.zen2.goslp-positional.noft}{1.01}
\pndef{rel.nas.zen2.goslp-positional.noft.n}{3}
\pndef{rel.nas.zen2.vegen.noft}{0.98}
\pndef{rel.nas.zen2.vegen.noft.n}{6}
\pndef{rel.nas.zen5.goslp.noft}{1.00}
\pndef{rel.nas.zen5.goslp.noft.n}{6}
\pndef{rel.nas.zen5.goslp-positional.noft}{1.00}
\pndef{rel.nas.zen5.goslp-positional.noft.n}{6}
\pndef{rel.nas.zen5.vegen.noft}{0.99}
\pndef{rel.nas.zen5.vegen.noft.n}{6}
\pndef{nasft.gold2.goslp.byteidentical}{--}
\pndef{nasft.gold2.goslp-positional.median}{--}
\pndef{rt.zen2.bt.adi.scalar}{28.66}
\pndef{rt.zen2.bt.adi.llvm-slp}{26.86}
\pndef{rt.zen2.bt.adi.goslp}{24.65}
\pndef{rt.zen2.bt.adi.rel}{1.09}
\pndef{rt.zen2.bt.binvcrhs.scalar}{13.13}
\pndef{rt.zen2.bt.binvcrhs.llvm-slp}{11.49}
\pndef{rt.zen2.bt.binvcrhs.goslp}{10.85}
\pndef{rt.zen2.bt.binvcrhs.rel}{1.06}
\pndef{rt.zen2.bt.compute-rhs.scalar}{3.52}
\pndef{rt.zen2.bt.compute-rhs.llvm-slp}{3.15}
\pndef{rt.zen2.bt.compute-rhs.goslp}{3.17}
\pndef{rt.zen2.bt.compute-rhs.rel}{0.99}
\pndef{rt.zen2.lu.main.scalar}{20.43}
\pndef{rt.zen2.lu.main.llvm-slp}{19.45}
\pndef{rt.zen2.lu.main.goslp}{19.59}
\pndef{rt.zen2.lu.main.rel}{0.99}
\pndef{rt.zen2.lu.rhs.scalar}{6.72}
\pndef{rt.zen2.lu.rhs.llvm-slp}{5.09}
\pndef{rt.zen2.lu.rhs.goslp}{5.30}
\pndef{rt.zen2.lu.rhs.rel}{0.96}
\pndef{rt.gold2.bt.adi.scalar}{55.27}
\pndef{rt.gold2.bt.adi.llvm-slp}{54.11}
\pndef{rt.gold2.bt.adi.goslp}{54.67}
\pndef{rt.gold2.bt.adi.rel}{0.99}
\pndef{rt.gold2.bt.binvcrhs.scalar}{16.70}
\pndef{rt.gold2.bt.binvcrhs.llvm-slp}{15.35}
\pndef{rt.gold2.bt.binvcrhs.goslp}{14.82}
\pndef{rt.gold2.bt.binvcrhs.rel}{1.04}
\pndef{rt.gold2.bt.compute-rhs.scalar}{5.71}
\pndef{rt.gold2.bt.compute-rhs.llvm-slp}{5.44}
\pndef{rt.gold2.bt.compute-rhs.goslp}{6.81}
\pndef{rt.gold2.bt.compute-rhs.rel}{0.80}
\pndef{rt.gold2.lu.main.scalar}{31.83}
\pndef{rt.gold2.lu.main.llvm-slp}{29.52}
\pndef{rt.gold2.lu.main.goslp}{29.61}
\pndef{rt.gold2.lu.main.rel}{1.00}
\pndef{rt.gold2.lu.rhs.scalar}{8.01}
\pndef{rt.gold2.lu.rhs.llvm-slp}{8.13}
\pndef{rt.gold2.lu.rhs.goslp}{8.46}
\pndef{rt.gold2.lu.rhs.rel}{0.96}
\pndef{rt.gold512.bt.adi.scalar}{53.24}
\pndef{rt.gold512.bt.adi.llvm-slp}{68.01}
\pndef{rt.gold512.bt.adi.goslp}{67.04}
\pndef{rt.gold512.bt.adi.rel}{1.01}
\pndef{rt.gold512.bt.binvcrhs.scalar}{16.63}
\pndef{rt.gold512.bt.binvcrhs.llvm-slp}{14.94}
\pndef{rt.gold512.bt.binvcrhs.goslp}{14.64}
\pndef{rt.gold512.bt.binvcrhs.rel}{1.02}
\pndef{rt.gold512.bt.compute-rhs.scalar}{5.60}
\pndef{rt.gold512.bt.compute-rhs.llvm-slp}{4.46}
\pndef{rt.gold512.bt.compute-rhs.goslp}{4.47}
\pndef{rt.gold512.bt.compute-rhs.rel}{1.00}
\pndef{rt.gold512.lu.main.scalar}{31.28}
\pndef{rt.gold512.lu.main.llvm-slp}{32.03}
\pndef{rt.gold512.lu.main.goslp}{30.70}
\pndef{rt.gold512.lu.main.rel}{1.04}
\pndef{rt.gold512.lu.rhs.scalar}{7.71}
\pndef{rt.gold512.lu.rhs.llvm-slp}{7.82}
\pndef{rt.gold512.lu.rhs.goslp}{7.63}
\pndef{rt.gold512.lu.rhs.rel}{1.02}
\pndef{rt.ni.gold2.bt.binvcrhs.slptrees}{40}
\pndef{rt.ni.gold2.bt.binvcrhs.scalar}{17.05}
\pndef{rt.ni.gold2.bt.binvcrhs.llvm-slp}{14.98}
\pndef{rt.ni.gold2.bt.binvcrhs.goslp}{14.75}
\pndef{rt.ni.gold2.bt.binvcrhs.rel}{1.02}
\pndef{rt.ni.gold2.bt.compute-rhs.slptrees}{21}
\pndef{rt.ni.gold2.bt.compute-rhs.scalar}{6.06}
\pndef{rt.ni.gold2.bt.compute-rhs.llvm-slp}{5.46}
\pndef{rt.ni.gold2.bt.compute-rhs.goslp}{5.59}
\pndef{rt.ni.gold2.bt.compute-rhs.rel}{0.98}
\pndef{rt.ni.gold2.bt.lhsx.slptrees}{13}
\pndef{rt.ni.gold2.bt.lhsx.scalar}{17.13}
\pndef{rt.ni.gold2.bt.lhsx.llvm-slp}{17.50}
\pndef{rt.ni.gold2.bt.lhsx.goslp}{16.67}
\pndef{rt.ni.gold2.bt.lhsx.rel}{1.05}
\pndef{rt.ni.gold2.bt.lhsy.slptrees}{13}
\pndef{rt.ni.gold2.bt.lhsy.scalar}{7.50}
\pndef{rt.ni.gold2.bt.lhsy.llvm-slp}{7.47}
\pndef{rt.ni.gold2.bt.lhsy.goslp}{7.73}
\pndef{rt.ni.gold2.bt.lhsy.rel}{0.97}
\pndef{rt.ni.gold2.bt.lhsz.slptrees}{16}
\pndef{rt.ni.gold2.bt.lhsz.scalar}{7.25}
\pndef{rt.ni.gold2.bt.lhsz.llvm-slp}{7.28}
\pndef{rt.ni.gold2.bt.lhsz.goslp}{7.51}
\pndef{rt.ni.gold2.bt.lhsz.rel}{0.97}
\pndef{rt.ni.gold2.bt.matmul-sub.slptrees}{--}
\pndef{rt.ni.gold2.bt.matmul-sub.scalar}{11.56}
\pndef{rt.ni.gold2.bt.matmul-sub.llvm-slp}{12.97}
\pndef{rt.ni.gold2.bt.matmul-sub.goslp}{12.47}
\pndef{rt.ni.gold2.bt.matmul-sub.rel}{1.04}
\pndef{rt.ni.gold2.bt.matvec-sub.slptrees}{--}
\pndef{rt.ni.gold2.bt.matvec-sub.scalar}{5.27}
\pndef{rt.ni.gold2.bt.matvec-sub.llvm-slp}{4.55}
\pndef{rt.ni.gold2.bt.matvec-sub.goslp}{4.63}
\pndef{rt.ni.gold2.bt.matvec-sub.rel}{0.98}
\pndef{rt.ni.gold2.lu.blts.slptrees}{6}
\pndef{rt.ni.gold2.lu.blts.scalar}{9.11}
\pndef{rt.ni.gold2.lu.blts.llvm-slp}{7.59}
\pndef{rt.ni.gold2.lu.blts.goslp}{7.96}
\pndef{rt.ni.gold2.lu.blts.rel}{0.95}
\pndef{rt.ni.gold2.lu.buts.slptrees}{5}
\pndef{rt.ni.gold2.lu.buts.scalar}{9.00}
\pndef{rt.ni.gold2.lu.buts.llvm-slp}{8.66}
\pndef{rt.ni.gold2.lu.buts.goslp}{8.35}
\pndef{rt.ni.gold2.lu.buts.rel}{1.04}
\pndef{rt.ni.gold2.lu.jacld.slptrees}{5}
\pndef{rt.ni.gold2.lu.jacld.scalar}{7.43}
\pndef{rt.ni.gold2.lu.jacld.llvm-slp}{6.84}
\pndef{rt.ni.gold2.lu.jacld.goslp}{7.05}
\pndef{rt.ni.gold2.lu.jacld.rel}{0.97}
\pndef{rt.ni.gold2.lu.jacu.slptrees}{5}
\pndef{rt.ni.gold2.lu.jacu.scalar}{7.52}
\pndef{rt.ni.gold2.lu.jacu.llvm-slp}{6.80}
\pndef{rt.ni.gold2.lu.jacu.goslp}{7.20}
\pndef{rt.ni.gold2.lu.jacu.rel}{0.94}
\pndef{rt.ni.gold2.lu.main.slptrees}{--}
\pndef{rt.ni.gold2.lu.main.scalar}{--}
\pndef{rt.ni.gold2.lu.main.llvm-slp}{--}
\pndef{rt.ni.gold2.lu.main.goslp}{--}
\pndef{rt.ni.gold2.lu.rhs.slptrees}{55}
\pndef{rt.ni.gold2.lu.rhs.scalar}{8.16}
\pndef{rt.ni.gold2.lu.rhs.llvm-slp}{8.31}
\pndef{rt.ni.gold2.lu.rhs.goslp}{8.52}
\pndef{rt.ni.gold2.lu.rhs.rel}{0.98}
\pndef{abl.goslp.nas.bt.gold2.reorder}{0.99}
\pndef{abl.goslp.nas.bt.gold2.positional}{1.00}
\pndef{abl.goslp.nas.cg.gold2.reorder}{1.00}
\pndef{abl.goslp.nas.cg.gold2.positional}{--}
\pndef{abl.goslp.nas.ep.gold2.reorder}{0.99}
\pndef{abl.goslp.nas.ep.gold2.positional}{--}
\pndef{abl.goslp.nas.ft.gold2.reorder}{0.89}
\pndef{abl.goslp.nas.ft.gold2.positional}{--}
\pndef{abl.goslp.nas.lu.gold2.reorder}{0.98}
\pndef{abl.goslp.nas.lu.gold2.positional}{1.01}
\pndef{abl.goslp.nas.mg.gold2.reorder}{1.00}
\pndef{abl.goslp.nas.mg.gold2.positional}{--}
\pndef{abl.goslp.nas.sp.gold2.reorder}{1.00}
\pndef{abl.goslp.nas.sp.gold2.positional}{1.01}
\pndef{abl.goslp.nas.geo.gold2.reorder}{0.99}
\pndef{abl.goslp.nas.geo.gold2.reorder.n}{3}
\pndef{abl.goslp.nas.geo.gold2.positional}{1.01}
\pndef{abl.goslp.nas.geo.gold2.positional.n}{3}
\pndef{abl.goslp.nas.bt.gold512.reorder}{1.01}
\pndef{abl.goslp.nas.bt.gold512.positional}{1.02}
\pndef{abl.goslp.nas.cg.gold512.reorder}{1.00}
\pndef{abl.goslp.nas.cg.gold512.positional}{--}
\pndef{abl.goslp.nas.ep.gold512.reorder}{0.98}
\pndef{abl.goslp.nas.ep.gold512.positional}{--}
\pndef{abl.goslp.nas.ft.gold512.reorder}{0.99}
\pndef{abl.goslp.nas.ft.gold512.positional}{--}
\pndef{abl.goslp.nas.lu.gold512.reorder}{1.02}
\pndef{abl.goslp.nas.lu.gold512.positional}{1.04}
\pndef{abl.goslp.nas.mg.gold512.reorder}{1.01}
\pndef{abl.goslp.nas.mg.gold512.positional}{--}
\pndef{abl.goslp.nas.sp.gold512.reorder}{1.01}
\pndef{abl.goslp.nas.sp.gold512.positional}{1.00}
\pndef{abl.goslp.nas.geo.gold512.reorder}{1.02}
\pndef{abl.goslp.nas.geo.gold512.reorder.n}{3}
\pndef{abl.goslp.nas.geo.gold512.positional}{1.02}
\pndef{abl.goslp.nas.geo.gold512.positional.n}{3}
\pndef{abl.goslp.nas.bt.zen2.reorder}{1.07}
\pndef{abl.goslp.nas.bt.zen2.positional}{1.01}
\pndef{abl.goslp.nas.cg.zen2.reorder}{0.99}
\pndef{abl.goslp.nas.cg.zen2.positional}{--}
\pndef{abl.goslp.nas.ep.zen2.reorder}{1.02}
\pndef{abl.goslp.nas.ep.zen2.positional}{--}
\pndef{abl.goslp.nas.ft.zen2.reorder}{1.00}
\pndef{abl.goslp.nas.ft.zen2.positional}{--}
\pndef{abl.goslp.nas.lu.zen2.reorder}{0.99}
\pndef{abl.goslp.nas.lu.zen2.positional}{1.02}
\pndef{abl.goslp.nas.mg.zen2.reorder}{1.00}
\pndef{abl.goslp.nas.mg.zen2.positional}{--}
\pndef{abl.goslp.nas.sp.zen2.reorder}{1.00}
\pndef{abl.goslp.nas.sp.zen2.positional}{1.00}
\pndef{abl.goslp.nas.geo.zen2.reorder}{1.02}
\pndef{abl.goslp.nas.geo.zen2.reorder.n}{3}
\pndef{abl.goslp.nas.geo.zen2.positional}{1.01}
\pndef{abl.goslp.nas.geo.zen2.positional.n}{3}
\pndef{abl.goslp.nas.routines.positional}{--}
\pndef{rep.pooled}{1}
\pndef{rep.jobs.gold2}{3}
\pndef{rep.jobs.gold2.max}{3}
\pndef{rep.jobs.gold2.nas}{3}
\pndef{rep.jobs.gold2.nas.max}{3}
\pndef{rep.jobs.gold512}{3}
\pndef{rep.jobs.gold512.max}{3}
\pndef{rep.jobs.gold512.nas}{3}
\pndef{rep.jobs.gold512.nas.max}{3}
\pndef{rep.jobs.zen2}{2}
\pndef{rep.jobs.zen2.max}{2}
\pndef{rep.jobs.zen2.nas}{2}
\pndef{rep.jobs.zen2.nas.max}{2}
\pndef{rep.jobs.zen5}{4}
\pndef{rep.jobs.zen5.max}{12}
\pndef{rep.jobs.zen5.nas}{12}
\pndef{rep.jobs.zen5.nas.max}{12}
\pndef{rep.check.relkeys}{168}
\pndef{rep.check.leave}{1}
\pndef{rep.check.changed}{24}
\pndef{rel.nas.gold512.autovesk.single}{1.01}
\pndef{rel.nas.zen5.vegen.single}{0.97}
\pndef{rel.vegen.zen5.autovesk.single}{0.93}
\pndef{rel.vegen.zen5.autovesk-tti.single}{0.94}
\pndef{rel.nas.gold512.autovesk-tti.single}{1.01}
\pndef{rel.nas.zen5.vegen-nolv.single}{0.82}
\pndef{rel.vegen.zen2.autovesk-tti.single}{0.92}
\pndef{rel.vegen.zen2.autovesk-dp.single}{0.86}
\pndef{rel.nas.zen5.goslp-positional.single}{1.01}
\pndef{rel.rest.zen2.llvm-slp-loopsrc.single}{0.60}
\pndef{rel.vegen.gold512.goslp.single}{0.70}
\pndef{rel.nas.zen5.autovesk-ilp.single}{1.04}
\pndef{rel.red.gold2.goslp.single}{0.25}
\pndef{rel.vegen.zen2.goslp.single}{0.64}
\pndef{rel.nas.gold512.vegen-nolv.single}{1.01}
\pndef{rel.avset.gold2.llvm-slp-loopsrc.single}{0.63}
\pndef{rel.rest.zen2.autovesk-dp.single}{1.02}
\pndef{rel.red.gold512.autovesk.single}{1.06}
\pndef{rel.nas.gold2.autovesk-dp.single}{0.99}
\pndef{rel.vegen.gold512.autovesk.single}{0.96}
\pndef{rel.avset.gold2.vegen.single}{0.53}
\pndef{rel.nas.gold512.autovesk-ilp.single}{1.00}
\pndef{rel.avset.gold2.autovesk-ilp.single}{1.02}
\pndef{rel.rest.zen5.autovesk-tti.single}{0.99}
\pndef{rep.check.maxmoves}{3}
\pndef{noise.gold2.ns.p50}{0.0068}
\pndef{noise.gold2.ns.p95}{0.052}
\pndef{noise.gold2.ns.p95x}{1.05}
\pndef{noise.gold2.ns.share5}{6}
\pndef{noise.gold2.ns.pairs}{28{,}029}
\pndef{noise.gold2.rel.p50}{0.0100}
\pndef{noise.gold2.rel.p95}{0.064}
\pndef{noise.gold2.rel.p95x}{1.07}
\pndef{noise.gold2.rel.share5}{8}
\pndef{noise.gold2.rel.pairs}{21{,}984}
\pndef{noise.gold2.nas.p50}{0.0054}
\pndef{noise.gold2.nas.p95}{0.036}
\pndef{noise.gold2.nas.p95x}{1.04}
\pndef{noise.gold2.nas.share5}{4}
\pndef{noise.gold2.nas.pairs}{336}
\pndef{noise.gold512.ns.p50}{0.0097}
\pndef{noise.gold512.ns.p95}{0.086}
\pndef{noise.gold512.ns.p95x}{1.09}
\pndef{noise.gold512.ns.share5}{11}
\pndef{noise.gold512.ns.pairs}{28{,}029}
\pndef{noise.gold512.rel.p50}{0.0162}
\pndef{noise.gold512.rel.p95}{0.096}
\pndef{noise.gold512.rel.p95x}{1.10}
\pndef{noise.gold512.rel.share5}{17}
\pndef{noise.gold512.rel.pairs}{21{,}984}
\pndef{noise.gold512.nas.p50}{0.0047}
\pndef{noise.gold512.nas.p95}{0.078}
\pndef{noise.gold512.nas.p95x}{1.08}
\pndef{noise.gold512.nas.share5}{6}
\pndef{noise.gold512.nas.pairs}{336}
\pndef{noise.zen2.ns.p50}{0.0056}
\pndef{noise.zen2.ns.p95}{0.108}
\pndef{noise.zen2.ns.p95x}{1.11}
\pndef{noise.zen2.ns.share5}{12}
\pndef{noise.zen2.ns.pairs}{9{,}343}
\pndef{noise.zen2.rel.p50}{0.0089}
\pndef{noise.zen2.rel.p95}{0.095}
\pndef{noise.zen2.rel.p95x}{1.10}
\pndef{noise.zen2.rel.share5}{12}
\pndef{noise.zen2.rel.pairs}{7{,}328}
\pndef{noise.zen2.nas.p50}{0.0020}
\pndef{noise.zen2.nas.p95}{0.014}
\pndef{noise.zen2.nas.p95x}{1.01}
\pndef{noise.zen2.nas.share5}{0}
\pndef{noise.zen2.nas.pairs}{112}
\pndef{noise.zen5.ns.p50}{0.0016}
\pndef{noise.zen5.ns.p95}{0.028}
\pndef{noise.zen5.ns.p95x}{1.03}
\pndef{noise.zen5.ns.share5}{2}
\pndef{noise.zen5.ns.pairs}{84{,}546}
\pndef{noise.zen5.rel.p50}{0.0037}
\pndef{noise.zen5.rel.p95}{0.034}
\pndef{noise.zen5.rel.p95x}{1.03}
\pndef{noise.zen5.rel.share5}{2}
\pndef{noise.zen5.rel.pairs}{65{,}250}
\pndef{noise.zen5.nas.p50}{0.0014}
\pndef{noise.zen5.nas.p95}{0.026}
\pndef{noise.zen5.nas.p95x}{1.03}
\pndef{noise.zen5.nas.share5}{1}
\pndef{noise.zen5.nas.pairs}{7{,}644}
\pndef{noise.gold2.relsys.pairs}{15{,}939}
\pndef{noise.gold2.relsys.p50}{0.0102}
\pndef{noise.gold2.relsys.p95}{0.0616}
\pndef{noise.gold2.relsys.share5}{8}
\pndef{noise.gold2.threshold}{1.06}
\pndef{noise.gold2.threshold.fine}{1.0636}
\pndef{noise.gold512.relsys.pairs}{15{,}939}
\pndef{noise.gold512.relsys.p50}{0.0162}
\pndef{noise.gold512.relsys.p95}{0.0923}
\pndef{noise.gold512.relsys.share5}{16}
\pndef{noise.gold512.threshold}{1.10}
\pndef{noise.gold512.threshold.fine}{1.0967}
\pndef{noise.zen2.relsys.pairs}{5{,}313}
\pndef{noise.zen2.relsys.p50}{0.0087}
\pndef{noise.zen2.relsys.p95}{0.0918}
\pndef{noise.zen2.relsys.share5}{11}
\pndef{noise.zen2.threshold}{1.10}
\pndef{noise.zen2.threshold.fine}{1.0961}
\pndef{noise.zen5.relsys.pairs}{45{,}954}
\pndef{noise.zen5.relsys.p50}{0.0035}
\pndef{noise.zen5.relsys.p95}{0.0335}
\pndef{noise.zen5.relsys.share5}{2}
\pndef{noise.zen5.threshold}{1.03}
\pndef{noise.zen5.threshold.fine}{1.0341}
\pndef{idm.thr.gold2}{1.06}
\pndef{idm.runs.gold2}{8}
\pndef{idm.vegen.gold2.llvm-slp}{1.14}
\pndef{idm.vegen.gold2.llvm-slp.fine}{1.139}
\pndef{idm.vegen.gold2.llvm-slp.n}{35}
\pndef{idm.vegen.gold2.llvm-slp.lo}{1.01}
\pndef{idm.vegen.gold2.llvm-slp.hi}{1.30}
\pndef{idm.vegen.gold2.llvm-slp.win}{16}
\pndef{idm.vegen.gold2.llvm-slp.tie}{9}
\pndef{idm.vegen.gold2.llvm-slp.loss}{10}
\pndef{idm.vegen.gold2.llvm-slp.bwin}{16}
\pndef{idm.vegen.gold2.llvm-slp.btie}{9}
\pndef{idm.vegen.gold2.llvm-slp.bloss}{10}
\pndef{idm.vegen.gold2.llvm-slp-thrm4}{1.09}
\pndef{idm.vegen.gold2.llvm-slp-thrm4.fine}{1.095}
\pndef{idm.vegen.gold2.llvm-slp-thrm4.n}{35}
\pndef{idm.vegen.gold2.llvm-slp-thrm4.lo}{0.98}
\pndef{idm.vegen.gold2.llvm-slp-thrm4.hi}{1.24}
\pndef{idm.vegen.gold2.llvm-slp-thrm4.win}{12}
\pndef{idm.vegen.gold2.llvm-slp-thrm4.tie}{19}
\pndef{idm.vegen.gold2.llvm-slp-thrm4.loss}{4}
\pndef{idm.vegen.gold2.llvm-slp-thrm4.bwin}{12}
\pndef{idm.vegen.gold2.llvm-slp-thrm4.btie}{19}
\pndef{idm.vegen.gold2.llvm-slp-thrm4.bloss}{4}
\pndef{idm.vegen.gold2.autovesk}{1.23}
\pndef{idm.vegen.gold2.autovesk.fine}{1.225}
\pndef{idm.vegen.gold2.autovesk.n}{35}
\pndef{idm.vegen.gold2.autovesk.lo}{1.08}
\pndef{idm.vegen.gold2.autovesk.hi}{1.42}
\pndef{idm.vegen.gold2.autovesk.win}{17}
\pndef{idm.vegen.gold2.autovesk.tie}{11}
\pndef{idm.vegen.gold2.autovesk.loss}{7}
\pndef{idm.vegen.gold2.autovesk.bwin}{17}
\pndef{idm.vegen.gold2.autovesk.btie}{11}
\pndef{idm.vegen.gold2.autovesk.bloss}{7}
\pndef{sc.vegen.gold2.autovesk-idiom}{2.28}
\pndef{sc.vegen.gold2.autovesk-idiom.n}{35}
\pndef{idm.vegen.gold2.thrm4-vs-llvm-slp}{1.04}
\pndef{idm.vegen.gold2.thrm4-vs-llvm-slp.fine}{1.036}
\pndef{idm.vegen.gold2.thrm4-vs-llvm-slp.n}{37}
\pndef{idm.vegen.gold2.thrm4-vs-llvm-slp.lo}{0.99}
\pndef{idm.vegen.gold2.thrm4-vs-llvm-slp.hi}{1.09}
\pndef{idm.red.gold2.llvm-slp}{1.02}
\pndef{idm.red.gold2.llvm-slp.fine}{1.021}
\pndef{idm.red.gold2.llvm-slp.n}{257}
\pndef{idm.red.gold2.llvm-slp.lo}{0.99}
\pndef{idm.red.gold2.llvm-slp.hi}{1.06}
\pndef{idm.red.gold2.llvm-slp.win}{69}
\pndef{idm.red.gold2.llvm-slp.tie}{156}
\pndef{idm.red.gold2.llvm-slp.loss}{32}
\pndef{idm.red.gold2.llvm-slp.bwin}{79}
\pndef{idm.red.gold2.llvm-slp.btie}{138}
\pndef{idm.red.gold2.llvm-slp.bloss}{40}
\pndef{idm.red.gold2.llvm-slp-thrm4}{1.03}
\pndef{idm.red.gold2.llvm-slp-thrm4.fine}{1.026}
\pndef{idm.red.gold2.llvm-slp-thrm4.n}{257}
\pndef{idm.red.gold2.llvm-slp-thrm4.lo}{0.99}
\pndef{idm.red.gold2.llvm-slp-thrm4.hi}{1.07}
\pndef{idm.red.gold2.llvm-slp-thrm4.win}{70}
\pndef{idm.red.gold2.llvm-slp-thrm4.tie}{163}
\pndef{idm.red.gold2.llvm-slp-thrm4.loss}{24}
\pndef{idm.red.gold2.llvm-slp-thrm4.bwin}{79}
\pndef{idm.red.gold2.llvm-slp-thrm4.btie}{149}
\pndef{idm.red.gold2.llvm-slp-thrm4.bloss}{29}
\pndef{idm.red.gold2.autovesk}{1.00}
\pndef{idm.red.gold2.autovesk.fine}{0.997}
\pndef{idm.red.gold2.autovesk.n}{257}
\pndef{idm.red.gold2.autovesk.lo}{0.99}
\pndef{idm.red.gold2.autovesk.hi}{1.00}
\pndef{idm.red.gold2.autovesk.win}{3}
\pndef{idm.red.gold2.autovesk.tie}{246}
\pndef{idm.red.gold2.autovesk.loss}{8}
\pndef{idm.red.gold2.autovesk.bwin}{6}
\pndef{idm.red.gold2.autovesk.btie}{239}
\pndef{idm.red.gold2.autovesk.bloss}{12}
\pndef{sc.red.gold2.autovesk-idiom}{4.59}
\pndef{sc.red.gold2.autovesk-idiom.n}{257}
\pndef{idm.red.gold2.thrm4-vs-llvm-slp}{1.00}
\pndef{idm.red.gold2.thrm4-vs-llvm-slp.fine}{0.995}
\pndef{idm.red.gold2.thrm4-vs-llvm-slp.n}{257}
\pndef{idm.red.gold2.thrm4-vs-llvm-slp.lo}{0.99}
\pndef{idm.red.gold2.thrm4-vs-llvm-slp.hi}{1.00}
\pndef{idm.rest.gold2.llvm-slp}{1.02}
\pndef{idm.rest.gold2.llvm-slp.fine}{1.016}
\pndef{idm.rest.gold2.llvm-slp.n}{390}
\pndef{idm.rest.gold2.llvm-slp.lo}{0.97}
\pndef{idm.rest.gold2.llvm-slp.hi}{1.08}
\pndef{idm.rest.gold2.llvm-slp.win}{74}
\pndef{idm.rest.gold2.llvm-slp.tie}{259}
\pndef{idm.rest.gold2.llvm-slp.loss}{57}
\pndef{idm.rest.gold2.llvm-slp.bwin}{74}
\pndef{idm.rest.gold2.llvm-slp.btie}{251}
\pndef{idm.rest.gold2.llvm-slp.bloss}{65}
\pndef{idm.rest.gold2.llvm-slp-thrm4}{1.02}
\pndef{idm.rest.gold2.llvm-slp-thrm4.fine}{1.016}
\pndef{idm.rest.gold2.llvm-slp-thrm4.n}{390}
\pndef{idm.rest.gold2.llvm-slp-thrm4.lo}{0.97}
\pndef{idm.rest.gold2.llvm-slp-thrm4.hi}{1.07}
\pndef{idm.rest.gold2.llvm-slp-thrm4.win}{67}
\pndef{idm.rest.gold2.llvm-slp-thrm4.tie}{267}
\pndef{idm.rest.gold2.llvm-slp-thrm4.loss}{56}
\pndef{idm.rest.gold2.llvm-slp-thrm4.bwin}{67}
\pndef{idm.rest.gold2.llvm-slp-thrm4.btie}{258}
\pndef{idm.rest.gold2.llvm-slp-thrm4.bloss}{65}
\pndef{idm.rest.gold2.autovesk}{1.00}
\pndef{idm.rest.gold2.autovesk.fine}{1.002}
\pndef{idm.rest.gold2.autovesk.n}{390}
\pndef{idm.rest.gold2.autovesk.lo}{1.00}
\pndef{idm.rest.gold2.autovesk.hi}{1.01}
\pndef{idm.rest.gold2.autovesk.win}{13}
\pndef{idm.rest.gold2.autovesk.tie}{372}
\pndef{idm.rest.gold2.autovesk.loss}{5}
\pndef{idm.rest.gold2.autovesk.bwin}{13}
\pndef{idm.rest.gold2.autovesk.btie}{372}
\pndef{idm.rest.gold2.autovesk.bloss}{5}
\pndef{sc.rest.gold2.autovesk-idiom}{2.20}
\pndef{sc.rest.gold2.autovesk-idiom.n}{390}
\pndef{idm.rest.gold2.thrm4-vs-llvm-slp}{1.00}
\pndef{idm.rest.gold2.thrm4-vs-llvm-slp.fine}{1.000}
\pndef{idm.rest.gold2.thrm4-vs-llvm-slp.n}{390}
\pndef{idm.rest.gold2.thrm4-vs-llvm-slp.lo}{1.00}
\pndef{idm.rest.gold2.thrm4-vs-llvm-slp.hi}{1.00}
\pndef{idm.avset.gold2.llvm-slp}{1.02}
\pndef{idm.avset.gold2.llvm-slp.fine}{1.018}
\pndef{idm.avset.gold2.llvm-slp.n}{647}
\pndef{idm.avset.gold2.llvm-slp.lo}{0.99}
\pndef{idm.avset.gold2.llvm-slp.hi}{1.06}
\pndef{idm.avset.gold2.llvm-slp.win}{143}
\pndef{idm.avset.gold2.llvm-slp.tie}{415}
\pndef{idm.avset.gold2.llvm-slp.loss}{89}
\pndef{idm.avset.gold2.llvm-slp.bwin}{153}
\pndef{idm.avset.gold2.llvm-slp.btie}{389}
\pndef{idm.avset.gold2.llvm-slp.bloss}{105}
\pndef{idm.avset.gold2.llvm-slp-thrm4}{1.02}
\pndef{idm.avset.gold2.llvm-slp-thrm4.fine}{1.020}
\pndef{idm.avset.gold2.llvm-slp-thrm4.n}{647}
\pndef{idm.avset.gold2.llvm-slp-thrm4.lo}{0.99}
\pndef{idm.avset.gold2.llvm-slp-thrm4.hi}{1.06}
\pndef{idm.avset.gold2.llvm-slp-thrm4.win}{137}
\pndef{idm.avset.gold2.llvm-slp-thrm4.tie}{430}
\pndef{idm.avset.gold2.llvm-slp-thrm4.loss}{80}
\pndef{idm.avset.gold2.llvm-slp-thrm4.bwin}{146}
\pndef{idm.avset.gold2.llvm-slp-thrm4.btie}{407}
\pndef{idm.avset.gold2.llvm-slp-thrm4.bloss}{94}
\pndef{idm.avset.gold2.autovesk}{1.00}
\pndef{idm.avset.gold2.autovesk.fine}{1.000}
\pndef{idm.avset.gold2.autovesk.n}{647}
\pndef{idm.avset.gold2.autovesk.lo}{1.00}
\pndef{idm.avset.gold2.autovesk.hi}{1.00}
\pndef{idm.avset.gold2.autovesk.win}{16}
\pndef{idm.avset.gold2.autovesk.tie}{618}
\pndef{idm.avset.gold2.autovesk.loss}{13}
\pndef{idm.avset.gold2.autovesk.bwin}{19}
\pndef{idm.avset.gold2.autovesk.btie}{611}
\pndef{idm.avset.gold2.autovesk.bloss}{17}
\pndef{sc.avset.gold2.autovesk-idiom}{2.95}
\pndef{sc.avset.gold2.autovesk-idiom.n}{647}
\pndef{idm.avset.gold2.thrm4-vs-llvm-slp}{1.00}
\pndef{idm.avset.gold2.thrm4-vs-llvm-slp.fine}{0.998}
\pndef{idm.avset.gold2.thrm4-vs-llvm-slp.n}{647}
\pndef{idm.avset.gold2.thrm4-vs-llvm-slp.lo}{1.00}
\pndef{idm.avset.gold2.thrm4-vs-llvm-slp.hi}{1.00}
\pndef{idm.nas.gold2.llvm-slp}{1.00}
\pndef{idm.nas.gold2.llvm-slp.fine}{1.002}
\pndef{idm.nas.gold2.llvm-slp.n}{7}
\pndef{idm.nas.gold2.llvm-slp.lo}{0.98}
\pndef{idm.nas.gold2.llvm-slp.hi}{1.02}
\pndef{idm.nas.gold2.llvm-slp.win}{0}
\pndef{idm.nas.gold2.llvm-slp.tie}{7}
\pndef{idm.nas.gold2.llvm-slp.loss}{0}
\pndef{idm.nas.gold2.llvm-slp.bwin}{1}
\pndef{idm.nas.gold2.llvm-slp.btie}{5}
\pndef{idm.nas.gold2.llvm-slp.bloss}{1}
\pndef{idm.nas.gold2.llvm-slp-thrm4}{1.03}
\pndef{idm.nas.gold2.llvm-slp-thrm4.fine}{1.028}
\pndef{idm.nas.gold2.llvm-slp-thrm4.n}{7}
\pndef{idm.nas.gold2.llvm-slp-thrm4.lo}{1.01}
\pndef{idm.nas.gold2.llvm-slp-thrm4.hi}{1.05}
\pndef{idm.nas.gold2.llvm-slp-thrm4.win}{1}
\pndef{idm.nas.gold2.llvm-slp-thrm4.tie}{6}
\pndef{idm.nas.gold2.llvm-slp-thrm4.loss}{0}
\pndef{idm.nas.gold2.llvm-slp-thrm4.bwin}{1}
\pndef{idm.nas.gold2.llvm-slp-thrm4.btie}{6}
\pndef{idm.nas.gold2.llvm-slp-thrm4.bloss}{0}
\pndef{idm.nas.gold2.autovesk}{1.00}
\pndef{idm.nas.gold2.autovesk.fine}{0.996}
\pndef{idm.nas.gold2.autovesk.n}{7}
\pndef{idm.nas.gold2.autovesk.lo}{0.98}
\pndef{idm.nas.gold2.autovesk.hi}{1.01}
\pndef{idm.nas.gold2.autovesk.win}{0}
\pndef{idm.nas.gold2.autovesk.tie}{7}
\pndef{idm.nas.gold2.autovesk.loss}{0}
\pndef{idm.nas.gold2.autovesk.bwin}{0}
\pndef{idm.nas.gold2.autovesk.btie}{6}
\pndef{idm.nas.gold2.autovesk.bloss}{1}
\pndef{sc.nas.gold2.autovesk-idiom}{1.11}
\pndef{sc.nas.gold2.autovesk-idiom.n}{7}
\pndef{idm.nas.gold2.thrm4-vs-llvm-slp}{0.98}
\pndef{idm.nas.gold2.thrm4-vs-llvm-slp.fine}{0.984}
\pndef{idm.nas.gold2.thrm4-vs-llvm-slp.n}{14}
\pndef{idm.nas.gold2.thrm4-vs-llvm-slp.lo}{0.97}
\pndef{idm.nas.gold2.thrm4-vs-llvm-slp.hi}{1.00}
\pndef{idm.vegen.gold2.top5}{\texttt{idct8\_partial}, \texttt{sbc\_analyze\_4}, \texttt{dot\_16x1x16\_uint8\_int8\_int32}, \texttt{dotprod\_int8x32}, \texttt{dotprod\_uint8x32}}
\pndef{idm.vegen.gold2.llvm-slp.changed}{1.46}
\pndef{idm.vegen.gold2.llvm-slp.changed.fine}{1.458}
\pndef{idm.vegen.gold2.llvm-slp.changed.n}{13}
\pndef{idm.vegen.gold2.llvm-slp.changed.lo}{1.10}
\pndef{idm.vegen.gold2.llvm-slp.changed.hi}{1.94}
\pndef{idm.vegen.gold2.llvm-slp.unchanged}{0.98}
\pndef{idm.vegen.gold2.llvm-slp.unchanged.fine}{0.984}
\pndef{idm.vegen.gold2.llvm-slp.unchanged.n}{22}
\pndef{idm.vegen.gold2.llvm-slp.unchanged.lo}{0.92}
\pndef{idm.vegen.gold2.llvm-slp.unchanged.hi}{1.04}
\pndef{idm.vegen.gold2.llvm-slp.wo5}{1.00}
\pndef{idm.vegen.gold2.llvm-slp.wo5.fine}{0.999}
\pndef{idm.vegen.gold2.llvm-slp.wo5.n}{30}
\pndef{idm.vegen.gold2.llvm-slp.wo5.lo}{0.92}
\pndef{idm.vegen.gold2.llvm-slp.wo5.hi}{1.08}
\pndef{idm.vegen.gold2.llvm-slp-thrm4.changed}{1.36}
\pndef{idm.vegen.gold2.llvm-slp-thrm4.changed.fine}{1.357}
\pndef{idm.vegen.gold2.llvm-slp-thrm4.changed.n}{13}
\pndef{idm.vegen.gold2.llvm-slp-thrm4.changed.lo}{1.05}
\pndef{idm.vegen.gold2.llvm-slp-thrm4.changed.hi}{1.75}
\pndef{idm.vegen.gold2.llvm-slp-thrm4.unchanged}{0.96}
\pndef{idm.vegen.gold2.llvm-slp-thrm4.unchanged.fine}{0.964}
\pndef{idm.vegen.gold2.llvm-slp-thrm4.unchanged.n}{22}
\pndef{idm.vegen.gold2.llvm-slp-thrm4.unchanged.lo}{0.88}
\pndef{idm.vegen.gold2.llvm-slp-thrm4.unchanged.hi}{1.03}
\pndef{idm.vegen.gold2.llvm-slp-thrm4.wo5}{0.98}
\pndef{idm.vegen.gold2.llvm-slp-thrm4.wo5.fine}{0.978}
\pndef{idm.vegen.gold2.llvm-slp-thrm4.wo5.n}{30}
\pndef{idm.vegen.gold2.llvm-slp-thrm4.wo5.lo}{0.89}
\pndef{idm.vegen.gold2.llvm-slp-thrm4.wo5.hi}{1.06}
\pndef{idm.vegen.gold2.llvm-slp.iso}{1.13}
\pndef{idm.vegen.gold2.llvm-slp.iso.fine}{1.130}
\pndef{idm.vegen.gold2.llvm-slp.iso.n}{35}
\pndef{idm.vegen.gold2.autovesk.idcode}{0.991}
\pndef{idm.vegen.gold2.autovesk.idcode.n}{22}
\pndef{idm.vegen.gold2.autovesk.idcode.p95x}{1.16}
\pndef{chg.gold2.n}{17}
\pndef{chg.gold2.faster}{14}
\pndef{chg.gold2.tied}{3}
\pndef{chg.gold2.slower}{0}
\pndef{chg.gold2.geo}{1.59}
\pndef{chg.gold2.geo.fine}{1.594}
\pndef{chg.gold2.autovesk.n}{4}
\pndef{chg.gold2.autovesk.faster}{3}
\pndef{chg.gold2.autovesk.tied}{1}
\pndef{chg.gold2.autovesk.slower}{0}
\pndef{chg.gold2.autovesk.geo}{1.16}
\pndef{chg.gold2.autovesk.geo.fine}{1.163}
\pndef{chg.gold2.vegen.n}{13}
\pndef{chg.gold2.vegen.faster}{11}
\pndef{chg.gold2.vegen.tied}{2}
\pndef{chg.gold2.vegen.slower}{0}
\pndef{chg.gold2.vegen.geo}{1.76}
\pndef{chg.gold2.vegen.geo.fine}{1.756}
\pndef{reg.idct4.gold2.vs-autovesk}{1.03}
\pndef{reg.idct4.gold2.vs-autovesk.fine}{1.026}
\pndef{reg.idct4.gold2.vs-llvm-slp}{0.59}
\pndef{reg.idct4.gold2.vs-llvm-slp.fine}{0.593}
\pndef{reg.idct4.gold2.vs-thrm4}{0.59}
\pndef{reg.idct4.gold2.vs-thrm4.fine}{0.593}
\pndef{reg.idct8.gold2.vs-autovesk}{0.99}
\pndef{reg.idct8.gold2.vs-autovesk.fine}{0.990}
\pndef{reg.idct8.gold2.vs-llvm-slp}{0.64}
\pndef{reg.idct8.gold2.vs-llvm-slp.fine}{0.640}
\pndef{reg.idct8.gold2.vs-thrm4}{0.64}
\pndef{reg.idct8.gold2.vs-thrm4.fine}{0.642}
\pndef{idc.gold2.total}{665}
\pndef{idc.gold2.below}{20}
\pndef{idc.gold2.below.min}{0.794}
\pndef{idc.gold2.below.max}{0.939}
\pndef{idc.gold2.above}{19}
\pndef{kv.g722-apply-qmf.gold2.autovesk-idiom}{1.65}
\pndef{kv.g722-apply-qmf.gold2.autovesk-idiom.vs-autovesk}{1.47}
\pndef{kv.g722-apply-qmf.gold2.autovesk-idiom.vs-thrm4}{1.65}
\pndef{kv.idct4.gold2.autovesk-idiom}{0.59}
\pndef{kv.idct4.gold2.autovesk-idiom.vs-autovesk}{1.03}
\pndef{kv.idct4.gold2.autovesk-idiom.vs-thrm4}{0.59}
\pndef{kv.idct8.gold2.autovesk-idiom}{0.64}
\pndef{kv.idct8.gold2.autovesk-idiom.vs-autovesk}{0.99}
\pndef{kv.idct8.gold2.autovesk-idiom.vs-thrm4}{0.64}
\pndef{kv.pmaddwd.gold2.autovesk-idiom}{1.00}
\pndef{kv.pmaddwd.gold2.autovesk-idiom.vs-autovesk}{3.18}
\pndef{kv.pmaddwd.gold2.autovesk-idiom.vs-thrm4}{1.01}
\pndef{kv.pmaddubs.gold2.autovesk-idiom}{0.98}
\pndef{kv.pmaddubs.gold2.autovesk-idiom.vs-autovesk}{6.07}
\pndef{kv.pmaddubs.gold2.autovesk-idiom.vs-thrm4}{0.98}
\pndef{kv.dotprod-int16x16.gold2.autovesk-idiom}{1.00}
\pndef{kv.dotprod-int16x16.gold2.autovesk-idiom.vs-autovesk}{1.25}
\pndef{kv.dotprod-int16x16.gold2.autovesk-idiom.vs-thrm4}{1.01}
\pndef{kv.dotprod-int32x8.gold2.autovesk-idiom}{1.43}
\pndef{kv.dotprod-int32x8.gold2.autovesk-idiom.vs-autovesk}{1.11}
\pndef{kv.dotprod-int32x8.gold2.autovesk-idiom.vs-thrm4}{1.21}
\pndef{kv.dot16x1x16.gold2.autovesk-idiom}{2.13}
\pndef{kv.dot16x1x16.gold2.autovesk-idiom.vs-autovesk}{2.77}
\pndef{kv.dot16x1x16.gold2.autovesk-idiom.vs-thrm4}{2.12}
\pndef{kv.idct8-partial.gold2.autovesk-idiom}{3.39}
\pndef{kv.idct8-partial.gold2.autovesk-idiom.vs-autovesk}{1.21}
\pndef{kv.idct8-partial.gold2.autovesk-idiom.vs-thrm4}{1.64}
\pndef{kv.chroma-const.gold2.autovesk-idiom}{1.58}
\pndef{kv.chroma-const.gold2.autovesk-idiom.vs-autovesk}{1.17}
\pndef{kv.chroma-const.gold2.autovesk-idiom.vs-thrm4}{1.50}
\pndef{kv.sbc-analyze-4.gold2.autovesk-idiom}{3.00}
\pndef{kv.sbc-analyze-4.gold2.autovesk-idiom.vs-autovesk}{2.06}
\pndef{kv.sbc-analyze-4.gold2.autovesk-idiom.vs-thrm4}{2.95}
\pndef{idm.thr.gold512}{1.10}
\pndef{idm.runs.gold512}{8}
\pndef{idm.vegen.gold512.llvm-slp}{1.10}
\pndef{idm.vegen.gold512.llvm-slp.fine}{1.105}
\pndef{idm.vegen.gold512.llvm-slp.n}{35}
\pndef{idm.vegen.gold512.llvm-slp.lo}{0.98}
\pndef{idm.vegen.gold512.llvm-slp.hi}{1.26}
\pndef{idm.vegen.gold512.llvm-slp.win}{10}
\pndef{idm.vegen.gold512.llvm-slp.tie}{15}
\pndef{idm.vegen.gold512.llvm-slp.loss}{10}
\pndef{idm.vegen.gold512.llvm-slp.bwin}{11}
\pndef{idm.vegen.gold512.llvm-slp.btie}{7}
\pndef{idm.vegen.gold512.llvm-slp.bloss}{17}
\pndef{idm.vegen.gold512.llvm-slp-thrm4}{1.11}
\pndef{idm.vegen.gold512.llvm-slp-thrm4.fine}{1.106}
\pndef{idm.vegen.gold512.llvm-slp-thrm4.n}{35}
\pndef{idm.vegen.gold512.llvm-slp-thrm4.lo}{0.99}
\pndef{idm.vegen.gold512.llvm-slp-thrm4.hi}{1.25}
\pndef{idm.vegen.gold512.llvm-slp-thrm4.win}{11}
\pndef{idm.vegen.gold512.llvm-slp-thrm4.tie}{13}
\pndef{idm.vegen.gold512.llvm-slp-thrm4.loss}{11}
\pndef{idm.vegen.gold512.llvm-slp-thrm4.bwin}{12}
\pndef{idm.vegen.gold512.llvm-slp-thrm4.btie}{7}
\pndef{idm.vegen.gold512.llvm-slp-thrm4.bloss}{16}
\pndef{idm.vegen.gold512.autovesk}{1.14}
\pndef{idm.vegen.gold512.autovesk.fine}{1.144}
\pndef{idm.vegen.gold512.autovesk.n}{35}
\pndef{idm.vegen.gold512.autovesk.lo}{1.04}
\pndef{idm.vegen.gold512.autovesk.hi}{1.28}
\pndef{idm.vegen.gold512.autovesk.win}{13}
\pndef{idm.vegen.gold512.autovesk.tie}{16}
\pndef{idm.vegen.gold512.autovesk.loss}{6}
\pndef{idm.vegen.gold512.autovesk.bwin}{15}
\pndef{idm.vegen.gold512.autovesk.btie}{11}
\pndef{idm.vegen.gold512.autovesk.bloss}{9}
\pndef{sc.vegen.gold512.autovesk-idiom}{2.25}
\pndef{sc.vegen.gold512.autovesk-idiom.n}{35}
\pndef{idm.vegen.gold512.thrm4-vs-llvm-slp}{1.00}
\pndef{idm.vegen.gold512.thrm4-vs-llvm-slp.fine}{0.996}
\pndef{idm.vegen.gold512.thrm4-vs-llvm-slp.n}{37}
\pndef{idm.vegen.gold512.thrm4-vs-llvm-slp.lo}{0.96}
\pndef{idm.vegen.gold512.thrm4-vs-llvm-slp.hi}{1.04}
\pndef{idm.red.gold512.llvm-slp}{1.06}
\pndef{idm.red.gold512.llvm-slp.fine}{1.058}
\pndef{idm.red.gold512.llvm-slp.n}{257}
\pndef{idm.red.gold512.llvm-slp.lo}{1.02}
\pndef{idm.red.gold512.llvm-slp.hi}{1.12}
\pndef{idm.red.gold512.llvm-slp.win}{65}
\pndef{idm.red.gold512.llvm-slp.tie}{173}
\pndef{idm.red.gold512.llvm-slp.loss}{19}
\pndef{idm.red.gold512.llvm-slp.bwin}{102}
\pndef{idm.red.gold512.llvm-slp.btie}{123}
\pndef{idm.red.gold512.llvm-slp.bloss}{32}
\pndef{idm.red.gold512.llvm-slp-thrm4}{1.06}
\pndef{idm.red.gold512.llvm-slp-thrm4.fine}{1.062}
\pndef{idm.red.gold512.llvm-slp-thrm4.n}{257}
\pndef{idm.red.gold512.llvm-slp-thrm4.lo}{1.02}
\pndef{idm.red.gold512.llvm-slp-thrm4.hi}{1.13}
\pndef{idm.red.gold512.llvm-slp-thrm4.win}{65}
\pndef{idm.red.gold512.llvm-slp-thrm4.tie}{175}
\pndef{idm.red.gold512.llvm-slp-thrm4.loss}{17}
\pndef{idm.red.gold512.llvm-slp-thrm4.bwin}{93}
\pndef{idm.red.gold512.llvm-slp-thrm4.btie}{140}
\pndef{idm.red.gold512.llvm-slp-thrm4.bloss}{24}
\pndef{idm.red.gold512.autovesk}{1.00}
\pndef{idm.red.gold512.autovesk.fine}{0.999}
\pndef{idm.red.gold512.autovesk.n}{257}
\pndef{idm.red.gold512.autovesk.lo}{1.00}
\pndef{idm.red.gold512.autovesk.hi}{1.00}
\pndef{idm.red.gold512.autovesk.win}{3}
\pndef{idm.red.gold512.autovesk.tie}{246}
\pndef{idm.red.gold512.autovesk.loss}{8}
\pndef{idm.red.gold512.autovesk.bwin}{15}
\pndef{idm.red.gold512.autovesk.btie}{222}
\pndef{idm.red.gold512.autovesk.bloss}{20}
\pndef{sc.red.gold512.autovesk-idiom}{5.30}
\pndef{sc.red.gold512.autovesk-idiom.n}{257}
\pndef{idm.red.gold512.thrm4-vs-llvm-slp}{1.00}
\pndef{idm.red.gold512.thrm4-vs-llvm-slp.fine}{0.997}
\pndef{idm.red.gold512.thrm4-vs-llvm-slp.n}{257}
\pndef{idm.red.gold512.thrm4-vs-llvm-slp.lo}{0.99}
\pndef{idm.red.gold512.thrm4-vs-llvm-slp.hi}{1.00}
\pndef{idm.rest.gold512.llvm-slp}{1.02}
\pndef{idm.rest.gold512.llvm-slp.fine}{1.018}
\pndef{idm.rest.gold512.llvm-slp.n}{390}
\pndef{idm.rest.gold512.llvm-slp.lo}{0.98}
\pndef{idm.rest.gold512.llvm-slp.hi}{1.06}
\pndef{idm.rest.gold512.llvm-slp.win}{80}
\pndef{idm.rest.gold512.llvm-slp.tie}{280}
\pndef{idm.rest.gold512.llvm-slp.loss}{30}
\pndef{idm.rest.gold512.llvm-slp.bwin}{94}
\pndef{idm.rest.gold512.llvm-slp.btie}{232}
\pndef{idm.rest.gold512.llvm-slp.bloss}{64}
\pndef{idm.rest.gold512.llvm-slp-thrm4}{1.02}
\pndef{idm.rest.gold512.llvm-slp-thrm4.fine}{1.018}
\pndef{idm.rest.gold512.llvm-slp-thrm4.n}{390}
\pndef{idm.rest.gold512.llvm-slp-thrm4.lo}{0.98}
\pndef{idm.rest.gold512.llvm-slp-thrm4.hi}{1.07}
\pndef{idm.rest.gold512.llvm-slp-thrm4.win}{73}
\pndef{idm.rest.gold512.llvm-slp-thrm4.tie}{283}
\pndef{idm.rest.gold512.llvm-slp-thrm4.loss}{34}
\pndef{idm.rest.gold512.llvm-slp-thrm4.bwin}{92}
\pndef{idm.rest.gold512.llvm-slp-thrm4.btie}{236}
\pndef{idm.rest.gold512.llvm-slp-thrm4.bloss}{62}
\pndef{idm.rest.gold512.autovesk}{1.02}
\pndef{idm.rest.gold512.autovesk.fine}{1.023}
\pndef{idm.rest.gold512.autovesk.n}{390}
\pndef{idm.rest.gold512.autovesk.lo}{1.00}
\pndef{idm.rest.gold512.autovesk.hi}{1.05}
\pndef{idm.rest.gold512.autovesk.win}{55}
\pndef{idm.rest.gold512.autovesk.tie}{324}
\pndef{idm.rest.gold512.autovesk.loss}{11}
\pndef{idm.rest.gold512.autovesk.bwin}{63}
\pndef{idm.rest.gold512.autovesk.btie}{304}
\pndef{idm.rest.gold512.autovesk.bloss}{23}
\pndef{sc.rest.gold512.autovesk-idiom}{2.49}
\pndef{sc.rest.gold512.autovesk-idiom.n}{390}
\pndef{idm.rest.gold512.thrm4-vs-llvm-slp}{1.00}
\pndef{idm.rest.gold512.thrm4-vs-llvm-slp.fine}{1.000}
\pndef{idm.rest.gold512.thrm4-vs-llvm-slp.n}{390}
\pndef{idm.rest.gold512.thrm4-vs-llvm-slp.lo}{1.00}
\pndef{idm.rest.gold512.thrm4-vs-llvm-slp.hi}{1.00}
\pndef{idm.avset.gold512.llvm-slp}{1.03}
\pndef{idm.avset.gold512.llvm-slp.fine}{1.034}
\pndef{idm.avset.gold512.llvm-slp.n}{647}
\pndef{idm.avset.gold512.llvm-slp.lo}{1.00}
\pndef{idm.avset.gold512.llvm-slp.hi}{1.07}
\pndef{idm.avset.gold512.llvm-slp.win}{145}
\pndef{idm.avset.gold512.llvm-slp.tie}{453}
\pndef{idm.avset.gold512.llvm-slp.loss}{49}
\pndef{idm.avset.gold512.llvm-slp.bwin}{196}
\pndef{idm.avset.gold512.llvm-slp.btie}{355}
\pndef{idm.avset.gold512.llvm-slp.bloss}{96}
\pndef{idm.avset.gold512.llvm-slp-thrm4}{1.04}
\pndef{idm.avset.gold512.llvm-slp-thrm4.fine}{1.035}
\pndef{idm.avset.gold512.llvm-slp-thrm4.n}{647}
\pndef{idm.avset.gold512.llvm-slp-thrm4.lo}{1.01}
\pndef{idm.avset.gold512.llvm-slp-thrm4.hi}{1.07}
\pndef{idm.avset.gold512.llvm-slp-thrm4.win}{138}
\pndef{idm.avset.gold512.llvm-slp-thrm4.tie}{458}
\pndef{idm.avset.gold512.llvm-slp-thrm4.loss}{51}
\pndef{idm.avset.gold512.llvm-slp-thrm4.bwin}{185}
\pndef{idm.avset.gold512.llvm-slp-thrm4.btie}{376}
\pndef{idm.avset.gold512.llvm-slp-thrm4.bloss}{86}
\pndef{idm.avset.gold512.autovesk}{1.01}
\pndef{idm.avset.gold512.autovesk.fine}{1.014}
\pndef{idm.avset.gold512.autovesk.n}{647}
\pndef{idm.avset.gold512.autovesk.lo}{1.00}
\pndef{idm.avset.gold512.autovesk.hi}{1.03}
\pndef{idm.avset.gold512.autovesk.win}{58}
\pndef{idm.avset.gold512.autovesk.tie}{570}
\pndef{idm.avset.gold512.autovesk.loss}{19}
\pndef{idm.avset.gold512.autovesk.bwin}{78}
\pndef{idm.avset.gold512.autovesk.btie}{526}
\pndef{idm.avset.gold512.autovesk.bloss}{43}
\pndef{sc.avset.gold512.autovesk-idiom}{3.36}
\pndef{sc.avset.gold512.autovesk-idiom.n}{647}
\pndef{idm.avset.gold512.thrm4-vs-llvm-slp}{1.00}
\pndef{idm.avset.gold512.thrm4-vs-llvm-slp.fine}{0.999}
\pndef{idm.avset.gold512.thrm4-vs-llvm-slp.n}{647}
\pndef{idm.avset.gold512.thrm4-vs-llvm-slp.lo}{1.00}
\pndef{idm.avset.gold512.thrm4-vs-llvm-slp.hi}{1.00}
\pndef{idm.nas.gold512.llvm-slp}{1.02}
\pndef{idm.nas.gold512.llvm-slp.fine}{1.024}
\pndef{idm.nas.gold512.llvm-slp.n}{7}
\pndef{idm.nas.gold512.llvm-slp.lo}{1.00}
\pndef{idm.nas.gold512.llvm-slp.hi}{1.06}
\pndef{idm.nas.gold512.llvm-slp.win}{1}
\pndef{idm.nas.gold512.llvm-slp.tie}{6}
\pndef{idm.nas.gold512.llvm-slp.loss}{0}
\pndef{idm.nas.gold512.llvm-slp.bwin}{2}
\pndef{idm.nas.gold512.llvm-slp.btie}{5}
\pndef{idm.nas.gold512.llvm-slp.bloss}{0}
\pndef{idm.nas.gold512.llvm-slp-thrm4}{1.03}
\pndef{idm.nas.gold512.llvm-slp-thrm4.fine}{1.027}
\pndef{idm.nas.gold512.llvm-slp-thrm4.n}{7}
\pndef{idm.nas.gold512.llvm-slp-thrm4.lo}{1.01}
\pndef{idm.nas.gold512.llvm-slp-thrm4.hi}{1.04}
\pndef{idm.nas.gold512.llvm-slp-thrm4.win}{0}
\pndef{idm.nas.gold512.llvm-slp-thrm4.tie}{7}
\pndef{idm.nas.gold512.llvm-slp-thrm4.loss}{0}
\pndef{idm.nas.gold512.llvm-slp-thrm4.bwin}{2}
\pndef{idm.nas.gold512.llvm-slp-thrm4.btie}{5}
\pndef{idm.nas.gold512.llvm-slp-thrm4.bloss}{0}
\pndef{idm.nas.gold512.autovesk}{1.01}
\pndef{idm.nas.gold512.autovesk.fine}{1.012}
\pndef{idm.nas.gold512.autovesk.n}{7}
\pndef{idm.nas.gold512.autovesk.lo}{1.00}
\pndef{idm.nas.gold512.autovesk.hi}{1.03}
\pndef{idm.nas.gold512.autovesk.win}{0}
\pndef{idm.nas.gold512.autovesk.tie}{7}
\pndef{idm.nas.gold512.autovesk.loss}{0}
\pndef{idm.nas.gold512.autovesk.bwin}{1}
\pndef{idm.nas.gold512.autovesk.btie}{6}
\pndef{idm.nas.gold512.autovesk.bloss}{0}
\pndef{sc.nas.gold512.autovesk-idiom}{1.03}
\pndef{sc.nas.gold512.autovesk-idiom.n}{7}
\pndef{idm.nas.gold512.thrm4-vs-llvm-slp}{0.99}
\pndef{idm.nas.gold512.thrm4-vs-llvm-slp.fine}{0.991}
\pndef{idm.nas.gold512.thrm4-vs-llvm-slp.n}{14}
\pndef{idm.nas.gold512.thrm4-vs-llvm-slp.lo}{0.98}
\pndef{idm.nas.gold512.thrm4-vs-llvm-slp.hi}{1.00}
\pndef{idm.vegen.gold512.top5}{\texttt{sbc\_analyze\_4}, \texttt{idct8\_partial}, \texttt{dotprod\_int8x32}, \texttt{dotprod\_uint8x32}, \texttt{hadd\_i16}}
\pndef{idm.vegen.gold512.llvm-slp.changed}{1.48}
\pndef{idm.vegen.gold512.llvm-slp.changed.fine}{1.479}
\pndef{idm.vegen.gold512.llvm-slp.changed.n}{13}
\pndef{idm.vegen.gold512.llvm-slp.changed.lo}{1.18}
\pndef{idm.vegen.gold512.llvm-slp.changed.hi}{1.87}
\pndef{idm.vegen.gold512.llvm-slp.unchanged}{0.93}
\pndef{idm.vegen.gold512.llvm-slp.unchanged.fine}{0.930}
\pndef{idm.vegen.gold512.llvm-slp.unchanged.n}{22}
\pndef{idm.vegen.gold512.llvm-slp.unchanged.lo}{0.85}
\pndef{idm.vegen.gold512.llvm-slp.unchanged.hi}{1.02}
\pndef{idm.vegen.gold512.llvm-slp.wo5}{0.96}
\pndef{idm.vegen.gold512.llvm-slp.wo5.fine}{0.962}
\pndef{idm.vegen.gold512.llvm-slp.wo5.n}{30}
\pndef{idm.vegen.gold512.llvm-slp.wo5.lo}{0.90}
\pndef{idm.vegen.gold512.llvm-slp.wo5.hi}{1.04}
\pndef{idm.vegen.gold512.llvm-slp-thrm4.changed}{1.42}
\pndef{idm.vegen.gold512.llvm-slp-thrm4.changed.fine}{1.416}
\pndef{idm.vegen.gold512.llvm-slp-thrm4.changed.n}{13}
\pndef{idm.vegen.gold512.llvm-slp-thrm4.changed.lo}{1.14}
\pndef{idm.vegen.gold512.llvm-slp-thrm4.changed.hi}{1.79}
\pndef{idm.vegen.gold512.llvm-slp-thrm4.unchanged}{0.96}
\pndef{idm.vegen.gold512.llvm-slp-thrm4.unchanged.fine}{0.956}
\pndef{idm.vegen.gold512.llvm-slp-thrm4.unchanged.n}{22}
\pndef{idm.vegen.gold512.llvm-slp-thrm4.unchanged.lo}{0.87}
\pndef{idm.vegen.gold512.llvm-slp-thrm4.unchanged.hi}{1.06}
\pndef{idm.vegen.gold512.llvm-slp-thrm4.wo5}{0.98}
\pndef{idm.vegen.gold512.llvm-slp-thrm4.wo5.fine}{0.982}
\pndef{idm.vegen.gold512.llvm-slp-thrm4.wo5.n}{30}
\pndef{idm.vegen.gold512.llvm-slp-thrm4.wo5.lo}{0.91}
\pndef{idm.vegen.gold512.llvm-slp-thrm4.wo5.hi}{1.06}
\pndef{idm.vegen.gold512.llvm-slp.iso}{1.05}
\pndef{idm.vegen.gold512.llvm-slp.iso.fine}{1.046}
\pndef{idm.vegen.gold512.llvm-slp.iso.n}{35}
\pndef{idm.vegen.gold512.autovesk.idcode}{0.962}
\pndef{idm.vegen.gold512.autovesk.idcode.n}{22}
\pndef{idm.vegen.gold512.autovesk.idcode.p95x}{1.16}
\pndef{chg.gold512.n}{93}
\pndef{chg.gold512.faster}{63}
\pndef{chg.gold512.tied}{28}
\pndef{chg.gold512.slower}{2}
\pndef{chg.gold512.geo}{1.20}
\pndef{chg.gold512.geo.fine}{1.200}
\pndef{chg.gold512.autovesk.n}{80}
\pndef{chg.gold512.autovesk.faster}{51}
\pndef{chg.gold512.autovesk.tied}{27}
\pndef{chg.gold512.autovesk.slower}{2}
\pndef{chg.gold512.autovesk.geo}{1.15}
\pndef{chg.gold512.autovesk.geo.fine}{1.153}
\pndef{chg.gold512.vegen.n}{13}
\pndef{chg.gold512.vegen.faster}{12}
\pndef{chg.gold512.vegen.tied}{1}
\pndef{chg.gold512.vegen.slower}{0}
\pndef{chg.gold512.vegen.geo}{1.53}
\pndef{chg.gold512.vegen.geo.fine}{1.533}
\pndef{reg.setck-nn-rn-add-n108.gold512.vs-autovesk}{1.01}
\pndef{reg.setck-nn-rn-add-n108.gold512.vs-autovesk.fine}{1.012}
\pndef{reg.setck-nn-rn-add-n108.gold512.vs-llvm-slp}{0.89}
\pndef{reg.setck-nn-rn-add-n108.gold512.vs-llvm-slp.fine}{0.892}
\pndef{reg.setck-nn-rn-add-n108.gold512.vs-thrm4}{0.88}
\pndef{reg.setck-nn-rn-add-n108.gold512.vs-thrm4.fine}{0.876}
\pndef{reg.setck-rn1-1-add-n100.gold512.vs-autovesk}{0.98}
\pndef{reg.setck-rn1-1-add-n100.gold512.vs-autovesk.fine}{0.977}
\pndef{reg.setck-rn1-1-add-n100.gold512.vs-llvm-slp}{0.86}
\pndef{reg.setck-rn1-1-add-n100.gold512.vs-llvm-slp.fine}{0.863}
\pndef{reg.setck-rn1-1-add-n100.gold512.vs-thrm4}{0.85}
\pndef{reg.setck-rn1-1-add-n100.gold512.vs-thrm4.fine}{0.853}
\pndef{reg.setck-rn1-n-add-n68.gold512.vs-autovesk}{1.27}
\pndef{reg.setck-rn1-n-add-n68.gold512.vs-autovesk.fine}{1.268}
\pndef{reg.setck-rn1-n-add-n68.gold512.vs-llvm-slp}{0.77}
\pndef{reg.setck-rn1-n-add-n68.gold512.vs-llvm-slp.fine}{0.775}
\pndef{reg.setck-rn1-n-add-n68.gold512.vs-thrm4}{0.78}
\pndef{reg.setck-rn1-n-add-n68.gold512.vs-thrm4.fine}{0.782}
\pndef{reg.setck-rn1-n-mul-n44.gold512.vs-autovesk}{1.16}
\pndef{reg.setck-rn1-n-mul-n44.gold512.vs-autovesk.fine}{1.161}
\pndef{reg.setck-rn1-n-mul-n44.gold512.vs-llvm-slp}{0.84}
\pndef{reg.setck-rn1-n-mul-n44.gold512.vs-llvm-slp.fine}{0.842}
\pndef{reg.setck-rn1-n-mul-n44.gold512.vs-thrm4}{0.83}
\pndef{reg.setck-rn1-n-mul-n44.gold512.vs-thrm4.fine}{0.832}
\pndef{reg.setck-rn1-n-mul-n68.gold512.vs-autovesk}{1.20}
\pndef{reg.setck-rn1-n-mul-n68.gold512.vs-autovesk.fine}{1.198}
\pndef{reg.setck-rn1-n-mul-n68.gold512.vs-llvm-slp}{0.75}
\pndef{reg.setck-rn1-n-mul-n68.gold512.vs-llvm-slp.fine}{0.753}
\pndef{reg.setck-rn1-n-mul-n68.gold512.vs-thrm4}{0.73}
\pndef{reg.setck-rn1-n-mul-n68.gold512.vs-thrm4.fine}{0.734}
\pndef{reg.setck-rnn-n-add-n20.gold512.vs-autovesk}{0.86}
\pndef{reg.setck-rnn-n-add-n20.gold512.vs-autovesk.fine}{0.860}
\pndef{reg.setck-rnn-n-add-n20.gold512.vs-llvm-slp}{0.82}
\pndef{reg.setck-rnn-n-add-n20.gold512.vs-llvm-slp.fine}{0.824}
\pndef{reg.setck-rnn-n-add-n20.gold512.vs-thrm4}{0.83}
\pndef{reg.setck-rnn-n-add-n20.gold512.vs-thrm4.fine}{0.828}
\pndef{reg.setck-rnn-n-mul-n20.gold512.vs-autovesk}{0.86}
\pndef{reg.setck-rnn-n-mul-n20.gold512.vs-autovesk.fine}{0.860}
\pndef{reg.setck-rnn-n-mul-n20.gold512.vs-llvm-slp}{0.87}
\pndef{reg.setck-rnn-n-mul-n20.gold512.vs-llvm-slp.fine}{0.873}
\pndef{reg.setck-rnn-n-mul-n20.gold512.vs-thrm4}{0.80}
\pndef{reg.setck-rnn-n-mul-n20.gold512.vs-thrm4.fine}{0.799}
\pndef{idc.gold512.total}{589}
\pndef{idc.gold512.below}{23}
\pndef{idc.gold512.below.min}{0.790}
\pndef{idc.gold512.below.max}{0.907}
\pndef{idc.gold512.above}{8}
\pndef{kv.g722-apply-qmf.gold512.autovesk-idiom}{1.03}
\pndef{kv.g722-apply-qmf.gold512.autovesk-idiom.vs-autovesk}{1.25}
\pndef{kv.g722-apply-qmf.gold512.autovesk-idiom.vs-thrm4}{1.04}
\pndef{kv.idct4.gold512.autovesk-idiom}{1.58}
\pndef{kv.idct4.gold512.autovesk-idiom.vs-autovesk}{1.48}
\pndef{kv.idct4.gold512.autovesk-idiom.vs-thrm4}{1.58}
\pndef{kv.idct8.gold512.autovesk-idiom}{0.99}
\pndef{kv.idct8.gold512.autovesk-idiom.vs-autovesk}{1.10}
\pndef{kv.idct8.gold512.autovesk-idiom.vs-thrm4}{0.98}
\pndef{kv.pmaddwd.gold512.autovesk-idiom}{1.02}
\pndef{kv.pmaddwd.gold512.autovesk-idiom.vs-autovesk}{2.65}
\pndef{kv.pmaddwd.gold512.autovesk-idiom.vs-thrm4}{1.03}
\pndef{kv.pmaddubs.gold512.autovesk-idiom}{0.92}
\pndef{kv.pmaddubs.gold512.autovesk-idiom.vs-autovesk}{3.84}
\pndef{kv.pmaddubs.gold512.autovesk-idiom.vs-thrm4}{0.93}
\pndef{kv.dotprod-int16x16.gold512.autovesk-idiom}{0.95}
\pndef{kv.dotprod-int16x16.gold512.autovesk-idiom.vs-autovesk}{1.14}
\pndef{kv.dotprod-int16x16.gold512.autovesk-idiom.vs-thrm4}{0.96}
\pndef{kv.dotprod-int32x8.gold512.autovesk-idiom}{0.98}
\pndef{kv.dotprod-int32x8.gold512.autovesk-idiom.vs-autovesk}{1.11}
\pndef{kv.dotprod-int32x8.gold512.autovesk-idiom.vs-thrm4}{0.91}
\pndef{kv.dot16x1x16.gold512.autovesk-idiom}{1.32}
\pndef{kv.dot16x1x16.gold512.autovesk-idiom.vs-autovesk}{1.80}
\pndef{kv.dot16x1x16.gold512.autovesk-idiom.vs-thrm4}{1.35}
\pndef{kv.idct8-partial.gold512.autovesk-idiom}{3.04}
\pndef{kv.idct8-partial.gold512.autovesk-idiom.vs-autovesk}{1.28}
\pndef{kv.idct8-partial.gold512.autovesk-idiom.vs-thrm4}{1.84}
\pndef{kv.chroma-const.gold512.autovesk-idiom}{1.54}
\pndef{kv.chroma-const.gold512.autovesk-idiom.vs-autovesk}{1.35}
\pndef{kv.chroma-const.gold512.autovesk-idiom.vs-thrm4}{1.55}
\pndef{kv.sbc-analyze-4.gold512.autovesk-idiom}{3.31}
\pndef{kv.sbc-analyze-4.gold512.autovesk-idiom.vs-autovesk}{1.85}
\pndef{kv.sbc-analyze-4.gold512.autovesk-idiom.vs-thrm4}{3.23}
\pndef{idm.thr.zen2}{1.10}
\pndef{idm.runs.zen2}{4}
\pndef{idm.vegen.zen2.llvm-slp}{1.08}
\pndef{idm.vegen.zen2.llvm-slp.fine}{1.083}
\pndef{idm.vegen.zen2.llvm-slp.n}{35}
\pndef{idm.vegen.zen2.llvm-slp.lo}{0.96}
\pndef{idm.vegen.zen2.llvm-slp.hi}{1.23}
\pndef{idm.vegen.zen2.llvm-slp.win}{10}
\pndef{idm.vegen.zen2.llvm-slp.tie}{17}
\pndef{idm.vegen.zen2.llvm-slp.loss}{8}
\pndef{idm.vegen.zen2.llvm-slp.bwin}{14}
\pndef{idm.vegen.zen2.llvm-slp.btie}{13}
\pndef{idm.vegen.zen2.llvm-slp.bloss}{8}
\pndef{idm.vegen.zen2.llvm-slp-thrm4}{1.04}
\pndef{idm.vegen.zen2.llvm-slp-thrm4.fine}{1.038}
\pndef{idm.vegen.zen2.llvm-slp-thrm4.n}{35}
\pndef{idm.vegen.zen2.llvm-slp-thrm4.lo}{0.93}
\pndef{idm.vegen.zen2.llvm-slp-thrm4.hi}{1.15}
\pndef{idm.vegen.zen2.llvm-slp-thrm4.win}{10}
\pndef{idm.vegen.zen2.llvm-slp-thrm4.tie}{21}
\pndef{idm.vegen.zen2.llvm-slp-thrm4.loss}{4}
\pndef{idm.vegen.zen2.llvm-slp-thrm4.bwin}{10}
\pndef{idm.vegen.zen2.llvm-slp-thrm4.btie}{19}
\pndef{idm.vegen.zen2.llvm-slp-thrm4.bloss}{6}
\pndef{idm.vegen.zen2.autovesk}{1.23}
\pndef{idm.vegen.zen2.autovesk.fine}{1.225}
\pndef{idm.vegen.zen2.autovesk.n}{35}
\pndef{idm.vegen.zen2.autovesk.lo}{1.07}
\pndef{idm.vegen.zen2.autovesk.hi}{1.44}
\pndef{idm.vegen.zen2.autovesk.win}{14}
\pndef{idm.vegen.zen2.autovesk.tie}{17}
\pndef{idm.vegen.zen2.autovesk.loss}{4}
\pndef{idm.vegen.zen2.autovesk.bwin}{15}
\pndef{idm.vegen.zen2.autovesk.btie}{16}
\pndef{idm.vegen.zen2.autovesk.bloss}{4}
\pndef{sc.vegen.zen2.autovesk-idiom}{2.71}
\pndef{sc.vegen.zen2.autovesk-idiom.n}{35}
\pndef{idm.vegen.zen2.thrm4-vs-llvm-slp}{1.04}
\pndef{idm.vegen.zen2.thrm4-vs-llvm-slp.fine}{1.039}
\pndef{idm.vegen.zen2.thrm4-vs-llvm-slp.n}{37}
\pndef{idm.vegen.zen2.thrm4-vs-llvm-slp.lo}{0.98}
\pndef{idm.vegen.zen2.thrm4-vs-llvm-slp.hi}{1.11}
\pndef{idm.red.zen2.llvm-slp}{1.02}
\pndef{idm.red.zen2.llvm-slp.fine}{1.021}
\pndef{idm.red.zen2.llvm-slp.n}{257}
\pndef{idm.red.zen2.llvm-slp.lo}{0.99}
\pndef{idm.red.zen2.llvm-slp.hi}{1.07}
\pndef{idm.red.zen2.llvm-slp.win}{43}
\pndef{idm.red.zen2.llvm-slp.tie}{183}
\pndef{idm.red.zen2.llvm-slp.loss}{31}
\pndef{idm.red.zen2.llvm-slp.bwin}{70}
\pndef{idm.red.zen2.llvm-slp.btie}{141}
\pndef{idm.red.zen2.llvm-slp.bloss}{46}
\pndef{idm.red.zen2.llvm-slp-thrm4}{1.02}
\pndef{idm.red.zen2.llvm-slp-thrm4.fine}{1.016}
\pndef{idm.red.zen2.llvm-slp-thrm4.n}{257}
\pndef{idm.red.zen2.llvm-slp-thrm4.lo}{0.98}
\pndef{idm.red.zen2.llvm-slp-thrm4.hi}{1.06}
\pndef{idm.red.zen2.llvm-slp-thrm4.win}{35}
\pndef{idm.red.zen2.llvm-slp-thrm4.tie}{192}
\pndef{idm.red.zen2.llvm-slp-thrm4.loss}{30}
\pndef{idm.red.zen2.llvm-slp-thrm4.bwin}{61}
\pndef{idm.red.zen2.llvm-slp-thrm4.btie}{151}
\pndef{idm.red.zen2.llvm-slp-thrm4.bloss}{45}
\pndef{idm.red.zen2.autovesk}{1.01}
\pndef{idm.red.zen2.autovesk.fine}{1.011}
\pndef{idm.red.zen2.autovesk.n}{257}
\pndef{idm.red.zen2.autovesk.lo}{1.01}
\pndef{idm.red.zen2.autovesk.hi}{1.02}
\pndef{idm.red.zen2.autovesk.win}{18}
\pndef{idm.red.zen2.autovesk.tie}{235}
\pndef{idm.red.zen2.autovesk.loss}{4}
\pndef{idm.red.zen2.autovesk.bwin}{27}
\pndef{idm.red.zen2.autovesk.btie}{225}
\pndef{idm.red.zen2.autovesk.bloss}{5}
\pndef{sc.red.zen2.autovesk-idiom}{4.95}
\pndef{sc.red.zen2.autovesk-idiom.n}{257}
\pndef{idm.red.zen2.thrm4-vs-llvm-slp}{1.01}
\pndef{idm.red.zen2.thrm4-vs-llvm-slp.fine}{1.005}
\pndef{idm.red.zen2.thrm4-vs-llvm-slp.n}{257}
\pndef{idm.red.zen2.thrm4-vs-llvm-slp.lo}{1.00}
\pndef{idm.red.zen2.thrm4-vs-llvm-slp.hi}{1.01}
\pndef{idm.rest.zen2.llvm-slp}{1.02}
\pndef{idm.rest.zen2.llvm-slp.fine}{1.018}
\pndef{idm.rest.zen2.llvm-slp.n}{390}
\pndef{idm.rest.zen2.llvm-slp.lo}{0.99}
\pndef{idm.rest.zen2.llvm-slp.hi}{1.05}
\pndef{idm.rest.zen2.llvm-slp.win}{50}
\pndef{idm.rest.zen2.llvm-slp.tie}{314}
\pndef{idm.rest.zen2.llvm-slp.loss}{26}
\pndef{idm.rest.zen2.llvm-slp.bwin}{98}
\pndef{idm.rest.zen2.llvm-slp.btie}{251}
\pndef{idm.rest.zen2.llvm-slp.bloss}{41}
\pndef{idm.rest.zen2.llvm-slp-thrm4}{1.02}
\pndef{idm.rest.zen2.llvm-slp-thrm4.fine}{1.021}
\pndef{idm.rest.zen2.llvm-slp-thrm4.n}{390}
\pndef{idm.rest.zen2.llvm-slp-thrm4.lo}{1.00}
\pndef{idm.rest.zen2.llvm-slp-thrm4.hi}{1.05}
\pndef{idm.rest.zen2.llvm-slp-thrm4.win}{54}
\pndef{idm.rest.zen2.llvm-slp-thrm4.tie}{313}
\pndef{idm.rest.zen2.llvm-slp-thrm4.loss}{23}
\pndef{idm.rest.zen2.llvm-slp-thrm4.bwin}{96}
\pndef{idm.rest.zen2.llvm-slp-thrm4.btie}{255}
\pndef{idm.rest.zen2.llvm-slp-thrm4.bloss}{39}
\pndef{idm.rest.zen2.autovesk}{1.00}
\pndef{idm.rest.zen2.autovesk.fine}{1.000}
\pndef{idm.rest.zen2.autovesk.n}{390}
\pndef{idm.rest.zen2.autovesk.lo}{1.00}
\pndef{idm.rest.zen2.autovesk.hi}{1.01}
\pndef{idm.rest.zen2.autovesk.win}{10}
\pndef{idm.rest.zen2.autovesk.tie}{375}
\pndef{idm.rest.zen2.autovesk.loss}{5}
\pndef{idm.rest.zen2.autovesk.bwin}{14}
\pndef{idm.rest.zen2.autovesk.btie}{366}
\pndef{idm.rest.zen2.autovesk.bloss}{10}
\pndef{sc.rest.zen2.autovesk-idiom}{2.19}
\pndef{sc.rest.zen2.autovesk-idiom.n}{390}
\pndef{idm.rest.zen2.thrm4-vs-llvm-slp}{1.00}
\pndef{idm.rest.zen2.thrm4-vs-llvm-slp.fine}{0.997}
\pndef{idm.rest.zen2.thrm4-vs-llvm-slp.n}{390}
\pndef{idm.rest.zen2.thrm4-vs-llvm-slp.lo}{0.99}
\pndef{idm.rest.zen2.thrm4-vs-llvm-slp.hi}{1.00}
\pndef{idm.avset.zen2.llvm-slp}{1.02}
\pndef{idm.avset.zen2.llvm-slp.fine}{1.019}
\pndef{idm.avset.zen2.llvm-slp.n}{647}
\pndef{idm.avset.zen2.llvm-slp.lo}{1.00}
\pndef{idm.avset.zen2.llvm-slp.hi}{1.04}
\pndef{idm.avset.zen2.llvm-slp.win}{93}
\pndef{idm.avset.zen2.llvm-slp.tie}{497}
\pndef{idm.avset.zen2.llvm-slp.loss}{57}
\pndef{idm.avset.zen2.llvm-slp.bwin}{168}
\pndef{idm.avset.zen2.llvm-slp.btie}{392}
\pndef{idm.avset.zen2.llvm-slp.bloss}{87}
\pndef{idm.avset.zen2.llvm-slp-thrm4}{1.02}
\pndef{idm.avset.zen2.llvm-slp-thrm4.fine}{1.019}
\pndef{idm.avset.zen2.llvm-slp-thrm4.n}{647}
\pndef{idm.avset.zen2.llvm-slp-thrm4.lo}{1.00}
\pndef{idm.avset.zen2.llvm-slp-thrm4.hi}{1.04}
\pndef{idm.avset.zen2.llvm-slp-thrm4.win}{89}
\pndef{idm.avset.zen2.llvm-slp-thrm4.tie}{505}
\pndef{idm.avset.zen2.llvm-slp-thrm4.loss}{53}
\pndef{idm.avset.zen2.llvm-slp-thrm4.bwin}{157}
\pndef{idm.avset.zen2.llvm-slp-thrm4.btie}{406}
\pndef{idm.avset.zen2.llvm-slp-thrm4.bloss}{84}
\pndef{idm.avset.zen2.autovesk}{1.00}
\pndef{idm.avset.zen2.autovesk.fine}{1.005}
\pndef{idm.avset.zen2.autovesk.n}{647}
\pndef{idm.avset.zen2.autovesk.lo}{1.00}
\pndef{idm.avset.zen2.autovesk.hi}{1.01}
\pndef{idm.avset.zen2.autovesk.win}{28}
\pndef{idm.avset.zen2.autovesk.tie}{610}
\pndef{idm.avset.zen2.autovesk.loss}{9}
\pndef{idm.avset.zen2.autovesk.bwin}{41}
\pndef{idm.avset.zen2.autovesk.btie}{591}
\pndef{idm.avset.zen2.autovesk.bloss}{15}
\pndef{sc.avset.zen2.autovesk-idiom}{3.03}
\pndef{sc.avset.zen2.autovesk-idiom.n}{647}
\pndef{idm.avset.zen2.thrm4-vs-llvm-slp}{1.00}
\pndef{idm.avset.zen2.thrm4-vs-llvm-slp.fine}{1.000}
\pndef{idm.avset.zen2.thrm4-vs-llvm-slp.n}{647}
\pndef{idm.avset.zen2.thrm4-vs-llvm-slp.lo}{1.00}
\pndef{idm.avset.zen2.thrm4-vs-llvm-slp.hi}{1.00}
\pndef{idm.nas.zen2.llvm-slp}{1.02}
\pndef{idm.nas.zen2.llvm-slp.fine}{1.020}
\pndef{idm.nas.zen2.llvm-slp.n}{7}
\pndef{idm.nas.zen2.llvm-slp.lo}{1.00}
\pndef{idm.nas.zen2.llvm-slp.hi}{1.06}
\pndef{idm.nas.zen2.llvm-slp.win}{1}
\pndef{idm.nas.zen2.llvm-slp.tie}{6}
\pndef{idm.nas.zen2.llvm-slp.loss}{0}
\pndef{idm.nas.zen2.llvm-slp.bwin}{1}
\pndef{idm.nas.zen2.llvm-slp.btie}{6}
\pndef{idm.nas.zen2.llvm-slp.bloss}{0}
\pndef{idm.nas.zen2.llvm-slp-thrm4}{1.05}
\pndef{idm.nas.zen2.llvm-slp-thrm4.fine}{1.051}
\pndef{idm.nas.zen2.llvm-slp-thrm4.n}{7}
\pndef{idm.nas.zen2.llvm-slp-thrm4.lo}{1.02}
\pndef{idm.nas.zen2.llvm-slp-thrm4.hi}{1.09}
\pndef{idm.nas.zen2.llvm-slp-thrm4.win}{2}
\pndef{idm.nas.zen2.llvm-slp-thrm4.tie}{5}
\pndef{idm.nas.zen2.llvm-slp-thrm4.loss}{0}
\pndef{idm.nas.zen2.llvm-slp-thrm4.bwin}{3}
\pndef{idm.nas.zen2.llvm-slp-thrm4.btie}{4}
\pndef{idm.nas.zen2.llvm-slp-thrm4.bloss}{0}
\pndef{idm.nas.zen2.autovesk}{1.01}
\pndef{idm.nas.zen2.autovesk.fine}{1.014}
\pndef{idm.nas.zen2.autovesk.n}{7}
\pndef{idm.nas.zen2.autovesk.lo}{1.00}
\pndef{idm.nas.zen2.autovesk.hi}{1.04}
\pndef{idm.nas.zen2.autovesk.win}{0}
\pndef{idm.nas.zen2.autovesk.tie}{7}
\pndef{idm.nas.zen2.autovesk.loss}{0}
\pndef{idm.nas.zen2.autovesk.bwin}{1}
\pndef{idm.nas.zen2.autovesk.btie}{6}
\pndef{idm.nas.zen2.autovesk.bloss}{0}
\pndef{sc.nas.zen2.autovesk-idiom}{1.20}
\pndef{sc.nas.zen2.autovesk-idiom.n}{7}
\pndef{idm.nas.zen2.thrm4-vs-llvm-slp}{0.97}
\pndef{idm.nas.zen2.thrm4-vs-llvm-slp.fine}{0.969}
\pndef{idm.nas.zen2.thrm4-vs-llvm-slp.n}{14}
\pndef{idm.nas.zen2.thrm4-vs-llvm-slp.lo}{0.95}
\pndef{idm.nas.zen2.thrm4-vs-llvm-slp.hi}{0.99}
\pndef{idm.vegen.zen2.top5}{\texttt{idct8\_partial}, \texttt{dotprod\_int8x32}, \texttt{dotprod\_uint8x32}, \texttt{dot\_16x1x16\_uint8\_int8\_int32}, \texttt{chroma\_const}}
\pndef{idm.vegen.zen2.llvm-slp.changed}{1.30}
\pndef{idm.vegen.zen2.llvm-slp.changed.fine}{1.304}
\pndef{idm.vegen.zen2.llvm-slp.changed.n}{13}
\pndef{idm.vegen.zen2.llvm-slp.changed.lo}{1.01}
\pndef{idm.vegen.zen2.llvm-slp.changed.hi}{1.71}
\pndef{idm.vegen.zen2.llvm-slp.unchanged}{0.97}
\pndef{idm.vegen.zen2.llvm-slp.unchanged.fine}{0.971}
\pndef{idm.vegen.zen2.llvm-slp.unchanged.n}{22}
\pndef{idm.vegen.zen2.llvm-slp.unchanged.lo}{0.88}
\pndef{idm.vegen.zen2.llvm-slp.unchanged.hi}{1.05}
\pndef{idm.vegen.zen2.llvm-slp.wo5}{0.96}
\pndef{idm.vegen.zen2.llvm-slp.wo5.fine}{0.965}
\pndef{idm.vegen.zen2.llvm-slp.wo5.n}{30}
\pndef{idm.vegen.zen2.llvm-slp.wo5.lo}{0.88}
\pndef{idm.vegen.zen2.llvm-slp.wo5.hi}{1.05}
\pndef{idm.vegen.zen2.llvm-slp-thrm4.changed}{1.23}
\pndef{idm.vegen.zen2.llvm-slp-thrm4.changed.fine}{1.233}
\pndef{idm.vegen.zen2.llvm-slp-thrm4.changed.n}{13}
\pndef{idm.vegen.zen2.llvm-slp-thrm4.changed.lo}{1.01}
\pndef{idm.vegen.zen2.llvm-slp-thrm4.changed.hi}{1.50}
\pndef{idm.vegen.zen2.llvm-slp-thrm4.unchanged}{0.94}
\pndef{idm.vegen.zen2.llvm-slp-thrm4.unchanged.fine}{0.938}
\pndef{idm.vegen.zen2.llvm-slp-thrm4.unchanged.n}{22}
\pndef{idm.vegen.zen2.llvm-slp-thrm4.unchanged.lo}{0.84}
\pndef{idm.vegen.zen2.llvm-slp-thrm4.unchanged.hi}{1.02}
\pndef{idm.vegen.zen2.llvm-slp-thrm4.wo5}{0.95}
\pndef{idm.vegen.zen2.llvm-slp-thrm4.wo5.fine}{0.948}
\pndef{idm.vegen.zen2.llvm-slp-thrm4.wo5.n}{30}
\pndef{idm.vegen.zen2.llvm-slp-thrm4.wo5.lo}{0.86}
\pndef{idm.vegen.zen2.llvm-slp-thrm4.wo5.hi}{1.02}
\pndef{idm.vegen.zen2.llvm-slp.iso}{1.09}
\pndef{idm.vegen.zen2.llvm-slp.iso.fine}{1.086}
\pndef{idm.vegen.zen2.llvm-slp.iso.n}{35}
\pndef{idm.vegen.zen2.autovesk.idcode}{1.023}
\pndef{idm.vegen.zen2.autovesk.idcode.n}{22}
\pndef{idm.vegen.zen2.autovesk.idcode.p95x}{1.18}
\pndef{chg.zen2.n}{17}
\pndef{chg.zen2.faster}{12}
\pndef{chg.zen2.tied}{4}
\pndef{chg.zen2.slower}{1}
\pndef{chg.zen2.geo}{1.56}
\pndef{chg.zen2.geo.fine}{1.558}
\pndef{chg.zen2.autovesk.n}{4}
\pndef{chg.zen2.autovesk.faster}{3}
\pndef{chg.zen2.autovesk.tied}{1}
\pndef{chg.zen2.autovesk.slower}{0}
\pndef{chg.zen2.autovesk.geo}{1.26}
\pndef{chg.zen2.autovesk.geo.fine}{1.262}
\pndef{chg.zen2.vegen.n}{13}
\pndef{chg.zen2.vegen.faster}{9}
\pndef{chg.zen2.vegen.tied}{3}
\pndef{chg.zen2.vegen.slower}{1}
\pndef{chg.zen2.vegen.geo}{1.66}
\pndef{chg.zen2.vegen.geo.fine}{1.663}
\pndef{reg.dotprod-int16x16.zen2.vs-autovesk}{0.99}
\pndef{reg.dotprod-int16x16.zen2.vs-autovesk.fine}{0.990}
\pndef{reg.dotprod-int16x16.zen2.vs-llvm-slp}{0.87}
\pndef{reg.dotprod-int16x16.zen2.vs-llvm-slp.fine}{0.865}
\pndef{reg.dotprod-int16x16.zen2.vs-thrm4}{1.18}
\pndef{reg.dotprod-int16x16.zen2.vs-thrm4.fine}{1.181}
\pndef{reg.g722-apply-qmf.zen2.vs-autovesk}{0.57}
\pndef{reg.g722-apply-qmf.zen2.vs-autovesk.fine}{0.570}
\pndef{reg.g722-apply-qmf.zen2.vs-llvm-slp}{0.74}
\pndef{reg.g722-apply-qmf.zen2.vs-llvm-slp.fine}{0.735}
\pndef{reg.g722-apply-qmf.zen2.vs-thrm4}{0.74}
\pndef{reg.g722-apply-qmf.zen2.vs-thrm4.fine}{0.736}
\pndef{reg.idct4.zen2.vs-autovesk}{1.17}
\pndef{reg.idct4.zen2.vs-autovesk.fine}{1.172}
\pndef{reg.idct4.zen2.vs-llvm-slp}{0.59}
\pndef{reg.idct4.zen2.vs-llvm-slp.fine}{0.590}
\pndef{reg.idct4.zen2.vs-thrm4}{0.59}
\pndef{reg.idct4.zen2.vs-thrm4.fine}{0.588}
\pndef{idc.zen2.total}{665}
\pndef{idc.zen2.below}{12}
\pndef{idc.zen2.below.min}{0.692}
\pndef{idc.zen2.below.max}{0.906}
\pndef{idc.zen2.above}{30}
\pndef{kv.g722-apply-qmf.zen2.autovesk-idiom}{0.74}
\pndef{kv.g722-apply-qmf.zen2.autovesk-idiom.vs-autovesk}{0.57}
\pndef{kv.g722-apply-qmf.zen2.autovesk-idiom.vs-thrm4}{0.74}
\pndef{kv.idct4.zen2.autovesk-idiom}{0.59}
\pndef{kv.idct4.zen2.autovesk-idiom.vs-autovesk}{1.17}
\pndef{kv.idct4.zen2.autovesk-idiom.vs-thrm4}{0.59}
\pndef{kv.idct8.zen2.autovesk-idiom}{0.99}
\pndef{kv.idct8.zen2.autovesk-idiom.vs-autovesk}{0.97}
\pndef{kv.idct8.zen2.autovesk-idiom.vs-thrm4}{0.98}
\pndef{kv.pmaddwd.zen2.autovesk-idiom}{1.03}
\pndef{kv.pmaddwd.zen2.autovesk-idiom.vs-autovesk}{2.31}
\pndef{kv.pmaddwd.zen2.autovesk-idiom.vs-thrm4}{1.03}
\pndef{kv.pmaddubs.zen2.autovesk-idiom}{0.99}
\pndef{kv.pmaddubs.zen2.autovesk-idiom.vs-autovesk}{4.34}
\pndef{kv.pmaddubs.zen2.autovesk-idiom.vs-thrm4}{0.98}
\pndef{kv.dotprod-int16x16.zen2.autovesk-idiom}{0.87}
\pndef{kv.dotprod-int16x16.zen2.autovesk-idiom.vs-autovesk}{0.99}
\pndef{kv.dotprod-int16x16.zen2.autovesk-idiom.vs-thrm4}{1.18}
\pndef{kv.dotprod-int32x8.zen2.autovesk-idiom}{1.10}
\pndef{kv.dotprod-int32x8.zen2.autovesk-idiom.vs-autovesk}{1.01}
\pndef{kv.dotprod-int32x8.zen2.autovesk-idiom.vs-thrm4}{1.15}
\pndef{kv.dot16x1x16.zen2.autovesk-idiom}{1.81}
\pndef{kv.dot16x1x16.zen2.autovesk-idiom.vs-autovesk}{4.36}
\pndef{kv.dot16x1x16.zen2.autovesk-idiom.vs-thrm4}{1.81}
\pndef{kv.idct8-partial.zen2.autovesk-idiom}{3.59}
\pndef{kv.idct8-partial.zen2.autovesk-idiom.vs-autovesk}{1.11}
\pndef{kv.idct8-partial.zen2.autovesk-idiom.vs-thrm4}{1.48}
\pndef{kv.chroma-const.zen2.autovesk-idiom}{1.65}
\pndef{kv.chroma-const.zen2.autovesk-idiom.vs-autovesk}{1.15}
\pndef{kv.chroma-const.zen2.autovesk-idiom.vs-thrm4}{1.53}
\pndef{kv.sbc-analyze-4.zen2.autovesk-idiom}{1.57}
\pndef{kv.sbc-analyze-4.zen2.autovesk-idiom.vs-autovesk}{1.73}
\pndef{kv.sbc-analyze-4.zen2.autovesk-idiom.vs-thrm4}{1.39}
\pndef{idm.thr.zen5}{1.03}
\pndef{idm.runs.zen5}{3}
\pndef{idm.vegen.zen5.llvm-slp}{1.13}
\pndef{idm.vegen.zen5.llvm-slp.fine}{1.127}
\pndef{idm.vegen.zen5.llvm-slp.n}{35}
\pndef{idm.vegen.zen5.llvm-slp.lo}{1.01}
\pndef{idm.vegen.zen5.llvm-slp.hi}{1.28}
\pndef{idm.vegen.zen5.llvm-slp.win}{8}
\pndef{idm.vegen.zen5.llvm-slp.tie}{23}
\pndef{idm.vegen.zen5.llvm-slp.loss}{4}
\pndef{idm.vegen.zen5.llvm-slp.bwin}{8}
\pndef{idm.vegen.zen5.llvm-slp.btie}{23}
\pndef{idm.vegen.zen5.llvm-slp.bloss}{4}
\pndef{idm.vegen.zen5.llvm-slp-thrm4}{1.09}
\pndef{idm.vegen.zen5.llvm-slp-thrm4.fine}{1.090}
\pndef{idm.vegen.zen5.llvm-slp-thrm4.n}{35}
\pndef{idm.vegen.zen5.llvm-slp-thrm4.lo}{0.99}
\pndef{idm.vegen.zen5.llvm-slp-thrm4.hi}{1.22}
\pndef{idm.vegen.zen5.llvm-slp-thrm4.win}{9}
\pndef{idm.vegen.zen5.llvm-slp-thrm4.tie}{23}
\pndef{idm.vegen.zen5.llvm-slp-thrm4.loss}{3}
\pndef{idm.vegen.zen5.llvm-slp-thrm4.bwin}{9}
\pndef{idm.vegen.zen5.llvm-slp-thrm4.btie}{23}
\pndef{idm.vegen.zen5.llvm-slp-thrm4.bloss}{3}
\pndef{idm.vegen.zen5.autovesk}{1.20}
\pndef{idm.vegen.zen5.autovesk.fine}{1.198}
\pndef{idm.vegen.zen5.autovesk.n}{35}
\pndef{idm.vegen.zen5.autovesk.lo}{1.08}
\pndef{idm.vegen.zen5.autovesk.hi}{1.37}
\pndef{idm.vegen.zen5.autovesk.win}{12}
\pndef{idm.vegen.zen5.autovesk.tie}{22}
\pndef{idm.vegen.zen5.autovesk.loss}{1}
\pndef{idm.vegen.zen5.autovesk.bwin}{11}
\pndef{idm.vegen.zen5.autovesk.btie}{23}
\pndef{idm.vegen.zen5.autovesk.bloss}{1}
\pndef{sc.vegen.zen5.autovesk-idiom}{2.61}
\pndef{sc.vegen.zen5.autovesk-idiom.n}{35}
\pndef{idm.vegen.zen5.thrm4-vs-llvm-slp}{1.03}
\pndef{idm.vegen.zen5.thrm4-vs-llvm-slp.fine}{1.031}
\pndef{idm.vegen.zen5.thrm4-vs-llvm-slp.n}{37}
\pndef{idm.vegen.zen5.thrm4-vs-llvm-slp.lo}{0.99}
\pndef{idm.vegen.zen5.thrm4-vs-llvm-slp.hi}{1.10}
\pndef{idm.red.zen5.llvm-slp}{1.00}
\pndef{idm.red.zen5.llvm-slp.fine}{1.004}
\pndef{idm.red.zen5.llvm-slp.n}{257}
\pndef{idm.red.zen5.llvm-slp.lo}{0.98}
\pndef{idm.red.zen5.llvm-slp.hi}{1.03}
\pndef{idm.red.zen5.llvm-slp.win}{60}
\pndef{idm.red.zen5.llvm-slp.tie}{154}
\pndef{idm.red.zen5.llvm-slp.loss}{43}
\pndef{idm.red.zen5.llvm-slp.bwin}{42}
\pndef{idm.red.zen5.llvm-slp.btie}{189}
\pndef{idm.red.zen5.llvm-slp.bloss}{26}
\pndef{idm.red.zen5.llvm-slp-thrm4}{1.00}
\pndef{idm.red.zen5.llvm-slp-thrm4.fine}{1.004}
\pndef{idm.red.zen5.llvm-slp-thrm4.n}{257}
\pndef{idm.red.zen5.llvm-slp-thrm4.lo}{0.98}
\pndef{idm.red.zen5.llvm-slp-thrm4.hi}{1.03}
\pndef{idm.red.zen5.llvm-slp-thrm4.win}{63}
\pndef{idm.red.zen5.llvm-slp-thrm4.tie}{148}
\pndef{idm.red.zen5.llvm-slp-thrm4.loss}{46}
\pndef{idm.red.zen5.llvm-slp-thrm4.bwin}{43}
\pndef{idm.red.zen5.llvm-slp-thrm4.btie}{187}
\pndef{idm.red.zen5.llvm-slp-thrm4.bloss}{27}
\pndef{idm.red.zen5.autovesk}{1.00}
\pndef{idm.red.zen5.autovesk.fine}{1.001}
\pndef{idm.red.zen5.autovesk.n}{257}
\pndef{idm.red.zen5.autovesk.lo}{1.00}
\pndef{idm.red.zen5.autovesk.hi}{1.00}
\pndef{idm.red.zen5.autovesk.win}{3}
\pndef{idm.red.zen5.autovesk.tie}{252}
\pndef{idm.red.zen5.autovesk.loss}{2}
\pndef{idm.red.zen5.autovesk.bwin}{3}
\pndef{idm.red.zen5.autovesk.btie}{252}
\pndef{idm.red.zen5.autovesk.bloss}{2}
\pndef{sc.red.zen5.autovesk-idiom}{3.73}
\pndef{sc.red.zen5.autovesk-idiom.n}{257}
\pndef{idm.red.zen5.thrm4-vs-llvm-slp}{1.00}
\pndef{idm.red.zen5.thrm4-vs-llvm-slp.fine}{0.999}
\pndef{idm.red.zen5.thrm4-vs-llvm-slp.n}{257}
\pndef{idm.red.zen5.thrm4-vs-llvm-slp.lo}{1.00}
\pndef{idm.red.zen5.thrm4-vs-llvm-slp.hi}{1.00}
\pndef{idm.rest.zen5.llvm-slp}{1.01}
\pndef{idm.rest.zen5.llvm-slp.fine}{1.007}
\pndef{idm.rest.zen5.llvm-slp.n}{390}
\pndef{idm.rest.zen5.llvm-slp.lo}{0.99}
\pndef{idm.rest.zen5.llvm-slp.hi}{1.03}
\pndef{idm.rest.zen5.llvm-slp.win}{90}
\pndef{idm.rest.zen5.llvm-slp.tie}{199}
\pndef{idm.rest.zen5.llvm-slp.loss}{101}
\pndef{idm.rest.zen5.llvm-slp.bwin}{64}
\pndef{idm.rest.zen5.llvm-slp.btie}{255}
\pndef{idm.rest.zen5.llvm-slp.bloss}{71}
\pndef{idm.rest.zen5.llvm-slp-thrm4}{1.01}
\pndef{idm.rest.zen5.llvm-slp-thrm4.fine}{1.007}
\pndef{idm.rest.zen5.llvm-slp-thrm4.n}{390}
\pndef{idm.rest.zen5.llvm-slp-thrm4.lo}{0.99}
\pndef{idm.rest.zen5.llvm-slp-thrm4.hi}{1.03}
\pndef{idm.rest.zen5.llvm-slp-thrm4.win}{91}
\pndef{idm.rest.zen5.llvm-slp-thrm4.tie}{199}
\pndef{idm.rest.zen5.llvm-slp-thrm4.loss}{100}
\pndef{idm.rest.zen5.llvm-slp-thrm4.bwin}{68}
\pndef{idm.rest.zen5.llvm-slp-thrm4.btie}{252}
\pndef{idm.rest.zen5.llvm-slp-thrm4.bloss}{70}
\pndef{idm.rest.zen5.autovesk}{1.00}
\pndef{idm.rest.zen5.autovesk.fine}{1.004}
\pndef{idm.rest.zen5.autovesk.n}{390}
\pndef{idm.rest.zen5.autovesk.lo}{1.00}
\pndef{idm.rest.zen5.autovesk.hi}{1.01}
\pndef{idm.rest.zen5.autovesk.win}{12}
\pndef{idm.rest.zen5.autovesk.tie}{371}
\pndef{idm.rest.zen5.autovesk.loss}{7}
\pndef{idm.rest.zen5.autovesk.bwin}{11}
\pndef{idm.rest.zen5.autovesk.btie}{375}
\pndef{idm.rest.zen5.autovesk.bloss}{4}
\pndef{sc.rest.zen5.autovesk-idiom}{2.64}
\pndef{sc.rest.zen5.autovesk-idiom.n}{390}
\pndef{idm.rest.zen5.thrm4-vs-llvm-slp}{1.00}
\pndef{idm.rest.zen5.thrm4-vs-llvm-slp.fine}{0.999}
\pndef{idm.rest.zen5.thrm4-vs-llvm-slp.n}{390}
\pndef{idm.rest.zen5.thrm4-vs-llvm-slp.lo}{1.00}
\pndef{idm.rest.zen5.thrm4-vs-llvm-slp.hi}{1.00}
\pndef{idm.avset.zen5.llvm-slp}{1.01}
\pndef{idm.avset.zen5.llvm-slp.fine}{1.006}
\pndef{idm.avset.zen5.llvm-slp.n}{647}
\pndef{idm.avset.zen5.llvm-slp.lo}{0.99}
\pndef{idm.avset.zen5.llvm-slp.hi}{1.02}
\pndef{idm.avset.zen5.llvm-slp.win}{150}
\pndef{idm.avset.zen5.llvm-slp.tie}{353}
\pndef{idm.avset.zen5.llvm-slp.loss}{144}
\pndef{idm.avset.zen5.llvm-slp.bwin}{106}
\pndef{idm.avset.zen5.llvm-slp.btie}{444}
\pndef{idm.avset.zen5.llvm-slp.bloss}{97}
\pndef{idm.avset.zen5.llvm-slp-thrm4}{1.01}
\pndef{idm.avset.zen5.llvm-slp-thrm4.fine}{1.006}
\pndef{idm.avset.zen5.llvm-slp-thrm4.n}{647}
\pndef{idm.avset.zen5.llvm-slp-thrm4.lo}{0.99}
\pndef{idm.avset.zen5.llvm-slp-thrm4.hi}{1.02}
\pndef{idm.avset.zen5.llvm-slp-thrm4.win}{154}
\pndef{idm.avset.zen5.llvm-slp-thrm4.tie}{347}
\pndef{idm.avset.zen5.llvm-slp-thrm4.loss}{146}
\pndef{idm.avset.zen5.llvm-slp-thrm4.bwin}{111}
\pndef{idm.avset.zen5.llvm-slp-thrm4.btie}{439}
\pndef{idm.avset.zen5.llvm-slp-thrm4.bloss}{97}
\pndef{idm.avset.zen5.autovesk}{1.00}
\pndef{idm.avset.zen5.autovesk.fine}{1.003}
\pndef{idm.avset.zen5.autovesk.n}{647}
\pndef{idm.avset.zen5.autovesk.lo}{1.00}
\pndef{idm.avset.zen5.autovesk.hi}{1.01}
\pndef{idm.avset.zen5.autovesk.win}{15}
\pndef{idm.avset.zen5.autovesk.tie}{623}
\pndef{idm.avset.zen5.autovesk.loss}{9}
\pndef{idm.avset.zen5.autovesk.bwin}{14}
\pndef{idm.avset.zen5.autovesk.btie}{627}
\pndef{idm.avset.zen5.autovesk.bloss}{6}
\pndef{sc.avset.zen5.autovesk-idiom}{3.03}
\pndef{sc.avset.zen5.autovesk-idiom.n}{647}
\pndef{idm.avset.zen5.thrm4-vs-llvm-slp}{1.00}
\pndef{idm.avset.zen5.thrm4-vs-llvm-slp.fine}{0.999}
\pndef{idm.avset.zen5.thrm4-vs-llvm-slp.n}{647}
\pndef{idm.avset.zen5.thrm4-vs-llvm-slp.lo}{1.00}
\pndef{idm.avset.zen5.thrm4-vs-llvm-slp.hi}{1.00}
\pndef{idm.nas.zen5.llvm-slp}{1.04}
\pndef{idm.nas.zen5.llvm-slp.fine}{1.037}
\pndef{idm.nas.zen5.llvm-slp.n}{7}
\pndef{idm.nas.zen5.llvm-slp.lo}{1.00}
\pndef{idm.nas.zen5.llvm-slp.hi}{1.11}
\pndef{idm.nas.zen5.llvm-slp.win}{1}
\pndef{idm.nas.zen5.llvm-slp.tie}{6}
\pndef{idm.nas.zen5.llvm-slp.loss}{0}
\pndef{idm.nas.zen5.llvm-slp.bwin}{1}
\pndef{idm.nas.zen5.llvm-slp.btie}{6}
\pndef{idm.nas.zen5.llvm-slp.bloss}{0}
\pndef{idm.nas.zen5.llvm-slp-thrm4}{1.05}
\pndef{idm.nas.zen5.llvm-slp-thrm4.fine}{1.053}
\pndef{idm.nas.zen5.llvm-slp-thrm4.n}{7}
\pndef{idm.nas.zen5.llvm-slp-thrm4.lo}{0.99}
\pndef{idm.nas.zen5.llvm-slp-thrm4.hi}{1.13}
\pndef{idm.nas.zen5.llvm-slp-thrm4.win}{3}
\pndef{idm.nas.zen5.llvm-slp-thrm4.tie}{3}
\pndef{idm.nas.zen5.llvm-slp-thrm4.loss}{1}
\pndef{idm.nas.zen5.llvm-slp-thrm4.bwin}{3}
\pndef{idm.nas.zen5.llvm-slp-thrm4.btie}{3}
\pndef{idm.nas.zen5.llvm-slp-thrm4.bloss}{1}
\pndef{idm.nas.zen5.autovesk}{1.00}
\pndef{idm.nas.zen5.autovesk.fine}{1.004}
\pndef{idm.nas.zen5.autovesk.n}{7}
\pndef{idm.nas.zen5.autovesk.lo}{1.00}
\pndef{idm.nas.zen5.autovesk.hi}{1.02}
\pndef{idm.nas.zen5.autovesk.win}{1}
\pndef{idm.nas.zen5.autovesk.tie}{6}
\pndef{idm.nas.zen5.autovesk.loss}{0}
\pndef{idm.nas.zen5.autovesk.bwin}{0}
\pndef{idm.nas.zen5.autovesk.btie}{7}
\pndef{idm.nas.zen5.autovesk.bloss}{0}
\pndef{sc.nas.zen5.autovesk-idiom}{1.22}
\pndef{sc.nas.zen5.autovesk-idiom.n}{7}
\pndef{idm.nas.zen5.thrm4-vs-llvm-slp}{0.97}
\pndef{idm.nas.zen5.thrm4-vs-llvm-slp.fine}{0.974}
\pndef{idm.nas.zen5.thrm4-vs-llvm-slp.n}{14}
\pndef{idm.nas.zen5.thrm4-vs-llvm-slp.lo}{0.95}
\pndef{idm.nas.zen5.thrm4-vs-llvm-slp.hi}{1.00}
\pndef{idm.vegen.zen5.top5}{\texttt{sbc\_analyze\_4}, \texttt{idct8\_partial}, \texttt{g722\_apply\_qmf}, \texttt{dot\_16x1x16\_uint8\_int8\_int32}, \texttt{dotprod\_uint8x32}}
\pndef{idm.vegen.zen5.llvm-slp.changed}{1.45}
\pndef{idm.vegen.zen5.llvm-slp.changed.fine}{1.446}
\pndef{idm.vegen.zen5.llvm-slp.changed.n}{13}
\pndef{idm.vegen.zen5.llvm-slp.changed.lo}{1.11}
\pndef{idm.vegen.zen5.llvm-slp.changed.hi}{1.89}
\pndef{idm.vegen.zen5.llvm-slp.unchanged}{0.97}
\pndef{idm.vegen.zen5.llvm-slp.unchanged.fine}{0.972}
\pndef{idm.vegen.zen5.llvm-slp.unchanged.n}{22}
\pndef{idm.vegen.zen5.llvm-slp.unchanged.lo}{0.93}
\pndef{idm.vegen.zen5.llvm-slp.unchanged.hi}{1.00}
\pndef{idm.vegen.zen5.llvm-slp.wo5}{1.00}
\pndef{idm.vegen.zen5.llvm-slp.wo5.fine}{0.998}
\pndef{idm.vegen.zen5.llvm-slp.wo5.n}{30}
\pndef{idm.vegen.zen5.llvm-slp.wo5.lo}{0.93}
\pndef{idm.vegen.zen5.llvm-slp.wo5.hi}{1.07}
\pndef{idm.vegen.zen5.llvm-slp-thrm4.changed}{1.32}
\pndef{idm.vegen.zen5.llvm-slp-thrm4.changed.fine}{1.317}
\pndef{idm.vegen.zen5.llvm-slp-thrm4.changed.n}{13}
\pndef{idm.vegen.zen5.llvm-slp-thrm4.changed.lo}{1.06}
\pndef{idm.vegen.zen5.llvm-slp-thrm4.changed.hi}{1.63}
\pndef{idm.vegen.zen5.llvm-slp-thrm4.unchanged}{0.97}
\pndef{idm.vegen.zen5.llvm-slp-thrm4.unchanged.fine}{0.974}
\pndef{idm.vegen.zen5.llvm-slp-thrm4.unchanged.n}{22}
\pndef{idm.vegen.zen5.llvm-slp-thrm4.unchanged.lo}{0.91}
\pndef{idm.vegen.zen5.llvm-slp-thrm4.unchanged.hi}{1.02}
\pndef{idm.vegen.zen5.llvm-slp-thrm4.wo5}{1.00}
\pndef{idm.vegen.zen5.llvm-slp-thrm4.wo5.fine}{0.999}
\pndef{idm.vegen.zen5.llvm-slp-thrm4.wo5.n}{30}
\pndef{idm.vegen.zen5.llvm-slp-thrm4.wo5.lo}{0.93}
\pndef{idm.vegen.zen5.llvm-slp-thrm4.wo5.hi}{1.08}
\pndef{idm.vegen.zen5.llvm-slp.iso}{1.13}
\pndef{idm.vegen.zen5.llvm-slp.iso.fine}{1.128}
\pndef{idm.vegen.zen5.llvm-slp.iso.n}{35}
\pndef{idm.vegen.zen5.autovesk.idcode}{0.993}
\pndef{idm.vegen.zen5.autovesk.idcode.n}{22}
\pndef{idm.vegen.zen5.autovesk.idcode.p95x}{1.00}
\pndef{chg.zen5.n}{17}
\pndef{chg.zen5.faster}{15}
\pndef{chg.zen5.tied}{1}
\pndef{chg.zen5.slower}{1}
\pndef{chg.zen5.geo}{1.55}
\pndef{chg.zen5.geo.fine}{1.554}
\pndef{chg.zen5.autovesk.n}{4}
\pndef{chg.zen5.autovesk.faster}{3}
\pndef{chg.zen5.autovesk.tied}{0}
\pndef{chg.zen5.autovesk.slower}{1}
\pndef{chg.zen5.autovesk.geo}{1.29}
\pndef{chg.zen5.autovesk.geo.fine}{1.292}
\pndef{chg.zen5.vegen.n}{13}
\pndef{chg.zen5.vegen.faster}{12}
\pndef{chg.zen5.vegen.tied}{1}
\pndef{chg.zen5.vegen.slower}{0}
\pndef{chg.zen5.vegen.geo}{1.64}
\pndef{chg.zen5.vegen.geo.fine}{1.645}
\pndef{reg.weight.zen5.vs-autovesk}{0.96}
\pndef{reg.weight.zen5.vs-autovesk.fine}{0.964}
\pndef{reg.weight.zen5.vs-llvm-slp}{1.17}
\pndef{reg.weight.zen5.vs-llvm-slp.fine}{1.175}
\pndef{reg.weight.zen5.vs-thrm4}{1.34}
\pndef{reg.weight.zen5.vs-thrm4.fine}{1.338}
\pndef{reg.idct4.zen5.vs-autovesk}{1.03}
\pndef{reg.idct4.zen5.vs-autovesk.fine}{1.031}
\pndef{reg.idct4.zen5.vs-llvm-slp}{0.63}
\pndef{reg.idct4.zen5.vs-llvm-slp.fine}{0.634}
\pndef{reg.idct4.zen5.vs-thrm4}{0.63}
\pndef{reg.idct4.zen5.vs-thrm4.fine}{0.633}
\pndef{reg.idct8.zen5.vs-autovesk}{1.09}
\pndef{reg.idct8.zen5.vs-autovesk.fine}{1.093}
\pndef{reg.idct8.zen5.vs-llvm-slp}{0.86}
\pndef{reg.idct8.zen5.vs-llvm-slp.fine}{0.857}
\pndef{reg.idct8.zen5.vs-thrm4}{0.86}
\pndef{reg.idct8.zen5.vs-thrm4.fine}{0.858}
\pndef{idc.zen5.total}{665}
\pndef{idc.zen5.below}{9}
\pndef{idc.zen5.below.min}{0.859}
\pndef{idc.zen5.below.max}{0.962}
\pndef{idc.zen5.above}{12}
\pndef{kv.g722-apply-qmf.zen5.autovesk-idiom}{1.82}
\pndef{kv.g722-apply-qmf.zen5.autovesk-idiom.vs-autovesk}{1.16}
\pndef{kv.g722-apply-qmf.zen5.autovesk-idiom.vs-thrm4}{1.82}
\pndef{kv.idct4.zen5.autovesk-idiom}{0.63}
\pndef{kv.idct4.zen5.autovesk-idiom.vs-autovesk}{1.03}
\pndef{kv.idct4.zen5.autovesk-idiom.vs-thrm4}{0.63}
\pndef{kv.idct8.zen5.autovesk-idiom}{0.86}
\pndef{kv.idct8.zen5.autovesk-idiom.vs-autovesk}{1.09}
\pndef{kv.idct8.zen5.autovesk-idiom.vs-thrm4}{0.86}
\pndef{kv.pmaddwd.zen5.autovesk-idiom}{0.98}
\pndef{kv.pmaddwd.zen5.autovesk-idiom.vs-autovesk}{1.96}
\pndef{kv.pmaddwd.zen5.autovesk-idiom.vs-thrm4}{0.98}
\pndef{kv.pmaddubs.zen5.autovesk-idiom}{0.99}
\pndef{kv.pmaddubs.zen5.autovesk-idiom.vs-autovesk}{4.10}
\pndef{kv.pmaddubs.zen5.autovesk-idiom.vs-thrm4}{0.99}
\pndef{kv.dotprod-int16x16.zen5.autovesk-idiom}{1.00}
\pndef{kv.dotprod-int16x16.zen5.autovesk-idiom.vs-autovesk}{1.16}
\pndef{kv.dotprod-int16x16.zen5.autovesk-idiom.vs-thrm4}{1.00}
\pndef{kv.dotprod-int32x8.zen5.autovesk-idiom}{1.16}
\pndef{kv.dotprod-int32x8.zen5.autovesk-idiom.vs-autovesk}{1.16}
\pndef{kv.dotprod-int32x8.zen5.autovesk-idiom.vs-thrm4}{1.16}
\pndef{kv.dot16x1x16.zen5.autovesk-idiom}{1.77}
\pndef{kv.dot16x1x16.zen5.autovesk-idiom.vs-autovesk}{3.23}
\pndef{kv.dot16x1x16.zen5.autovesk-idiom.vs-thrm4}{1.77}
\pndef{kv.idct8-partial.zen5.autovesk-idiom}{3.42}
\pndef{kv.idct8-partial.zen5.autovesk-idiom.vs-autovesk}{1.02}
\pndef{kv.idct8-partial.zen5.autovesk-idiom.vs-thrm4}{1.28}
\pndef{kv.chroma-const.zen5.autovesk-idiom}{1.61}
\pndef{kv.chroma-const.zen5.autovesk-idiom.vs-autovesk}{1.41}
\pndef{kv.chroma-const.zen5.autovesk-idiom.vs-thrm4}{1.58}
\pndef{kv.sbc-analyze-4.zen5.autovesk-idiom}{3.57}
\pndef{kv.sbc-analyze-4.zen5.autovesk-idiom.vs-autovesk}{2.23}
\pndef{kv.sbc-analyze-4.zen5.autovesk-idiom.vs-thrm4}{2.89}
\pndef{idm.jobs.gold2}{2}
\pndef{idm.jobs.gold512}{2}
\pndef{idm.jobs.zen2}{2}
\pndef{idm.jobs.zen5}{3}
\pndef{ctime.idiom.autovesk.autovesk.median}{0.24}
\pndef{ctime.idiom.autovesk.autovesk.max}{0.30}
\pndef{ctime.idiom.autovesk.autovesk.n}{1{,}941}
\pndef{ctime.idiom.autovesk.autovesk-idiom.median}{0.24}
\pndef{ctime.idiom.autovesk.autovesk-idiom.max}{0.30}
\pndef{ctime.idiom.autovesk.autovesk-idiom.n}{1{,}941}
\pndef{ctime.idiom.vegen.autovesk.median}{0.16}
\pndef{ctime.idiom.vegen.autovesk.max}{0.20}
\pndef{ctime.idiom.vegen.autovesk.n}{105}
\pndef{ctime.idiom.vegen.autovesk-idiom.median}{0.16}
\pndef{ctime.idiom.vegen.autovesk-idiom.max}{0.20}
\pndef{ctime.idiom.vegen.autovesk-idiom.n}{105}
\pndef{ctime.idiom.nas.autovesk.median}{1.54}
\pndef{ctime.idiom.nas.autovesk.max}{4.15}
\pndef{ctime.idiom.nas.autovesk.n}{21}
\pndef{ctime.idiom.nas.autovesk-idiom.median}{1.15}
\pndef{ctime.idiom.nas.autovesk-idiom.max}{3.10}
\pndef{ctime.idiom.nas.autovesk-idiom.n}{21}
\pndef{lit.g722.idiom.instr}{21}
\pndef{lit.g722.idiom.ymm}{8}
\pndef{lit.g722.idiom.vpmaddwd}{2}
\pndef{lit.g722.autovesk.instr}{27}
\pndef{lit.g722.autovesk.ymm}{13}
\pndef{lit.g722.autovesk.vpmaddwd}{3}
\pndef{lit.g722.llvm-slp.instr}{47}
\pndef{lit.idct4.idiom.instr}{36}
\pndef{lit.idct4.autovesk.instr}{41}
\pndef{lit.idct4.idiom.shuf}{16}
\pndef{lit.idct4.llvm-slp.instr}{28}
\pndef{lit.idct4.llvm-slp.shuf}{7}
\pndef{lit.idct8.idiom.instr}{210}
\pndef{lit.idct8.idiom.shuf}{111}
\pndef{lit.idct8.llvm-slp.instr}{214}
\pndef{lit.idct8.llvm-slp.shuf}{68}
\pndef{lit.ident.same}{8{,}280}
\pndef{lit.ident.total}{8{,}280}
\pndef{idm.bitident.same}{8{,}280}
\pndef{idm.bitident.total}{8{,}280}
\pndef{lit.ilp.budget}{100{,}000}
\pndef{lit.ilp.btbinvcrhs.solves}{3{,}913{,}661}
\pndef{lit.phase1.avx2.autovesk}{49.6}
\pndef{lit.phase1.avx2.idiom}{59.2}
\pndef{lit.phase1.avx512.autovesk}{93}
\pndef{lit.phase1.avx512.idiom}{268}
\pndef{lit.search.avx2.autovesk}{1.2}
\pndef{lit.search.avx2.idiom}{4.2}
\pndef{lit.search.avx512.autovesk}{43.8}
\pndef{lit.search.avx512.idiom}{215.4}
\pndef{lit.search.avx512.max.autovesk}{2.9}
\pndef{lit.search.avx512.max.idiom}{21.0}
\pndef{lit.search.vegen.max}{0.4}
\pndef{lit.search.nas.avx2.autovesk}{23}
\pndef{lit.search.nas.avx2.idiom}{49}
\pndef{lit.search.nas.avx2.max.autovesk}{11.6}
\pndef{lit.search.nas.avx2.max.idiom}{26.6}
\pndef{lit.g722.mca.maskstore}{1}
\pndef{lit.g722.mca.zen2.latency}{100}
\pndef{lit.g722.mca.zen2.cycles.idiom}{7{,}478}
\pndef{lit.g722.mca.zen2.cycles.autovesk}{2{,}016}
\pndef{lit.g722.mca.zen2.iterations}{200}
\pndef{lit.g722.mca.zen2.ipc.idiom}{0.56}
\pndef{lit.g722.mca.zen2.ipc.autovesk}{2.68}
\pndef{lit.g722.mca.zen5.uops}{42}
\pndef{lit.g722.mca.zen5.rthroughput}{12}
\pndef{exp.g722perf.llvm-slp.cycles}{12.7}
\pndef{exp.g722perf.llvm-slp.instructions}{46.6}
\pndef{exp.g722perf.llvm-slp.uops}{41.9}
\pndef{exp.g722perf.llvm-slp.r0076}{12.3}
\pndef{exp.g722perf.autovesk.cycles}{8.6}
\pndef{exp.g722perf.autovesk.instructions}{29.1}
\pndef{exp.g722perf.autovesk.uops}{31.9}
\pndef{exp.g722perf.autovesk.r0076}{9.4}
\pndef{exp.g722perf.autovesk-idiom.cycles}{17.8}
\pndef{exp.g722perf.autovesk-idiom.instructions}{22.8}
\pndef{exp.g722perf.autovesk-idiom.uops}{51.8}
\pndef{exp.g722perf.autovesk-idiom.r0076}{17.2}
\pndef{exp.g722perf.instructions}{0.78}
\pndef{exp.g722perf.uops}{1.62}
\pndef{exp.g722perf.cycles}{2.08}
\pndef{exp.g722perf.diff.instructions}{-6.4}
\pndef{exp.g722perf.diff.uops}{19.9}
\pndef{exp.g722perf.diff.cycles}{9.3}
\pndef{exp.noslp.identical.avset}{647}
\pndef{exp.noslp.identical.avset.total}{647}
\pndef{exp.noslp.identical.vegen}{34}
\pndef{exp.noslp.identical.vegen.total}{35}
\pndef{exp.noslp.changed.names}{\texttt{cmul}}
\pndef{lit.ilp.btbinvcrhs.sec}{110.7}
\pndef{lit.ilp.btbinvcrhs.secplain}{11.8}
\pndef{exp.nocost.vegen.gold2.vs-idiom}{0.92}
\pndef{exp.nocost.vegen.gold2.vs-idiom.fine}{0.919}
\pndef{exp.nocost.vegen.gold2.vs-idiom.n}{35}
\pndef{exp.nocost.vegen.gold2.vs-idiom.lo}{0.83}
\pndef{exp.nocost.vegen.gold2.vs-idiom.hi}{1.00}
\pndef{exp.nocost.vegen.gold2.vs-idiom.win}{7}
\pndef{exp.nocost.vegen.gold2.vs-idiom.tie}{15}
\pndef{exp.nocost.vegen.gold2.vs-idiom.loss}{13}
\pndef{exp.nocost.vegen.gold2.vs-llvm-slp}{1.03}
\pndef{exp.nocost.vegen.gold2.vs-llvm-slp.fine}{1.035}
\pndef{exp.nocost.vegen.gold2.vs-llvm-slp.n}{35}
\pndef{exp.nocost.vegen.gold2.vs-llvm-slp.lo}{0.94}
\pndef{exp.nocost.vegen.gold2.vs-llvm-slp.hi}{1.15}
\pndef{exp.nocost.vegen.gold2.vs-llvm-slp.win}{6}
\pndef{exp.nocost.vegen.gold2.vs-llvm-slp.tie}{23}
\pndef{exp.nocost.vegen.gold2.vs-llvm-slp.loss}{6}
\pndef{exp.nocost.vegen.gold2.vs-autovesk}{1.12}
\pndef{exp.nocost.vegen.gold2.vs-autovesk.fine}{1.123}
\pndef{exp.nocost.vegen.gold2.vs-autovesk.n}{35}
\pndef{exp.nocost.vegen.gold2.vs-autovesk.lo}{0.98}
\pndef{exp.nocost.vegen.gold2.vs-autovesk.hi}{1.32}
\pndef{exp.nocost.vegen.gold2.vs-autovesk.win}{9}
\pndef{exp.nocost.vegen.gold2.vs-autovesk.tie}{17}
\pndef{exp.nocost.vegen.gold2.vs-autovesk.loss}{9}
\pndef{exp.nocost.vegen.gold512.vs-idiom}{0.95}
\pndef{exp.nocost.vegen.gold512.vs-idiom.fine}{0.953}
\pndef{exp.nocost.vegen.gold512.vs-idiom.n}{35}
\pndef{exp.nocost.vegen.gold512.vs-idiom.lo}{0.89}
\pndef{exp.nocost.vegen.gold512.vs-idiom.hi}{1.01}
\pndef{exp.nocost.vegen.gold512.vs-idiom.win}{6}
\pndef{exp.nocost.vegen.gold512.vs-idiom.tie}{22}
\pndef{exp.nocost.vegen.gold512.vs-idiom.loss}{7}
\pndef{exp.nocost.vegen.gold512.vs-llvm-slp}{1.04}
\pndef{exp.nocost.vegen.gold512.vs-llvm-slp.fine}{1.041}
\pndef{exp.nocost.vegen.gold512.vs-llvm-slp.n}{35}
\pndef{exp.nocost.vegen.gold512.vs-llvm-slp.lo}{0.95}
\pndef{exp.nocost.vegen.gold512.vs-llvm-slp.hi}{1.15}
\pndef{exp.nocost.vegen.gold512.vs-llvm-slp.win}{11}
\pndef{exp.nocost.vegen.gold512.vs-llvm-slp.tie}{13}
\pndef{exp.nocost.vegen.gold512.vs-llvm-slp.loss}{11}
\pndef{exp.nocost.vegen.gold512.vs-autovesk}{1.07}
\pndef{exp.nocost.vegen.gold512.vs-autovesk.fine}{1.074}
\pndef{exp.nocost.vegen.gold512.vs-autovesk.n}{35}
\pndef{exp.nocost.vegen.gold512.vs-autovesk.lo}{0.97}
\pndef{exp.nocost.vegen.gold512.vs-autovesk.hi}{1.21}
\pndef{exp.nocost.vegen.gold512.vs-autovesk.win}{11}
\pndef{exp.nocost.vegen.gold512.vs-autovesk.tie}{17}
\pndef{exp.nocost.vegen.gold512.vs-autovesk.loss}{7}
\pndef{exp.nocost.vegen.zen2.vs-idiom}{0.95}
\pndef{exp.nocost.vegen.zen2.vs-idiom.fine}{0.950}
\pndef{exp.nocost.vegen.zen2.vs-idiom.n}{35}
\pndef{exp.nocost.vegen.zen2.vs-idiom.lo}{0.87}
\pndef{exp.nocost.vegen.zen2.vs-idiom.hi}{1.02}
\pndef{exp.nocost.vegen.zen2.vs-idiom.win}{4}
\pndef{exp.nocost.vegen.zen2.vs-idiom.tie}{23}
\pndef{exp.nocost.vegen.zen2.vs-idiom.loss}{8}
\pndef{exp.nocost.vegen.zen2.vs-llvm-slp}{1.02}
\pndef{exp.nocost.vegen.zen2.vs-llvm-slp.fine}{1.019}
\pndef{exp.nocost.vegen.zen2.vs-llvm-slp.n}{35}
\pndef{exp.nocost.vegen.zen2.vs-llvm-slp.lo}{0.93}
\pndef{exp.nocost.vegen.zen2.vs-llvm-slp.hi}{1.13}
\pndef{exp.nocost.vegen.zen2.vs-llvm-slp.win}{7}
\pndef{exp.nocost.vegen.zen2.vs-llvm-slp.tie}{22}
\pndef{exp.nocost.vegen.zen2.vs-llvm-slp.loss}{6}
\pndef{exp.nocost.vegen.zen2.vs-autovesk}{1.15}
\pndef{exp.nocost.vegen.zen2.vs-autovesk.fine}{1.149}
\pndef{exp.nocost.vegen.zen2.vs-autovesk.n}{35}
\pndef{exp.nocost.vegen.zen2.vs-autovesk.lo}{0.98}
\pndef{exp.nocost.vegen.zen2.vs-autovesk.hi}{1.38}
\pndef{exp.nocost.vegen.zen2.vs-autovesk.win}{8}
\pndef{exp.nocost.vegen.zen2.vs-autovesk.tie}{21}
\pndef{exp.nocost.vegen.zen2.vs-autovesk.loss}{6}
\pndef{exp.nocost.vegen.zen5.vs-idiom}{0.95}
\pndef{exp.nocost.vegen.zen5.vs-idiom.fine}{0.950}
\pndef{exp.nocost.vegen.zen5.vs-idiom.n}{35}
\pndef{exp.nocost.vegen.zen5.vs-idiom.lo}{0.88}
\pndef{exp.nocost.vegen.zen5.vs-idiom.hi}{1.02}
\pndef{exp.nocost.vegen.zen5.vs-idiom.win}{6}
\pndef{exp.nocost.vegen.zen5.vs-idiom.tie}{21}
\pndef{exp.nocost.vegen.zen5.vs-idiom.loss}{8}
\pndef{exp.nocost.vegen.zen5.vs-llvm-slp}{1.07}
\pndef{exp.nocost.vegen.zen5.vs-llvm-slp.fine}{1.065}
\pndef{exp.nocost.vegen.zen5.vs-llvm-slp.n}{35}
\pndef{exp.nocost.vegen.zen5.vs-llvm-slp.lo}{0.99}
\pndef{exp.nocost.vegen.zen5.vs-llvm-slp.hi}{1.16}
\pndef{exp.nocost.vegen.zen5.vs-llvm-slp.win}{7}
\pndef{exp.nocost.vegen.zen5.vs-llvm-slp.tie}{23}
\pndef{exp.nocost.vegen.zen5.vs-llvm-slp.loss}{5}
\pndef{exp.nocost.vegen.zen5.vs-autovesk}{1.13}
\pndef{exp.nocost.vegen.zen5.vs-autovesk.fine}{1.127}
\pndef{exp.nocost.vegen.zen5.vs-autovesk.n}{35}
\pndef{exp.nocost.vegen.zen5.vs-autovesk.lo}{0.99}
\pndef{exp.nocost.vegen.zen5.vs-autovesk.hi}{1.30}
\pndef{exp.nocost.vegen.zen5.vs-autovesk.win}{9}
\pndef{exp.nocost.vegen.zen5.vs-autovesk.tie}{21}
\pndef{exp.nocost.vegen.zen5.vs-autovesk.loss}{5}
\pndef{exp.nocost.avset.gold2.vs-idiom}{1.01}
\pndef{exp.nocost.avset.gold2.vs-idiom.fine}{1.005}
\pndef{exp.nocost.avset.gold2.vs-idiom.n}{647}
\pndef{exp.nocost.avset.gold2.vs-idiom.lo}{1.00}
\pndef{exp.nocost.avset.gold2.vs-idiom.hi}{1.01}
\pndef{exp.nocost.avset.gold2.vs-idiom.win}{29}
\pndef{exp.nocost.avset.gold2.vs-idiom.tie}{615}
\pndef{exp.nocost.avset.gold2.vs-idiom.loss}{3}
\pndef{exp.nocost.avset.gold2.vs-llvm-slp}{1.02}
\pndef{exp.nocost.avset.gold2.vs-llvm-slp.fine}{1.022}
\pndef{exp.nocost.avset.gold2.vs-llvm-slp.n}{647}
\pndef{exp.nocost.avset.gold2.vs-llvm-slp.lo}{0.99}
\pndef{exp.nocost.avset.gold2.vs-llvm-slp.hi}{1.06}
\pndef{exp.nocost.avset.gold2.vs-llvm-slp.win}{140}
\pndef{exp.nocost.avset.gold2.vs-llvm-slp.tie}{430}
\pndef{exp.nocost.avset.gold2.vs-llvm-slp.loss}{77}
\pndef{exp.nocost.avset.gold2.vs-autovesk}{1.00}
\pndef{exp.nocost.avset.gold2.vs-autovesk.fine}{1.001}
\pndef{exp.nocost.avset.gold2.vs-autovesk.n}{647}
\pndef{exp.nocost.avset.gold2.vs-autovesk.lo}{1.00}
\pndef{exp.nocost.avset.gold2.vs-autovesk.hi}{1.00}
\pndef{exp.nocost.avset.gold2.vs-autovesk.win}{11}
\pndef{exp.nocost.avset.gold2.vs-autovesk.tie}{633}
\pndef{exp.nocost.avset.gold2.vs-autovesk.loss}{3}
\pndef{exp.nocost.avset.gold512.vs-idiom}{1.01}
\pndef{exp.nocost.avset.gold512.vs-idiom.fine}{1.006}
\pndef{exp.nocost.avset.gold512.vs-idiom.n}{647}
\pndef{exp.nocost.avset.gold512.vs-idiom.lo}{1.00}
\pndef{exp.nocost.avset.gold512.vs-idiom.hi}{1.01}
\pndef{exp.nocost.avset.gold512.vs-idiom.win}{29}
\pndef{exp.nocost.avset.gold512.vs-idiom.tie}{615}
\pndef{exp.nocost.avset.gold512.vs-idiom.loss}{3}
\pndef{exp.nocost.avset.gold512.vs-llvm-slp}{1.04}
\pndef{exp.nocost.avset.gold512.vs-llvm-slp.fine}{1.037}
\pndef{exp.nocost.avset.gold512.vs-llvm-slp.n}{647}
\pndef{exp.nocost.avset.gold512.vs-llvm-slp.lo}{1.01}
\pndef{exp.nocost.avset.gold512.vs-llvm-slp.hi}{1.07}
\pndef{exp.nocost.avset.gold512.vs-llvm-slp.win}{148}
\pndef{exp.nocost.avset.gold512.vs-llvm-slp.tie}{456}
\pndef{exp.nocost.avset.gold512.vs-llvm-slp.loss}{43}
\pndef{exp.nocost.avset.gold512.vs-autovesk}{1.02}
\pndef{exp.nocost.avset.gold512.vs-autovesk.fine}{1.017}
\pndef{exp.nocost.avset.gold512.vs-autovesk.n}{647}
\pndef{exp.nocost.avset.gold512.vs-autovesk.lo}{1.01}
\pndef{exp.nocost.avset.gold512.vs-autovesk.hi}{1.03}
\pndef{exp.nocost.avset.gold512.vs-autovesk.win}{55}
\pndef{exp.nocost.avset.gold512.vs-autovesk.tie}{584}
\pndef{exp.nocost.avset.gold512.vs-autovesk.loss}{8}
\pndef{exp.nocost.avset.zen2.vs-idiom}{1.00}
\pndef{exp.nocost.avset.zen2.vs-idiom.fine}{1.003}
\pndef{exp.nocost.avset.zen2.vs-idiom.n}{647}
\pndef{exp.nocost.avset.zen2.vs-idiom.lo}{1.00}
\pndef{exp.nocost.avset.zen2.vs-idiom.hi}{1.01}
\pndef{exp.nocost.avset.zen2.vs-idiom.win}{26}
\pndef{exp.nocost.avset.zen2.vs-idiom.tie}{604}
\pndef{exp.nocost.avset.zen2.vs-idiom.loss}{17}
\pndef{exp.nocost.avset.zen2.vs-llvm-slp}{1.02}
\pndef{exp.nocost.avset.zen2.vs-llvm-slp.fine}{1.018}
\pndef{exp.nocost.avset.zen2.vs-llvm-slp.n}{647}
\pndef{exp.nocost.avset.zen2.vs-llvm-slp.lo}{1.00}
\pndef{exp.nocost.avset.zen2.vs-llvm-slp.hi}{1.04}
\pndef{exp.nocost.avset.zen2.vs-llvm-slp.win}{93}
\pndef{exp.nocost.avset.zen2.vs-llvm-slp.tie}{496}
\pndef{exp.nocost.avset.zen2.vs-llvm-slp.loss}{58}
\pndef{exp.nocost.avset.zen2.vs-autovesk}{1.00}
\pndef{exp.nocost.avset.zen2.vs-autovesk.fine}{1.002}
\pndef{exp.nocost.avset.zen2.vs-autovesk.n}{647}
\pndef{exp.nocost.avset.zen2.vs-autovesk.lo}{1.00}
\pndef{exp.nocost.avset.zen2.vs-autovesk.hi}{1.00}
\pndef{exp.nocost.avset.zen2.vs-autovesk.win}{22}
\pndef{exp.nocost.avset.zen2.vs-autovesk.tie}{605}
\pndef{exp.nocost.avset.zen2.vs-autovesk.loss}{20}
\pndef{exp.nocost.avset.zen5.vs-idiom}{1.00}
\pndef{exp.nocost.avset.zen5.vs-idiom.fine}{1.000}
\pndef{exp.nocost.avset.zen5.vs-idiom.n}{647}
\pndef{exp.nocost.avset.zen5.vs-idiom.lo}{1.00}
\pndef{exp.nocost.avset.zen5.vs-idiom.hi}{1.00}
\pndef{exp.nocost.avset.zen5.vs-idiom.win}{15}
\pndef{exp.nocost.avset.zen5.vs-idiom.tie}{617}
\pndef{exp.nocost.avset.zen5.vs-idiom.loss}{15}
\pndef{exp.nocost.avset.zen5.vs-llvm-slp}{1.01}
\pndef{exp.nocost.avset.zen5.vs-llvm-slp.fine}{1.006}
\pndef{exp.nocost.avset.zen5.vs-llvm-slp.n}{647}
\pndef{exp.nocost.avset.zen5.vs-llvm-slp.lo}{0.99}
\pndef{exp.nocost.avset.zen5.vs-llvm-slp.hi}{1.02}
\pndef{exp.nocost.avset.zen5.vs-llvm-slp.win}{146}
\pndef{exp.nocost.avset.zen5.vs-llvm-slp.tie}{358}
\pndef{exp.nocost.avset.zen5.vs-llvm-slp.loss}{143}
\pndef{exp.nocost.avset.zen5.vs-autovesk}{1.00}
\pndef{exp.nocost.avset.zen5.vs-autovesk.fine}{1.000}
\pndef{exp.nocost.avset.zen5.vs-autovesk.n}{647}
\pndef{exp.nocost.avset.zen5.vs-autovesk.lo}{1.00}
\pndef{exp.nocost.avset.zen5.vs-autovesk.hi}{1.00}
\pndef{exp.nocost.avset.zen5.vs-autovesk.win}{19}
\pndef{exp.nocost.avset.zen5.vs-autovesk.tie}{603}
\pndef{exp.nocost.avset.zen5.vs-autovesk.loss}{25}
\pndef{exp.nocost.nas.gold2.vs-idiom}{0.99}
\pndef{exp.nocost.nas.gold2.vs-idiom.fine}{0.994}
\pndef{exp.nocost.nas.gold2.vs-idiom.n}{7}
\pndef{exp.nocost.nas.gold2.vs-idiom.lo}{0.99}
\pndef{exp.nocost.nas.gold2.vs-idiom.hi}{1.00}
\pndef{exp.nocost.nas.gold2.vs-idiom.win}{0}
\pndef{exp.nocost.nas.gold2.vs-idiom.tie}{7}
\pndef{exp.nocost.nas.gold2.vs-idiom.loss}{0}
\pndef{exp.nocost.nas.gold2.vs-llvm-slp}{1.01}
\pndef{exp.nocost.nas.gold2.vs-llvm-slp.fine}{1.009}
\pndef{exp.nocost.nas.gold2.vs-llvm-slp.n}{7}
\pndef{exp.nocost.nas.gold2.vs-llvm-slp.lo}{1.00}
\pndef{exp.nocost.nas.gold2.vs-llvm-slp.hi}{1.02}
\pndef{exp.nocost.nas.gold2.vs-llvm-slp.win}{0}
\pndef{exp.nocost.nas.gold2.vs-llvm-slp.tie}{7}
\pndef{exp.nocost.nas.gold2.vs-llvm-slp.loss}{0}
\pndef{exp.nocost.nas.gold2.vs-autovesk}{0.98}
\pndef{exp.nocost.nas.gold2.vs-autovesk.fine}{0.981}
\pndef{exp.nocost.nas.gold2.vs-autovesk.n}{7}
\pndef{exp.nocost.nas.gold2.vs-autovesk.lo}{0.95}
\pndef{exp.nocost.nas.gold2.vs-autovesk.hi}{1.01}
\pndef{exp.nocost.nas.gold2.vs-autovesk.win}{0}
\pndef{exp.nocost.nas.gold2.vs-autovesk.tie}{6}
\pndef{exp.nocost.nas.gold2.vs-autovesk.loss}{1}
\pndef{exp.nocost.nas.gold512.vs-idiom}{1.00}
\pndef{exp.nocost.nas.gold512.vs-idiom.fine}{0.999}
\pndef{exp.nocost.nas.gold512.vs-idiom.n}{7}
\pndef{exp.nocost.nas.gold512.vs-idiom.lo}{1.00}
\pndef{exp.nocost.nas.gold512.vs-idiom.hi}{1.00}
\pndef{exp.nocost.nas.gold512.vs-idiom.win}{0}
\pndef{exp.nocost.nas.gold512.vs-idiom.tie}{7}
\pndef{exp.nocost.nas.gold512.vs-idiom.loss}{0}
\pndef{exp.nocost.nas.gold512.vs-llvm-slp}{1.01}
\pndef{exp.nocost.nas.gold512.vs-llvm-slp.fine}{1.006}
\pndef{exp.nocost.nas.gold512.vs-llvm-slp.n}{7}
\pndef{exp.nocost.nas.gold512.vs-llvm-slp.lo}{0.99}
\pndef{exp.nocost.nas.gold512.vs-llvm-slp.hi}{1.03}
\pndef{exp.nocost.nas.gold512.vs-llvm-slp.win}{0}
\pndef{exp.nocost.nas.gold512.vs-llvm-slp.tie}{7}
\pndef{exp.nocost.nas.gold512.vs-llvm-slp.loss}{0}
\pndef{exp.nocost.nas.gold512.vs-autovesk}{0.99}
\pndef{exp.nocost.nas.gold512.vs-autovesk.fine}{0.989}
\pndef{exp.nocost.nas.gold512.vs-autovesk.n}{7}
\pndef{exp.nocost.nas.gold512.vs-autovesk.lo}{0.95}
\pndef{exp.nocost.nas.gold512.vs-autovesk.hi}{1.01}
\pndef{exp.nocost.nas.gold512.vs-autovesk.win}{0}
\pndef{exp.nocost.nas.gold512.vs-autovesk.tie}{6}
\pndef{exp.nocost.nas.gold512.vs-autovesk.loss}{1}
\pndef{exp.nocost.nas.zen2.vs-idiom}{1.00}
\pndef{exp.nocost.nas.zen2.vs-idiom.fine}{0.998}
\pndef{exp.nocost.nas.zen2.vs-idiom.n}{7}
\pndef{exp.nocost.nas.zen2.vs-idiom.lo}{0.99}
\pndef{exp.nocost.nas.zen2.vs-idiom.hi}{1.00}
\pndef{exp.nocost.nas.zen2.vs-idiom.win}{0}
\pndef{exp.nocost.nas.zen2.vs-idiom.tie}{7}
\pndef{exp.nocost.nas.zen2.vs-idiom.loss}{0}
\pndef{exp.nocost.nas.zen2.vs-llvm-slp}{1.02}
\pndef{exp.nocost.nas.zen2.vs-llvm-slp.fine}{1.019}
\pndef{exp.nocost.nas.zen2.vs-llvm-slp.n}{7}
\pndef{exp.nocost.nas.zen2.vs-llvm-slp.lo}{1.00}
\pndef{exp.nocost.nas.zen2.vs-llvm-slp.hi}{1.05}
\pndef{exp.nocost.nas.zen2.vs-llvm-slp.win}{1}
\pndef{exp.nocost.nas.zen2.vs-llvm-slp.tie}{6}
\pndef{exp.nocost.nas.zen2.vs-llvm-slp.loss}{0}
\pndef{exp.nocost.nas.zen2.vs-autovesk}{1.01}
\pndef{exp.nocost.nas.zen2.vs-autovesk.fine}{1.013}
\pndef{exp.nocost.nas.zen2.vs-autovesk.n}{7}
\pndef{exp.nocost.nas.zen2.vs-autovesk.lo}{0.99}
\pndef{exp.nocost.nas.zen2.vs-autovesk.hi}{1.04}
\pndef{exp.nocost.nas.zen2.vs-autovesk.win}{0}
\pndef{exp.nocost.nas.zen2.vs-autovesk.tie}{7}
\pndef{exp.nocost.nas.zen2.vs-autovesk.loss}{0}
\pndef{exp.nocost.nas.zen5.vs-idiom}{1.00}
\pndef{exp.nocost.nas.zen5.vs-idiom.fine}{1.003}
\pndef{exp.nocost.nas.zen5.vs-idiom.n}{7}
\pndef{exp.nocost.nas.zen5.vs-idiom.lo}{0.99}
\pndef{exp.nocost.nas.zen5.vs-idiom.hi}{1.02}
\pndef{exp.nocost.nas.zen5.vs-idiom.win}{1}
\pndef{exp.nocost.nas.zen5.vs-idiom.tie}{6}
\pndef{exp.nocost.nas.zen5.vs-idiom.loss}{0}
\pndef{exp.nocost.nas.zen5.vs-llvm-slp}{1.03}
\pndef{exp.nocost.nas.zen5.vs-llvm-slp.fine}{1.030}
\pndef{exp.nocost.nas.zen5.vs-llvm-slp.n}{7}
\pndef{exp.nocost.nas.zen5.vs-llvm-slp.lo}{1.00}
\pndef{exp.nocost.nas.zen5.vs-llvm-slp.hi}{1.10}
\pndef{exp.nocost.nas.zen5.vs-llvm-slp.win}{1}
\pndef{exp.nocost.nas.zen5.vs-llvm-slp.tie}{6}
\pndef{exp.nocost.nas.zen5.vs-llvm-slp.loss}{0}
\pndef{exp.nocost.nas.zen5.vs-autovesk}{1.00}
\pndef{exp.nocost.nas.zen5.vs-autovesk.fine}{1.002}
\pndef{exp.nocost.nas.zen5.vs-autovesk.n}{7}
\pndef{exp.nocost.nas.zen5.vs-autovesk.lo}{1.00}
\pndef{exp.nocost.nas.zen5.vs-autovesk.hi}{1.01}
\pndef{exp.nocost.nas.zen5.vs-autovesk.win}{0}
\pndef{exp.nocost.nas.zen5.vs-autovesk.tie}{7}
\pndef{exp.nocost.nas.zen5.vs-autovesk.loss}{0}
\pndef{exp.tti.vegen.gold2.vs-idiom}{1.00}
\pndef{exp.tti.vegen.gold2.vs-idiom.fine}{0.997}
\pndef{exp.tti.vegen.gold2.vs-idiom.n}{35}
\pndef{exp.tti.vegen.gold2.vs-idiom.lo}{0.95}
\pndef{exp.tti.vegen.gold2.vs-idiom.hi}{1.04}
\pndef{exp.tti.vegen.gold2.vs-idiom.win}{9}
\pndef{exp.tti.vegen.gold2.vs-idiom.tie}{15}
\pndef{exp.tti.vegen.gold2.vs-idiom.loss}{11}
\pndef{exp.tti.vegen.gold2.vs-llvm-slp}{1.13}
\pndef{exp.tti.vegen.gold2.vs-llvm-slp.fine}{1.126}
\pndef{exp.tti.vegen.gold2.vs-llvm-slp.n}{35}
\pndef{exp.tti.vegen.gold2.vs-llvm-slp.lo}{1.01}
\pndef{exp.tti.vegen.gold2.vs-llvm-slp.hi}{1.28}
\pndef{exp.tti.vegen.gold2.vs-llvm-slp.win}{9}
\pndef{exp.tti.vegen.gold2.vs-llvm-slp.tie}{23}
\pndef{exp.tti.vegen.gold2.vs-llvm-slp.loss}{3}
\pndef{exp.tti.vegen.gold2.vs-autovesk}{1.22}
\pndef{exp.tti.vegen.gold2.vs-autovesk.fine}{1.222}
\pndef{exp.tti.vegen.gold2.vs-autovesk.n}{35}
\pndef{exp.tti.vegen.gold2.vs-autovesk.lo}{1.07}
\pndef{exp.tti.vegen.gold2.vs-autovesk.hi}{1.43}
\pndef{exp.tti.vegen.gold2.vs-autovesk.win}{14}
\pndef{exp.tti.vegen.gold2.vs-autovesk.tie}{16}
\pndef{exp.tti.vegen.gold2.vs-autovesk.loss}{5}
\pndef{exp.tti.vegen.gold512.vs-idiom}{1.01}
\pndef{exp.tti.vegen.gold512.vs-idiom.fine}{1.013}
\pndef{exp.tti.vegen.gold512.vs-idiom.n}{35}
\pndef{exp.tti.vegen.gold512.vs-idiom.lo}{0.99}
\pndef{exp.tti.vegen.gold512.vs-idiom.hi}{1.04}
\pndef{exp.tti.vegen.gold512.vs-idiom.win}{4}
\pndef{exp.tti.vegen.gold512.vs-idiom.tie}{30}
\pndef{exp.tti.vegen.gold512.vs-idiom.loss}{1}
\pndef{exp.tti.vegen.gold512.vs-llvm-slp}{1.13}
\pndef{exp.tti.vegen.gold512.vs-llvm-slp.fine}{1.132}
\pndef{exp.tti.vegen.gold512.vs-llvm-slp.n}{35}
\pndef{exp.tti.vegen.gold512.vs-llvm-slp.lo}{1.01}
\pndef{exp.tti.vegen.gold512.vs-llvm-slp.hi}{1.30}
\pndef{exp.tti.vegen.gold512.vs-llvm-slp.win}{11}
\pndef{exp.tti.vegen.gold512.vs-llvm-slp.tie}{13}
\pndef{exp.tti.vegen.gold512.vs-llvm-slp.loss}{11}
\pndef{exp.tti.vegen.gold512.vs-autovesk}{1.15}
\pndef{exp.tti.vegen.gold512.vs-autovesk.fine}{1.154}
\pndef{exp.tti.vegen.gold512.vs-autovesk.n}{35}
\pndef{exp.tti.vegen.gold512.vs-autovesk.lo}{1.05}
\pndef{exp.tti.vegen.gold512.vs-autovesk.hi}{1.30}
\pndef{exp.tti.vegen.gold512.vs-autovesk.win}{15}
\pndef{exp.tti.vegen.gold512.vs-autovesk.tie}{16}
\pndef{exp.tti.vegen.gold512.vs-autovesk.loss}{4}
\pndef{exp.tti.vegen.zen2.vs-idiom}{1.04}
\pndef{exp.tti.vegen.zen2.vs-idiom.fine}{1.043}
\pndef{exp.tti.vegen.zen2.vs-idiom.n}{35}
\pndef{exp.tti.vegen.zen2.vs-idiom.lo}{0.97}
\pndef{exp.tti.vegen.zen2.vs-idiom.hi}{1.14}
\pndef{exp.tti.vegen.zen2.vs-idiom.win}{5}
\pndef{exp.tti.vegen.zen2.vs-idiom.tie}{22}
\pndef{exp.tti.vegen.zen2.vs-idiom.loss}{8}
\pndef{exp.tti.vegen.zen2.vs-llvm-slp}{1.12}
\pndef{exp.tti.vegen.zen2.vs-llvm-slp.fine}{1.123}
\pndef{exp.tti.vegen.zen2.vs-llvm-slp.n}{35}
\pndef{exp.tti.vegen.zen2.vs-llvm-slp.lo}{1.01}
\pndef{exp.tti.vegen.zen2.vs-llvm-slp.hi}{1.28}
\pndef{exp.tti.vegen.zen2.vs-llvm-slp.win}{10}
\pndef{exp.tti.vegen.zen2.vs-llvm-slp.tie}{20}
\pndef{exp.tti.vegen.zen2.vs-llvm-slp.loss}{5}
\pndef{exp.tti.vegen.zen2.vs-autovesk}{1.29}
\pndef{exp.tti.vegen.zen2.vs-autovesk.fine}{1.286}
\pndef{exp.tti.vegen.zen2.vs-autovesk.n}{35}
\pndef{exp.tti.vegen.zen2.vs-autovesk.lo}{1.10}
\pndef{exp.tti.vegen.zen2.vs-autovesk.hi}{1.51}
\pndef{exp.tti.vegen.zen2.vs-autovesk.win}{14}
\pndef{exp.tti.vegen.zen2.vs-autovesk.tie}{17}
\pndef{exp.tti.vegen.zen2.vs-autovesk.loss}{4}
\pndef{exp.tti.vegen.zen5.vs-idiom}{1.01}
\pndef{exp.tti.vegen.zen5.vs-idiom.fine}{1.008}
\pndef{exp.tti.vegen.zen5.vs-idiom.n}{35}
\pndef{exp.tti.vegen.zen5.vs-idiom.lo}{0.96}
\pndef{exp.tti.vegen.zen5.vs-idiom.hi}{1.06}
\pndef{exp.tti.vegen.zen5.vs-idiom.win}{7}
\pndef{exp.tti.vegen.zen5.vs-idiom.tie}{22}
\pndef{exp.tti.vegen.zen5.vs-idiom.loss}{6}
\pndef{exp.tti.vegen.zen5.vs-llvm-slp}{1.13}
\pndef{exp.tti.vegen.zen5.vs-llvm-slp.fine}{1.131}
\pndef{exp.tti.vegen.zen5.vs-llvm-slp.n}{35}
\pndef{exp.tti.vegen.zen5.vs-llvm-slp.lo}{1.03}
\pndef{exp.tti.vegen.zen5.vs-llvm-slp.hi}{1.28}
\pndef{exp.tti.vegen.zen5.vs-llvm-slp.win}{8}
\pndef{exp.tti.vegen.zen5.vs-llvm-slp.tie}{24}
\pndef{exp.tti.vegen.zen5.vs-llvm-slp.loss}{3}
\pndef{exp.tti.vegen.zen5.vs-autovesk}{1.20}
\pndef{exp.tti.vegen.zen5.vs-autovesk.fine}{1.199}
\pndef{exp.tti.vegen.zen5.vs-autovesk.n}{35}
\pndef{exp.tti.vegen.zen5.vs-autovesk.lo}{1.08}
\pndef{exp.tti.vegen.zen5.vs-autovesk.hi}{1.35}
\pndef{exp.tti.vegen.zen5.vs-autovesk.win}{13}
\pndef{exp.tti.vegen.zen5.vs-autovesk.tie}{20}
\pndef{exp.tti.vegen.zen5.vs-autovesk.loss}{2}
\pndef{exp.tti.avset.gold2.vs-idiom}{1.01}
\pndef{exp.tti.avset.gold2.vs-idiom.fine}{1.005}
\pndef{exp.tti.avset.gold2.vs-idiom.n}{647}
\pndef{exp.tti.avset.gold2.vs-idiom.lo}{1.00}
\pndef{exp.tti.avset.gold2.vs-idiom.hi}{1.01}
\pndef{exp.tti.avset.gold2.vs-idiom.win}{28}
\pndef{exp.tti.avset.gold2.vs-idiom.tie}{613}
\pndef{exp.tti.avset.gold2.vs-idiom.loss}{6}
\pndef{exp.tti.avset.gold2.vs-llvm-slp}{1.02}
\pndef{exp.tti.avset.gold2.vs-llvm-slp.fine}{1.024}
\pndef{exp.tti.avset.gold2.vs-llvm-slp.n}{647}
\pndef{exp.tti.avset.gold2.vs-llvm-slp.lo}{0.99}
\pndef{exp.tti.avset.gold2.vs-llvm-slp.hi}{1.06}
\pndef{exp.tti.avset.gold2.vs-llvm-slp.win}{154}
\pndef{exp.tti.avset.gold2.vs-llvm-slp.tie}{419}
\pndef{exp.tti.avset.gold2.vs-llvm-slp.loss}{74}
\pndef{exp.tti.avset.gold2.vs-autovesk}{1.00}
\pndef{exp.tti.avset.gold2.vs-autovesk.fine}{1.000}
\pndef{exp.tti.avset.gold2.vs-autovesk.n}{647}
\pndef{exp.tti.avset.gold2.vs-autovesk.lo}{1.00}
\pndef{exp.tti.avset.gold2.vs-autovesk.hi}{1.00}
\pndef{exp.tti.avset.gold2.vs-autovesk.win}{7}
\pndef{exp.tti.avset.gold2.vs-autovesk.tie}{633}
\pndef{exp.tti.avset.gold2.vs-autovesk.loss}{7}
\pndef{exp.tti.avset.gold512.vs-idiom}{1.00}
\pndef{exp.tti.avset.gold512.vs-idiom.fine}{1.005}
\pndef{exp.tti.avset.gold512.vs-idiom.n}{647}
\pndef{exp.tti.avset.gold512.vs-idiom.lo}{1.00}
\pndef{exp.tti.avset.gold512.vs-idiom.hi}{1.01}
\pndef{exp.tti.avset.gold512.vs-idiom.win}{29}
\pndef{exp.tti.avset.gold512.vs-idiom.tie}{605}
\pndef{exp.tti.avset.gold512.vs-idiom.loss}{13}
\pndef{exp.tti.avset.gold512.vs-llvm-slp}{1.04}
\pndef{exp.tti.avset.gold512.vs-llvm-slp.fine}{1.037}
\pndef{exp.tti.avset.gold512.vs-llvm-slp.n}{647}
\pndef{exp.tti.avset.gold512.vs-llvm-slp.lo}{1.01}
\pndef{exp.tti.avset.gold512.vs-llvm-slp.hi}{1.08}
\pndef{exp.tti.avset.gold512.vs-llvm-slp.win}{144}
\pndef{exp.tti.avset.gold512.vs-llvm-slp.tie}{458}
\pndef{exp.tti.avset.gold512.vs-llvm-slp.loss}{45}
\pndef{exp.tti.avset.gold512.vs-autovesk}{1.02}
\pndef{exp.tti.avset.gold512.vs-autovesk.fine}{1.015}
\pndef{exp.tti.avset.gold512.vs-autovesk.n}{647}
\pndef{exp.tti.avset.gold512.vs-autovesk.lo}{1.00}
\pndef{exp.tti.avset.gold512.vs-autovesk.hi}{1.03}
\pndef{exp.tti.avset.gold512.vs-autovesk.win}{55}
\pndef{exp.tti.avset.gold512.vs-autovesk.tie}{580}
\pndef{exp.tti.avset.gold512.vs-autovesk.loss}{12}
\pndef{exp.tti.avset.zen2.vs-idiom}{1.00}
\pndef{exp.tti.avset.zen2.vs-idiom.fine}{1.004}
\pndef{exp.tti.avset.zen2.vs-idiom.n}{647}
\pndef{exp.tti.avset.zen2.vs-idiom.lo}{1.00}
\pndef{exp.tti.avset.zen2.vs-idiom.hi}{1.01}
\pndef{exp.tti.avset.zen2.vs-idiom.win}{27}
\pndef{exp.tti.avset.zen2.vs-idiom.tie}{608}
\pndef{exp.tti.avset.zen2.vs-idiom.loss}{12}
\pndef{exp.tti.avset.zen2.vs-llvm-slp}{1.02}
\pndef{exp.tti.avset.zen2.vs-llvm-slp.fine}{1.019}
\pndef{exp.tti.avset.zen2.vs-llvm-slp.n}{647}
\pndef{exp.tti.avset.zen2.vs-llvm-slp.lo}{1.00}
\pndef{exp.tti.avset.zen2.vs-llvm-slp.hi}{1.05}
\pndef{exp.tti.avset.zen2.vs-llvm-slp.win}{92}
\pndef{exp.tti.avset.zen2.vs-llvm-slp.tie}{506}
\pndef{exp.tti.avset.zen2.vs-llvm-slp.loss}{49}
\pndef{exp.tti.avset.zen2.vs-autovesk}{1.00}
\pndef{exp.tti.avset.zen2.vs-autovesk.fine}{1.001}
\pndef{exp.tti.avset.zen2.vs-autovesk.n}{647}
\pndef{exp.tti.avset.zen2.vs-autovesk.lo}{1.00}
\pndef{exp.tti.avset.zen2.vs-autovesk.hi}{1.00}
\pndef{exp.tti.avset.zen2.vs-autovesk.win}{14}
\pndef{exp.tti.avset.zen2.vs-autovesk.tie}{617}
\pndef{exp.tti.avset.zen2.vs-autovesk.loss}{16}
\pndef{exp.tti.avset.zen5.vs-idiom}{1.00}
\pndef{exp.tti.avset.zen5.vs-idiom.fine}{1.001}
\pndef{exp.tti.avset.zen5.vs-idiom.n}{647}
\pndef{exp.tti.avset.zen5.vs-idiom.lo}{1.00}
\pndef{exp.tti.avset.zen5.vs-idiom.hi}{1.00}
\pndef{exp.tti.avset.zen5.vs-idiom.win}{18}
\pndef{exp.tti.avset.zen5.vs-idiom.tie}{616}
\pndef{exp.tti.avset.zen5.vs-idiom.loss}{13}
\pndef{exp.tti.avset.zen5.vs-llvm-slp}{1.01}
\pndef{exp.tti.avset.zen5.vs-llvm-slp.fine}{1.006}
\pndef{exp.tti.avset.zen5.vs-llvm-slp.n}{647}
\pndef{exp.tti.avset.zen5.vs-llvm-slp.lo}{0.99}
\pndef{exp.tti.avset.zen5.vs-llvm-slp.hi}{1.02}
\pndef{exp.tti.avset.zen5.vs-llvm-slp.win}{150}
\pndef{exp.tti.avset.zen5.vs-llvm-slp.tie}{353}
\pndef{exp.tti.avset.zen5.vs-llvm-slp.loss}{144}
\pndef{exp.tti.avset.zen5.vs-autovesk}{1.00}
\pndef{exp.tti.avset.zen5.vs-autovesk.fine}{1.000}
\pndef{exp.tti.avset.zen5.vs-autovesk.n}{647}
\pndef{exp.tti.avset.zen5.vs-autovesk.lo}{1.00}
\pndef{exp.tti.avset.zen5.vs-autovesk.hi}{1.00}
\pndef{exp.tti.avset.zen5.vs-autovesk.win}{18}
\pndef{exp.tti.avset.zen5.vs-autovesk.tie}{604}
\pndef{exp.tti.avset.zen5.vs-autovesk.loss}{25}
\pndef{exp.tti.nas.gold2.vs-idiom}{1.01}
\pndef{exp.tti.nas.gold2.vs-idiom.fine}{1.010}
\pndef{exp.tti.nas.gold2.vs-idiom.n}{7}
\pndef{exp.tti.nas.gold2.vs-idiom.lo}{0.99}
\pndef{exp.tti.nas.gold2.vs-idiom.hi}{1.04}
\pndef{exp.tti.nas.gold2.vs-idiom.win}{1}
\pndef{exp.tti.nas.gold2.vs-idiom.tie}{6}
\pndef{exp.tti.nas.gold2.vs-idiom.loss}{0}
\pndef{exp.tti.nas.gold2.vs-llvm-slp}{1.02}
\pndef{exp.tti.nas.gold2.vs-llvm-slp.fine}{1.020}
\pndef{exp.tti.nas.gold2.vs-llvm-slp.n}{7}
\pndef{exp.tti.nas.gold2.vs-llvm-slp.lo}{1.00}
\pndef{exp.tti.nas.gold2.vs-llvm-slp.hi}{1.05}
\pndef{exp.tti.nas.gold2.vs-llvm-slp.win}{1}
\pndef{exp.tti.nas.gold2.vs-llvm-slp.tie}{6}
\pndef{exp.tti.nas.gold2.vs-llvm-slp.loss}{0}
\pndef{exp.tti.nas.gold2.vs-autovesk}{1.01}
\pndef{exp.tti.nas.gold2.vs-autovesk.fine}{1.015}
\pndef{exp.tti.nas.gold2.vs-autovesk.n}{7}
\pndef{exp.tti.nas.gold2.vs-autovesk.lo}{1.00}
\pndef{exp.tti.nas.gold2.vs-autovesk.hi}{1.04}
\pndef{exp.tti.nas.gold2.vs-autovesk.win}{1}
\pndef{exp.tti.nas.gold2.vs-autovesk.tie}{6}
\pndef{exp.tti.nas.gold2.vs-autovesk.loss}{0}
\pndef{exp.tti.nas.gold512.vs-idiom}{1.00}
\pndef{exp.tti.nas.gold512.vs-idiom.fine}{1.001}
\pndef{exp.tti.nas.gold512.vs-idiom.n}{7}
\pndef{exp.tti.nas.gold512.vs-idiom.lo}{0.98}
\pndef{exp.tti.nas.gold512.vs-idiom.hi}{1.03}
\pndef{exp.tti.nas.gold512.vs-idiom.win}{0}
\pndef{exp.tti.nas.gold512.vs-idiom.tie}{7}
\pndef{exp.tti.nas.gold512.vs-idiom.loss}{0}
\pndef{exp.tti.nas.gold512.vs-llvm-slp}{1.01}
\pndef{exp.tti.nas.gold512.vs-llvm-slp.fine}{1.007}
\pndef{exp.tti.nas.gold512.vs-llvm-slp.n}{7}
\pndef{exp.tti.nas.gold512.vs-llvm-slp.lo}{0.99}
\pndef{exp.tti.nas.gold512.vs-llvm-slp.hi}{1.03}
\pndef{exp.tti.nas.gold512.vs-llvm-slp.win}{0}
\pndef{exp.tti.nas.gold512.vs-llvm-slp.tie}{7}
\pndef{exp.tti.nas.gold512.vs-llvm-slp.loss}{0}
\pndef{exp.tti.nas.gold512.vs-autovesk}{1.01}
\pndef{exp.tti.nas.gold512.vs-autovesk.fine}{1.008}
\pndef{exp.tti.nas.gold512.vs-autovesk.n}{7}
\pndef{exp.tti.nas.gold512.vs-autovesk.lo}{0.99}
\pndef{exp.tti.nas.gold512.vs-autovesk.hi}{1.03}
\pndef{exp.tti.nas.gold512.vs-autovesk.win}{0}
\pndef{exp.tti.nas.gold512.vs-autovesk.tie}{7}
\pndef{exp.tti.nas.gold512.vs-autovesk.loss}{0}
\pndef{exp.tti.nas.zen2.vs-idiom}{1.00}
\pndef{exp.tti.nas.zen2.vs-idiom.fine}{0.996}
\pndef{exp.tti.nas.zen2.vs-idiom.n}{7}
\pndef{exp.tti.nas.zen2.vs-idiom.lo}{0.99}
\pndef{exp.tti.nas.zen2.vs-idiom.hi}{1.00}
\pndef{exp.tti.nas.zen2.vs-idiom.win}{0}
\pndef{exp.tti.nas.zen2.vs-idiom.tie}{7}
\pndef{exp.tti.nas.zen2.vs-idiom.loss}{0}
\pndef{exp.tti.nas.zen2.vs-llvm-slp}{1.02}
\pndef{exp.tti.nas.zen2.vs-llvm-slp.fine}{1.016}
\pndef{exp.tti.nas.zen2.vs-llvm-slp.n}{7}
\pndef{exp.tti.nas.zen2.vs-llvm-slp.lo}{1.00}
\pndef{exp.tti.nas.zen2.vs-llvm-slp.hi}{1.05}
\pndef{exp.tti.nas.zen2.vs-llvm-slp.win}{1}
\pndef{exp.tti.nas.zen2.vs-llvm-slp.tie}{6}
\pndef{exp.tti.nas.zen2.vs-llvm-slp.loss}{0}
\pndef{exp.tti.nas.zen2.vs-autovesk}{1.01}
\pndef{exp.tti.nas.zen2.vs-autovesk.fine}{1.012}
\pndef{exp.tti.nas.zen2.vs-autovesk.n}{7}
\pndef{exp.tti.nas.zen2.vs-autovesk.lo}{1.00}
\pndef{exp.tti.nas.zen2.vs-autovesk.hi}{1.03}
\pndef{exp.tti.nas.zen2.vs-autovesk.win}{0}
\pndef{exp.tti.nas.zen2.vs-autovesk.tie}{7}
\pndef{exp.tti.nas.zen2.vs-autovesk.loss}{0}
\pndef{exp.tti.nas.zen5.vs-idiom}{1.00}
\pndef{exp.tti.nas.zen5.vs-idiom.fine}{1.000}
\pndef{exp.tti.nas.zen5.vs-idiom.n}{7}
\pndef{exp.tti.nas.zen5.vs-idiom.lo}{0.99}
\pndef{exp.tti.nas.zen5.vs-idiom.hi}{1.00}
\pndef{exp.tti.nas.zen5.vs-idiom.win}{0}
\pndef{exp.tti.nas.zen5.vs-idiom.tie}{7}
\pndef{exp.tti.nas.zen5.vs-idiom.loss}{0}
\pndef{exp.tti.nas.zen5.vs-llvm-slp}{1.03}
\pndef{exp.tti.nas.zen5.vs-llvm-slp.fine}{1.033}
\pndef{exp.tti.nas.zen5.vs-llvm-slp.n}{7}
\pndef{exp.tti.nas.zen5.vs-llvm-slp.lo}{1.00}
\pndef{exp.tti.nas.zen5.vs-llvm-slp.hi}{1.10}
\pndef{exp.tti.nas.zen5.vs-llvm-slp.win}{1}
\pndef{exp.tti.nas.zen5.vs-llvm-slp.tie}{6}
\pndef{exp.tti.nas.zen5.vs-llvm-slp.loss}{0}
\pndef{exp.tti.nas.zen5.vs-autovesk}{1.00}
\pndef{exp.tti.nas.zen5.vs-autovesk.fine}{1.002}
\pndef{exp.tti.nas.zen5.vs-autovesk.n}{7}
\pndef{exp.tti.nas.zen5.vs-autovesk.lo}{1.00}
\pndef{exp.tti.nas.zen5.vs-autovesk.hi}{1.00}
\pndef{exp.tti.nas.zen5.vs-autovesk.win}{0}
\pndef{exp.tti.nas.zen5.vs-autovesk.tie}{7}
\pndef{exp.tti.nas.zen5.vs-autovesk.loss}{0}
\pndef{exp.noslp.vegen.gold2.vs-idiom}{1.00}
\pndef{exp.noslp.vegen.gold2.vs-idiom.fine}{0.999}
\pndef{exp.noslp.vegen.gold2.vs-idiom.n}{35}
\pndef{exp.noslp.vegen.gold2.vs-idiom.lo}{0.99}
\pndef{exp.noslp.vegen.gold2.vs-idiom.hi}{1.00}
\pndef{exp.noslp.vegen.gold2.vs-idiom.win}{0}
\pndef{exp.noslp.vegen.gold2.vs-idiom.tie}{34}
\pndef{exp.noslp.vegen.gold2.vs-idiom.loss}{1}
\pndef{exp.noslp.vegen.gold2.vs-llvm-slp}{1.12}
\pndef{exp.noslp.vegen.gold2.vs-llvm-slp.fine}{1.125}
\pndef{exp.noslp.vegen.gold2.vs-llvm-slp.n}{35}
\pndef{exp.noslp.vegen.gold2.vs-llvm-slp.lo}{0.99}
\pndef{exp.noslp.vegen.gold2.vs-llvm-slp.hi}{1.29}
\pndef{exp.noslp.vegen.gold2.vs-llvm-slp.win}{16}
\pndef{exp.noslp.vegen.gold2.vs-llvm-slp.tie}{9}
\pndef{exp.noslp.vegen.gold2.vs-llvm-slp.loss}{10}
\pndef{exp.noslp.vegen.gold2.vs-autovesk}{1.22}
\pndef{exp.noslp.vegen.gold2.vs-autovesk.fine}{1.221}
\pndef{exp.noslp.vegen.gold2.vs-autovesk.n}{35}
\pndef{exp.noslp.vegen.gold2.vs-autovesk.lo}{1.07}
\pndef{exp.noslp.vegen.gold2.vs-autovesk.hi}{1.43}
\pndef{exp.noslp.vegen.gold2.vs-autovesk.win}{16}
\pndef{exp.noslp.vegen.gold2.vs-autovesk.tie}{12}
\pndef{exp.noslp.vegen.gold2.vs-autovesk.loss}{7}
\pndef{exp.noslp.vegen.gold512.vs-idiom}{1.01}
\pndef{exp.noslp.vegen.gold512.vs-idiom.fine}{1.008}
\pndef{exp.noslp.vegen.gold512.vs-idiom.n}{35}
\pndef{exp.noslp.vegen.gold512.vs-idiom.lo}{0.99}
\pndef{exp.noslp.vegen.gold512.vs-idiom.hi}{1.03}
\pndef{exp.noslp.vegen.gold512.vs-idiom.win}{6}
\pndef{exp.noslp.vegen.gold512.vs-idiom.tie}{27}
\pndef{exp.noslp.vegen.gold512.vs-idiom.loss}{2}
\pndef{exp.noslp.vegen.gold512.vs-llvm-slp}{1.11}
\pndef{exp.noslp.vegen.gold512.vs-llvm-slp.fine}{1.107}
\pndef{exp.noslp.vegen.gold512.vs-llvm-slp.n}{35}
\pndef{exp.noslp.vegen.gold512.vs-llvm-slp.lo}{0.98}
\pndef{exp.noslp.vegen.gold512.vs-llvm-slp.hi}{1.27}
\pndef{exp.noslp.vegen.gold512.vs-llvm-slp.win}{11}
\pndef{exp.noslp.vegen.gold512.vs-llvm-slp.tie}{9}
\pndef{exp.noslp.vegen.gold512.vs-llvm-slp.loss}{15}
\pndef{exp.noslp.vegen.gold512.vs-autovesk}{1.14}
\pndef{exp.noslp.vegen.gold512.vs-autovesk.fine}{1.138}
\pndef{exp.noslp.vegen.gold512.vs-autovesk.n}{35}
\pndef{exp.noslp.vegen.gold512.vs-autovesk.lo}{1.04}
\pndef{exp.noslp.vegen.gold512.vs-autovesk.hi}{1.27}
\pndef{exp.noslp.vegen.gold512.vs-autovesk.win}{11}
\pndef{exp.noslp.vegen.gold512.vs-autovesk.tie}{22}
\pndef{exp.noslp.vegen.gold512.vs-autovesk.loss}{2}
\pndef{exp.noslp.vegen.zen2.vs-idiom}{1.01}
\pndef{exp.noslp.vegen.zen2.vs-idiom.fine}{1.014}
\pndef{exp.noslp.vegen.zen2.vs-idiom.n}{35}
\pndef{exp.noslp.vegen.zen2.vs-idiom.lo}{0.99}
\pndef{exp.noslp.vegen.zen2.vs-idiom.hi}{1.04}
\pndef{exp.noslp.vegen.zen2.vs-idiom.win}{3}
\pndef{exp.noslp.vegen.zen2.vs-idiom.tie}{31}
\pndef{exp.noslp.vegen.zen2.vs-idiom.loss}{1}
\pndef{exp.noslp.vegen.zen2.vs-llvm-slp}{1.05}
\pndef{exp.noslp.vegen.zen2.vs-llvm-slp.fine}{1.049}
\pndef{exp.noslp.vegen.zen2.vs-llvm-slp.n}{35}
\pndef{exp.noslp.vegen.zen2.vs-llvm-slp.lo}{0.93}
\pndef{exp.noslp.vegen.zen2.vs-llvm-slp.hi}{1.20}
\pndef{exp.noslp.vegen.zen2.vs-llvm-slp.win}{8}
\pndef{exp.noslp.vegen.zen2.vs-llvm-slp.tie}{15}
\pndef{exp.noslp.vegen.zen2.vs-llvm-slp.loss}{12}
\pndef{exp.noslp.vegen.zen2.vs-autovesk}{1.20}
\pndef{exp.noslp.vegen.zen2.vs-autovesk.fine}{1.196}
\pndef{exp.noslp.vegen.zen2.vs-autovesk.n}{35}
\pndef{exp.noslp.vegen.zen2.vs-autovesk.lo}{1.03}
\pndef{exp.noslp.vegen.zen2.vs-autovesk.hi}{1.43}
\pndef{exp.noslp.vegen.zen2.vs-autovesk.win}{12}
\pndef{exp.noslp.vegen.zen2.vs-autovesk.tie}{14}
\pndef{exp.noslp.vegen.zen2.vs-autovesk.loss}{9}
\pndef{exp.noslp.vegen.zen5.vs-idiom}{1.00}
\pndef{exp.noslp.vegen.zen5.vs-idiom.fine}{1.000}
\pndef{exp.noslp.vegen.zen5.vs-idiom.n}{35}
\pndef{exp.noslp.vegen.zen5.vs-idiom.lo}{0.99}
\pndef{exp.noslp.vegen.zen5.vs-idiom.hi}{1.01}
\pndef{exp.noslp.vegen.zen5.vs-idiom.win}{1}
\pndef{exp.noslp.vegen.zen5.vs-idiom.tie}{33}
\pndef{exp.noslp.vegen.zen5.vs-idiom.loss}{1}
\pndef{exp.noslp.vegen.zen5.vs-llvm-slp}{1.12}
\pndef{exp.noslp.vegen.zen5.vs-llvm-slp.fine}{1.115}
\pndef{exp.noslp.vegen.zen5.vs-llvm-slp.n}{35}
\pndef{exp.noslp.vegen.zen5.vs-llvm-slp.lo}{0.99}
\pndef{exp.noslp.vegen.zen5.vs-llvm-slp.hi}{1.27}
\pndef{exp.noslp.vegen.zen5.vs-llvm-slp.win}{9}
\pndef{exp.noslp.vegen.zen5.vs-llvm-slp.tie}{18}
\pndef{exp.noslp.vegen.zen5.vs-llvm-slp.loss}{8}
\pndef{exp.noslp.vegen.zen5.vs-autovesk}{1.18}
\pndef{exp.noslp.vegen.zen5.vs-autovesk.fine}{1.179}
\pndef{exp.noslp.vegen.zen5.vs-autovesk.n}{35}
\pndef{exp.noslp.vegen.zen5.vs-autovesk.lo}{1.05}
\pndef{exp.noslp.vegen.zen5.vs-autovesk.hi}{1.35}
\pndef{exp.noslp.vegen.zen5.vs-autovesk.win}{13}
\pndef{exp.noslp.vegen.zen5.vs-autovesk.tie}{16}
\pndef{exp.noslp.vegen.zen5.vs-autovesk.loss}{6}
\pndef{exp.noslp.avset.gold2.vs-idiom}{1.00}
\pndef{exp.noslp.avset.gold2.vs-idiom.fine}{0.999}
\pndef{exp.noslp.avset.gold2.vs-idiom.n}{647}
\pndef{exp.noslp.avset.gold2.vs-idiom.lo}{1.00}
\pndef{exp.noslp.avset.gold2.vs-idiom.hi}{1.00}
\pndef{exp.noslp.avset.gold2.vs-idiom.win}{11}
\pndef{exp.noslp.avset.gold2.vs-idiom.tie}{626}
\pndef{exp.noslp.avset.gold2.vs-idiom.loss}{10}
\pndef{exp.noslp.avset.gold2.vs-llvm-slp}{1.02}
\pndef{exp.noslp.avset.gold2.vs-llvm-slp.fine}{1.018}
\pndef{exp.noslp.avset.gold2.vs-llvm-slp.n}{647}
\pndef{exp.noslp.avset.gold2.vs-llvm-slp.lo}{0.99}
\pndef{exp.noslp.avset.gold2.vs-llvm-slp.hi}{1.06}
\pndef{exp.noslp.avset.gold2.vs-llvm-slp.win}{147}
\pndef{exp.noslp.avset.gold2.vs-llvm-slp.tie}{400}
\pndef{exp.noslp.avset.gold2.vs-llvm-slp.loss}{100}
\pndef{exp.noslp.avset.gold2.vs-autovesk}{1.00}
\pndef{exp.noslp.avset.gold2.vs-autovesk.fine}{0.995}
\pndef{exp.noslp.avset.gold2.vs-autovesk.n}{647}
\pndef{exp.noslp.avset.gold2.vs-autovesk.lo}{0.99}
\pndef{exp.noslp.avset.gold2.vs-autovesk.hi}{1.00}
\pndef{exp.noslp.avset.gold2.vs-autovesk.win}{11}
\pndef{exp.noslp.avset.gold2.vs-autovesk.tie}{607}
\pndef{exp.noslp.avset.gold2.vs-autovesk.loss}{29}
\pndef{exp.noslp.avset.gold512.vs-idiom}{1.00}
\pndef{exp.noslp.avset.gold512.vs-idiom.fine}{0.997}
\pndef{exp.noslp.avset.gold512.vs-idiom.n}{647}
\pndef{exp.noslp.avset.gold512.vs-idiom.lo}{0.99}
\pndef{exp.noslp.avset.gold512.vs-idiom.hi}{1.00}
\pndef{exp.noslp.avset.gold512.vs-idiom.win}{4}
\pndef{exp.noslp.avset.gold512.vs-idiom.tie}{629}
\pndef{exp.noslp.avset.gold512.vs-idiom.loss}{14}
\pndef{exp.noslp.avset.gold512.vs-llvm-slp}{1.03}
\pndef{exp.noslp.avset.gold512.vs-llvm-slp.fine}{1.032}
\pndef{exp.noslp.avset.gold512.vs-llvm-slp.n}{647}
\pndef{exp.noslp.avset.gold512.vs-llvm-slp.lo}{1.00}
\pndef{exp.noslp.avset.gold512.vs-llvm-slp.hi}{1.07}
\pndef{exp.noslp.avset.gold512.vs-llvm-slp.win}{143}
\pndef{exp.noslp.avset.gold512.vs-llvm-slp.tie}{432}
\pndef{exp.noslp.avset.gold512.vs-llvm-slp.loss}{72}
\pndef{exp.noslp.avset.gold512.vs-autovesk}{1.01}
\pndef{exp.noslp.avset.gold512.vs-autovesk.fine}{1.008}
\pndef{exp.noslp.avset.gold512.vs-autovesk.n}{647}
\pndef{exp.noslp.avset.gold512.vs-autovesk.lo}{1.00}
\pndef{exp.noslp.avset.gold512.vs-autovesk.hi}{1.02}
\pndef{exp.noslp.avset.gold512.vs-autovesk.win}{50}
\pndef{exp.noslp.avset.gold512.vs-autovesk.tie}{553}
\pndef{exp.noslp.avset.gold512.vs-autovesk.loss}{44}
\pndef{exp.noslp.avset.zen2.vs-idiom}{1.00}
\pndef{exp.noslp.avset.zen2.vs-idiom.fine}{1.004}
\pndef{exp.noslp.avset.zen2.vs-idiom.n}{647}
\pndef{exp.noslp.avset.zen2.vs-idiom.lo}{1.00}
\pndef{exp.noslp.avset.zen2.vs-idiom.hi}{1.01}
\pndef{exp.noslp.avset.zen2.vs-idiom.win}{20}
\pndef{exp.noslp.avset.zen2.vs-idiom.tie}{620}
\pndef{exp.noslp.avset.zen2.vs-idiom.loss}{7}
\pndef{exp.noslp.avset.zen2.vs-llvm-slp}{1.02}
\pndef{exp.noslp.avset.zen2.vs-llvm-slp.fine}{1.019}
\pndef{exp.noslp.avset.zen2.vs-llvm-slp.n}{647}
\pndef{exp.noslp.avset.zen2.vs-llvm-slp.lo}{1.00}
\pndef{exp.noslp.avset.zen2.vs-llvm-slp.hi}{1.04}
\pndef{exp.noslp.avset.zen2.vs-llvm-slp.win}{93}
\pndef{exp.noslp.avset.zen2.vs-llvm-slp.tie}{491}
\pndef{exp.noslp.avset.zen2.vs-llvm-slp.loss}{63}
\pndef{exp.noslp.avset.zen2.vs-autovesk}{1.00}
\pndef{exp.noslp.avset.zen2.vs-autovesk.fine}{1.002}
\pndef{exp.noslp.avset.zen2.vs-autovesk.n}{647}
\pndef{exp.noslp.avset.zen2.vs-autovesk.lo}{1.00}
\pndef{exp.noslp.avset.zen2.vs-autovesk.hi}{1.01}
\pndef{exp.noslp.avset.zen2.vs-autovesk.win}{26}
\pndef{exp.noslp.avset.zen2.vs-autovesk.tie}{601}
\pndef{exp.noslp.avset.zen2.vs-autovesk.loss}{20}
\pndef{exp.noslp.avset.zen5.vs-idiom}{1.00}
\pndef{exp.noslp.avset.zen5.vs-idiom.fine}{1.001}
\pndef{exp.noslp.avset.zen5.vs-idiom.n}{647}
\pndef{exp.noslp.avset.zen5.vs-idiom.lo}{1.00}
\pndef{exp.noslp.avset.zen5.vs-idiom.hi}{1.00}
\pndef{exp.noslp.avset.zen5.vs-idiom.win}{23}
\pndef{exp.noslp.avset.zen5.vs-idiom.tie}{603}
\pndef{exp.noslp.avset.zen5.vs-idiom.loss}{21}
\pndef{exp.noslp.avset.zen5.vs-llvm-slp}{1.00}
\pndef{exp.noslp.avset.zen5.vs-llvm-slp.fine}{1.004}
\pndef{exp.noslp.avset.zen5.vs-llvm-slp.n}{647}
\pndef{exp.noslp.avset.zen5.vs-llvm-slp.lo}{0.99}
\pndef{exp.noslp.avset.zen5.vs-llvm-slp.hi}{1.02}
\pndef{exp.noslp.avset.zen5.vs-llvm-slp.win}{148}
\pndef{exp.noslp.avset.zen5.vs-llvm-slp.tie}{350}
\pndef{exp.noslp.avset.zen5.vs-llvm-slp.loss}{149}
\pndef{exp.noslp.avset.zen5.vs-autovesk}{1.00}
\pndef{exp.noslp.avset.zen5.vs-autovesk.fine}{0.999}
\pndef{exp.noslp.avset.zen5.vs-autovesk.n}{647}
\pndef{exp.noslp.avset.zen5.vs-autovesk.lo}{1.00}
\pndef{exp.noslp.avset.zen5.vs-autovesk.hi}{1.00}
\pndef{exp.noslp.avset.zen5.vs-autovesk.win}{17}
\pndef{exp.noslp.avset.zen5.vs-autovesk.tie}{603}
\pndef{exp.noslp.avset.zen5.vs-autovesk.loss}{27}
\pndef{exp.noslp.nas.gold2.vs-idiom}{1.02}
\pndef{exp.noslp.nas.gold2.vs-idiom.fine}{1.018}
\pndef{exp.noslp.nas.gold2.vs-idiom.n}{7}
\pndef{exp.noslp.nas.gold2.vs-idiom.lo}{1.00}
\pndef{exp.noslp.nas.gold2.vs-idiom.hi}{1.05}
\pndef{exp.noslp.nas.gold2.vs-idiom.win}{1}
\pndef{exp.noslp.nas.gold2.vs-idiom.tie}{6}
\pndef{exp.noslp.nas.gold2.vs-idiom.loss}{0}
\pndef{exp.noslp.nas.gold2.vs-llvm-slp}{1.03}
\pndef{exp.noslp.nas.gold2.vs-llvm-slp.fine}{1.027}
\pndef{exp.noslp.nas.gold2.vs-llvm-slp.n}{7}
\pndef{exp.noslp.nas.gold2.vs-llvm-slp.lo}{1.00}
\pndef{exp.noslp.nas.gold2.vs-llvm-slp.hi}{1.06}
\pndef{exp.noslp.nas.gold2.vs-llvm-slp.win}{1}
\pndef{exp.noslp.nas.gold2.vs-llvm-slp.tie}{6}
\pndef{exp.noslp.nas.gold2.vs-llvm-slp.loss}{0}
\pndef{exp.noslp.nas.gold2.vs-autovesk}{1.02}
\pndef{exp.noslp.nas.gold2.vs-autovesk.fine}{1.021}
\pndef{exp.noslp.nas.gold2.vs-autovesk.n}{7}
\pndef{exp.noslp.nas.gold2.vs-autovesk.lo}{1.00}
\pndef{exp.noslp.nas.gold2.vs-autovesk.hi}{1.06}
\pndef{exp.noslp.nas.gold2.vs-autovesk.win}{1}
\pndef{exp.noslp.nas.gold2.vs-autovesk.tie}{6}
\pndef{exp.noslp.nas.gold2.vs-autovesk.loss}{0}
\pndef{exp.noslp.nas.gold512.vs-idiom}{1.00}
\pndef{exp.noslp.nas.gold512.vs-idiom.fine}{0.996}
\pndef{exp.noslp.nas.gold512.vs-idiom.n}{7}
\pndef{exp.noslp.nas.gold512.vs-idiom.lo}{0.99}
\pndef{exp.noslp.nas.gold512.vs-idiom.hi}{1.00}
\pndef{exp.noslp.nas.gold512.vs-idiom.win}{0}
\pndef{exp.noslp.nas.gold512.vs-idiom.tie}{7}
\pndef{exp.noslp.nas.gold512.vs-idiom.loss}{0}
\pndef{exp.noslp.nas.gold512.vs-llvm-slp}{0.99}
\pndef{exp.noslp.nas.gold512.vs-llvm-slp.fine}{0.993}
\pndef{exp.noslp.nas.gold512.vs-llvm-slp.n}{7}
\pndef{exp.noslp.nas.gold512.vs-llvm-slp.lo}{0.96}
\pndef{exp.noslp.nas.gold512.vs-llvm-slp.hi}{1.02}
\pndef{exp.noslp.nas.gold512.vs-llvm-slp.win}{0}
\pndef{exp.noslp.nas.gold512.vs-llvm-slp.tie}{7}
\pndef{exp.noslp.nas.gold512.vs-llvm-slp.loss}{0}
\pndef{exp.noslp.nas.gold512.vs-autovesk}{1.00}
\pndef{exp.noslp.nas.gold512.vs-autovesk.fine}{1.000}
\pndef{exp.noslp.nas.gold512.vs-autovesk.n}{7}
\pndef{exp.noslp.nas.gold512.vs-autovesk.lo}{0.99}
\pndef{exp.noslp.nas.gold512.vs-autovesk.hi}{1.01}
\pndef{exp.noslp.nas.gold512.vs-autovesk.win}{0}
\pndef{exp.noslp.nas.gold512.vs-autovesk.tie}{7}
\pndef{exp.noslp.nas.gold512.vs-autovesk.loss}{0}
\pndef{exp.noslp.nas.zen2.vs-idiom}{1.00}
\pndef{exp.noslp.nas.zen2.vs-idiom.fine}{0.999}
\pndef{exp.noslp.nas.zen2.vs-idiom.n}{7}
\pndef{exp.noslp.nas.zen2.vs-idiom.lo}{1.00}
\pndef{exp.noslp.nas.zen2.vs-idiom.hi}{1.00}
\pndef{exp.noslp.nas.zen2.vs-idiom.win}{0}
\pndef{exp.noslp.nas.zen2.vs-idiom.tie}{7}
\pndef{exp.noslp.nas.zen2.vs-idiom.loss}{0}
\pndef{exp.noslp.nas.zen2.vs-llvm-slp}{1.02}
\pndef{exp.noslp.nas.zen2.vs-llvm-slp.fine}{1.020}
\pndef{exp.noslp.nas.zen2.vs-llvm-slp.n}{7}
\pndef{exp.noslp.nas.zen2.vs-llvm-slp.lo}{1.00}
\pndef{exp.noslp.nas.zen2.vs-llvm-slp.hi}{1.05}
\pndef{exp.noslp.nas.zen2.vs-llvm-slp.win}{1}
\pndef{exp.noslp.nas.zen2.vs-llvm-slp.tie}{6}
\pndef{exp.noslp.nas.zen2.vs-llvm-slp.loss}{0}
\pndef{exp.noslp.nas.zen2.vs-autovesk}{1.01}
\pndef{exp.noslp.nas.zen2.vs-autovesk.fine}{1.014}
\pndef{exp.noslp.nas.zen2.vs-autovesk.n}{7}
\pndef{exp.noslp.nas.zen2.vs-autovesk.lo}{1.00}
\pndef{exp.noslp.nas.zen2.vs-autovesk.hi}{1.04}
\pndef{exp.noslp.nas.zen2.vs-autovesk.win}{0}
\pndef{exp.noslp.nas.zen2.vs-autovesk.tie}{7}
\pndef{exp.noslp.nas.zen2.vs-autovesk.loss}{0}
\pndef{exp.noslp.nas.zen5.vs-idiom}{1.00}
\pndef{exp.noslp.nas.zen5.vs-idiom.fine}{1.000}
\pndef{exp.noslp.nas.zen5.vs-idiom.n}{7}
\pndef{exp.noslp.nas.zen5.vs-idiom.lo}{0.99}
\pndef{exp.noslp.nas.zen5.vs-idiom.hi}{1.01}
\pndef{exp.noslp.nas.zen5.vs-idiom.win}{0}
\pndef{exp.noslp.nas.zen5.vs-idiom.tie}{7}
\pndef{exp.noslp.nas.zen5.vs-idiom.loss}{0}
\pndef{exp.noslp.nas.zen5.vs-llvm-slp}{1.03}
\pndef{exp.noslp.nas.zen5.vs-llvm-slp.fine}{1.035}
\pndef{exp.noslp.nas.zen5.vs-llvm-slp.n}{7}
\pndef{exp.noslp.nas.zen5.vs-llvm-slp.lo}{0.99}
\pndef{exp.noslp.nas.zen5.vs-llvm-slp.hi}{1.11}
\pndef{exp.noslp.nas.zen5.vs-llvm-slp.win}{1}
\pndef{exp.noslp.nas.zen5.vs-llvm-slp.tie}{6}
\pndef{exp.noslp.nas.zen5.vs-llvm-slp.loss}{0}
\pndef{exp.noslp.nas.zen5.vs-autovesk}{1.01}
\pndef{exp.noslp.nas.zen5.vs-autovesk.fine}{1.005}
\pndef{exp.noslp.nas.zen5.vs-autovesk.n}{7}
\pndef{exp.noslp.nas.zen5.vs-autovesk.lo}{0.99}
\pndef{exp.noslp.nas.zen5.vs-autovesk.hi}{1.02}
\pndef{exp.noslp.nas.zen5.vs-autovesk.win}{0}
\pndef{exp.noslp.nas.zen5.vs-autovesk.tie}{7}
\pndef{exp.noslp.nas.zen5.vs-autovesk.loss}{0}
\pndef{exp.noslp-plain.vegen.gold2.vs-idiom}{0.81}
\pndef{exp.noslp-plain.vegen.gold2.vs-idiom.fine}{0.806}
\pndef{exp.noslp-plain.vegen.gold2.vs-idiom.n}{35}
\pndef{exp.noslp-plain.vegen.gold2.vs-idiom.lo}{0.69}
\pndef{exp.noslp-plain.vegen.gold2.vs-idiom.hi}{0.91}
\pndef{exp.noslp-plain.vegen.gold2.vs-idiom.win}{6}
\pndef{exp.noslp-plain.vegen.gold2.vs-idiom.tie}{9}
\pndef{exp.noslp-plain.vegen.gold2.vs-idiom.loss}{20}
\pndef{exp.noslp-plain.vegen.gold2.vs-llvm-slp}{0.91}
\pndef{exp.noslp-plain.vegen.gold2.vs-llvm-slp.fine}{0.907}
\pndef{exp.noslp-plain.vegen.gold2.vs-llvm-slp.n}{35}
\pndef{exp.noslp-plain.vegen.gold2.vs-llvm-slp.lo}{0.78}
\pndef{exp.noslp-plain.vegen.gold2.vs-llvm-slp.hi}{1.03}
\pndef{exp.noslp-plain.vegen.gold2.vs-llvm-slp.win}{4}
\pndef{exp.noslp-plain.vegen.gold2.vs-llvm-slp.tie}{21}
\pndef{exp.noslp-plain.vegen.gold2.vs-llvm-slp.loss}{10}
\pndef{exp.noslp-plain.vegen.gold2.vs-autovesk}{0.98}
\pndef{exp.noslp-plain.vegen.gold2.vs-autovesk.fine}{0.985}
\pndef{exp.noslp-plain.vegen.gold2.vs-autovesk.n}{35}
\pndef{exp.noslp-plain.vegen.gold2.vs-autovesk.lo}{0.97}
\pndef{exp.noslp-plain.vegen.gold2.vs-autovesk.hi}{1.00}
\pndef{exp.noslp-plain.vegen.gold2.vs-autovesk.win}{2}
\pndef{exp.noslp-plain.vegen.gold2.vs-autovesk.tie}{27}
\pndef{exp.noslp-plain.vegen.gold2.vs-autovesk.loss}{6}
\pndef{exp.noslp-plain.vegen.gold512.vs-idiom}{0.88}
\pndef{exp.noslp-plain.vegen.gold512.vs-idiom.fine}{0.882}
\pndef{exp.noslp-plain.vegen.gold512.vs-idiom.n}{35}
\pndef{exp.noslp-plain.vegen.gold512.vs-idiom.lo}{0.79}
\pndef{exp.noslp-plain.vegen.gold512.vs-idiom.hi}{0.97}
\pndef{exp.noslp-plain.vegen.gold512.vs-idiom.win}{6}
\pndef{exp.noslp-plain.vegen.gold512.vs-idiom.tie}{15}
\pndef{exp.noslp-plain.vegen.gold512.vs-idiom.loss}{14}
\pndef{exp.noslp-plain.vegen.gold512.vs-llvm-slp}{0.97}
\pndef{exp.noslp-plain.vegen.gold512.vs-llvm-slp.fine}{0.968}
\pndef{exp.noslp-plain.vegen.gold512.vs-llvm-slp.n}{35}
\pndef{exp.noslp-plain.vegen.gold512.vs-llvm-slp.lo}{0.84}
\pndef{exp.noslp-plain.vegen.gold512.vs-llvm-slp.hi}{1.11}
\pndef{exp.noslp-plain.vegen.gold512.vs-llvm-slp.win}{8}
\pndef{exp.noslp-plain.vegen.gold512.vs-llvm-slp.tie}{7}
\pndef{exp.noslp-plain.vegen.gold512.vs-llvm-slp.loss}{20}
\pndef{exp.noslp-plain.vegen.gold512.vs-autovesk}{1.00}
\pndef{exp.noslp-plain.vegen.gold512.vs-autovesk.fine}{0.995}
\pndef{exp.noslp-plain.vegen.gold512.vs-autovesk.n}{35}
\pndef{exp.noslp-plain.vegen.gold512.vs-autovesk.lo}{0.96}
\pndef{exp.noslp-plain.vegen.gold512.vs-autovesk.hi}{1.02}
\pndef{exp.noslp-plain.vegen.gold512.vs-autovesk.win}{5}
\pndef{exp.noslp-plain.vegen.gold512.vs-autovesk.tie}{25}
\pndef{exp.noslp-plain.vegen.gold512.vs-autovesk.loss}{5}
\pndef{exp.noslp-plain.vegen.zen2.vs-idiom}{0.85}
\pndef{exp.noslp-plain.vegen.zen2.vs-idiom.fine}{0.848}
\pndef{exp.noslp-plain.vegen.zen2.vs-idiom.n}{35}
\pndef{exp.noslp-plain.vegen.zen2.vs-idiom.lo}{0.71}
\pndef{exp.noslp-plain.vegen.zen2.vs-idiom.hi}{0.98}
\pndef{exp.noslp-plain.vegen.zen2.vs-idiom.win}{9}
\pndef{exp.noslp-plain.vegen.zen2.vs-idiom.tie}{14}
\pndef{exp.noslp-plain.vegen.zen2.vs-idiom.loss}{12}
\pndef{exp.noslp-plain.vegen.zen2.vs-llvm-slp}{0.88}
\pndef{exp.noslp-plain.vegen.zen2.vs-llvm-slp.fine}{0.877}
\pndef{exp.noslp-plain.vegen.zen2.vs-llvm-slp.n}{35}
\pndef{exp.noslp-plain.vegen.zen2.vs-llvm-slp.lo}{0.76}
\pndef{exp.noslp-plain.vegen.zen2.vs-llvm-slp.hi}{1.00}
\pndef{exp.noslp-plain.vegen.zen2.vs-llvm-slp.win}{3}
\pndef{exp.noslp-plain.vegen.zen2.vs-llvm-slp.tie}{22}
\pndef{exp.noslp-plain.vegen.zen2.vs-llvm-slp.loss}{10}
\pndef{exp.noslp-plain.vegen.zen2.vs-autovesk}{1.00}
\pndef{exp.noslp-plain.vegen.zen2.vs-autovesk.fine}{1.000}
\pndef{exp.noslp-plain.vegen.zen2.vs-autovesk.n}{35}
\pndef{exp.noslp-plain.vegen.zen2.vs-autovesk.lo}{0.98}
\pndef{exp.noslp-plain.vegen.zen2.vs-autovesk.hi}{1.02}
\pndef{exp.noslp-plain.vegen.zen2.vs-autovesk.win}{1}
\pndef{exp.noslp-plain.vegen.zen2.vs-autovesk.tie}{32}
\pndef{exp.noslp-plain.vegen.zen2.vs-autovesk.loss}{2}
\pndef{exp.noslp-plain.vegen.zen5.vs-idiom}{0.84}
\pndef{exp.noslp-plain.vegen.zen5.vs-idiom.fine}{0.841}
\pndef{exp.noslp-plain.vegen.zen5.vs-idiom.n}{35}
\pndef{exp.noslp-plain.vegen.zen5.vs-idiom.lo}{0.74}
\pndef{exp.noslp-plain.vegen.zen5.vs-idiom.hi}{0.94}
\pndef{exp.noslp-plain.vegen.zen5.vs-idiom.win}{5}
\pndef{exp.noslp-plain.vegen.zen5.vs-idiom.tie}{17}
\pndef{exp.noslp-plain.vegen.zen5.vs-idiom.loss}{13}
\pndef{exp.noslp-plain.vegen.zen5.vs-llvm-slp}{0.94}
\pndef{exp.noslp-plain.vegen.zen5.vs-llvm-slp.fine}{0.938}
\pndef{exp.noslp-plain.vegen.zen5.vs-llvm-slp.n}{35}
\pndef{exp.noslp-plain.vegen.zen5.vs-llvm-slp.lo}{0.82}
\pndef{exp.noslp-plain.vegen.zen5.vs-llvm-slp.hi}{1.07}
\pndef{exp.noslp-plain.vegen.zen5.vs-llvm-slp.win}{4}
\pndef{exp.noslp-plain.vegen.zen5.vs-llvm-slp.tie}{21}
\pndef{exp.noslp-plain.vegen.zen5.vs-llvm-slp.loss}{10}
\pndef{exp.noslp-plain.vegen.zen5.vs-autovesk}{0.99}
\pndef{exp.noslp-plain.vegen.zen5.vs-autovesk.fine}{0.991}
\pndef{exp.noslp-plain.vegen.zen5.vs-autovesk.n}{35}
\pndef{exp.noslp-plain.vegen.zen5.vs-autovesk.lo}{0.98}
\pndef{exp.noslp-plain.vegen.zen5.vs-autovesk.hi}{1.00}
\pndef{exp.noslp-plain.vegen.zen5.vs-autovesk.win}{0}
\pndef{exp.noslp-plain.vegen.zen5.vs-autovesk.tie}{33}
\pndef{exp.noslp-plain.vegen.zen5.vs-autovesk.loss}{2}
\pndef{exp.noslp-plain.avset.gold2.vs-idiom}{1.01}
\pndef{exp.noslp-plain.avset.gold2.vs-idiom.fine}{1.006}
\pndef{exp.noslp-plain.avset.gold2.vs-idiom.n}{647}
\pndef{exp.noslp-plain.avset.gold2.vs-idiom.lo}{1.00}
\pndef{exp.noslp-plain.avset.gold2.vs-idiom.hi}{1.01}
\pndef{exp.noslp-plain.avset.gold2.vs-idiom.win}{33}
\pndef{exp.noslp-plain.avset.gold2.vs-idiom.tie}{607}
\pndef{exp.noslp-plain.avset.gold2.vs-idiom.loss}{7}
\pndef{exp.noslp-plain.avset.gold2.vs-llvm-slp}{1.02}
\pndef{exp.noslp-plain.avset.gold2.vs-llvm-slp.fine}{1.024}
\pndef{exp.noslp-plain.avset.gold2.vs-llvm-slp.n}{647}
\pndef{exp.noslp-plain.avset.gold2.vs-llvm-slp.lo}{0.99}
\pndef{exp.noslp-plain.avset.gold2.vs-llvm-slp.hi}{1.06}
\pndef{exp.noslp-plain.avset.gold2.vs-llvm-slp.win}{149}
\pndef{exp.noslp-plain.avset.gold2.vs-llvm-slp.tie}{413}
\pndef{exp.noslp-plain.avset.gold2.vs-llvm-slp.loss}{85}
\pndef{exp.noslp-plain.avset.gold2.vs-autovesk}{1.00}
\pndef{exp.noslp-plain.avset.gold2.vs-autovesk.fine}{1.001}
\pndef{exp.noslp-plain.avset.gold2.vs-autovesk.n}{647}
\pndef{exp.noslp-plain.avset.gold2.vs-autovesk.lo}{1.00}
\pndef{exp.noslp-plain.avset.gold2.vs-autovesk.hi}{1.00}
\pndef{exp.noslp-plain.avset.gold2.vs-autovesk.win}{10}
\pndef{exp.noslp-plain.avset.gold2.vs-autovesk.tie}{628}
\pndef{exp.noslp-plain.avset.gold2.vs-autovesk.loss}{9}
\pndef{exp.noslp-plain.avset.gold512.vs-idiom}{0.99}
\pndef{exp.noslp-plain.avset.gold512.vs-idiom.fine}{0.990}
\pndef{exp.noslp-plain.avset.gold512.vs-idiom.n}{647}
\pndef{exp.noslp-plain.avset.gold512.vs-idiom.lo}{0.98}
\pndef{exp.noslp-plain.avset.gold512.vs-idiom.hi}{1.00}
\pndef{exp.noslp-plain.avset.gold512.vs-idiom.win}{32}
\pndef{exp.noslp-plain.avset.gold512.vs-idiom.tie}{565}
\pndef{exp.noslp-plain.avset.gold512.vs-idiom.loss}{50}
\pndef{exp.noslp-plain.avset.gold512.vs-llvm-slp}{1.02}
\pndef{exp.noslp-plain.avset.gold512.vs-llvm-slp.fine}{1.024}
\pndef{exp.noslp-plain.avset.gold512.vs-llvm-slp.n}{647}
\pndef{exp.noslp-plain.avset.gold512.vs-llvm-slp.lo}{1.00}
\pndef{exp.noslp-plain.avset.gold512.vs-llvm-slp.hi}{1.06}
\pndef{exp.noslp-plain.avset.gold512.vs-llvm-slp.win}{117}
\pndef{exp.noslp-plain.avset.gold512.vs-llvm-slp.tie}{485}
\pndef{exp.noslp-plain.avset.gold512.vs-llvm-slp.loss}{45}
\pndef{exp.noslp-plain.avset.gold512.vs-autovesk}{1.00}
\pndef{exp.noslp-plain.avset.gold512.vs-autovesk.fine}{1.001}
\pndef{exp.noslp-plain.avset.gold512.vs-autovesk.n}{647}
\pndef{exp.noslp-plain.avset.gold512.vs-autovesk.lo}{1.00}
\pndef{exp.noslp-plain.avset.gold512.vs-autovesk.hi}{1.00}
\pndef{exp.noslp-plain.avset.gold512.vs-autovesk.win}{5}
\pndef{exp.noslp-plain.avset.gold512.vs-autovesk.tie}{639}
\pndef{exp.noslp-plain.avset.gold512.vs-autovesk.loss}{3}
\pndef{exp.noslp-plain.avset.zen2.vs-idiom}{1.00}
\pndef{exp.noslp-plain.avset.zen2.vs-idiom.fine}{1.001}
\pndef{exp.noslp-plain.avset.zen2.vs-idiom.n}{647}
\pndef{exp.noslp-plain.avset.zen2.vs-idiom.lo}{1.00}
\pndef{exp.noslp-plain.avset.zen2.vs-idiom.hi}{1.00}
\pndef{exp.noslp-plain.avset.zen2.vs-idiom.win}{24}
\pndef{exp.noslp-plain.avset.zen2.vs-idiom.tie}{602}
\pndef{exp.noslp-plain.avset.zen2.vs-idiom.loss}{21}
\pndef{exp.noslp-plain.avset.zen2.vs-llvm-slp}{1.02}
\pndef{exp.noslp-plain.avset.zen2.vs-llvm-slp.fine}{1.016}
\pndef{exp.noslp-plain.avset.zen2.vs-llvm-slp.n}{647}
\pndef{exp.noslp-plain.avset.zen2.vs-llvm-slp.lo}{0.99}
\pndef{exp.noslp-plain.avset.zen2.vs-llvm-slp.hi}{1.04}
\pndef{exp.noslp-plain.avset.zen2.vs-llvm-slp.win}{80}
\pndef{exp.noslp-plain.avset.zen2.vs-llvm-slp.tie}{513}
\pndef{exp.noslp-plain.avset.zen2.vs-llvm-slp.loss}{54}
\pndef{exp.noslp-plain.avset.zen2.vs-autovesk}{1.00}
\pndef{exp.noslp-plain.avset.zen2.vs-autovesk.fine}{0.999}
\pndef{exp.noslp-plain.avset.zen2.vs-autovesk.n}{647}
\pndef{exp.noslp-plain.avset.zen2.vs-autovesk.lo}{1.00}
\pndef{exp.noslp-plain.avset.zen2.vs-autovesk.hi}{1.00}
\pndef{exp.noslp-plain.avset.zen2.vs-autovesk.win}{9}
\pndef{exp.noslp-plain.avset.zen2.vs-autovesk.tie}{623}
\pndef{exp.noslp-plain.avset.zen2.vs-autovesk.loss}{15}
\pndef{exp.noslp-plain.avset.zen5.vs-idiom}{1.00}
\pndef{exp.noslp-plain.avset.zen5.vs-idiom.fine}{0.999}
\pndef{exp.noslp-plain.avset.zen5.vs-idiom.n}{647}
\pndef{exp.noslp-plain.avset.zen5.vs-idiom.lo}{1.00}
\pndef{exp.noslp-plain.avset.zen5.vs-idiom.hi}{1.00}
\pndef{exp.noslp-plain.avset.zen5.vs-idiom.win}{19}
\pndef{exp.noslp-plain.avset.zen5.vs-idiom.tie}{608}
\pndef{exp.noslp-plain.avset.zen5.vs-idiom.loss}{20}
\pndef{exp.noslp-plain.avset.zen5.vs-llvm-slp}{1.00}
\pndef{exp.noslp-plain.avset.zen5.vs-llvm-slp.fine}{1.002}
\pndef{exp.noslp-plain.avset.zen5.vs-llvm-slp.n}{647}
\pndef{exp.noslp-plain.avset.zen5.vs-llvm-slp.lo}{0.99}
\pndef{exp.noslp-plain.avset.zen5.vs-llvm-slp.hi}{1.02}
\pndef{exp.noslp-plain.avset.zen5.vs-llvm-slp.win}{140}
\pndef{exp.noslp-plain.avset.zen5.vs-llvm-slp.tie}{362}
\pndef{exp.noslp-plain.avset.zen5.vs-llvm-slp.loss}{145}
\pndef{exp.noslp-plain.avset.zen5.vs-autovesk}{1.00}
\pndef{exp.noslp-plain.avset.zen5.vs-autovesk.fine}{0.997}
\pndef{exp.noslp-plain.avset.zen5.vs-autovesk.n}{647}
\pndef{exp.noslp-plain.avset.zen5.vs-autovesk.lo}{0.99}
\pndef{exp.noslp-plain.avset.zen5.vs-autovesk.hi}{1.00}
\pndef{exp.noslp-plain.avset.zen5.vs-autovesk.win}{13}
\pndef{exp.noslp-plain.avset.zen5.vs-autovesk.tie}{609}
\pndef{exp.noslp-plain.avset.zen5.vs-autovesk.loss}{25}
\pndef{exp.noslp-plain.nas.gold2.vs-idiom}{1.01}
\pndef{exp.noslp-plain.nas.gold2.vs-idiom.fine}{1.011}
\pndef{exp.noslp-plain.nas.gold2.vs-idiom.n}{7}
\pndef{exp.noslp-plain.nas.gold2.vs-idiom.lo}{0.99}
\pndef{exp.noslp-plain.nas.gold2.vs-idiom.hi}{1.05}
\pndef{exp.noslp-plain.nas.gold2.vs-idiom.win}{1}
\pndef{exp.noslp-plain.nas.gold2.vs-idiom.tie}{6}
\pndef{exp.noslp-plain.nas.gold2.vs-idiom.loss}{0}
\pndef{exp.noslp-plain.nas.gold2.vs-llvm-slp}{1.02}
\pndef{exp.noslp-plain.nas.gold2.vs-llvm-slp.fine}{1.019}
\pndef{exp.noslp-plain.nas.gold2.vs-llvm-slp.n}{7}
\pndef{exp.noslp-plain.nas.gold2.vs-llvm-slp.lo}{1.00}
\pndef{exp.noslp-plain.nas.gold2.vs-llvm-slp.hi}{1.06}
\pndef{exp.noslp-plain.nas.gold2.vs-llvm-slp.win}{1}
\pndef{exp.noslp-plain.nas.gold2.vs-llvm-slp.tie}{6}
\pndef{exp.noslp-plain.nas.gold2.vs-llvm-slp.loss}{0}
\pndef{exp.noslp-plain.nas.gold2.vs-autovesk}{1.01}
\pndef{exp.noslp-plain.nas.gold2.vs-autovesk.fine}{1.013}
\pndef{exp.noslp-plain.nas.gold2.vs-autovesk.n}{7}
\pndef{exp.noslp-plain.nas.gold2.vs-autovesk.lo}{0.99}
\pndef{exp.noslp-plain.nas.gold2.vs-autovesk.hi}{1.05}
\pndef{exp.noslp-plain.nas.gold2.vs-autovesk.win}{1}
\pndef{exp.noslp-plain.nas.gold2.vs-autovesk.tie}{6}
\pndef{exp.noslp-plain.nas.gold2.vs-autovesk.loss}{0}
\pndef{exp.noslp-plain.nas.gold512.vs-idiom}{0.99}
\pndef{exp.noslp-plain.nas.gold512.vs-idiom.fine}{0.993}
\pndef{exp.noslp-plain.nas.gold512.vs-idiom.n}{7}
\pndef{exp.noslp-plain.nas.gold512.vs-idiom.lo}{0.98}
\pndef{exp.noslp-plain.nas.gold512.vs-idiom.hi}{1.00}
\pndef{exp.noslp-plain.nas.gold512.vs-idiom.win}{0}
\pndef{exp.noslp-plain.nas.gold512.vs-idiom.tie}{7}
\pndef{exp.noslp-plain.nas.gold512.vs-idiom.loss}{0}
\pndef{exp.noslp-plain.nas.gold512.vs-llvm-slp}{0.99}
\pndef{exp.noslp-plain.nas.gold512.vs-llvm-slp.fine}{0.990}
\pndef{exp.noslp-plain.nas.gold512.vs-llvm-slp.n}{7}
\pndef{exp.noslp-plain.nas.gold512.vs-llvm-slp.lo}{0.96}
\pndef{exp.noslp-plain.nas.gold512.vs-llvm-slp.hi}{1.01}
\pndef{exp.noslp-plain.nas.gold512.vs-llvm-slp.win}{0}
\pndef{exp.noslp-plain.nas.gold512.vs-llvm-slp.tie}{7}
\pndef{exp.noslp-plain.nas.gold512.vs-llvm-slp.loss}{0}
\pndef{exp.noslp-plain.nas.gold512.vs-autovesk}{1.00}
\pndef{exp.noslp-plain.nas.gold512.vs-autovesk.fine}{0.997}
\pndef{exp.noslp-plain.nas.gold512.vs-autovesk.n}{7}
\pndef{exp.noslp-plain.nas.gold512.vs-autovesk.lo}{0.99}
\pndef{exp.noslp-plain.nas.gold512.vs-autovesk.hi}{1.00}
\pndef{exp.noslp-plain.nas.gold512.vs-autovesk.win}{0}
\pndef{exp.noslp-plain.nas.gold512.vs-autovesk.tie}{7}
\pndef{exp.noslp-plain.nas.gold512.vs-autovesk.loss}{0}
\pndef{exp.noslp-plain.nas.zen2.vs-idiom}{0.99}
\pndef{exp.noslp-plain.nas.zen2.vs-idiom.fine}{0.985}
\pndef{exp.noslp-plain.nas.zen2.vs-idiom.n}{7}
\pndef{exp.noslp-plain.nas.zen2.vs-idiom.lo}{0.96}
\pndef{exp.noslp-plain.nas.zen2.vs-idiom.hi}{1.00}
\pndef{exp.noslp-plain.nas.zen2.vs-idiom.win}{0}
\pndef{exp.noslp-plain.nas.zen2.vs-idiom.tie}{7}
\pndef{exp.noslp-plain.nas.zen2.vs-idiom.loss}{0}
\pndef{exp.noslp-plain.nas.zen2.vs-llvm-slp}{1.01}
\pndef{exp.noslp-plain.nas.zen2.vs-llvm-slp.fine}{1.005}
\pndef{exp.noslp-plain.nas.zen2.vs-llvm-slp.n}{7}
\pndef{exp.noslp-plain.nas.zen2.vs-llvm-slp.lo}{1.00}
\pndef{exp.noslp-plain.nas.zen2.vs-llvm-slp.hi}{1.01}
\pndef{exp.noslp-plain.nas.zen2.vs-llvm-slp.win}{0}
\pndef{exp.noslp-plain.nas.zen2.vs-llvm-slp.tie}{7}
\pndef{exp.noslp-plain.nas.zen2.vs-llvm-slp.loss}{0}
\pndef{exp.noslp-plain.nas.zen2.vs-autovesk}{1.00}
\pndef{exp.noslp-plain.nas.zen2.vs-autovesk.fine}{0.999}
\pndef{exp.noslp-plain.nas.zen2.vs-autovesk.n}{7}
\pndef{exp.noslp-plain.nas.zen2.vs-autovesk.lo}{0.99}
\pndef{exp.noslp-plain.nas.zen2.vs-autovesk.hi}{1.00}
\pndef{exp.noslp-plain.nas.zen2.vs-autovesk.win}{0}
\pndef{exp.noslp-plain.nas.zen2.vs-autovesk.tie}{7}
\pndef{exp.noslp-plain.nas.zen2.vs-autovesk.loss}{0}
\pndef{exp.noslp-plain.nas.zen5.vs-idiom}{0.99}
\pndef{exp.noslp-plain.nas.zen5.vs-idiom.fine}{0.995}
\pndef{exp.noslp-plain.nas.zen5.vs-idiom.n}{7}
\pndef{exp.noslp-plain.nas.zen5.vs-idiom.lo}{0.98}
\pndef{exp.noslp-plain.nas.zen5.vs-idiom.hi}{1.01}
\pndef{exp.noslp-plain.nas.zen5.vs-idiom.win}{0}
\pndef{exp.noslp-plain.nas.zen5.vs-idiom.tie}{6}
\pndef{exp.noslp-plain.nas.zen5.vs-idiom.loss}{1}
\pndef{exp.noslp-plain.nas.zen5.vs-llvm-slp}{1.03}
\pndef{exp.noslp-plain.nas.zen5.vs-llvm-slp.fine}{1.029}
\pndef{exp.noslp-plain.nas.zen5.vs-llvm-slp.n}{7}
\pndef{exp.noslp-plain.nas.zen5.vs-llvm-slp.lo}{0.99}
\pndef{exp.noslp-plain.nas.zen5.vs-llvm-slp.hi}{1.10}
\pndef{exp.noslp-plain.nas.zen5.vs-llvm-slp.win}{1}
\pndef{exp.noslp-plain.nas.zen5.vs-llvm-slp.tie}{6}
\pndef{exp.noslp-plain.nas.zen5.vs-llvm-slp.loss}{0}
\pndef{exp.noslp-plain.nas.zen5.vs-autovesk}{1.00}
\pndef{exp.noslp-plain.nas.zen5.vs-autovesk.fine}{1.000}
\pndef{exp.noslp-plain.nas.zen5.vs-autovesk.n}{7}
\pndef{exp.noslp-plain.nas.zen5.vs-autovesk.lo}{0.99}
\pndef{exp.noslp-plain.nas.zen5.vs-autovesk.hi}{1.01}
\pndef{exp.noslp-plain.nas.zen5.vs-autovesk.win}{0}
\pndef{exp.noslp-plain.nas.zen5.vs-autovesk.tie}{7}
\pndef{exp.noslp-plain.nas.zen5.vs-autovesk.loss}{0}
\pndef{exp.nocost.changed.gold2.n}{17}
\pndef{exp.nocost.changed.gold2.faster}{12}
\pndef{exp.nocost.changed.gold2.tied}{1}
\pndef{exp.nocost.changed.gold2.slower}{4}
\pndef{exp.nocost.changed.gold2.geo}{1.36}
\pndef{exp.nocost.changed.gold2.geo.fine}{1.360}
\pndef{exp.nocost.changed.gold2.slower.min}{0.298}
\pndef{exp.nocost.changed.gold2.slower.max}{0.923}
\pndef{exp.nocost.changed.gold2.slower.names}{\texttt{idct8\_partial}, \texttt{idct8}, \texttt{sbc\_analyze\_4}, \texttt{g722\_apply\_qmf}}
\pndef{exp.nocost.changed.gold2.slower.idcnear}{2}
\pndef{exp.nocost.changed.gold512.n}{91}
\pndef{exp.nocost.changed.gold512.faster}{54}
\pndef{exp.nocost.changed.gold512.tied}{34}
\pndef{exp.nocost.changed.gold512.slower}{3}
\pndef{exp.nocost.changed.gold512.geo}{1.17}
\pndef{exp.nocost.changed.gold512.geo.fine}{1.171}
\pndef{exp.nocost.changed.gold512.slower.min}{0.497}
\pndef{exp.nocost.changed.gold512.slower.max}{0.906}
\pndef{exp.nocost.changed.gold512.slower.names}{\texttt{idct8\_partial}, \texttt{setck\_rN1\_N\_mul\_N52}, \texttt{dotprod\_uint8x32}}
\pndef{exp.nocost.changed.gold512.slower.idcnear}{5}
\pndef{exp.nocost.changed.zen2.n}{17}
\pndef{exp.nocost.changed.zen2.faster}{11}
\pndef{exp.nocost.changed.zen2.tied}{2}
\pndef{exp.nocost.changed.zen2.slower}{4}
\pndef{exp.nocost.changed.zen2.geo}{1.44}
\pndef{exp.nocost.changed.zen2.geo.fine}{1.436}
\pndef{exp.nocost.changed.zen2.slower.min}{0.340}
\pndef{exp.nocost.changed.zen2.slower.max}{0.902}
\pndef{exp.nocost.changed.zen2.slower.names}{\texttt{idct8\_partial}, \texttt{idct8}, \texttt{g722\_apply\_qmf}, \texttt{dotprod\_int32x8}}
\pndef{exp.nocost.changed.zen2.slower.idcnear}{1}
\pndef{exp.nocost.changed.zen5.n}{17}
\pndef{exp.nocost.changed.zen5.faster}{12}
\pndef{exp.nocost.changed.zen5.tied}{0}
\pndef{exp.nocost.changed.zen5.slower}{5}
\pndef{exp.nocost.changed.zen5.geo}{1.37}
\pndef{exp.nocost.changed.zen5.geo.fine}{1.368}
\pndef{exp.nocost.changed.zen5.slower.min}{0.365}
\pndef{exp.nocost.changed.zen5.slower.max}{0.964}
\pndef{exp.nocost.changed.zen5.slower.names}{\texttt{idct8\_partial}, \texttt{dotprod\_int32x8}, \texttt{idct8}, \texttt{g722\_apply\_qmf}, \texttt{weight}}
\pndef{exp.nocost.changed.zen5.slower.idcnear}{5}
\pndef{kv.idct8-partial.gold2.nocost-vs-idiom}{0.25}
\pndef{kv.idct8-partial.gold2.nocost-vs-idiom.fine}{0.245}
\pndef{kv.idct8-partial.gold2.nocost-vs-autovesk}{0.30}
\pndef{kv.idct8-partial.gold2.nocost-vs-autovesk.fine}{0.298}
\pndef{kv.dotprod-int32x8.gold2.nocost-vs-idiom}{1.01}
\pndef{kv.dotprod-int32x8.gold2.nocost-vs-idiom.fine}{1.010}
\pndef{kv.dotprod-int32x8.gold2.nocost-vs-autovesk}{1.12}
\pndef{kv.dotprod-int32x8.gold2.nocost-vs-autovesk.fine}{1.122}
\pndef{kv.idct8.gold2.nocost-vs-idiom}{0.87}
\pndef{kv.idct8.gold2.nocost-vs-idiom.fine}{0.871}
\pndef{kv.idct8.gold2.nocost-vs-autovesk}{0.87}
\pndef{kv.idct8.gold2.nocost-vs-autovesk.fine}{0.868}
\pndef{kv.g722-apply-qmf.gold2.nocost-vs-idiom}{0.62}
\pndef{kv.g722-apply-qmf.gold2.nocost-vs-idiom.fine}{0.625}
\pndef{kv.g722-apply-qmf.gold2.nocost-vs-autovesk}{0.92}
\pndef{kv.g722-apply-qmf.gold2.nocost-vs-autovesk.fine}{0.923}
\pndef{kv.weight.gold2.nocost-vs-idiom}{1.00}
\pndef{kv.weight.gold2.nocost-vs-idiom.fine}{1.000}
\pndef{kv.weight.gold2.nocost-vs-autovesk}{1.02}
\pndef{kv.weight.gold2.nocost-vs-autovesk.fine}{1.024}
\pndef{exp.nocost.gold2.losers}{\texttt{idct8\_partial}, \texttt{sbc\_analyze\_4}, \texttt{g722\_apply\_qmf}, \texttt{abs\_i8}, \texttt{idct8}, \texttt{abs\_i16}, \texttt{abs\_i32}, \texttt{max\_ps}, \texttt{min\_ps}, \texttt{hsub\_pd}, \texttt{hadd\_pd}, \texttt{setck\_N1\_1\_mul\_N12}, \texttt{abs\_ps}, \texttt{abs\_pd}, \texttt{setck\_rN1\_1\_mul\_N120}, \texttt{setck\_N1\_1\_add\_N12}}
\pndef{exp.nocost.gold2.losers.n}{16}
\pndef{exp.nocost.gold2.losers.vegen}{\texttt{idct8\_partial}, \texttt{sbc\_analyze\_4}, \texttt{g722\_apply\_qmf}, \texttt{abs\_i8}, \texttt{idct8}, \texttt{abs\_i16}, \texttt{abs\_i32}, \texttt{max\_ps}, \texttt{min\_ps}, \texttt{hsub\_pd}, \texttt{hadd\_pd}, \texttt{abs\_ps}, \texttt{abs\_pd}}
\pndef{exp.nocost.gold2.losers.vegen.n}{13}
\pndef{exp.nocost.gold2.losers.autovesk}{\texttt{idct8\_partial}, \texttt{abs\_i8}, \texttt{idct8}, \texttt{abs\_i32}, \texttt{abs\_i16}, \texttt{FT\_split}, \texttt{sbc\_analyze\_4}, \texttt{setck\_NN\_1\_mul\_N8}, \texttt{abs\_ps}, \texttt{setck\_rN1\_1\_mul\_N8}, \texttt{abs\_pd}, \texttt{g722\_apply\_qmf}, \texttt{setck\_N1\_1\_add\_N128}}
\pndef{exp.nocost.gold2.losers.autovesk.n}{13}
\pndef{exp.nocost.gold2.losers.autovesk.vegen}{\texttt{idct8\_partial}, \texttt{abs\_i8}, \texttt{idct8}, \texttt{abs\_i32}, \texttt{abs\_i16}, \texttt{sbc\_analyze\_4}, \texttt{abs\_ps}, \texttt{abs\_pd}, \texttt{g722\_apply\_qmf}}
\pndef{exp.nocost.gold2.losers.autovesk.vegen.n}{9}
\pndef{kv.idct8-partial.gold512.nocost-vs-idiom}{0.44}
\pndef{kv.idct8-partial.gold512.nocost-vs-idiom.fine}{0.445}
\pndef{kv.idct8-partial.gold512.nocost-vs-autovesk}{0.50}
\pndef{kv.idct8-partial.gold512.nocost-vs-autovesk.fine}{0.497}
\pndef{kv.dotprod-int32x8.gold512.nocost-vs-idiom}{1.00}
\pndef{kv.dotprod-int32x8.gold512.nocost-vs-idiom.fine}{1.002}
\pndef{kv.dotprod-int32x8.gold512.nocost-vs-autovesk}{1.11}
\pndef{kv.dotprod-int32x8.gold512.nocost-vs-autovesk.fine}{1.112}
\pndef{kv.idct8.gold512.nocost-vs-idiom}{0.82}
\pndef{kv.idct8.gold512.nocost-vs-idiom.fine}{0.822}
\pndef{kv.idct8.gold512.nocost-vs-autovesk}{0.91}
\pndef{kv.idct8.gold512.nocost-vs-autovesk.fine}{0.910}
\pndef{kv.g722-apply-qmf.gold512.nocost-vs-idiom}{1.00}
\pndef{kv.g722-apply-qmf.gold512.nocost-vs-idiom.fine}{1.000}
\pndef{kv.g722-apply-qmf.gold512.nocost-vs-autovesk}{1.28}
\pndef{kv.g722-apply-qmf.gold512.nocost-vs-autovesk.fine}{1.276}
\pndef{kv.weight.gold512.nocost-vs-idiom}{1.00}
\pndef{kv.weight.gold512.nocost-vs-idiom.fine}{0.998}
\pndef{kv.weight.gold512.nocost-vs-autovesk}{1.01}
\pndef{kv.weight.gold512.nocost-vs-autovesk.fine}{1.007}
\pndef{exp.nocost.gold512.losers}{\texttt{idct8\_partial}, \texttt{dotprod\_uint8x32}, \texttt{dotprod\_int8x32}, \texttt{sbc\_analyze\_4}, \texttt{idct8}, \texttt{setck\_N1\_N\_mul\_N124}, \texttt{abs\_i8}, \texttt{setck\_N1\_1\_mul\_N4}, \texttt{abs\_ps}, \texttt{setck\_N1\_1\_mul\_N20}}
\pndef{exp.nocost.gold512.losers.n}{10}
\pndef{exp.nocost.gold512.losers.vegen}{\texttt{idct8\_partial}, \texttt{dotprod\_uint8x32}, \texttt{dotprod\_int8x32}, \texttt{sbc\_analyze\_4}, \texttt{idct8}, \texttt{abs\_i8}, \texttt{abs\_ps}}
\pndef{exp.nocost.gold512.losers.vegen.n}{7}
\pndef{exp.nocost.gold512.losers.autovesk}{\texttt{idct8\_partial}, \texttt{abs\_i8}, \texttt{setck\_N1\_N\_mul\_N124}, \texttt{abs\_ps}, \texttt{hadd\_i32}, \texttt{setck\_rN1\_N\_mul\_N52}, \texttt{setck\_NN\_N\_mul\_N4}, \texttt{setck\_N1\_1\_mul\_N4}, \texttt{hsub\_ps}, \texttt{setck\_NN\_N\_add\_N4}, \texttt{setck\_rN1\_N\_add\_N16}, \texttt{FT\_split}, \texttt{mul\_addsub\_pd}, \texttt{setck\_sNsN\_N\_add\_N16}, \texttt{dotprod\_uint8x32}, \texttt{setck\_rN1\_1\_mul\_N120}}
\pndef{exp.nocost.gold512.losers.autovesk.n}{16}
\pndef{exp.nocost.gold512.losers.autovesk.vegen}{\texttt{idct8\_partial}, \texttt{abs\_i8}, \texttt{abs\_ps}, \texttt{hadd\_i32}, \texttt{hsub\_ps}, \texttt{mul\_addsub\_pd}, \texttt{dotprod\_uint8x32}}
\pndef{exp.nocost.gold512.losers.autovesk.vegen.n}{7}
\pndef{kv.idct8-partial.zen2.nocost-vs-idiom}{0.30}
\pndef{kv.idct8-partial.zen2.nocost-vs-idiom.fine}{0.301}
\pndef{kv.idct8-partial.zen2.nocost-vs-autovesk}{0.34}
\pndef{kv.idct8-partial.zen2.nocost-vs-autovesk.fine}{0.340}
\pndef{kv.dotprod-int32x8.zen2.nocost-vs-idiom}{0.86}
\pndef{kv.dotprod-int32x8.zen2.nocost-vs-idiom.fine}{0.862}
\pndef{kv.dotprod-int32x8.zen2.nocost-vs-autovesk}{0.90}
\pndef{kv.dotprod-int32x8.zen2.nocost-vs-autovesk.fine}{0.902}
\pndef{kv.idct8.zen2.nocost-vs-idiom}{0.67}
\pndef{kv.idct8.zen2.nocost-vs-idiom.fine}{0.666}
\pndef{kv.idct8.zen2.nocost-vs-autovesk}{0.64}
\pndef{kv.idct8.zen2.nocost-vs-autovesk.fine}{0.644}
\pndef{kv.g722-apply-qmf.zen2.nocost-vs-idiom}{1.46}
\pndef{kv.g722-apply-qmf.zen2.nocost-vs-idiom.fine}{1.460}
\pndef{kv.g722-apply-qmf.zen2.nocost-vs-autovesk}{0.83}
\pndef{kv.g722-apply-qmf.zen2.nocost-vs-autovesk.fine}{0.834}
\pndef{kv.weight.zen2.nocost-vs-idiom}{1.00}
\pndef{kv.weight.zen2.nocost-vs-idiom.fine}{0.999}
\pndef{kv.weight.zen2.nocost-vs-autovesk}{0.99}
\pndef{kv.weight.zen2.nocost-vs-autovesk.fine}{0.990}
\pndef{exp.nocost.zen2.losers}{\texttt{idct8\_partial}, \texttt{idct8}, \texttt{sbc\_analyze\_4}, \texttt{chroma\_const}, \texttt{setck\_rN1\_1\_mul\_N36}, \texttt{setck\_NN\_N\_add\_N48}, \texttt{setck\_NN\_N\_mul\_N4}, \texttt{setck\_rNN\_1\_mul\_N68}, \texttt{max\_pd}, \texttt{setck\_rNN\_N\_add\_N12}, \texttt{setck\_NN\_N\_add\_N4}, \texttt{min\_pd}, \texttt{setck\_NN\_rN\_add\_N4}, \texttt{setck\_rNN\_N\_mul\_N12}, \texttt{setck\_rN1\_1\_mul\_N8}, \texttt{dotprod\_int32x8}, \texttt{setck\_N1\_1\_mul\_N8}, \texttt{setck\_NN\_1\_mul\_N8}, \texttt{setck\_NN\_rN\_mul\_N100}, \texttt{setck\_rN1\_1\_mul\_N20}, \texttt{setck\_N1\_1\_add\_N24}, \texttt{setck\_N1\_1\_add\_N20}, \texttt{abs\_ps}, \texttt{setck\_NN\_1\_add\_N8}, \texttt{setck\_N1\_1\_add\_N100}}
\pndef{exp.nocost.zen2.losers.n}{25}
\pndef{exp.nocost.zen2.losers.vegen}{\texttt{idct8\_partial}, \texttt{idct8}, \texttt{sbc\_analyze\_4}, \texttt{chroma\_const}, \texttt{max\_pd}, \texttt{min\_pd}, \texttt{dotprod\_int32x8}, \texttt{abs\_ps}}
\pndef{exp.nocost.zen2.losers.vegen.n}{8}
\pndef{exp.nocost.zen2.losers.autovesk}{\texttt{idct8\_partial}, \texttt{idct8}, \texttt{setck\_sNsN\_N\_add\_N8}, \texttt{setck\_NN\_N\_add\_N48}, \texttt{g722\_apply\_qmf}, \texttt{setck\_rNN\_N\_mul\_N12}, \texttt{setck\_rNN\_1\_mul\_N68}, \texttt{setck\_rNN\_N\_add\_N12}, \texttt{setck\_rN1\_N\_add\_N8}, \texttt{setck\_rN1\_N\_mul\_N8}, \texttt{setck\_N1\_1\_mul\_N8}, \texttt{setck\_rN1\_1\_mul\_N36}, \texttt{setck\_rN1\_1\_add\_N8}, \texttt{hadd\_i16}, \texttt{setck\_NN\_1\_mul\_N8}, \texttt{cmul}, \texttt{setck\_rN1\_1\_mul\_N20}, \texttt{setck\_N1\_1\_add\_N24}, \texttt{setck\_NN\_1\_add\_N8}, \texttt{setck\_N1\_1\_add\_N8}, \texttt{setck\_rN1\_1\_mul\_N8}, \texttt{setck\_rNN\_N\_add\_N8}, \texttt{dotprod\_int32x8}, \texttt{setck\_sNsN\_N\_mul\_N8}, \texttt{setck\_rNN\_N\_mul\_N8}, \texttt{setck\_NN\_rN\_add\_N88}}
\pndef{exp.nocost.zen2.losers.autovesk.n}{26}
\pndef{exp.nocost.zen2.losers.autovesk.vegen}{\texttt{idct8\_partial}, \texttt{idct8}, \texttt{g722\_apply\_qmf}, \texttt{hadd\_i16}, \texttt{cmul}, \texttt{dotprod\_int32x8}}
\pndef{exp.nocost.zen2.losers.autovesk.vegen.n}{6}
\pndef{kv.idct8-partial.zen5.nocost-vs-idiom}{0.36}
\pndef{kv.idct8-partial.zen5.nocost-vs-idiom.fine}{0.356}
\pndef{kv.idct8-partial.zen5.nocost-vs-autovesk}{0.36}
\pndef{kv.idct8-partial.zen5.nocost-vs-autovesk.fine}{0.365}
\pndef{kv.dotprod-int32x8.zen5.nocost-vs-idiom}{0.86}
\pndef{kv.dotprod-int32x8.zen5.nocost-vs-idiom.fine}{0.859}
\pndef{kv.dotprod-int32x8.zen5.nocost-vs-autovesk}{0.86}
\pndef{kv.dotprod-int32x8.zen5.nocost-vs-autovesk.fine}{0.859}
\pndef{kv.idct8.zen5.nocost-vs-idiom}{0.81}
\pndef{kv.idct8.zen5.nocost-vs-idiom.fine}{0.811}
\pndef{kv.idct8.zen5.nocost-vs-autovesk}{0.89}
\pndef{kv.idct8.zen5.nocost-vs-autovesk.fine}{0.887}
\pndef{kv.g722-apply-qmf.zen5.nocost-vs-idiom}{0.78}
\pndef{kv.g722-apply-qmf.zen5.nocost-vs-idiom.fine}{0.778}
\pndef{kv.g722-apply-qmf.zen5.nocost-vs-autovesk}{0.91}
\pndef{kv.g722-apply-qmf.zen5.nocost-vs-autovesk.fine}{0.906}
\pndef{kv.weight.zen5.nocost-vs-idiom}{1.00}
\pndef{kv.weight.zen5.nocost-vs-idiom.fine}{1.000}
\pndef{kv.weight.zen5.nocost-vs-autovesk}{0.96}
\pndef{kv.weight.zen5.nocost-vs-autovesk.fine}{0.964}
\pndef{exp.nocost.zen5.losers}{\texttt{idct8\_partial}, \texttt{sbc\_analyze\_4}, \texttt{g722\_apply\_qmf}, \texttt{idct8}, \texttt{hsub\_i16}, \texttt{setck\_rN1\_N\_mul\_N12}, \texttt{setck\_rN1\_1\_mul\_N8}, \texttt{setck\_NN\_rN\_add\_N4}, \texttt{dotprod\_int32x8}, \texttt{setck\_N1\_N\_add\_N8}, \texttt{setck\_NN\_1\_mul\_N8}, \texttt{setck\_rN1\_N\_add\_N8}, \texttt{setck\_N1\_1\_mul\_N8}, \texttt{setck\_rN1\_N\_mul\_N8}, \texttt{abs\_ps}, \texttt{setck\_rN1\_N\_add\_N12}, \texttt{setck\_N1\_N\_mul\_N8}, \texttt{hadd\_i16}, \texttt{setck\_rN1\_N\_mul\_N16}, \texttt{setck\_NN\_N\_add\_N104}, \texttt{setck\_NN\_N\_mul\_N104}, \texttt{setck\_N1\_1\_add\_N72}, \texttt{setck\_sNsN\_N\_mul\_N112}}
\pndef{exp.nocost.zen5.losers.n}{23}
\pndef{exp.nocost.zen5.losers.vegen}{\texttt{idct8\_partial}, \texttt{sbc\_analyze\_4}, \texttt{g722\_apply\_qmf}, \texttt{idct8}, \texttt{hsub\_i16}, \texttt{dotprod\_int32x8}, \texttt{abs\_ps}, \texttt{hadd\_i16}}
\pndef{exp.nocost.zen5.losers.vegen.n}{8}
\pndef{exp.nocost.zen5.losers.autovesk}{\texttt{idct8\_partial}, \texttt{setck\_NN\_1\_mul\_N8}, \texttt{setck\_sNsN\_N\_mul\_N8}, \texttt{setck\_N1\_1\_mul\_N8}, \texttt{setck\_rN1\_1\_mul\_N8}, \texttt{cmul}, \texttt{setck\_rN1\_N\_add\_N8}, \texttt{setck\_rN1\_N\_mul\_N12}, \texttt{setck\_N1\_N\_mul\_N16}, \texttt{dotprod\_int32x8}, \texttt{setck\_N1\_1\_mul\_N12}, \texttt{setck\_rN1\_N\_add\_N12}, \texttt{setck\_N1\_1\_add\_N8}, \texttt{setck\_rNN\_N\_mul\_N8}, \texttt{setck\_rN1\_1\_add\_N8}, \texttt{setck\_rN1\_N\_mul\_N8}, \texttt{setck\_N1\_N\_add\_N12}, \texttt{setck\_rNN\_N\_add\_N8}, \texttt{setck\_sNsN\_N\_add\_N8}, \texttt{setck\_N1\_N\_mul\_N12}, \texttt{setck\_N1\_N\_add\_N16}, \texttt{idct8}, \texttt{g722\_apply\_qmf}, \texttt{setck\_NN\_N\_add\_N104}, \texttt{setck\_NN\_1\_mul\_N32}, \texttt{setck\_NN\_N\_mul\_N104}, \texttt{setck\_NN\_rN\_mul\_N120}, \texttt{weight}, \texttt{setck\_N1\_1\_mul\_N76}, \texttt{setck\_NN\_N\_mul\_N112}}
\pndef{exp.nocost.zen5.losers.autovesk.n}{30}
\pndef{exp.nocost.zen5.losers.autovesk.vegen}{\texttt{idct8\_partial}, \texttt{cmul}, \texttt{dotprod\_int32x8}, \texttt{idct8}, \texttt{g722\_apply\_qmf}}
\pndef{exp.nocost.zen5.losers.autovesk.vegen.n}{5}
\pndef{exp.tti.changed.gold2.n}{23}
\pndef{exp.tti.changed.gold2.faster}{17}
\pndef{exp.tti.changed.gold2.tied}{5}
\pndef{exp.tti.changed.gold2.slower}{1}
\pndef{exp.tti.changed.gold2.geo}{1.43}
\pndef{exp.tti.changed.gold2.geo.fine}{1.426}
\pndef{exp.tti.changed.gold2.slower.min}{0.906}
\pndef{exp.tti.changed.gold2.slower.max}{0.906}
\pndef{exp.tti.changed.gold2.slower.names}{\texttt{setck\_rN1\_1\_add\_N24}}
\pndef{exp.tti.changed.gold2.slower.idcnear}{1}
\pndef{kv.g722-apply-qmf.gold2.tti-vs-autovesk}{1.06}
\pndef{kv.g722-apply-qmf.gold2.tti-vs-autovesk.fine}{1.060}
\pndef{kv.g722-apply-qmf.gold2.tti-vs-idiom}{0.73}
\pndef{kv.g722-apply-qmf.gold2.tti-vs-idiom.fine}{0.735}
\pndef{exp.tti.changed.gold512.n}{105}
\pndef{exp.tti.changed.gold512.faster}{61}
\pndef{exp.tti.changed.gold512.tied}{36}
\pndef{exp.tti.changed.gold512.slower}{8}
\pndef{exp.tti.changed.gold512.geo}{1.15}
\pndef{exp.tti.changed.gold512.geo.fine}{1.152}
\pndef{exp.tti.changed.gold512.slower.min}{0.717}
\pndef{exp.tti.changed.gold512.slower.max}{0.907}
\pndef{exp.tti.changed.gold512.slower.names}{\texttt{setck\_NN\_1\_add\_N4}, \texttt{setck\_rN1\_1\_add\_N116}, \texttt{setck\_rNN\_N\_add\_N20}, \texttt{setck\_NN\_1\_mul\_N4}, \texttt{setck\_rNN\_1\_mul\_N4}, \texttt{setck\_rNN\_1\_add\_N4}, \texttt{setck\_N1\_1\_mul\_N4}, \texttt{setck\_rN1\_1\_mul\_N4}}
\pndef{exp.tti.changed.gold512.slower.idcnear}{4}
\pndef{kv.g722-apply-qmf.gold512.tti-vs-autovesk}{1.34}
\pndef{kv.g722-apply-qmf.gold512.tti-vs-autovesk.fine}{1.337}
\pndef{kv.g722-apply-qmf.gold512.tti-vs-idiom}{1.03}
\pndef{kv.g722-apply-qmf.gold512.tti-vs-idiom.fine}{1.025}
\pndef{exp.tti.changed.zen2.n}{23}
\pndef{exp.tti.changed.zen2.faster}{15}
\pndef{exp.tti.changed.zen2.tied}{3}
\pndef{exp.tti.changed.zen2.slower}{5}
\pndef{exp.tti.changed.zen2.geo}{1.52}
\pndef{exp.tti.changed.zen2.geo.fine}{1.520}
\pndef{exp.tti.changed.zen2.slower.min}{0.824}
\pndef{exp.tti.changed.zen2.slower.max}{0.902}
\pndef{exp.tti.changed.zen2.slower.names}{\texttt{setck\_rN1\_1\_add\_N24}, \texttt{setck\_rN1\_1\_add\_N8}, \texttt{cmul}, \texttt{setck\_N1\_1\_add\_N8}, \texttt{dotprod\_int32x8}}
\pndef{exp.tti.changed.zen2.slower.idcnear}{3}
\pndef{kv.g722-apply-qmf.zen2.tti-vs-autovesk}{1.12}
\pndef{kv.g722-apply-qmf.zen2.tti-vs-autovesk.fine}{1.122}
\pndef{kv.g722-apply-qmf.zen2.tti-vs-idiom}{1.97}
\pndef{kv.g722-apply-qmf.zen2.tti-vs-idiom.fine}{1.967}
\pndef{exp.tti.changed.zen5.n}{23}
\pndef{exp.tti.changed.zen5.faster}{16}
\pndef{exp.tti.changed.zen5.tied}{3}
\pndef{exp.tti.changed.zen5.slower}{4}
\pndef{exp.tti.changed.zen5.geo}{1.37}
\pndef{exp.tti.changed.zen5.geo.fine}{1.368}
\pndef{exp.tti.changed.zen5.slower.min}{0.859}
\pndef{exp.tti.changed.zen5.slower.max}{0.860}
\pndef{exp.tti.changed.zen5.slower.names}{\texttt{dotprod\_int32x8}, \texttt{cmul}, \texttt{setck\_rN1\_1\_add\_N8}, \texttt{setck\_N1\_1\_add\_N8}}
\pndef{exp.tti.changed.zen5.slower.idcnear}{5}
\pndef{kv.g722-apply-qmf.zen5.tti-vs-autovesk}{1.08}
\pndef{kv.g722-apply-qmf.zen5.tti-vs-autovesk.fine}{1.079}
\pndef{kv.g722-apply-qmf.zen5.tti-vs-idiom}{0.93}
\pndef{kv.g722-apply-qmf.zen5.tti-vs-idiom.fine}{0.928}
\pndef{exp.tti.vsidiom.gold2.avset}{6}
\pndef{exp.tti.vsidiom.gold2.avset.total}{647}
\pndef{exp.tti.vsidiom.gold2.vegen}{10}
\pndef{exp.tti.vsidiom.gold2.vegen.total}{35}
\pndef{exp.tti.g722.planvsidiom.gold2}{1}
\pndef{exp.tti.vsidiom.epyc2.avset}{6}
\pndef{exp.tti.vsidiom.epyc2.avset.total}{647}
\pndef{exp.tti.vsidiom.epyc2.vegen}{10}
\pndef{exp.tti.vsidiom.epyc2.vegen.total}{35}
\pndef{exp.tti.g722.planvsidiom.epyc2}{1}
\pndef{exp.tti.vsidiom.gold512.avset}{40}
\pndef{exp.tti.vsidiom.gold512.avset.total}{647}
\pndef{exp.tti.vsidiom.gold512.vegen}{1}
\pndef{exp.tti.vsidiom.gold512.vegen.total}{35}
\pndef{exp.tti.g722.planvsidiom.gold512}{1}
\pndef{exp.tti.vsidiom.losers.gold2.n}{3}
\pndef{exp.tti.vsidiom.losers.gold2.red}{1}
\pndef{exp.tti.vsidiom.losers.gold2.min}{0.73}
\pndef{exp.tti.vsidiom.losers.gold2.max}{0.91}
\pndef{exp.tti.vsidiom.losers.gold512.n}{9}
\pndef{exp.tti.vsidiom.losers.gold512.red}{7}
\pndef{exp.tti.vsidiom.losers.gold512.min}{0.75}
\pndef{exp.tti.vsidiom.losers.gold512.max}{0.89}
\pndef{exp.tti.vsidiom.losers.zen2.n}{3}
\pndef{exp.tti.vsidiom.losers.zen2.red}{1}
\pndef{exp.tti.vsidiom.losers.zen2.min}{0.74}
\pndef{exp.tti.vsidiom.losers.zen2.max}{0.83}
\pndef{exp.tti.vsidiom.losers.zen5.n}{3}
\pndef{exp.tti.vsidiom.losers.zen5.red}{0}
\pndef{exp.tti.vsidiom.losers.zen5.min}{0.60}
\pndef{exp.tti.vsidiom.losers.zen5.max}{0.93}
\pndef{exp.nocost.vsidiom.gold2.avset}{0}
\pndef{exp.nocost.vsidiom.gold2.avset.total}{647}
\pndef{exp.nocost.vsidiom.gold2.vegen}{8}
\pndef{exp.nocost.vsidiom.gold2.vegen.total}{35}
\pndef{exp.nocost.g722.planvsidiom.gold2}{1}
\pndef{exp.nocost.vsidiom.epyc2.avset}{0}
\pndef{exp.nocost.vsidiom.epyc2.avset.total}{647}
\pndef{exp.nocost.vsidiom.epyc2.vegen}{8}
\pndef{exp.nocost.vsidiom.epyc2.vegen.total}{35}
\pndef{exp.nocost.g722.planvsidiom.epyc2}{1}
\pndef{exp.nocost.vsidiom.gold512.avset}{4}
\pndef{exp.nocost.vsidiom.gold512.avset.total}{647}
\pndef{exp.nocost.vsidiom.gold512.vegen}{6}
\pndef{exp.nocost.vsidiom.gold512.vegen.total}{35}
\pndef{exp.nocost.g722.planvsidiom.gold512}{0}
\pndef{lit.g722.tti.instr}{28}
\pndef{lit.g722.idiom.maskstore}{1}
\pndef{exp.nocost.changed.gold2}{8}
\pndef{exp.nocost.changed.gold2.total}{682}
\pndef{exp.nocost.changed.gold512}{10}
\pndef{exp.nocost.changed.gold512.total}{682}
\pndef{exp.nocost.changed.epyc2}{8}
\pndef{exp.nocost.changed.epyc2.total}{682}
\pndef{knob.thrm2.autovesk.zen5}{1.00}
\pndef{knob.thrm2.autovesk.zen5.fine}{1.000}
\pndef{knob.thrm2.autovesk.zen5.n}{647}
\pndef{knob.thrm2.autovesk.zen5.max}{1.16}
\pndef{knob.thrm2.autovesk.zen5.maxkernel}{\texttt{setck\_rN1\_1\_add\_N4}}
\pndef{knob.thrm2.autovesk.zen5.min}{0.86}
\pndef{knob.thrm2.autovesk.zen5.minkernel}{\texttt{setck\_N1\_1\_mul\_N4}}
\pndef{knob.thrm2.vegen.zen5}{1.04}
\pndef{knob.thrm2.vegen.zen5.fine}{1.038}
\pndef{knob.thrm2.vegen.zen5.n}{37}
\pndef{knob.thrm2.vegen.zen5.max}{2.61}
\pndef{knob.thrm2.vegen.zen5.maxkernel}{\texttt{idct8\_partial}}
\pndef{knob.thrm2.vegen.zen5.min}{0.86}
\pndef{knob.thrm2.vegen.zen5.minkernel}{\texttt{cmul}}
\pndef{knob.thrm4.autovesk.gold2}{0.99}
\pndef{knob.thrm4.autovesk.gold2.fine}{0.995}
\pndef{knob.thrm4.autovesk.gold2.n}{647}
\pndef{knob.thrm4.autovesk.gold2.max}{1.10}
\pndef{knob.thrm4.autovesk.gold2.maxkernel}{\texttt{convolution16}}
\pndef{knob.thrm4.autovesk.gold2.min}{0.74}
\pndef{knob.thrm4.autovesk.gold2.minkernel}{\texttt{weight}}
\pndef{knob.thrm4.autovesk.gold512}{0.99}
\pndef{knob.thrm4.autovesk.gold512.fine}{0.993}
\pndef{knob.thrm4.autovesk.gold512.n}{647}
\pndef{knob.thrm4.autovesk.gold512.max}{1.18}
\pndef{knob.thrm4.autovesk.gold512.maxkernel}{\texttt{setck\_NN\_1\_add\_N48}}
\pndef{knob.thrm4.autovesk.gold512.min}{0.78}
\pndef{knob.thrm4.autovesk.gold512.minkernel}{\texttt{setck\_N1\_N\_mul\_N16}}
\pndef{knob.thrm4.autovesk.zen2}{1.00}
\pndef{knob.thrm4.autovesk.zen2.fine}{1.003}
\pndef{knob.thrm4.autovesk.zen2.n}{647}
\pndef{knob.thrm4.autovesk.zen2.max}{1.32}
\pndef{knob.thrm4.autovesk.zen2.maxkernel}{\texttt{setck\_N1\_N\_mul\_N8}}
\pndef{knob.thrm4.autovesk.zen2.min}{0.81}
\pndef{knob.thrm4.autovesk.zen2.minkernel}{\texttt{setck\_N1\_1\_add\_N8}}
\pndef{knob.thrm4.autovesk.zen5}{1.00}
\pndef{knob.thrm4.autovesk.zen5.fine}{1.001}
\pndef{knob.thrm4.autovesk.zen5.n}{647}
\pndef{knob.thrm4.autovesk.zen5.max}{1.21}
\pndef{knob.thrm4.autovesk.zen5.maxkernel}{\texttt{convolution16}}
\pndef{knob.thrm4.autovesk.zen5.min}{0.86}
\pndef{knob.thrm4.autovesk.zen5.minkernel}{\texttt{setck\_NN\_N\_add\_N12}}
\pndef{knob.thrm4.vegen.gold2}{1.01}
\pndef{knob.thrm4.vegen.gold2.fine}{1.005}
\pndef{knob.thrm4.vegen.gold2.n}{37}
\pndef{knob.thrm4.vegen.gold2.max}{1.80}
\pndef{knob.thrm4.vegen.gold2.maxkernel}{\texttt{idct8\_partial}}
\pndef{knob.thrm4.vegen.gold2.min}{0.80}
\pndef{knob.thrm4.vegen.gold2.minkernel}{\texttt{dotprod\_int32x8}}
\pndef{knob.thrm4.vegen.gold512}{0.98}
\pndef{knob.thrm4.vegen.gold512.fine}{0.980}
\pndef{knob.thrm4.vegen.gold512.n}{37}
\pndef{knob.thrm4.vegen.gold512.max}{1.64}
\pndef{knob.thrm4.vegen.gold512.maxkernel}{\texttt{idct8\_partial}}
\pndef{knob.thrm4.vegen.gold512.min}{0.81}
\pndef{knob.thrm4.vegen.gold512.minkernel}{\texttt{pmaddubs}}
\pndef{knob.thrm4.vegen.zen2}{1.02}
\pndef{knob.thrm4.vegen.zen2.fine}{1.023}
\pndef{knob.thrm4.vegen.zen2.n}{37}
\pndef{knob.thrm4.vegen.zen2.max}{2.43}
\pndef{knob.thrm4.vegen.zen2.maxkernel}{\texttt{idct8\_partial}}
\pndef{knob.thrm4.vegen.zen2.min}{0.81}
\pndef{knob.thrm4.vegen.zen2.minkernel}{\texttt{hsub\_ps}}
\pndef{knob.thrm4.vegen.zen5}{1.04}
\pndef{knob.thrm4.vegen.zen5.fine}{1.039}
\pndef{knob.thrm4.vegen.zen5.n}{37}
\pndef{knob.thrm4.vegen.zen5.max}{2.61}
\pndef{knob.thrm4.vegen.zen5.maxkernel}{\texttt{idct8\_partial}}
\pndef{knob.thrm4.vegen.zen5.min}{0.94}
\pndef{knob.thrm4.vegen.zen5.minkernel}{\texttt{idct\_add}}
\pndef{knob.thrm4.nas.gold2.prog}{1.00}
\pndef{knob.thrm4.nas.gold2.prog.fine}{1.003}
\pndef{knob.thrm4.nas.gold2.prog.n}{7}
\pndef{knob.thrm4.nas.gold2}{1.00}
\pndef{knob.thrm4.nas.gold2.fine}{0.995}
\pndef{knob.thrm4.nas.gold2.n}{14}
\pndef{knob.thrm4.nas.gold2.max}{1.11}
\pndef{knob.thrm4.nas.gold2.maxkernel}{\texttt{FT}}
\pndef{knob.thrm4.nas.gold2.min}{0.96}
\pndef{knob.thrm4.nas.gold2.minkernel}{\texttt{EP}}
\pndef{knob.thrm4.nas.gold512.prog}{1.00}
\pndef{knob.thrm4.nas.gold512.prog.fine}{1.003}
\pndef{knob.thrm4.nas.gold512.prog.n}{7}
\pndef{knob.thrm4.nas.gold512}{0.99}
\pndef{knob.thrm4.nas.gold512.fine}{0.995}
\pndef{knob.thrm4.nas.gold512.n}{14}
\pndef{knob.thrm4.nas.gold512.max}{1.08}
\pndef{knob.thrm4.nas.gold512.maxkernel}{\texttt{FT}}
\pndef{knob.thrm4.nas.gold512.min}{0.96}
\pndef{knob.thrm4.nas.gold512.minkernel}{\texttt{EP}}
\pndef{knob.thrm4.nas.zen2.prog}{0.97}
\pndef{knob.thrm4.nas.zen2.prog.fine}{0.968}
\pndef{knob.thrm4.nas.zen2.prog.n}{7}
\pndef{knob.thrm4.nas.zen2}{0.97}
\pndef{knob.thrm4.nas.zen2.fine}{0.969}
\pndef{knob.thrm4.nas.zen2.n}{14}
\pndef{knob.thrm4.nas.zen2.max}{1.02}
\pndef{knob.thrm4.nas.zen2.maxkernel}{\texttt{CG}}
\pndef{knob.thrm4.nas.zen2.min}{0.89}
\pndef{knob.thrm4.nas.zen2.minkernel}{\texttt{EP}}
\pndef{knob.thrm4.nas.zen5.prog}{0.96}
\pndef{knob.thrm4.nas.zen5.prog.fine}{0.962}
\pndef{knob.thrm4.nas.zen5.prog.n}{7}
\pndef{knob.thrm4.nas.zen5}{0.97}
\pndef{knob.thrm4.nas.zen5.fine}{0.974}
\pndef{knob.thrm4.nas.zen5.n}{14}
\pndef{knob.thrm4.nas.zen5.max}{1.05}
\pndef{knob.thrm4.nas.zen5.maxkernel}{\texttt{CG\_split}}
\pndef{knob.thrm4.nas.zen5.min}{0.90}
\pndef{knob.thrm4.nas.zen5.minkernel}{\texttt{EP\_split}}
\pndef{knob.horstore.autovesk.zen5}{1.00}
\pndef{knob.horstore.autovesk.zen5.fine}{1.000}
\pndef{knob.horstore.autovesk.zen5.n}{647}
\pndef{knob.horstore.autovesk.zen5.max}{1.16}
\pndef{knob.horstore.autovesk.zen5.maxkernel}{\texttt{setck\_rNN\_N\_add\_N8}}
\pndef{knob.horstore.autovesk.zen5.min}{0.86}
\pndef{knob.horstore.autovesk.zen5.minkernel}{\texttt{setck\_NN\_N\_add\_N12}}
\pndef{knob.horstore.vegen.zen5}{1.00}
\pndef{knob.horstore.vegen.zen5.fine}{0.999}
\pndef{knob.horstore.vegen.zen5.n}{37}
\pndef{knob.horstore.vegen.zen5.max}{1.16}
\pndef{knob.horstore.vegen.zen5.maxkernel}{\texttt{abs\_pd}}
\pndef{knob.horstore.vegen.zen5.min}{0.86}
\pndef{knob.horstore.vegen.zen5.minkernel}{\texttt{cmul}}
\pndef{knob.reg512.autovesk.gold2}{--}
\pndef{knob.reg512.autovesk.gold512}{--}
\pndef{knob.reg512.autovesk.zen2}{--}
\pndef{knob.reg512.autovesk.zen5}{--}
\pndef{knob.reg512.vegen.gold2}{--}
\pndef{knob.reg512.vegen.gold512}{--}
\pndef{knob.reg512.vegen.zen2}{--}
\pndef{knob.reg512.vegen.zen5}{--}
\pndef{perf.kernels.headroom}{167}
\pndef{perf.kernels.control}{20}
\pndef{perf.heldkernels}{4}
\pndef{perf.threshold}{1.0341}
\pndef{perf.autovesk.win.all}{147}
\pndef{perf.autovesk.win.n}{117}
\pndef{perf.autovesk.win.instr.min}{0.34}
\pndef{perf.autovesk.win.instr.median}{1.00}
\pndef{perf.autovesk.win.instr.max}{3.23}
\pndef{perf.autovesk.win.instr.above1}{57}
\pndef{perf.autovesk.win.ipc.min}{0.31}
\pndef{perf.autovesk.win.ipc.median}{1.14}
\pndef{perf.autovesk.win.ipc.max}{11.45}
\pndef{perf.autovesk.win.ipc.above1}{75}
\pndef{perf.autovesk.loss.all}{148}
\pndef{perf.autovesk.loss.n}{23}
\pndef{perf.autovesk.loss.instr.min}{0.64}
\pndef{perf.autovesk.loss.instr.median}{0.93}
\pndef{perf.autovesk.loss.instr.max}{1.06}
\pndef{perf.autovesk.loss.instr.above1}{7}
\pndef{perf.autovesk.loss.ipc.min}{0.65}
\pndef{perf.autovesk.loss.ipc.median}{1.16}
\pndef{perf.autovesk.loss.ipc.max}{1.76}
\pndef{perf.autovesk.loss.ipc.above1}{17}
\pndef{perf.autovesk-ilp.win.all}{144}
\pndef{perf.autovesk-ilp.win.n}{116}
\pndef{perf.autovesk-ilp.win.instr.min}{0.57}
\pndef{perf.autovesk-ilp.win.instr.median}{1.02}
\pndef{perf.autovesk-ilp.win.instr.max}{3.00}
\pndef{perf.autovesk-ilp.win.instr.above1}{64}
\pndef{perf.autovesk-ilp.win.ipc.min}{0.25}
\pndef{perf.autovesk-ilp.win.ipc.median}{1.09}
\pndef{perf.autovesk-ilp.win.ipc.max}{4.30}
\pndef{perf.autovesk-ilp.win.ipc.above1}{73}
\pndef{perf.autovesk-ilp.loss.all}{146}
\pndef{perf.autovesk-ilp.loss.n}{26}
\pndef{perf.autovesk-ilp.loss.instr.min}{0.77}
\pndef{perf.autovesk-ilp.loss.instr.median}{0.87}
\pndef{perf.autovesk-ilp.loss.instr.max}{1.10}
\pndef{perf.autovesk-ilp.loss.instr.above1}{7}
\pndef{perf.autovesk-ilp.loss.ipc.min}{0.69}
\pndef{perf.autovesk-ilp.loss.ipc.median}{1.08}
\pndef{perf.autovesk-ilp.loss.ipc.max}{1.66}
\pndef{perf.autovesk-ilp.loss.ipc.above1}{19}
\pndef{perf.autovesk-tti.win.all}{137}
\pndef{perf.autovesk-tti.win.n}{106}
\pndef{perf.autovesk-tti.win.instr.min}{0.34}
\pndef{perf.autovesk-tti.win.instr.median}{1.00}
\pndef{perf.autovesk-tti.win.instr.max}{3.37}
\pndef{perf.autovesk-tti.win.instr.above1}{52}
\pndef{perf.autovesk-tti.win.ipc.min}{0.13}
\pndef{perf.autovesk-tti.win.ipc.median}{1.11}
\pndef{perf.autovesk-tti.win.ipc.max}{4.95}
\pndef{perf.autovesk-tti.win.ipc.above1}{67}
\pndef{perf.autovesk-tti.loss.all}{152}
\pndef{perf.autovesk-tti.loss.n}{25}
\pndef{perf.autovesk-tti.loss.instr.min}{0.66}
\pndef{perf.autovesk-tti.loss.instr.median}{0.86}
\pndef{perf.autovesk-tti.loss.instr.max}{1.09}
\pndef{perf.autovesk-tti.loss.instr.above1}{4}
\pndef{perf.autovesk-tti.loss.ipc.min}{0.75}
\pndef{perf.autovesk-tti.loss.ipc.median}{1.11}
\pndef{perf.autovesk-tti.loss.ipc.max}{1.95}
\pndef{perf.autovesk-tti.loss.ipc.above1}{21}
\pndef{perf.autovesk-dp.win.all}{127}
\pndef{perf.autovesk-dp.win.n}{103}
\pndef{perf.autovesk-dp.win.instr.min}{0.36}
\pndef{perf.autovesk-dp.win.instr.median}{1.02}
\pndef{perf.autovesk-dp.win.instr.max}{2.59}
\pndef{perf.autovesk-dp.win.instr.above1}{62}
\pndef{perf.autovesk-dp.win.ipc.min}{0.30}
\pndef{perf.autovesk-dp.win.ipc.median}{1.06}
\pndef{perf.autovesk-dp.win.ipc.max}{7.21}
\pndef{perf.autovesk-dp.win.ipc.above1}{62}
\pndef{perf.autovesk-dp.loss.all}{129}
\pndef{perf.autovesk-dp.loss.n}{17}
\pndef{perf.autovesk-dp.loss.instr.min}{0.79}
\pndef{perf.autovesk-dp.loss.instr.median}{0.84}
\pndef{perf.autovesk-dp.loss.instr.max}{1.02}
\pndef{perf.autovesk-dp.loss.instr.above1}{2}
\pndef{perf.autovesk-dp.loss.ipc.min}{0.67}
\pndef{perf.autovesk-dp.loss.ipc.median}{1.04}
\pndef{perf.autovesk-dp.loss.ipc.max}{1.38}
\pndef{perf.autovesk-dp.loss.ipc.above1}{10}
\pndef{perf.goslp.win.all}{75}
\pndef{perf.goslp.win.n}{68}
\pndef{perf.goslp.win.instr.min}{0.87}
\pndef{perf.goslp.win.instr.median}{1.03}
\pndef{perf.goslp.win.instr.max}{2.67}
\pndef{perf.goslp.win.instr.above1}{53}
\pndef{perf.goslp.win.ipc.min}{0.26}
\pndef{perf.goslp.win.ipc.median}{1.04}
\pndef{perf.goslp.win.ipc.max}{1.70}
\pndef{perf.goslp.win.ipc.above1}{44}
\pndef{perf.goslp.loss.all}{412}
\pndef{perf.goslp.loss.n}{76}
\pndef{perf.goslp.loss.instr.min}{0.18}
\pndef{perf.goslp.loss.instr.median}{0.54}
\pndef{perf.goslp.loss.instr.max}{1.26}
\pndef{perf.goslp.loss.instr.above1}{6}
\pndef{perf.goslp.loss.ipc.min}{0.18}
\pndef{perf.goslp.loss.ipc.median}{0.69}
\pndef{perf.goslp.loss.ipc.max}{2.60}
\pndef{perf.goslp.loss.ipc.above1}{20}
\pndef{perf.goslp-positional.win.all}{76}
\pndef{perf.goslp-positional.win.n}{68}
\pndef{perf.goslp-positional.win.instr.min}{0.80}
\pndef{perf.goslp-positional.win.instr.median}{1.02}
\pndef{perf.goslp-positional.win.instr.max}{2.59}
\pndef{perf.goslp-positional.win.instr.above1}{53}
\pndef{perf.goslp-positional.win.ipc.min}{0.46}
\pndef{perf.goslp-positional.win.ipc.median}{1.05}
\pndef{perf.goslp-positional.win.ipc.max}{4.01}
\pndef{perf.goslp-positional.win.ipc.above1}{43}
\pndef{perf.goslp-positional.loss.all}{480}
\pndef{perf.goslp-positional.loss.n}{83}
\pndef{perf.goslp-positional.loss.instr.min}{0.27}
\pndef{perf.goslp-positional.loss.instr.median}{0.56}
\pndef{perf.goslp-positional.loss.instr.max}{1.27}
\pndef{perf.goslp-positional.loss.instr.above1}{7}
\pndef{perf.goslp-positional.loss.ipc.min}{0.21}
\pndef{perf.goslp-positional.loss.ipc.median}{0.69}
\pndef{perf.goslp-positional.loss.ipc.max}{2.08}
\pndef{perf.goslp-positional.loss.ipc.above1}{19}
\pndef{perf.vegen.win.all}{25}
\pndef{perf.vegen.win.n}{18}
\pndef{perf.vegen.win.instr.min}{0.73}
\pndef{perf.vegen.win.instr.median}{1.01}
\pndef{perf.vegen.win.instr.max}{3.17}
\pndef{perf.vegen.win.instr.above1}{10}
\pndef{perf.vegen.win.ipc.min}{0.49}
\pndef{perf.vegen.win.ipc.median}{1.13}
\pndef{perf.vegen.win.ipc.max}{2.04}
\pndef{perf.vegen.win.ipc.above1}{12}
\pndef{perf.vegen.loss.all}{545}
\pndef{perf.vegen.loss.n}{129}
\pndef{perf.vegen.loss.instr.min}{0.25}
\pndef{perf.vegen.loss.instr.median}{0.65}
\pndef{perf.vegen.loss.instr.max}{1.05}
\pndef{perf.vegen.loss.instr.above1}{6}
\pndef{perf.vegen.loss.ipc.min}{0.15}
\pndef{perf.vegen.loss.ipc.median}{0.95}
\pndef{perf.vegen.loss.ipc.max}{2.98}
\pndef{perf.vegen.loss.ipc.above1}{60}
\pndef{chk.tieband.lo}{0.95}
\pndef{chk.tieband.hi}{1.05}
\pndef{chk.boot.b}{2{,}000}
\pndef{chk.gov.autovesk.n}{5{,}823}
\pndef{chk.gov.autovesk.median}{1.00}
\pndef{chk.gov.autovesk.p5}{0.98}
\pndef{chk.gov.autovesk.p95}{1.03}
\pndef{chk.gov.autovesk.median.fine}{1.000}
\pndef{chk.gov.autovesk.p5.fine}{0.977}
\pndef{chk.gov.autovesk.p95.fine}{1.025}
\pndef{chk.gov.autovesk.outside}{2}
\pndef{chk.gov.autovesk.noscalar.n}{4{,}529}
\pndef{chk.gov.autovesk.noscalar.median}{1.00}
\pndef{chk.gov.autovesk.noscalar.p5}{0.98}
\pndef{chk.gov.autovesk.noscalar.p95}{1.02}
\pndef{chk.gov.autovesk.noscalar.median.fine}{1.000}
\pndef{chk.gov.autovesk.noscalar.p5.fine}{0.978}
\pndef{chk.gov.autovesk.noscalar.p95.fine}{1.024}
\pndef{chk.gov.autovesk.noscalar.outside}{2}
\pndef{chk.gov.vegen.n}{187}
\pndef{chk.gov.vegen.median}{1.00}
\pndef{chk.gov.vegen.p5}{0.99}
\pndef{chk.gov.vegen.p95}{1.02}
\pndef{chk.gov.vegen.median.fine}{1.000}
\pndef{chk.gov.vegen.p5.fine}{0.994}
\pndef{chk.gov.vegen.p95.fine}{1.016}
\pndef{chk.gov.vegen.outside}{2}
\pndef{chk.gov.vegen.noscalar.n}{140}
\pndef{chk.gov.vegen.noscalar.median}{1.00}
\pndef{chk.gov.vegen.noscalar.p5}{0.99}
\pndef{chk.gov.vegen.noscalar.p95}{1.02}
\pndef{chk.gov.vegen.noscalar.median.fine}{1.000}
\pndef{chk.gov.vegen.noscalar.p5.fine}{0.995}
\pndef{chk.gov.vegen.noscalar.p95.fine}{1.016}
\pndef{chk.gov.vegen.noscalar.outside}{1}
\pndef{chk.mode.gold2.n}{8{,}746}
\pndef{chk.mode.gold2.median}{1.01}
\pndef{chk.mode.gold2.p5}{0.94}
\pndef{chk.mode.gold2.p95}{1.08}
\pndef{chk.mode.gold2.median.fine}{1.008}
\pndef{chk.mode.gold2.p5.fine}{0.936}
\pndef{chk.mode.gold2.p95.fine}{1.083}
\pndef{chk.mode.gold2.outside}{23}
\pndef{chk.mode.gold512.n}{8{,}748}
\pndef{chk.mode.gold512.median}{1.01}
\pndef{chk.mode.gold512.p5}{0.92}
\pndef{chk.mode.gold512.p95}{1.14}
\pndef{chk.mode.gold512.median.fine}{1.012}
\pndef{chk.mode.gold512.p5.fine}{0.917}
\pndef{chk.mode.gold512.p95.fine}{1.136}
\pndef{chk.mode.gold512.outside}{39}
\pndef{chk.mode.zen2.n}{7{,}378}
\pndef{chk.mode.zen2.median}{1.00}
\pndef{chk.mode.zen2.p5}{0.95}
\pndef{chk.mode.zen2.p95}{1.07}
\pndef{chk.mode.zen2.median.fine}{1.001}
\pndef{chk.mode.zen2.p5.fine}{0.953}
\pndef{chk.mode.zen2.p95.fine}{1.074}
\pndef{chk.mode.zen2.outside}{12}
\pndef{chk.mode.zen5.n}{9{,}005}
\pndef{chk.mode.zen5.median}{1.00}
\pndef{chk.mode.zen5.p5}{0.98}
\pndef{chk.mode.zen5.p95}{1.02}
\pndef{chk.mode.zen5.median.fine}{1.000}
\pndef{chk.mode.zen5.p5.fine}{0.976}
\pndef{chk.mode.zen5.p95.fine}{1.022}
\pndef{chk.mode.zen5.outside}{2}
\pndef{chk.mode.all.n}{33{,}877}
\pndef{chk.mode.all.median.fine}{1.002}
\pndef{chk.mode.all.p5.fine}{0.948}
\pndef{chk.mode.all.p95.fine}{1.096}
\pndef{chk.mode.all.outside}{19}
\pndef{chk.mode.noscalar.gold2.n}{6{,}037}
\pndef{chk.mode.noscalar.gold2.median}{1.00}
\pndef{chk.mode.noscalar.gold2.p5}{0.91}
\pndef{chk.mode.noscalar.gold2.p95}{1.06}
\pndef{chk.mode.noscalar.gold2.median.fine}{1.002}
\pndef{chk.mode.noscalar.gold2.p5.fine}{0.912}
\pndef{chk.mode.noscalar.gold2.p95.fine}{1.061}
\pndef{chk.mode.noscalar.gold2.outside}{14}
\pndef{chk.mode.noscalar.gold512.n}{6{,}037}
\pndef{chk.mode.noscalar.gold512.median}{1.00}
\pndef{chk.mode.noscalar.gold512.p5}{0.91}
\pndef{chk.mode.noscalar.gold512.p95}{1.09}
\pndef{chk.mode.noscalar.gold512.median.fine}{1.001}
\pndef{chk.mode.noscalar.gold512.p5.fine}{0.905}
\pndef{chk.mode.noscalar.gold512.p95.fine}{1.088}
\pndef{chk.mode.noscalar.gold512.outside}{26}
\pndef{chk.mode.noscalar.zen2.n}{5{,}353}
\pndef{chk.mode.noscalar.zen2.median}{1.00}
\pndef{chk.mode.noscalar.zen2.p5}{0.95}
\pndef{chk.mode.noscalar.zen2.p95}{1.06}
\pndef{chk.mode.noscalar.zen2.median.fine}{1.000}
\pndef{chk.mode.noscalar.zen2.p5.fine}{0.948}
\pndef{chk.mode.noscalar.zen2.p95.fine}{1.060}
\pndef{chk.mode.noscalar.zen2.outside}{11}
\pndef{chk.mode.noscalar.zen5.n}{6{,}259}
\pndef{chk.mode.noscalar.zen5.median}{1.00}
\pndef{chk.mode.noscalar.zen5.p5}{0.98}
\pndef{chk.mode.noscalar.zen5.p95}{1.02}
\pndef{chk.mode.noscalar.zen5.median.fine}{1.000}
\pndef{chk.mode.noscalar.zen5.p5.fine}{0.976}
\pndef{chk.mode.noscalar.zen5.p95.fine}{1.022}
\pndef{chk.mode.noscalar.zen5.outside}{2}
\pndef{chk.mode.noscalar.all.n}{23{,}686}
\pndef{chk.mode.noscalar.all.median.fine}{1.000}
\pndef{chk.mode.noscalar.all.p5.fine}{0.935}
\pndef{chk.mode.noscalar.all.p95.fine}{1.060}
\pndef{chk.mode.noscalar.all.outside}{13}

\pndef{v3.thr.avset.gold2.autovesk.faster}{146}
\pndef{v3.thr.avset.gold2.autovesk.within}{409}
\pndef{v3.thr.avset.gold2.autovesk.slower}{92}
\pndef{v3.thr.avset.gold512.autovesk.faster}{116}
\pndef{v3.thr.avset.gold512.autovesk.within}{473}
\pndef{v3.thr.avset.gold512.autovesk.slower}{58}
\pndef{v3.thr.avset.zen2.autovesk.faster}{104}
\pndef{v3.thr.avset.zen2.autovesk.within}{488}
\pndef{v3.thr.avset.zen2.autovesk.slower}{55}
\pndef{v3.thr.avset.zen5.autovesk.faster}{148}
\pndef{v3.thr.avset.zen5.autovesk.within}{346}
\pndef{v3.thr.avset.zen5.autovesk.slower}{153}
\pndef{v3.thr.vegen.gold2.autovesk.faster}{7}
\pndef{v3.thr.vegen.gold2.autovesk.slower}{18}
\pndef{v3.thr.vegen.gold512.autovesk.faster}{9}
\pndef{v3.thr.vegen.gold512.autovesk.slower}{21}
\pndef{v3.thr.vegen.zen2.autovesk.faster}{11}
\pndef{v3.thr.vegen.zen2.autovesk.slower}{13}
\pndef{v3.thr.vegen.zen5.autovesk.faster}{5}
\pndef{v3.thr.vegen.zen5.autovesk.slower}{10}

\newcommand{\inputwithcaption}[2]{\begingroup\let\vthreeorigcaption\caption
  \renewcommand{\caption}[1]{\vthreeorigcaption{#1}}\input{#2}\endgroup}

\begin{document}

\title[Improving Global SIMD Packing]{Improving Global SIMD Packing for Static Kernels with Irregular Memory Accesses}

\author{Mohamed Bouaziz}
\email{mohamed.bouaziz@kaust.edu.sa}
\affiliation{\institution{KAUST}\country{Saudi Arabia}}

\author{Bérenger Bramas}
\email{berenger.bramas@inria.fr}
\affiliation{\institution{ICube Lab}\country{France}}
\affiliation{\institution{Inria}\country{France}}

\author{Suhaib A. Fahmy}
\email{suhaib.fahmy@kaust.edu.sa}
\affiliation{\institution{KAUST}\country{Saudi Arabia}}

\begin{abstract}
Compilers exploit SIMD hardware by combining independent scalar operations into vector instructions, a technique known as superword-level parallelism (SLP) vectorization. In static kernels, whose sizes and subscripts are fixed at compile time, every address is known, yet non-contiguous and permuted accesses still make good packings hard to find. Mainstream compilers build packs greedily, one seed at a time, so an early profitable choice can rule out a better combination elsewhere in the kernel. Earlier research has explored other pack-selection strategies, lane-ordering algorithms, pattern matching for complex instructions, and global approaches that build and compare complete vectorizations.

In this work, we implement Autovesk in MLIR and extend its global packing approach. Autovesk fully unrolls static kernels, groups scalar operations and memory accesses, and explores alternative packings to construct and cost complete vector graphs. Our implementation supports integer-linear-programming-based pack selection, dynamic-programming lane ordering, and the LLVM SLP cost model. We further introduce Autovesk+idiom, which recognizes instruction patterns that can be implemented using non-SIMD instructions. These extensions allow us to evaluate different packing and cost-model decisions within a common framework.

Experimental results show that Autovesk+idiom achieves \pn{idm.vegen.zen2.llvm-slp}$\times$ to \pn{idm.vegen.gold2.llvm-slp}$\times$ speedup over LLVM's SLP vectorizer, and \pn{idm.vegen.gold512.autovesk}$\times$ to \pn{idm.vegen.gold2.autovesk}$\times$ over the original Autovesk.
\end{abstract}


\maketitle

\section{Introduction}\label{sec:intro}

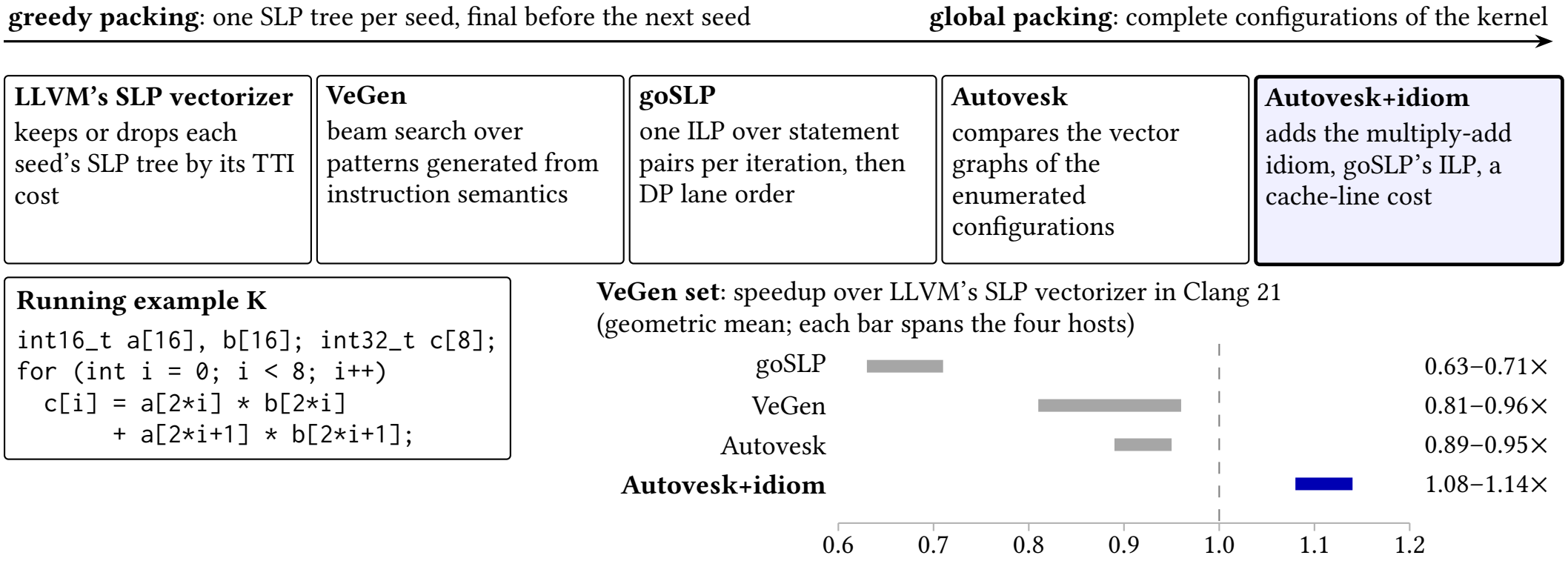
\begin{figure}[t]
  \centering
  \begin{tikzpicture}[
      font=\scriptsize,
      sys/.style={draw, rounded corners=1pt, inner sep=2.5pt, anchor=north west, align=left},
      ours/.style={sys, line width=0.9pt, fill=blue!6},
      axis/.style={-{Stealth[length=1.6mm]}, line width=0.6pt},
      bar/.style={line width=3.2pt},
    ]
    \def\bw{2.79}
    \draw[axis] (0,0.30) -- (5*\bw-0.12,0.30);
    \node[anchor=south west, inner sep=1pt] at (0,0.34) {\textbf{greedy packing}: one SLP tree per seed, final before the next seed};
    \node[anchor=south east, inner sep=1pt] at (5*\bw-0.12,0.34) {\textbf{global packing}: complete configurations of the kernel};
    \newcommand{\sysbox}[2]{\parbox[t][1.5cm][t]{2.5cm}{\raggedright\textbf{#1}\\[1pt]#2
    }}
    \node[sys] at (0*\bw,0) {\sysbox{LLVM's SLP vectorizer}{keeps or drops each seed's SLP tree by its TTI cost}
    };
    \node[sys] at (1*\bw,0) {\sysbox{VeGen}{beam search over patterns generated from instruction semantics}
    };
    \node[sys] at (2*\bw,0) {\sysbox{goSLP}{one ILP over statement pairs per iteration, then DP lane order}
    };
    \node[sys] at (3*\bw,0) {\sysbox{Autovesk}{compares the vector graphs of the enumerated configurations}
    };
    \node[ours] at (4*\bw,0) {\sysbox{Autovesk+idiom}{adds the multiply-add idiom, goSLP's ILP, a cache-line cost}
    };

    \node[draw, rounded corners=1pt, anchor=north west, inner sep=3pt, align=left] at (0,-1.8) {%
      \textbf{Running example K}\\[2pt]
      \texttt{int16\_t a[16], b[16]; int32\_t c[8];}\\
      \texttt{for (int i = 0; i < 8; i++)}\\
      \texttt{\ \ c[i] = a[2*i] * b[2*i]}\\
      \texttt{\ \ \ \ \ \ \ + a[2*i+1] * b[2*i+1];}};

    \def\xo{7.45}\def\xs{8.5}\def\xmin{0.60}
    \newcommand{\X}[1]{{\xo+((#1)-\xmin)*\xs}}
    \node[anchor=north west, inner sep=1pt, align=left] at (5.25,-1.8)
      {\textbf{VeGen set}: speedup over LLVM's SLP vectorizer in Clang~21\\(geometric mean; each bar spans the four hosts)};
    \foreach \t in {0.6,0.7,0.8,0.9,1.0,1.1,1.2}
      \draw[gray!60] (\X{\t},-4.0) -- (\X{\t},-4.07) node[below, inner sep=1pt, text=black] {\t};
    \draw[gray!60] (\X{0.6},-4.0) -- (\X{1.2},-4.0);
    \draw[dashed, gray] (\X{1.0},-2.4) -- (\X{1.0},-4.0);
    \newcommand{\rbar}[5]{%
      \draw[bar, #5] (\X{\pn{#2}},#1) -- (\X{\pn{#3}},#1);
      \node[anchor=east, inner sep=0pt] at (\xo-0.1,#1) {#4};
      \node[anchor=west, inner sep=0pt] at (\X{1.215},#1) {\pn{#2}--\pn{#3}$\times$};}
    \rbar{-2.6}{rel.vegen.zen2.goslp}{rel.vegen.gold512.goslp}{goSLP}{gray!70}
    \rbar{-2.95}{rel.vegen.gold2.vegen}{rel.vegen.gold512.vegen}{VeGen}{gray!70}
    \rbar{-3.3}{rel.vegen.gold2.autovesk}{rel.vegen.gold512.autovesk}{Autovesk}{gray!70}
    \rbar{-3.65}{idm.vegen.zen2.llvm-slp}{idm.vegen.gold2.llvm-slp}{\textbf{Autovesk+idiom}}{blue!70!black}
  \end{tikzpicture}
  \caption{Packing strategies, with geometric-mean speedups over Clang~21 LLVM SLP on the VeGen set.}
  \label{fig:overview}
\end{figure}

Modern processors execute single-instruction, multiple-data (SIMD) instructions across vector-register lanes, as in the x86 AVX2 and AVX-512 extensions~\citep{intel_sdm}. To make use of these instructions, compilers employ auto-vectorization techniques that map scalar code to them, such as~\citep{karrenberg2011wfv,kruppe2019spmd,hajali2020neurovectorizer,moghaddasi2025vectron,alladi2026transformers,li2026t2t,tang2026dravx}. For instance, a loop vectorizer executes consecutive iterations as widened statements across multiple lanes~\citep{allen1987automatic,allen1988compiling,kennedy2001optimizing,eichenberger2004alignment}. However, memory accesses in those loops may be non-contiguous, permuted, or irregular~\citep{nuzman2006interleaved,baghsorkhi2016flexvec,jiang2018conflict,xie2018cvr}. Even when loops are fully unrolled to expose every address in static kernels whose sizes are fixed at compile time, loop vectorizers can still miss vectorization opportunities~\citep{holewinski2012dynamic}. Exploiting these opportunities requires techniques that form vector operations from scalar instructions, order their lanes, assemble operands through loads and shuffles or gathers and scatters, and account for target costs~\citep{mendis2018goslp,chen2021vegen}.

\citet{larsen2000slp} introduced superword-level parallelism (SLP) to pack independent, isomorphic instructions of a basic block into vector instructions. Subsequent work improved pack construction and operand ordering~\citep{liu2012holistic,porpodas2015pslp,porpodas2015tslp,porpodas2018lslp,porpodas2019snslp} and broadened the capabilities of SLP vectorization~\citep{mendis2018goslp,rocha2020valu,chen2021vegen,chen2022supervec,tayeb2023autovesk}. However, packing decisions are not independent. The instructions selected for one pack determine its lane ordering and operand requirements, which can affect the cost and feasibility of other packs. A locally profitable choice may therefore prevent a more profitable combination of vector operations. This makes the scope over which packing decisions are considered an important aspect of vectorization.

Existing vectorizers explore these decisions using different search strategies, ranging from greedy packing to global packing that considers complete vector configurations (\cref{fig:overview}). LLVM's SLP vectorizer~\citep{llvm-vectorizers} follows a greedy strategy, constructing packs from individual seeds and evaluating them using its TargetTransformInfo (TTI) cost model~\citep{llvm-slp-source,llvm-tti-source}. VeGen~\citep{chen2021vegen} extends the search through semantic instruction patterns and beam search over competing packing selections. goSLP~\citep{mendis2018goslp} uses integer linear programming (ILP) to select pairs of independent instructions, allowing packing decisions to be considered jointly rather than one seed at a time. Autovesk~\citep{tayeb2023autovesk}, on the other hand, uses what we call \emph{global packing}, exploring complete vector graphs generated from transformation configurations of fully unrolled static kernels. These frameworks provide representative approaches to packing selection, from local greedy decisions to configurations covering the entire kernel, although their search spaces and supported transformations also differ.

The distinction matters because broader packing decisions can account for interactions that narrower searches may miss. Besides, their effectiveness also depends on the supported instruction patterns, available transformations, and cost model. This means techniques developed for narrower packing strategies may also benefit global packing. Thus, this motivates a comparison of these approaches under a common, modern compiler baseline and an investigation of whether these techniques can improve global packing.

To investigate these questions, we reimplemented goSLP as an LLVM~21 pass, ported VeGen to LLVM~21, and reimplemented an extensible version of Autovesk. We evaluate them against Clang~21 on each other's benchmark sets and across four x86 hosts. This provides a common basis for reassessing the previously reported performance gains. The comparison also reveals limitations in Autovesk's instruction coverage that its configurations cannot express natively.

We then investigate whether techniques from these vectorizers can improve Autovesk's global packing. We extend Autovesk with goSLP's ILP pair selection (Autovesk+ILP) and lane ordering with dynamic programming (DP) (Autovesk+DP), LLVM's TTI cost model (Autovesk+TTI), and recognition of selected non-SIMD instruction patterns supported by VeGen. Building on these extensions, we introduce Autovesk+idiom, which combines the additional pattern representation with ILP-based division of operation groups and a cache-line term in the cost model. We evaluate the extensions individually and in combination to determine their effect on vectorization quality.

In summary, our contributions are as follows:
\begin{itemize}
\item A cross-system re-evaluation of VeGen, goSLP, and Autovesk against Clang~21 on each other's benchmark sets and four x86 hosts.
\item A comparison of greedy packing and Autovesk's global packing, examining the effect of packing strategies on vectorization.
\item The Autovesk+idiom extension evaluated through an ablation study of the techniques incorporated into global packing.
\end{itemize}

Our results show that the published gains for VeGen and goSLP over older compiler baselines do not hold against Clang~21. The comparisons also indicate that full unrolling is the main source of Autovesk's advantage over Clang~21, rather than global packing alone. On its own benchmark set, Autovesk remains within the study's geometric-mean equality range of LLVM's SLP vectorizer, although individual kernels show performance differences in both directions across the four hosts.

On the VeGen benchmark set, Autovesk+idiom is \pn{idm.vegen.zen2.llvm-slp}$\times$ to \pn{idm.vegen.gold2.llvm-slp}$\times$ faster than LLVM's SLP vectorizer in Clang~21 and \pn{idm.vegen.gold512.autovesk}$\times$ to \pn{idm.vegen.gold2.autovesk}$\times$ faster than plain Autovesk across the four hosts, while preserving plain Autovesk's performance on the other benchmark sets. These results show that techniques developed for other packing strategies can also benefit global packing, particularly by extending the instruction patterns and configurations the global search can consider.

\section{Background}\label{sec:background}

In this section, we use a running kernel example K to illustrate how non-contiguous accesses affect loop vectorization and how full unrolling exposes opportunities for SLP vectorization. We then define SLP packing and its constraints, showing how pack selection and lane ordering affect the resulting vector instructions and their costs. Finally, we describe how LLVM's SLP vectorizer, VeGen, goSLP, and Autovesk explore packing decisions, from greedy selection to global packing.

\subsection{Auto-Vectorization of a Kernel}\label{sec:bg-loop}\label{sec:bg-k}

A loop vectorizer widens statements across $V$ consecutive iterations~\citep{llvm-vectorizers,mlir-affine-supervectorize}. However, vectorization becomes more challenging when operands are not accessed in contiguous order across iterations. In Listing~\cref{lst:k}, K produces eight \texttt{int32\_t} outputs, each the sum of two \texttt{int16\_t} products. The outputs fit in one 256-bit vector register.

\begin{lstlisting}[caption={The running example K: eight i32 outputs, each the sum of two products of i16 values.}, label={lst:k}]
void K(const int16_t *restrict a, const int16_t *restrict b, int32_t *restrict c) {
  for (int i = 0; i < 8; i++)
    c[i] = a[2*i] * b[2*i] + a[2*i+1] * b[2*i+1];
}
\end{lstlisting}

For $V=8$, K stores eight contiguous \texttt{int32\_t} values, but each load expression accesses an \texttt{int16\_t} stream at stride~2, interleaving the even and odd elements of $a$ and $b$. A vectorizer can assemble these operands by loading sixteen contiguous elements and separating the streams with shuffles~\citep{nuzman2006interleaved}, or by combining scalar loads with inserts~\citep{llvm-vectorizers}. Thus, even though the stores are contiguous, the input arrangement requires additional instructions.

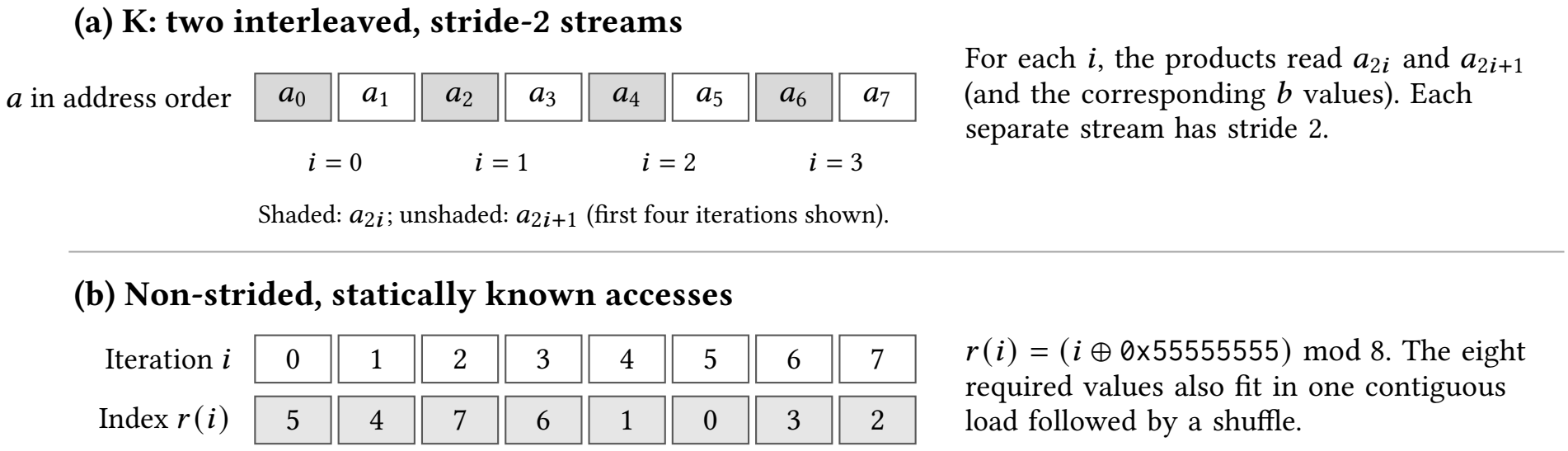
\begin{figure}[t]
  \centering
  \begin{tikzpicture}[
      x=1cm,y=1cm,font=\scriptsize,
      cell/.style={draw=black!65,minimum width=0.61cm,minimum height=0.38cm,
        inner sep=0.3pt,align=center,font=\scriptsize},
      lbl/.style={anchor=east,inner sep=1pt,font=\scriptsize},
      head/.style={anchor=west,font=\footnotesize\bfseries,inner sep=1pt},
    ]
    \node[head] at (0,1.35) {(a) K: two interleaved, stride-2 streams};
    \node[lbl] at (1.35,0.76) {$a$ in address order};
    \foreach \j in {0,...,7} {
      \pgfmathtruncatemacro{\evenodd}{mod(\j,2)}
      \ifnum\evenodd=0
        \node[cell,fill=black!15] at ({1.80+0.67*\j},0.76) {$a_{\j}$};
      \else
        \node[cell,fill=white] at ({1.80+0.67*\j},0.76) {$a_{\j}$};
      \fi
    }
    \foreach \j in {0,...,3} {
      \node[font=\tiny,inner sep=0pt] at ({2.135+1.34*\j},0.24) {$i=\j$};
    }
    \node[anchor=west,align=left,text width=4.5cm,inner sep=1pt] at (7.15,0.77)
       {For each $i$, the products read $a_{2i}$ and $a_{2i+1}$ (and the corresponding $b$ values). Each separate stream has stride 2.};
    \node[font=\tiny,anchor=west,inner sep=1pt] at (1.48,-0.19)
       {Shaded: $a_{2i}$; unshaded: $a_{2i+1}$ (first four iterations shown).};
    \draw[black!35] (0,-0.48) -- (12,-0.48);
    \node[head] at (0,-0.84) {(b) Non-strided, statically known accesses};
    \node[lbl] at (1.35,-1.34) {Iteration $i$};
    \foreach \j in {0,...,7} {
      \node[cell,fill=white] at ({1.80+0.67*\j},-1.34) {$\j$};
    }
    \node[lbl] at (1.35,-1.83) {Index $r(i)$};
    \foreach \j/\r in {0/5,1/4,2/7,3/6,4/1,5/0,6/3,7/2} {
      \node[cell,fill=black!10] at ({1.80+0.67*\j},-1.83) {$\r$};
    }
    \node[anchor=west,align=left,text width=4.5cm,inner sep=1pt] at (7.15,-1.57)
       {$r(i)=(i\mathbin{\oplus}\mathtt{0x55555555})\bmod 8$. The eight required values also fit in one contiguous load followed by a shuffle.};
  \end{tikzpicture}
  \caption{Two access orders with known subscripts. (a) K has regular interleaving; the example displays $i=0,\ldots,3$ of its eight iterations. (b) The Autovesk index expression with $N=8$ yields a non-strided permutation. Neither pattern forces a per-lane gather, because a compiler can use wide loads and shuffles when the address range permits.}
  \label{fig:bg-access}
\end{figure}

Other static kernels have non-strided accesses whose addresses are known at compile time. For instance, the index expression $r(i)=(i\mathbin{\oplus}\mathtt{0x55555555})\bmod N$ from Autovesk~\citep{tayeb2023autovesk} produces $(5,4,7,6,1,0,3,2)$ for $N=8$. Although this pattern is non-affine, its eight elements can be obtained from one contiguous load followed by a shuffle, as shown in \cref{fig:bg-access}. Depending on the addresses and target, other arrangements may use scalar loads and inserts or gathers. Besides, full unrolling exposes the individual statements and their accesses in a single basic block, allowing SLP vectorizers to consider packs across iterations, including those with non-affine accesses.

\subsection{SLP Vectorization}\label{sec:bg-slp}

SLP vectorization operates within a basic block~\citep{larsen2000slp}. Two statements are \emph{independent} when neither depends on the other through values or memory, and \emph{isomorphic} when they apply the same operation to the same operand types~\citep{larsen2000slp,mendis2018goslp}. Conventional SLP forms a \emph{pack}, an ordered tuple of independent, isomorphic statements executed by one vector instruction. The vector width $V$ denotes the number of lanes, and the \emph{lane order} determines which statement occupies each lane.

The choice of packs and their lane orders determines how operands are assembled and consumed. For K, let $m_j=a_jb_j$, so that $c_i=m_{2i}+m_{2i+1}$. The addition pack requires the products $(m_0,m_2,\ldots,m_{14})$ and $(m_1,m_3,\ldots,m_{15})$ in the store order $(c_0,\ldots,c_7)$. However, product packs ordered as $(m_0,\ldots,m_7)$ and $(m_8,\ldots,m_{15})$ require two-source shuffles to supply these operands. Alternatively, even and odd product packs avoid these shuffles but require assembling strided input operands. These arrangements show how selecting one pack affects the operand costs of others, and how lane ordering can introduce additional shuffles~\citep{llvm-tti-source}.

Instruction-pattern recognition also affects vectorization opportunities. In K, each $c_i$ sums two products of signed 16-bit operands, which the AVX2 instruction \texttt{vpmaddwd} can compute directly by multiplying adjacent operand pairs and adding the products into 32-bit results~\citep{intel-sdm}. This avoids separate sign extensions, multiplications, and additions, provided the compiler recognizes the combined operation. However, Autovesk's depth-separated packing does not expose this pattern, and Clang~21 instead generates an instruction for multiplication, another for horizontal addition, and another for lane reordering.

\subsection{The Packing Problem}\label{sec:bg-problem}

Let $S$ be the statements of a basic block and $s\prec t$ indicate that $t$ depends on $s$, directly or transitively. A pack is an ordered tuple $p=(p_0,\ldots,p_{w-1})$, where $w\le V$, its statements are distinct, and $p_i$ occupies lane $i$. Let $\bar p$ denote its set of statements. A packing $P$ selects packs from $S$ and leaves $U(P)=S\setminus\bigcup_{p\in P}\bar p$ scalar. Conventional SLP additionally requires independence and isomorphism among the statements of each pack~\citep{larsen2000slp,mendis2018goslp}.

\begin{figure}[t]
\centering
\begin{tikzpicture}[
  font=\scriptsize,
  lane/.style={
    draw=black!70,
    minimum width=0.57cm,
    minimum height=0.45cm,
    inner sep=0pt,
    fill=blue!10
  },
  shared/.style={
    lane,
    fill=orange!25,
    draw=black,
    line width=0.85pt
  },
  result/.style={lane,fill=teal!15},
  heading/.style={
    font=\scriptsize\bfseries,
    anchor=west
  },
  note/.style={
    font=\tiny,
    text=black!75,
    anchor=west
  },
  arr/.style={
    ->,>=stealth,
    draw=black!75,
    line width=0.55pt
  }
]

\node[heading] at (0,2.80)
  {(a) Input-adjacent packing};

\node[note] at (0,2.48)
  {Adjacent product indices; rearrangement before addition};

\node[note] at (1,2.25) {lane 0};
\node[note] at (1.65,2.25) {lane 1};

\node[anchor=east] at (1.02,1.87) {$p_0$};
\node[shared] at (1.40,1.87) {$m_0$};
\node[lane]   at (1.99,1.87) {$m_1$};

\node[anchor=east] at (1.02,1.25) {$p_1$};
\node[lane] at (1.40,1.25) {$m_2$};
\node[lane] at (1.99,1.25) {$m_3$};

\draw[arr] (2.37,1.56) -- (3.27,1.56)
  node[midway,above,font=\tiny] {2 shuffles};

\node[lane] at (3.70,1.87) {$m_0$};
\node[lane] at (4.29,1.87) {$m_2$};

\node[lane] at (3.70,1.25) {$m_1$};
\node[lane] at (4.29,1.25) {$m_3$};

\node[note] at (3,2.25)
  {Aligned operands};

\draw[arr] (4.67,1.56) -- (6.05,1.56)
  node[midway,above,font=\tiny] {vector $+$};

\node[result] at (6.47,1.56) {$c_0$};
\node[result] at (7.06,1.56) {$c_1$};

\draw[black!25] (0,0.89) -- (7.58,0.89);

\node[heading] at (0,0.57)
  {(b) Addition-aligned packing};

\node[note] at (0,0.25)
  {Strided product indices; operands already aligned};

\node[anchor=east] at (1.02,-0.22) {$q_0$};
\node[shared] at (1.40,-0.22) {$m_0$};
\node[lane]   at (1.99,-0.22) {$m_2$};

\node[anchor=east] at (1.02,-0.84) {$q_1$};
\node[lane] at (1.40,-0.84) {$m_1$};
\node[lane] at (1.99,-0.84) {$m_3$};

\draw[arr] (2.37,-0.53) -- (6.05,-0.53)
  node[midway,above,font=\tiny]
  {vector $+$ (no product shuffles)};

\node[result] at (6.47,-0.53) {$c_0$};
\node[result] at (7.06,-0.53) {$c_1$};

\draw[black!25] (0,-1.24) -- (7.58,-1.24);

\node[anchor=west,font=\scriptsize] at (0,-1.60) {
  $\bar p_0\cap\bar q_0=\{m_0\}$
  $\;\Rightarrow\;$
  $p_0$ and $q_0$ cannot coexist.
};

\end{tikzpicture}

\caption{Alternative packings for K.
Input-adjacent packs need product shuffles before
addition, while addition-aligned packs need strided
operand assembly. The highlighted $m_0$ prevents
selecting $p_0$ and $q_0$ together.}
\label{fig:bg-packing-k}
\end{figure}
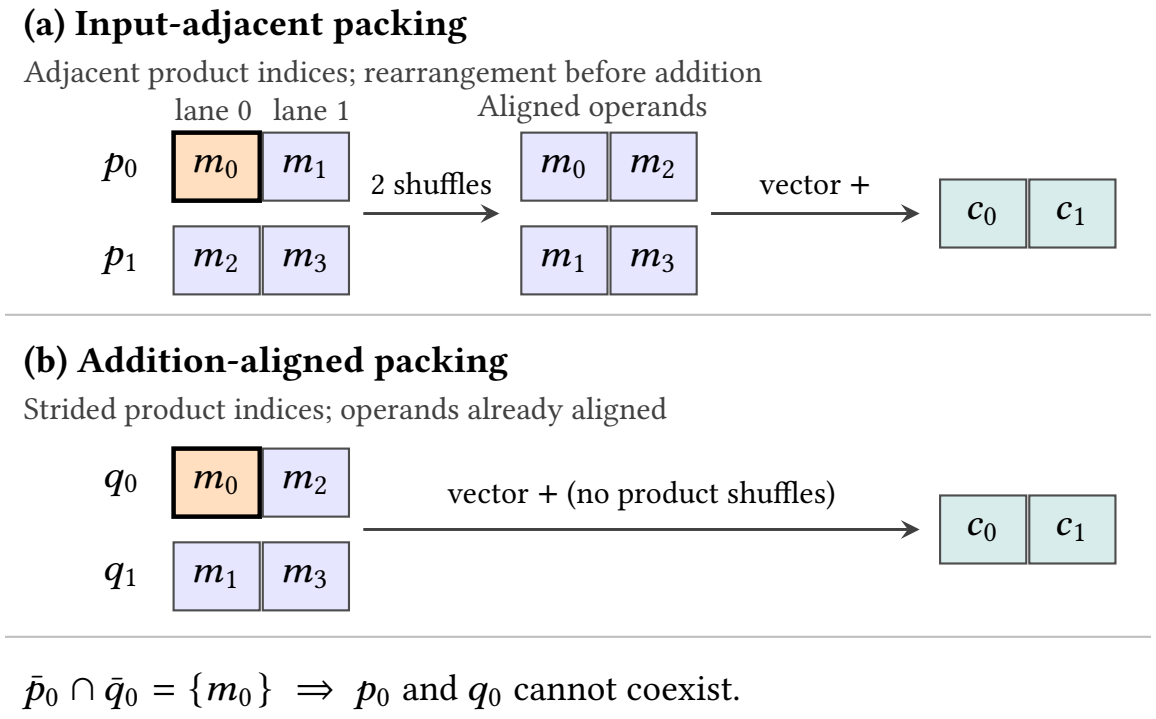

A legal packing must contain disjoint packs, so that each statement belongs to at most one pack. \cref{fig:bg-packing-k} illustrates two alternative product packings for K. Grouping adjacent products favors contiguous input accesses, while grouping products by their positions in the additions aligns their operands at the cost of assembling strided inputs. Both alternatives are individually legal, but the packs $(m_0,m_1)$ and $(m_0,m_2)$ cannot coexist because they share $m_0$.

The packing must also preserve dependencies without introducing cycles~\citep{mendis2018goslp,chen2021vegen}. It induces a packing graph $G_P$ that contains one node for each selected pack and each scalar statement in $U(P)$, with an edge $u\to v$ between distinct nodes $u\ne v$ when a statement in $u$ precedes one in $v$ under $\prec$. Legal packing requires that $G_P$ be acyclic to ensure that the resulting vector and scalar operations can be ordered consistently with their dependencies.

Analytically, the packing problem can be formulated as searching for a legal packing of minimum cost as follows:
\begin{equation}\label{eq:bg-packing}
  \min_{P \text{ legal}} \; C(P), \qquad
  C(P) = \sum_{p \in P} \bigl( c_{\mathrm{vec}}(p) + c_{\mathrm{opd}}(p, P) + c_{\mathrm{ext}}(p, P) \bigr)
       + \sum_{s \in U(P)} c_{\mathrm{sc}}(s).
\end{equation}
Here $c_{\mathrm{vec}}$ and $c_{\mathrm{sc}}$ model vector and scalar execution costs, $c_{\mathrm{opd}}$ accounts for shuffles, inserts, and broadcasts supplying operands, and $c_{\mathrm{ext}}$ covers scalar extraction from packs. Both operand assembly and extraction costs depend on the other packs selected in $P$. Finding an optimal packing is NP-hard in general~\citep{mendis2018goslp,chen2021vegen}, while $N$ connected packs of width $V$ alone admit $(V!)^N$ combinations of lane orders~\citep{mendis2018goslp}. Vectorizers therefore use heuristics to restrict the search space and estimate the costs.

\subsection{Greedy and Global Packing}\label{sec:bg-axis}

Vectorizers restrict the packing problem through different candidate selection and search strategies. LLVM's SLP vectorizer makes greedy decisions based on individual seeds, whereas VeGen and goSLP consider competing selections via beam search and ILP, respectively. Autovesk instead compares complete vector graphs constructed from heuristic configurations. These approaches differ in the scope of their packing decisions, although each restricts the search space in a different way. \cref{fig:bg-selection-k} illustrates this distinction on K. LLVM's SLP vectorizer evaluates a tree from the contiguous store seed, whereas Autovesk compares eight configurations across $V=8$ and $V/2=4$, selecting the partitioning strategy with the lowest modelled cost.

\begin{figure}[t]
  \centering
  \begin{tikzpicture}[
      x=1cm,y=1cm,font=\scriptsize,
      panel/.style={draw=black!60,rounded corners=1.5pt,inner sep=3pt},
      selbox/.style={draw=black!55,rounded corners=1pt,text width=4.6cm,
        minimum height=0.48cm,inner sep=2pt,align=center},
      lab/.style={font=\footnotesize\bfseries,anchor=west},
    ]
    \node[lab] at (0.12,0.38) {(a) LLVM's SLP vectorizer};
    \node[lab] at (6.05,0.38) {(b) Autovesk, $V=8$ and $V/2$};
    \node[panel,anchor=north west,minimum width=5.5cm,minimum height=3.12cm] at (0,0.14) {};
    \node[panel,anchor=north west,minimum width=5.5cm,minimum height=3.12cm] at (5.93,0.14) {};
    \node[selbox,fill=black!8] at (2.75,-0.43) {K's contiguous store seed $(c_0,\ldots,c_7)$};
    \node[selbox] at (2.75,-1.15) {Follow operands into an SLP tree, with even/odd product packs};
    \node[selbox] at (2.75,-1.91) {TTI compares this SLP tree with its scalar statements; accept or reject};
    \node[font=\tiny,align=center,text width=4.7cm] at (2.75,-2.66)
      {One seed in K; no later seed competes for these statements};
    \node[anchor=north west,inner sep=1pt] at (6.16,-0.20) {
      \renewcommand{\arraystretch}{1.08}\setlength{\tabcolsep}{5pt}%
      \begin{tabular}{@{}lr@{}}
        \textbf{Complete configuration} & \textbf{Cost}\\
        \hline
        Original order ($V=8$) & 32\\
        \textbf{Partitioning ($V=8$)} & \textbf{16}\\
        Heavy-first ($V=8$) & 25\\
        Clustering ($V=8$) & 16\\
        Best at $V/2=4$ & 32\\
        Scalar statements & 96\\
      \end{tabular}};
    \node[font=\tiny,anchor=north west,inner sep=1pt,text width=4.9cm]
      at (6.14,-2.45) {Select partitioning: first among the lowest-cost complete candidates};
  \end{tikzpicture}
  \caption{Pack-selection scopes illustrated on K. LLVM's SLP vectorizer evaluates its one store-seeded SLP tree, while Autovesk compares the modeled cost of complete vector graphs from restricted configurations.}
  \label{fig:bg-selection-k}
\end{figure}

\begin{figure}[t]
  \centering
  \tikzset{
    pk/.style={draw, rounded corners=1pt, inner sep=1.2pt, font=\scriptsize, minimum height=3.4mm},
    pkx/.style={pk, dashed, draw=black!50, text=black!70},
    sc/.style={draw, circle, inner sep=0.5pt, font=\scriptsize},
    sh/.style={draw, fill=black!8, rounded corners=1pt, inner sep=1pt, font=\tiny},
    fl/.style={draw=black!50, fill=black!6, font=\tiny, inner sep=1.3pt, rounded corners=1pt,
      align=center, minimum height=4.6mm},
    fa/.style={-{Stealth[length=1.1mm]}, black!60},
    ea/.style={-{Stealth[length=1.1mm]}, line width=0.4pt},
    eax/.style={ea, dashed, black!50},
    nt/.style={font=\tiny, align=left, inner sep=1pt},
    em/.style={font=\scriptsize, anchor=west, inner sep=0pt, align=left},
    ttl/.style={font=\footnotesize\bfseries, anchor=west, inner sep=0pt},
  }%
  \begin{minipage}[t]{0.495\textwidth}
    \begin{tikzpicture}[baseline=(current bounding box.north)]
      \node[ttl] at (0,0) {(a) LLVM's SLP vectorizer};
      \node[fl, anchor=west] (f1) at (0,-0.45) {store\\seeds};
      \node[fl, right=2mm of f1] (f2) {grow one\\SLP tree};
      \node[fl, right=2mm of f2] (f3) {accept if\\TTI cost $<0$};
      \node[fl, right=2mm of f3] (f4) {emit, then\\next seed};
      \draw[fa] (f1)--(f2); \draw[fa] (f2)--(f3); \draw[fa] (f3)--(f4);
      \node[pk] (s) at (3.0,-1.05) {$+$: $c_0\,c_1\cdots c_7$};
      \node[pk] (pe) at (2.0,-1.53) {$m_0\,m_2\cdots m_{14}$};
      \node[pk] (po) at (4.0,-1.53) {$m_1\,m_3\cdots m_{15}$};
      \node[sh] (ae) at (2.0,-2.01) {$a_0\,a_2\cdots a_{14}$};
      \node[sh] (ao) at (4.0,-2.01) {$a_1\,a_3\cdots a_{15}$};
      \node[pk] (aw) at (3.0,-2.49) {$a_0\,a_1\cdots a_{15}$};
      \draw[ea] (aw)--(ae); \draw[ea] (aw)--(ao);
      \draw[ea] (ae)--(pe); \draw[ea] (ao)--(po);
      \draw[ea] (pe)--(s); \draw[ea] (po)--(s);
      \node[nt, anchor=west] at (3.95,-2.49) {one load, two\\one-source shuffles};
      \node[em] at (0,-2.95) {\textit{Emits:} load, \texttt{vpmaddwd}, store (5)};
    \end{tikzpicture}
  \end{minipage}\hfill
  \begin{minipage}[t]{0.495\textwidth}
    \begin{tikzpicture}[baseline=(current bounding box.north)]
      \node[ttl] at (0,0) {(b) VeGen};
      \node[fl, anchor=west] (f1) at (0,-0.45) {instruction\\descriptions};
      \node[fl, right=2mm of f1] (f2) {matches,\\seeds};
      \node[fl, right=2mm of f2] (f3) {beam search ($k$),\\DP over producers};
      \node[fl, right=2mm of f3] (f4) {lower, back-end\\shuffles};
      \draw[fa] (f1)--(f2); \draw[fa] (f2)--(f3); \draw[fa] (f3)--(f4);
      \node[pk] (s) at (2.0,-1.05) {$c_0\,c_1\cdots c_7$};
      \node[nt, anchor=west] at (2.85,-1.05) {\texttt{vpmaddwd}, lane $i$: $m_{2i}+m_{2i+1}$};
      \node[pk] (la) at (1.0,-1.65) {$a_0\,a_1\cdots a_{15}$};
      \node[pk] (lb) at (3.0,-1.65) {$b_0\,b_1\cdots b_{15}$};
      \draw[ea] (la)--(s); \draw[ea] (lb)--(s);
      \node[pkx, anchor=west, align=left, font=\tiny] at (0,-2.3)
        {other producer: $+$ of $m_0\,m_2\cdots m_{14}$ and $m_1\,m_3\cdots m_{15}$,\\loads with gaps built with inserts};
      \node[em] at (0,-2.95) {\textit{Emits:} \texttt{vpmaddwd}, two \texttt{vpshufb} half-swaps (9)};
    \end{tikzpicture}
  \end{minipage}

  \vspace{1.5mm}
  \begin{minipage}[t]{0.495\textwidth}
    \begin{tikzpicture}[baseline=(current bounding box.north)]
      \node[ttl] at (0,0) {(c) goSLP};
      \node[fl, anchor=west] (f1) at (0,-0.45) {candidate\\pairs};
      \node[fl, right=2mm of f1] (f2) {one ILP\\per iteration};
      \node[fl, right=2mm of f2] (f3) {pairs become\\statements};
      \node[fl, right=2mm of f3] (f4) {lane-order\\DP};
      \draw[fa] (f1)--(f2); \draw[fa] (f2)--(f3); \draw[fa] (f3)--(f4);
      \node[nt] at (1.25,-0.95) {store side};
      \node[pk] (s01) at (1.25,-1.3) {$+$: $c_0\,c_1$};
      \node[pk] (p02) at (0.6,-1.78) {$m_0\,m_2$};
      \node[pk] (p13) at (1.9,-1.78) {$m_1\,m_3$};
      \node[pkx] (a02) at (0.6,-2.26) {$a_0\,a_2$};
      \node[pkx] (a13) at (1.9,-2.26) {$a_1\,a_3$};
      \draw[eax] (a02)--(p02); \draw[eax] (a13)--(p13);
      \draw[ea] (p02)--(s01); \draw[ea] (p13)--(s01);
      \node[nt, anchor=west] at (2.4,-2.26) {inserts};
      \node[nt] at (4.3,-0.95) {load side};
      \node[sc] (s0) at (4.3,-1.3) {$c_0$};
      \node[pk] (p01) at (4.3,-1.78) {$m_0\,m_1$};
      \node[pk] (a01) at (4.3,-2.26) {$a_0\,a_1$};
      \draw[ea] (a01)--(p01);
      \draw[ea] (p01.north west) to[bend left=20] (s0.south west);
      \draw[ea] (p01.north east) to[bend right=20] (s0.south east);
      \node[nt, anchor=west] at (4.75,-1.55) {two\\extracts};
      \node[em] at (0,-2.95) {\textit{Emits:} scalar code (65), no pair chosen};
    \end{tikzpicture}
  \end{minipage}\hfill
  \begin{minipage}[t]{0.495\textwidth}
    \begin{tikzpicture}[baseline=(current bounding box.north)]
      \node[ttl] at (0,0) {(d) Autovesk};
      \node[fl, anchor=west, text width=9mm] (f1) at (0,-0.45) {operation groups};
      \node[fl, right=2mm of f1] (f2) {all\\configurations};
      \node[fl, right=2mm of f2] (f3) {lane order,\\shuffles};
      \node[fl, right=2mm of f3] (f4) {lowest whole-\\kernel cost};
      \draw[fa] (f1)--(f2); \draw[fa] (f2)--(f3); \draw[fa] (f3)--(f4);
      \node[pk] (s) at (2.6,-1.05) {$+$: $c_0\,c_1\cdots c_7$};
      \node[sh] (se) at (2.0,-1.53) {even};
      \node[sh] (so) at (3.2,-1.53) {odd};
      \node[pk] (pa) at (1.6,-2.01) {$m_0\,m_1\cdots m_7$};
      \node[pk] (pb) at (3.6,-2.01) {$m_8\,m_9\cdots m_{15}$};
      \node[pk] (aa) at (1.6,-2.49) {$a_0\,a_1\cdots a_7$};
      \node[pk] (ab) at (3.6,-2.49) {$a_8\,a_9\cdots a_{15}$};
      \draw[ea] (aa)--(pa); \draw[ea] (ab)--(pb);
      \draw[ea] (pa)--(se); \draw[ea] (pb)--(se); \draw[ea] (pa)--(so); \draw[ea] (pb)--(so);
      \draw[ea] (se)--(s); \draw[ea] (so)--(s);
      \node[nt, anchor=west] at (4.3,-1.53) {two two-source\\shuffles};
      \node[em] at (0,-2.95) {\textit{Emits:} 4 \texttt{vpmovsxwd}, 2 \texttt{vpmulld}, \texttt{vphaddd}, \texttt{vpermq} (11)};
    \end{tikzpicture}
  \end{minipage}
  \caption{The four packing algorithms on K. Packs and operand alternatives are illustrative; the instruction counts in parentheses come from compiled EPYC AVX2 object code. Each $m_j=a_jb_j$ uses sign-extended inputs, and $c_i=m_{2i}+m_{2i+1}$. The $b$ operands follow the same index pattern as $a$. Dashed boxes show the unused producer in (b) and invalid non-contiguous load pairs in (c).}
  \label{fig:packers-k}
\end{figure}
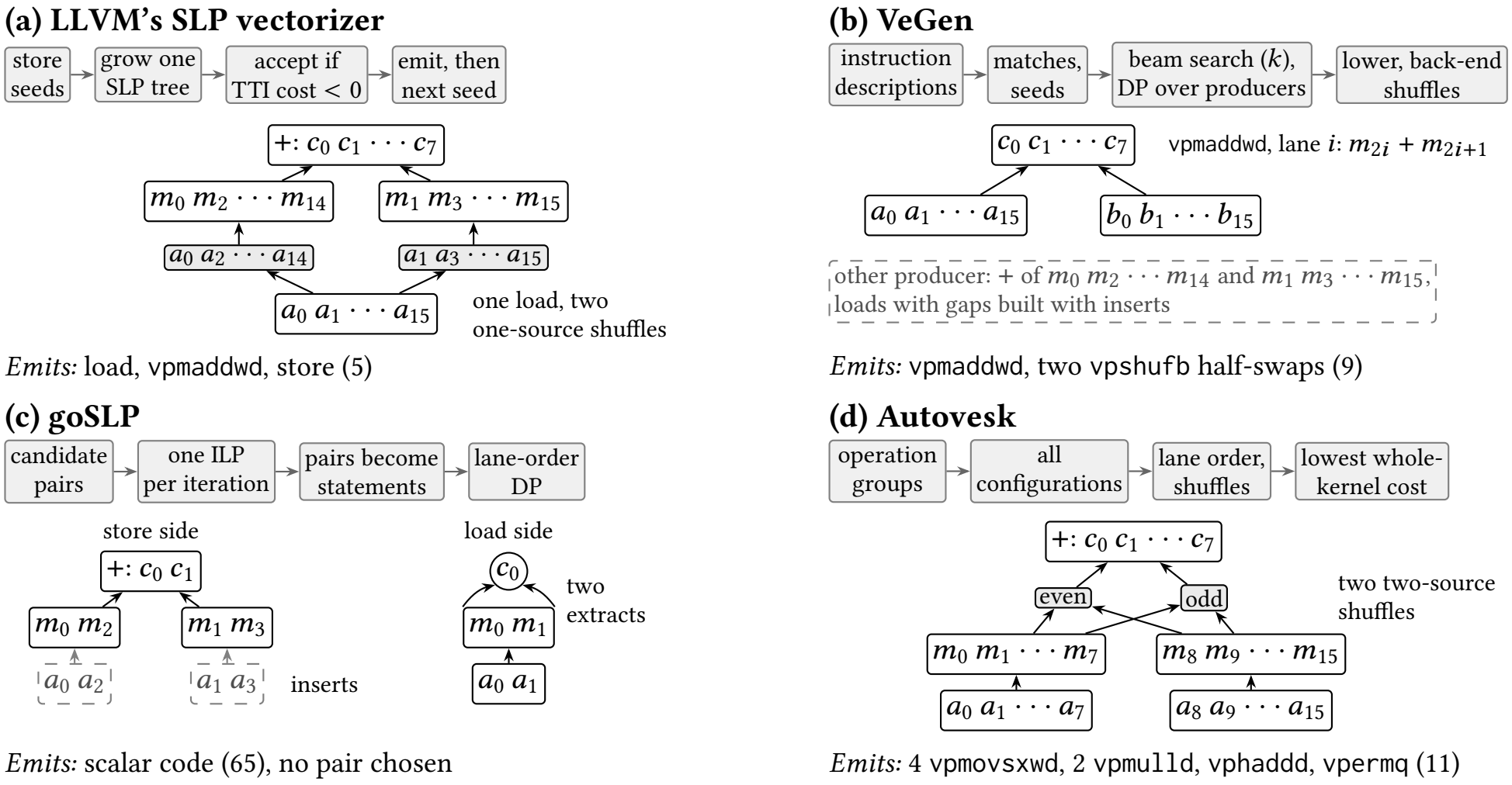

\subsubsection{Greedy Packing in LLVM's SLP Vectorizer}\label{sec:packers-llvm}

LLVM's SLP vectorizer identifies seeds within each basic block, including contiguous store chains and reduction operands~\citep{llvm-slp-source}. From each seed, it builds an SLP tree by following operand dependencies, with the seed constraining the lane order (\cref{fig:packers-k}a). Operands satisfying the legality conditions discussed in~\cref{sec:bg-problem} form candidate packs, while others are assembled using inserts. Loads accessed in a different order can be sorted and shuffled, and loads spanning a short range with gaps can use wider loads followed by shuffles. Thus, fully unrolled non-strided accesses do not necessarily require individual scalar loads, as discussed in \cref{sec:bg-loop}.

The profitability test compares the vector cost of each SLP tree against the scalar instructions it replaces, accounting for inserts, extracts, and estimated spills using LLVM's TTI~\citep{llvm-tti-source}. For vectorization to happen, it requires a negative cost difference. Otherwise, the tree may be retried at a smaller vector width. Finally, accepted trees are emitted before subsequent seeds are examined and earlier selections become unavailable for reconsideration.

\subsubsection{VeGen}\label{sec:packers-vegen}

\citet{chen2021vegen} extend SLP vectorization to instructions whose lanes may perform different scalar operations or whose output lanes combine several input lanes. VeGen derives matchers from instruction semantics to identify the scalar statements computing each output lane. Matches across lanes then form candidate packs.

As shown in \cref{fig:packers-k}b, VeGen constructs pack selections from stores towards loads. It starts with packs of contiguous stores or statements feeding stores, then adds candidate packs whose lanes compute operands of previously selected packs. Operands without matching packs are assembled from scalars using inserts. A beam search keeps the $k$ cheapest partial selections at each step and returns the cheapest complete selection. Since keeping all statements scalar is also a valid selection, vectorization occurs only when the cost model predicts a gain. With $k=1$, the search reduces to VeGen's SLP heuristic.

\subsubsection{goSLP}\label{sec:packers-goslp}

\citet{mendis2018goslp} use ILP to select packs across a function (\cref{fig:packers-k}c). Candidates initially consist of pairs of independent, isomorphic statements within the same basic block, with paired loads and stores required to access adjacent addresses. The ILP selects non-overlapping pairs that minimize vector execution costs together with inserts for unpaired operands and extracts for scalar consumers. Selected pairs become the inputs of another ILP that doubles the pack width, repeating until the target vector width is reached.

Each ILP finds an optimal selection among its candidates, but subsequent iterations cannot revise previously selected pairs. Once the packs are selected, a separate DP pass determines their lane orders to minimize shuffles. Since the ILP does not account for these shuffles, its optimal selection of pairs does not necessarily minimize the cost of the resulting vectorization.

\subsubsection{Global Packing in Autovesk}\label{sec:autovesk}\label{sec:autovesk-stages}\label{sec:autovesk-space}

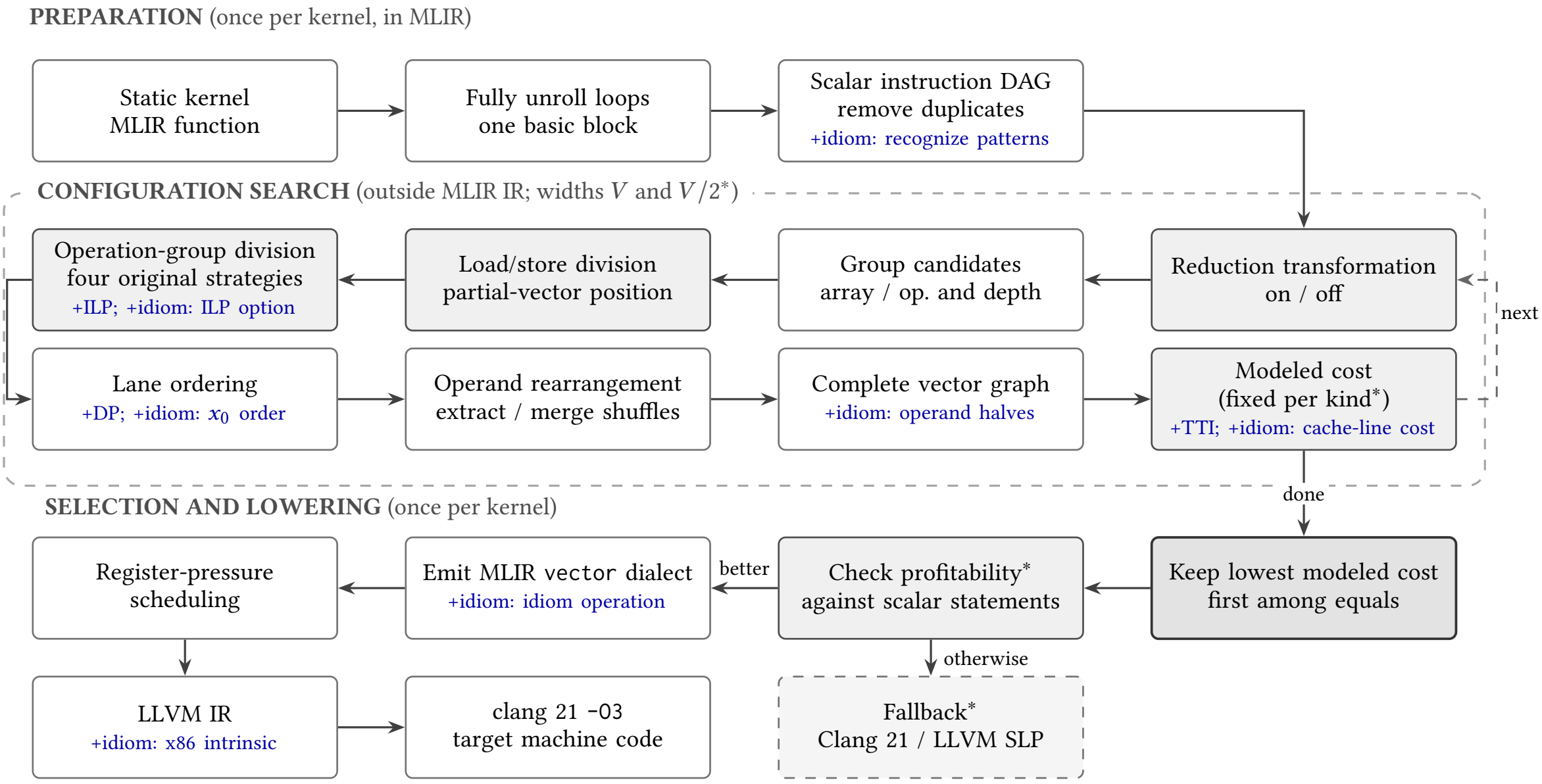
\begin{figure}[t]
\centering
\begin{tikzpicture}[
  x=1cm,y=1cm, font=\scriptsize,
  stage/.style={draw=black!55,fill=white,rounded corners=2pt,
  line width=.5pt,minimum width=3.02cm,minimum height=1.02cm,
  text width=2.85cm,align=center,inner sep=3pt},
  choice/.style={stage,fill=black!6,draw=black!70},
  select/.style={stage,fill=black!11,draw=black!80,line width=.7pt},
  back/.style={stage,fill=black!4,dashed},
  flow/.style={-{Stealth[length=1.7mm]},line width=.6pt,draw=black!75},
  recur/.style={-{Stealth[length=1.7mm]},draw=black!60,dashed,line width=.55pt},
  phase/.style={font=\scriptsize\bfseries,text=black!70,anchor=west},
  extension/.style={font=\tiny,text=blue!65!black},
]
\def\xA{0}\def\xB{3.75}\def\xC{7.5}\def\xD{11.25}

\def\yPrep{0}
\def\yOne{-1.7}
\def\yTwo{-2.9}
\def\yPost{-4.8}
\def\yEnd{-6.2}
\node[phase] at (-1.69,.93) {PREPARATION \normalfont (once per kernel, in MLIR)};
\node[stage] (input) at (\xA,\yPrep) {Static kernel\\MLIR function};
\node[stage] (unroll) at (\xB,\yPrep) {Fully unroll loops\\one basic block};
\node[stage] (dag) at (\xC,\yPrep) {Scalar instruction DAG\\remove duplicates\\{\color{blue!65!black}\tiny +idiom: recognize patterns}};
\node[choice] (reduce) at (\xD,\yOne) {Reduction transformation\\on / off};
\node[stage] (group) at (\xC,\yOne) {Group candidates\\array / op. and depth};
\node[choice] (mem) at (\xB,\yOne) {Load/store division\\partial-vector position};
\node[choice] (op) at (\xA,\yOne) {Operation-group division\\four original strategies\\{\color{blue!65!black}\tiny +ILP; +idiom: ILP option}};
\node[stage] (lane) at (\xA,\yTwo) {Lane ordering\\{\color{blue!65!black}\tiny +DP; +idiom: $x_0$ order}};
\node[stage] (shuf) at (\xB,\yTwo) {Operand rearrangement\\extract / merge shuffles};
\node[stage] (graph) at (\xC,\yTwo) {Complete vector graph\\{\color{blue!65!black}\tiny +idiom: operand halves}};
\node[choice] (cost) at (\xD,\yTwo) {Modeled cost (fixed per kind$^{*}$)\\{\color{blue!65!black}\tiny +TTI; +idiom: cache-line cost}};
\node[phase] at (-1.53,-4) {SELECTION AND LOWERING \normalfont (once per kernel)};
\node[select] (best) at (\xD,\yPost) {Keep lowest modeled cost\\first among equals};
\node[choice] (prof) at (\xC,\yPost) {Check profitability$^{*}$\\against scalar statements};
\node[stage] (emit) at (\xB,\yPost) {Emit MLIR \texttt{vector} dialect\\{\color{blue!65!black}\tiny +idiom: idiom operation}};
\node[stage] (schedule) at (\xA,\yPost) {Register-pressure scheduling};
\node[stage] (llvm) at (\xA,\yEnd) {LLVM IR\\{\color{blue!65!black}\tiny +idiom: x86 intrinsic}};
\node[stage] (clang) at (\xB,\yEnd) {clang~21 \texttt{-O3}\\target machine code};
\node[back] (fallback) at (\xC,\yEnd) {Fallback$^{*}$\\Clang~21 / LLVM SLP};
\begin{scope}[on background layer]
 \node[draw=black!35,dashed,rounded corners=5pt,line width=.6pt,
   inner xsep=8pt,inner ysep=10pt,fit=(reduce)(op)(lane)(cost)] (searchbox) {};
\end{scope}
\node[phase,fill=white,inner xsep=4pt] at ([xshift=2mm]searchbox.north west)
 {CONFIGURATION SEARCH \normalfont (outside MLIR IR; widths $V$ and $V/2^{*}$)};
\draw[flow] (input) -- (unroll);
\draw[flow] (unroll) -- (dag);
\draw[flow] (dag.east) -- ++(.20,0) -| (reduce.north);
\draw[flow] (reduce) -- (group);
\draw[flow] (group) -- (mem);
\draw[flow] (mem) -- (op);
\draw[flow] (op.west) -- ++(-.25,0) |- (lane.west);
\draw[flow] (lane) -- (shuf);
\draw[flow] (shuf) -- (graph);
\draw[flow] (graph) -- (cost);
\draw[recur] (cost.east) -- ++(.40,0) |- node[pos=.36,anchor=west,font=\tiny,fill=white,inner sep=1pt] {next} (reduce.east);
\draw[flow] (cost.south) -- node[midway,fill=white,inner sep=1pt,font=\tiny] {done} (best.north);
\draw[flow] (best) -- (prof);
\draw[flow] (prof) -- node[midway,above,font=\tiny] {better} (emit);
\draw[flow] (prof.south) -- node[midway,right,font=\tiny] {otherwise} (fallback.north);
\draw[flow] (emit) -- (schedule);
\draw[flow] (schedule) -- (llvm);
\draw[flow] (llvm) -- (clang);
\end{tikzpicture}
\caption{MLIR implementation of Autovesk and its extensions. The dashed region constructs and costs complete vector graphs for widths $V$ and $V/2$ outside the MLIR. Shaded stages indicate enumerated choices or decisions; blue annotations identify the extensions evaluated at each stage. A fallback to Clang~21 with LLVM SLP is used when no profitable graph is found. $^{*}$ Denotes implementation-specific elements.}
\label{fig:autovesk-flow}\label{fig:mlir-flow}
\end{figure}

Autovesk~\citep{tayeb2023autovesk} uses global packing to compare complete vector graphs of static kernels (\cref{fig:packers-k}d). Its flow, shown in \cref{fig:autovesk-flow}, begins by fully unrolling loops and removing duplicate instructions to produce a directed acyclic graph (DAG) of constants, loads, operations, and stores. It then applies reduction transformations that divide chains longer than $V$ into $V$ partial chains followed by a horizontal reduction. Grouping identifies packing candidates by array for memory operations and by operation and depth for other statements.

Memory-group division favors contiguous accesses and fewer memory instructions while exploring partial-vector placements. For operation groups larger than $V$, Autovesk uses a score based on common predecessors and successors to identify statements that benefit from being packed together. Our implementation considers four division strategies: retaining the original statement order, two partitioning variants, and clustering. The partitioning variants start with statements with the lowest mutual score and grow separate partitions, either by selecting the strongest remaining association or by assigning statements based on their accumulated scores within each partition. Clustering initializes several subgroups with weakly related statements, then assigns the remaining statements to those with the highest accumulated scores. After division, lane ordering attempts to preserve available operand lanes and introduces extraction and merging shuffles when necessary. Each resulting vector graph is then evaluated using a target-dependent cost model, where we measure packing cost in instruction-cost units. This cost is obtained by summing fixed ISA-dependent weights assigned to the vector instructions in a configuration. Unit-cost instructions contribute 1 each, while more expensive operations receive higher weights.

Configuration search compares complete vector graphs across reduction choices, partial-vector positions, and the four operation-group division strategies. Our implementation limits enumeration to 100{\,}000 configurations, evaluates widths $V$ and $V/2$, and falls back to Clang~21 and LLVM's SLP vectorizer when neither width improves on scalar execution. Within each configuration, heuristic divisions assign statements to packs and determine their lane orders. Autovesk then selects the complete graph with the lowest modelled cost. Although it compares complete configurations, it does not explore all legal packings of \cref{eq:bg-packing}, since the available packs and lane orders are restricted by its heuristics. Autovesk describes its search as greedy because individual decisions within each configuration cannot be revised, even though the complete configurations are compared afterward.

\section{The MLIR Flow and Autovesk+idiom}\label{sec:mlir}

We reimplemented Autovesk in MLIR and extended its operation-group division, lane ordering, cost evaluation, and instruction coverage to investigate how techniques from other vectorizers can benefit global packing. We first examine individual extensions, then introduce Autovesk+idiom, which combines selected extensions to address limitations in the configurations that Autovesk can generate and evaluate. We refer to the implementation without these extensions as \emph{plain Autovesk}.

\subsection{The MLIR Flow}\label{sec:mlir-flow}

Our implementation operates on MLIR modules~\citep{lattner2021mlir} and follows the stages shown in \cref{fig:autovesk-flow}. Static kernels are parsed into MLIR code, where preparation fully unrolls loops into single basic blocks. Configuration search constructs vector graphs outside MLIR, evaluates the modelled costs of the resulting graphs, and selects a graph for generation. Only the selected graph is materialized back into MLIR and lowered to LLVM IR~\citep{mlir-target-llvmir}, which Clang~21 compiles at \texttt{-O3} for the target architecture.

\subsection{Extensions from goSLP and LLVM}\label{sec:mlir-ext}

We use this implementation to investigate three extensions to plain Autovesk. Autovesk+ILP introduces another operation-group division strategy, Autovesk+DP explores alternative lane orders, and Autovesk+TTI changes the cost model used to rank configurations. Each extension modifies one stage while leaving the others, allowing us to evaluate its effect separately.

Autovesk+ILP incorporates goSLP's iterative pair selection as another strategy for dividing operation groups larger than $V$. It considers every eligible pair within a group and selects pairs using ILP, progressively constructing wider packs. Unlike goSLP, it uses Autovesk's vector-instruction and shuffle costs. The resulting divisions are evaluated alongside Autovesk's four original strategies, allowing the search to consider packings that those heuristics cannot generate.

Autovesk+DP keeps the selected packs but replaces the original lane ordering algorithm with goSLP's lane-order DP on the vectorization graph. Load and store packs remain constrained, while each unconstrained node retains the original lane-ordering algorithm's order as one of its candidates. The extension therefore explores alternative lane orders and their resulting shuffles without changing pack membership. This allows us to examine whether improving operand arrangements within a configuration also improves global packing.

Autovesk+TTI keeps the candidate vector graphs but replaces Autovesk's fixed instruction costs with LLVM's TTI costs for the target CPU. Shuffle costs are evaluated based on their masks rather than being assigned a fixed value. Thus, the extension changes the ranking of complete configurations without changing their packs or lane orders, allowing us to examine whether target-specific cost estimates improve configuration selection.

\subsection{Autovesk+idiom}\label{sec:idiom}

\subsubsection{Instruction Recognition and Exactness}\label{sec:idiom-recognition}

The previous extensions modify packing decisions and their modeled costs, but do not change the operations available for packing. On K, plain Autovesk packs sign extensions, products, and additions separately. LLVM's SLP vectorizer instead emits IR that x86 instruction selection combines into \texttt{vpmaddwd}. Plain Autovesk cannot generate this instruction because its operation groups contain individual scalar operations rather than the multiply-add pattern. Autovesk+idiom recognizes such patterns before grouping, allowing the search to compare configurations with these instructions with those generated by plain Autovesk.

Recognition starts from an integer addition of two widening products. A \emph{widening product} multiplies operands sign- or zero-extended from narrower integer types, or constants that fit those types. For instance, K computes $c_i=a_{2i}b_{2i}+a_{2i+1}b_{2i+1}$. When the instruction-specific conditions of \cref{tab:idiom-kinds} are satisfied, we replace the two products and their addition with one idiom operation carrying the four narrow operands. Each lane of the resulting vector instruction computes the sum of two products.

For \texttt{madd\_wd} and \texttt{madd\_dq}, recognition also handles longer integer addition chains by pairing qualifying products according to the order of their first operands. Unpaired terms, including accumulators, remain in the chain. This reassociation preserves the result because the matched additions use wrapping integer arithmetic without no-overflow flags. Floating-point operations are excluded. The additional conditions in \cref{tab:idiom-kinds} account for the wrapping boundary case of \texttt{vpmaddwd} and the source clamp required by the saturating \texttt{vpmaddubsw} instruction.

\begin{table}[t]
\caption{Idiom kinds of Autovesk+idiom.}
\label{tab:idiom-kinds}
\footnotesize\setlength{\tabcolsep}{3pt}
\begin{tabular}{@{}lp{3.3cm}p{2.3cm}p{4.9cm}@{}}
\toprule
Idiom kind & Factors $\to$ result & x86 instructions & Exact for every input because\\
\midrule
\texttt{madd\_wd} & i16, or i8, u8, and constants widened to i16 $\to$ i32 & \texttt{vpmaddwd} & the only sum outside i32, $2 \cdot (-2^{15})^2 = 2^{31}$, gives \texttt{0x80000000}, the value of the wrapping addition\\ %
\texttt{madd\_ubsw} & u8 $\times$ i8 $\to$ i16 & \texttt{vpmaddubsw} & each product is exact in 16 bits, so the saturation equals the clamp to i16 that the source must contain\\ %
\texttt{madd\_dq} & i32 $\to$ i64 & 2$\times$\texttt{vpsrlq}, 2$\times$\texttt{vpmuldq}, \texttt{vpaddq} & recognition requires sign extensions from i32, which \texttt{vpmuldq} multiplies as signed values\\ %
\bottomrule
\end{tabular}
\end{table}

\subsubsection{Packing and Lane Ordering}\label{sec:idiom-packing}

Recognizing an idiom is insufficient unless its operands can be assembled into vector packs. Conventional SLP maps each statement to one lane of its operand packs, whereas each multiply-add idiom consumes two adjacent narrow-input pairs per result lane. A pack of $V$ idiom statements therefore reads each wide operand from two halves of $V$ narrow lanes. The lower half contains the pairs corresponding to the first $V/2$ statements, and the upper half contains those corresponding to the remaining statements. The original lane-ordering algorithm's one-to-one correspondence between statements and operand lanes no longer holds. We instead order idiom statements according to the pack and lane positions of their first operands.

\subsubsection{Cost Estimation}\label{sec:idiom-cost}

The additional instructions require costs that can be compared with ordinary configurations. We assign a cost of 1 to the idiom patterns \texttt{madd\_wd} and \texttt{madd\_ubsw}, corresponding to one instruction. For \texttt{madd\_dq}, the five-instruction lowering has a modeled cost of 7 instruction-cost units at 256 bits and 5 at 512 bits, using TTI's per-instruction costs. The difference is due to the concatenations that add 1 instruction-cost units for each wide operand whose halves are not supplied by adjacent load packs.

The original cost model can assign equal costs to configurations whose memory operations cross different numbers of cache lines. Intel defines a load or store crossing a 64-byte cache line as a cache-line split~\citep{intel2019optref}. We add a heuristic cost of 1 for each load or store pack crossing a cache line, allowing the model to distinguish some positions of partial vectors that otherwise have equal costs.

\subsubsection{Configuration Search and Selection}\label{sec:idiom-selection}

Autovesk+idiom extends the configuration search by adding idiom recognition as an on/off option. Configurations with idioms are enumerated after those of plain Autovesk, and equal modeled costs keep the first configuration. Thus, an idiom configuration must have a strictly lower modeled cost to replace an earlier selection, which makes the additional instruction candidates compete with ordinary configurations under the extended cost model instead of unconditionally replacing them.

Autovesk+idiom also incorporates ILP-based operation-group division as an additional strategy, enumerated after Autovesk's four original strategies. ILP applies only to configurations without idioms.
Thus, ILP division and idiom recognition generate separate candidate configurations that are compared using the same cost model.

\subsubsection{Lowering and Limitations}\label{sec:idiom-lowering}

MLIR's x86 vector dialect lacks operations for the supported idioms. We lower \texttt{madd\_wd} and \texttt{madd\_ubsw} to LLVM x86 intrinsic calls after concatenating their operand halves. LLVM~21 lacks an intrinsic for \texttt{madd\_dq}, which we lower instead to shifts, two multiplications, and an addition (\cref{tab:idiom-kinds}).

\section{Experimental Methodology}\label{sec:method}

We compare LLVM's SLP vectorizer, our goSLP reimplementation, the VeGen port, and plain Autovesk under Clang~21. The cross-system evaluation uses each paper's benchmark set, while a separate comparison of loop and fully unrolled source examines the contribution of unrolling. We then evaluate changes to Autovesk's pack selection, lane ordering, and cost model, followed by Autovesk+idiom and its ablations.

\subsection{Systems and Compilation}\label{sec:method-systems}\label{sec:method-check}\label{sec:res-coverage}

\begin{table}[t]
\centering
\small
\caption{The beenchmark sets. The Autovesk set contains \pn{grp.avset.n} kernels, the VeGen set \pn{grp.vegen.n}, and NAS 7 programs.}
\label{tab:benchmark-sets}
\begin{tabular}{@{}p{0.13\textwidth}p{0.13\textwidth}p{0.29\textwidth}p{0.36\textwidth}@{}}
\toprule
Set & Group & Composition & Characteristics \\
\midrule
\multirow{3}{*}{Autovesk}
 & Set-CK
 & 10 patterns, two operations, 32 sizes
 & Scalar and array operands; contiguous, permuted, and shifted accesses; array and scalar outputs. \\
 & KA, KB
 & Two example kernels
 & Shifted array accesses (KA) and a scalar reduction (KB). \\
 & Set-NK
 & Five instances of four numerical kernels
 & Bicubic interpolation, differentiation weights, and convolution. \\
\midrule
\multirow{2}{*}{VeGen}
 & Instruction selection
 & 21 tests derived from LLVM
 & SIMD and non-SIMD vector instructions, including horizontal operations and multiply-add idioms. \\
 & Application kernels
 & Image and signal processing, dot products, and convolution
 & Interleaved operands, reductions, and instruction patterns combining multiple scalar operations. \\
\midrule
NAS
 & Whole programs
 & Seven Class~A programs
 & Numerical workloads containing loops, memory accesses, and computations beyond individual static kernels. \\
\bottomrule
\end{tabular}
\end{table}

All the following systems use LLVM and Clang~21 for the C front-end and back-end optimisations. Autovesk instead generates LLVM IR through MLIR and uses Clang~21 for subsequent optimization. The LLVM baseline uses the SLP vectorizer using \texttt{-O3}. We also test the case where we accept SLP trees up to four cost units above scalar cost instead of the default setting that requires the vector cost to be lower than the scalar cost. For scalar code, it is compiled with \texttt{-O3 -fno-vectorize -fno-slp-vectorize} that turn off vectorization and SLP in particular.

Our goSLP pass replaces LLVM's SLP vectorizer. HiGHS~1.15.1~\citep{huangfu2018highs} Gurobi~12.0.0~\citep{gurobi} were used to solve ILPs. VeGen uses a beam search of width $k=128$, and with $k=1$ being equivalent to SLP evaluated separately. Plain Autovesk and its extensions use MLIR followed by Clang~21. We also disable LLVM's SLP vectorizer during Autovesk+idiom lowering in an ablation to check whether a subsequent SLP pass can recover its gains.

The kernel benchmark sets use \texttt{-ffast-math}, following Autovesk~\citep{tayeb2023autovesk}, and \texttt{restrict} pointers to match the non-aliasing assumption of VeGen's kernels~\citep{chen2021vegen}. We also use the original class~A programs from the NAS Parallel Benchmarks (NAS). Besides, the execution is restricted to one thread~\citep{mendis2018goslp}. Those are compiled without fast-math and with \texttt{-ffp-contract=off} on all systems to prevent the compiler from fusing separate floating-point operations into single instructions.

\subsection{Benchmarks and Coverage}\label{sec:method-sets}

As shown in~\cref{tab:benchmark-sets}, we use three benchmark sets from the evaluations of Autovesk, VeGen, and goSLP. They cover different aspects of vectorization, such as static kernels with regular and irregular memory accesses, instruction patterns supported by x86 vector extensions, and whole-program numerical workloads. Notably, the first two sets consist of individual kernels, whereas NAS measures complete programs.

The Autovesk set contains \pn{grp.avset.n} double-precision floating-point kernels. Its largest group, Set-CK, contains ten patterns of different combinations of scalar and array operands, memory accesses, and output types. Each pattern has two inputs and one output, with either addition or multiplication as the arithmetic operation. Each of these is evaluated over \(N\) elements, where \(N=4,8,\ldots,128\). Input accesses may be contiguous, permuted, or circularly shifted, while outputs may be arrays or scalar reductions.
The set also includes KA and KB, the two examples used to illustrate Autovesk's transformations, and Set-NK, which contains numerical kernels from applications~\citep{tayeb2023autovesk}.

All systems receive the same fully unrolled C source for the Autovesk set. We report the \pn{grp.red.n} scalar-output reductions
separately from the remaining \pn{grp.rest.n} kernels, since reduction support differs across the evaluated vectorizers.

The VeGen set contains \pn{grp.vegen.n} C ports of the authors' benchmarks~\citep{vegenbench-repo,chen2021vegen}. Unlike the Autovesk set, it focuses on instruction patterns that conventional SIMD packing may not recognize. It includes 21 tests derived from LLVM's x86 instruction-selection tests, originally designed to check the lowering of vector IR to target instructions. These tests exercise operations such as horizontal additions and multiply-add instructions, where an output lane may combine several input elements. The remaining kernels include image and signal-processing computations, dot products, and a convolution kernel from TVM. They provide larger computation graphs in which recognizing an instruction pattern also requires selecting and assembling its operands. We refer to \texttt{pmaddwd}, \texttt{pmaddubs}, \texttt{dotprod\_int16x16}, and \texttt{dot\_16x1x16\_\allowbreak uint8\_\allowbreak int8\_\allowbreak int32} as multiply-add kernels because their outputs sum products of narrow integers (16-bit integers).

Finally, the NAS set contains seven programs from NPB3.0-omp-C~\citep{npb3-omp-c,bailey1991nas}, that goSLP use for evaluation~\citep{mendis2018goslp}. Unlike the two kernel sets, NAS evaluates vectorization within complete numerical programs, including the block tridiagonal solver BT and the three-dimensional Fourier transform FT.
Since Autovesk requires static kernels, we only use static NAS kernels.

Each kernel object is checked with five input seeds against a reference build compiled at \texttt{-O0 -ffp-contract=off} to disable optimizations including vectorization. Integer results must match exactly; double-precision and single-precision floating-point results use relative tolerances of $10^{-9}$ and $10^{-4}$, respectively. Finally, NAS programs must pass their own verification.

\subsection{Targets and Measurements}\label{sec:method-hosts}\label{sec:method-timing}

We distinguish a \emph{target}, which fixes the processor and ISA used to generate object code, from a \emph{host}, on which that object is measured. The Xeon Gold~6248 supports Xeon AVX-512 and Xeon AVX2 targets. The EPYC AVX2 target runs on both EPYC~7702 (Zen~2) and EPYC~9255 (Zen~5). These three targets give four host configurations. All AVX-512 measurements use the Xeon, both EPYC processors execute the same 256-bit AVX2 code, and the Zen~5's 512-bit datapath remained unused.

For each kernel, we compile the versions produced by the evaluated systems and execute them using the same timing program and measurements are taken after warm-up. We measure ten rounds, each running the systems in random order on an isolated core of a dedicated server. NAS instead uses program-reported execution times from three runs.

\subsection{Experimental Configurations and Statistics}\label{sec:method-stats}

We compare fully unrolled loops across vectorizers on the Autovesk set and also compile its original non-unrolled versions with LLVM's SLP vectorizer. For the individual extensions, Autovesk+ILP, Autovesk+DP, and Autovesk+TTI are each compared with plain Autovesk. We also compare VeGen at $k=1$ and $k=128$ and LLVM SLP at its default and threshold $-4$ settings. The Autovesk+idiom ablations force recognized idioms without cost-based selection, replace the built-in idiom costs with TTI costs, or disable LLVM SLP when compiling the selected graph. A compilation-time comparison measures the total vectorizer-pass time for plain Autovesk and Autovesk+idiom.

We regard geometric means in [\pn{chk.tieband.lo}, \pn{chk.tieband.hi}] as equal to the baseline for this study. To account for performance variation between benchmark jobs, we estimate a noise threshold for each host using repeated measurements. We set this threshold to cover 95\% of the observed variation in speedup ratios relative to LLVM SLP, so that small differences caused by measurement noise are not treated as performance improvements or regressions. We count faster, slower, and within-noise kernels separately because equal geometric means can hide opposing changes. An individual kernel is considered faster or slower only when its speedup exceeds the host-specific cross-job noise threshold or falls below its reciprocal. It is \pn{noise.zen5.threshold} on Zen~5, \pn{noise.gold2.threshold} on Xeon AVX2, and \pn{noise.zen2.threshold} on Zen~2 and Xeon AVX-512.

\section{Experimental Results}\label{sec:res}

We first reassess published speedups against Clang~21 re-evaluating VeGen, goSLP, and Autovesk, whose vectorization capabilities have evolved since their original publications. We then isolate the effect of full unrolling in Autovesk and examine the remaining limitations of their packing strategies. These findings motivate our investigation of individual extensions to Autovesk, from which we develop and evaluate our proposed Autovesk+idiom approach.

\subsection{Published Gains Against Clang~21}\label{sec:res-published}

The published evaluations of goSLP and VeGen used older versions of LLVM. This makes the reported improvements difficult to interpret relative to current compiler capabilities. Thus, we re-evaluate both systems using our reimplementations and ports against Clang~21 to establish a common baseline before assessing our proposed extensions.

\begin{figure*}[t]
\centering
\tikzset{
  slp/.style={
    fill=blue!30,
    draw=blue!80!black,
    line width=0.4pt,
    pattern=north east lines,
    pattern color=black!70
  },
  xeonav2/.style={
    fill=blue!30,
    draw=blue!80!black,
    line width=0.4pt,
    pattern=north east lines,
    pattern color=blue!85!black
  },
  xeonav512/.style={
    fill=orange!35,
    draw=orange!75!black,
    line width=0.4pt,
    pattern=dots,
    pattern color=orange!85!black
  },
  zen2/.style={
    fill=teal!30,
    draw=teal!80!black,
    line width=0.4pt,
    pattern=horizontal lines,
    pattern color=teal!85!black
  },
  zen5/.style={
    fill=teal!30,
    draw=teal!80!black,
    line width=0.4pt,
    pattern=north west lines,
    pattern color=teal!85!black
  }
}
\begin{tikzpicture}
\begin{axis}[
  width=0.94\textwidth,height=4cm,
  ybar,/pgf/bar width=3.5pt,ymin=0.86,ymax=1.27,
  xmin=-0.56,xmax=7.56,
  xtick={0,1,2,3,4,5,6,7},
  xticklabels={BT,CG,EP,FT,LU,MG,SP,{Geo. mean}},
  tick label style={font=\scriptsize},ylabel={Speedup vs LLVM SLP},
  ylabel style={font=\scriptsize},
  ymajorgrids,grid style={draw=black!9},
  axis line style={draw=black!60},scaled y ticks=false,
]
\addplot+[slp,bar shift=-12.5pt] coordinates {(0,1.22) (1,1.03) (2,1.00) (3,0.97) (4,1.05) (5,1.00) (6,1.00) (7,1.04)};
\addplot+[xeonav2,bar shift=-6.2pt] coordinates {(0,0.99) (1,1.00) (2,0.99) (3,0.89) (4,0.98) (5,1.00) (6,1.00) (7,0.98)};
\addplot+[xeonav512,bar shift=0pt] coordinates {(0,1.01) (1,1.00) (2,0.98) (3,0.99) (4,1.02) (5,1.01) (6,1.01) (7,1.01)};
\addplot+[zen2,bar shift=6.2pt] coordinates {(0,1.07) (1,0.99) (2,1.02) (3,1.00) (4,0.99) (5,1.00) (6,1.00) (7,1.01)};
\addplot+[zen5,bar shift=12.5pt] coordinates {(0,0.98) (1,0.99) (2,0.99) (3,1.00) (4,1.03) (5,1.01) (6,1.01) (7,1.00)};
\addplot+[sharp plot,no marks,draw=gray!75,densely dashed,line width=0.6pt,forget plot] coordinates {(-0.56,1) (7.56,1)};
\end{axis}
\end{tikzpicture}\par\vspace{1.5mm}
{\scriptsize \tikz[baseline=-0.35ex]\path[slp] (0,0) rectangle (0.23,0.12);\ Published goSLP \qquad \tikz[baseline=-0.35ex]\path[xeonav2] (0,0) rectangle (0.23,0.12);\ Xeon AVX2, Clang 21 \qquad \tikz[baseline=-0.35ex]\path[xeonav512] (0,0) rectangle (0.23,0.12);\ Xeon AVX-512, Clang 21 \qquad \tikz[baseline=-0.35ex]\path[zen2] (0,0) rectangle (0.23,0.12);\ Zen 2, Clang 21 \qquad \tikz[baseline=-0.35ex]\path[zen5] (0,0) rectangle (0.23,0.12);\ Zen 5, Clang 21\par}
\caption{Speedup of goSLP on NAS programs in geometric mean. The published ratios use LLVM values from the goSLP paper, whereas our measured ratios compare the reimplementation against Clang~21's LLVM SLP.}
\label{fig:published-goslp-bars}
\end{figure*}
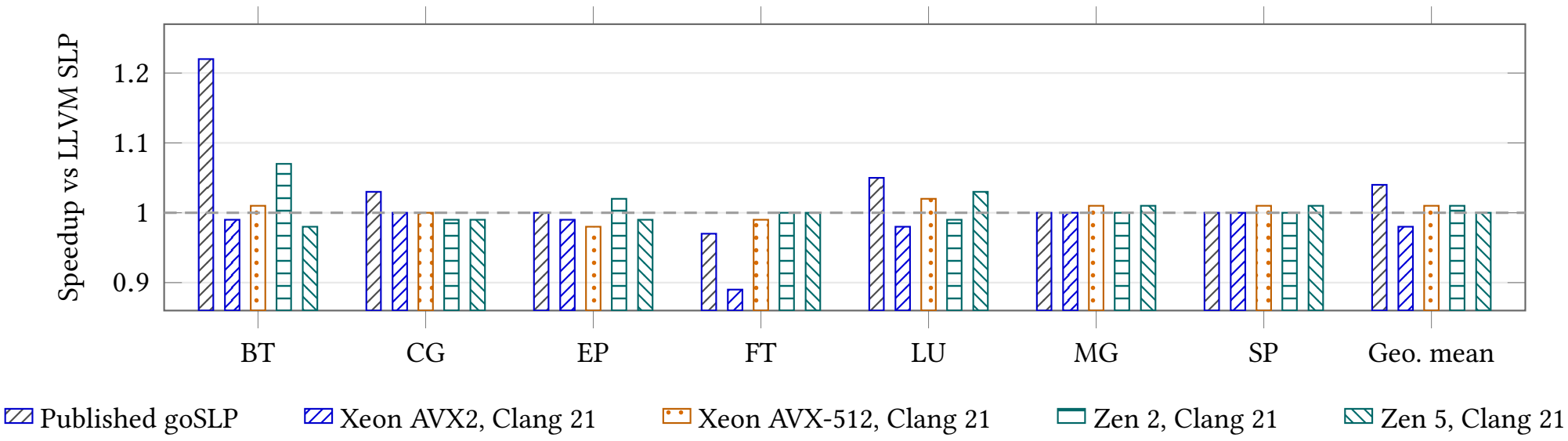

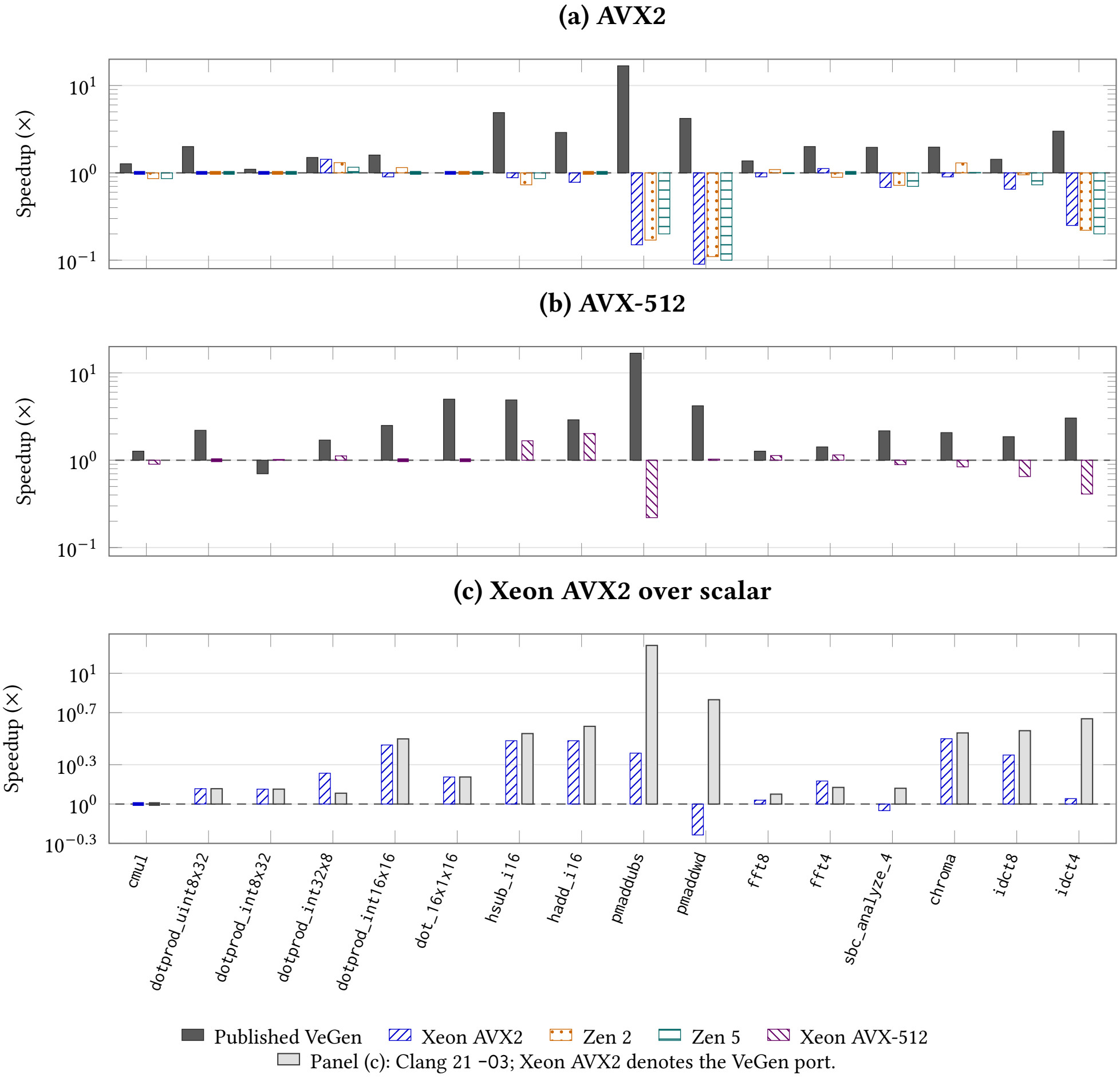
\begin{figure*}[t]
\centering

\tikzset{
  vbPub/.style={
    fill=black!65,draw=black!85,line width=0.25pt
  },
  vbA2/.style={
    fill=blue!25,draw=blue!80!black,
    pattern=north east lines,
    pattern color=blue!80!black,line width=0.25pt
  },
  vbZ2/.style={
    fill=orange!30,draw=orange!80!black,
    pattern=dots,
    pattern color=orange!80!black,line width=0.25pt
  },
  vbZ5/.style={
    fill=teal!25,draw=teal!80!black,
    pattern=horizontal lines,
    pattern color=teal!80!black,line width=0.25pt
  },
  vbA512/.style={
    fill=violet!25,draw=violet!80!black,
    pattern=north west lines,
    pattern color=violet!80!black,line width=0.25pt
  },
  vbClang/.style={
    fill=black!12,draw=black!75,line width=0.4pt
  }
}

\newcommand{\RatioBar}[4]{%
  \pgfmathsetmacro{\barleft}{#1+#2}%
  \pgfmathsetmacro{\barright}{#1+#2+0.18}%
  \ifdim#3pt=1pt
    \edef\RBcmd{%
      \noexpand\draw[#4,line width=1.2pt]
      (axis cs:\barleft,1) --
      (axis cs:\barright,1);%
    }%
  \else
    \edef\RBcmd{%
      \noexpand\path[#4]
      (axis cs:\barleft,1)
      rectangle
      (axis cs:\barright,#3);%
    }%
  \fi
  \RBcmd
}

\begin{tikzpicture}
\begin{groupplot}[
  group style={
    group size=1 by 3,
    vertical sep=0.9cm
  },
  width=0.95\textwidth,
  height=4cm,
  xmin=-0.6,xmax=15.6,
  xtick={0,...,15},
  xticklabel=\empty,
  ymin=0.08,ymax=20,
  ymode=log,
  ytick={0.1,1,10},
  tick label style={font=\scriptsize},
  title style={font=\small\bfseries},
  ylabel style={font=\scriptsize},
  ymajorgrids,
  grid style={draw=black!10},
  axis line style={draw=black!55},
  tick style={draw=black!45},
  scaled ticks=false,
]

\nextgroupplot[
  title={(a) AVX2},
  ylabel={Speedup ($\times$)}
]
\draw[black!70,densely dashed]
  (axis cs:-0.5,1)--(axis cs:15.5,1);

\foreach \i/\v in {
  0/1.27,1/2,2/1.1,3/1.5,4/1.6,
  6/4.9,7/2.9,8/16.8,9/4.2,
  10/1.37,11/2,12/1.96,13/1.97,
  14/1.43,15/3
}{
  \RatioBar{\i}{-0.42}{\v}{vbPub}
}

\foreach \i/\v in {
  0/1,1/1,2/1,3/1.43,4/0.9,5/1,
  6/0.88,7/0.78,8/0.15,9/0.09,
  10/0.9,11/1.12,12/0.68,13/0.9,
  14/0.65,15/0.25
}{
  \RatioBar{\i}{-0.20}{\v}{vbA2}
}

\foreach \i/\v in {
  0/0.86,1/1,2/1,3/1.31,4/1.15,5/1,
  6/0.73,7/1,8/0.17,9/0.11,
  10/1.09,11/0.89,12/0.72,13/1.3,
  14/0.95,15/0.22
}{
  \RatioBar{\i}{0.02}{\v}{vbZ2}
}

\foreach \i/\v in {
  0/0.86,1/1,2/1,3/1.16,4/1,5/1,
  6/0.86,7/1,8/0.2,9/0.1,
  10/0.98,11/1,12/0.7,13/1.01,
  14/0.73,15/0.2
}{
  \RatioBar{\i}{0.24}{\v}{vbZ5}
}

\nextgroupplot[
  title={(b) AVX-512},
  ylabel={Speedup ($\times$)}
]
\draw[black!70,densely dashed]
  (axis cs:-0.5,1)--(axis cs:15.5,1);

\foreach \i/\v in {
  0/1.27,1/2.2,2/0.7,3/1.7,
  4/2.5,5/5,6/4.9,7/2.9,
  8/16.8,9/4.2,10/1.27,11/1.42,
  12/2.17,13/2.07,14/1.86,15/3.04
}{
  \RatioBar{\i}{-0.22}{\v}{vbPub}
}

\foreach \i/\v in {
  0/0.9,1/1,2/1.02,3/1.12,
  4/1,5/1,6/1.67,7/2.02,
  8/0.22,9/1.03,10/1.13,11/1.15,
  12/0.89,13/0.84,14/0.65,15/0.41
}{
  \RatioBar{\i}{0.04}{\v}{vbA512}
}

\nextgroupplot[
  title={(c) Xeon AVX2 over scalar},
  ylabel={Speedup ($\times$)},
  ymin=0.5,ymax=20,
  ytick={0.5,1,2,5,10},
  xticklabels={
    {\texttt{cmul}},
    {\texttt{dotprod\_uint8x32}},
    {\texttt{dotprod\_int8x32}},
    {\texttt{dotprod\_int32x8}},
    {\texttt{dotprod\_int16x16}},
    {\texttt{dot\_16x1x16}},
    {\texttt{hsub\_i16}},
    {\texttt{hadd\_i16}},
    {\texttt{pmaddubs}},
    {\texttt{pmaddwd}},
    {\texttt{fft8}},
    {\texttt{fft4}},
    {\texttt{sbc\_analyze\_4}},
    {\texttt{chroma}},
    {\texttt{idct8}},
    {\texttt{idct4}}
  },
  xticklabel style={
    font=\tiny,rotate=70,anchor=east
  }
]
\draw[black!70,densely dashed]
  (axis cs:-0.5,1)--(axis cs:15.5,1);

\foreach \i/\v in {
  0/1,1/1.31,2/1.3,3/1.72,
  4/2.83,5/1.61,6/3.05,7/3.05,
  8/2.45,9/0.58,10/1.07,11/1.5,
  12/0.89,13/3.16,14/2.37,15/1.1
}{
  \RatioBar{\i}{-0.22}{\v}{vbA2}
}

\foreach \i/\v in {
  0/1,1/1.31,2/1.3,3/1.21,
  4/3.15,5/1.61,6/3.46,7/3.93,
  8/16.34,9/6.28,10/1.19,11/1.34,
  12/1.32,13/3.5,14/3.64,15/4.49
}{
  \RatioBar{\i}{0.04}{\v}{vbClang}
}

\end{groupplot}
\end{tikzpicture}

\par\vspace{1.5mm}
{\scriptsize
\tikz[baseline=-0.35ex]
  \path[vbPub] (0,0) rectangle (0.25,0.13);
\ Published VeGen \quad
\tikz[baseline=-0.35ex]
  \path[vbA2] (0,0) rectangle (0.25,0.13);
\ Xeon AVX2 \quad
\tikz[baseline=-0.35ex]
  \path[vbZ2] (0,0) rectangle (0.25,0.13);
\ Zen 2 \quad
\tikz[baseline=-0.35ex]
  \path[vbZ5] (0,0) rectangle (0.25,0.13);
\ Zen 5 \quad
\tikz[baseline=-0.35ex]
  \path[vbA512] (0,0) rectangle (0.25,0.13);
\ Xeon AVX-512
\par
\tikz[baseline=-0.35ex]
  \path[vbClang] (0,0) rectangle (0.25,0.13);
\ Panel (c): Clang~21 \texttt{-O3};
Xeon AVX2 denotes the VeGen port.
\par}

\caption{VeGen kernel speedups. Panels (a,b) show published
VeGen/LLVM~10 and ported VeGen/Clang~21 ratios;
panel (c) compares the VeGen port and Clang~21 against
scalar code. Bars extend from parity ($1\times$);
axes use logarithmic scales.}
\label{fig:published-vegen-bars}
\label{fig:vegen-scalar-bars}
\end{figure*}

\paragraph{goSLP.}
\cref{fig:published-goslp-bars} compares goSLP's published NAS geometric mean of \pn{pub.goslp.geo.paper}$\times$ across all the benchmarks. All the benchmarks reported comparable execution times against the published value except BT and FT. The whole suite against our measured \pn{pub.goslp.geo.gold2}$\times$ to \pn{pub.goslp.geo.zen2}$\times$. These ratios fall within the study's 5\% equality criterion. On BT, the largest published NAS speedup of \pn{pub.goslp.bt.paper}$\times$ falls to at most \pn{pub.goslp.bt.zen2}$\times$ on Zen~2. Besides, if we exclude FT, the one with the highest variations, goSLP becomes \pn{rel.nas.gold2.goslp.noft}$\times$ on AVX2.

\paragraph{VeGen.}
As shown in~\cref{fig:published-vegen-bars}, of the \pn{pub.vegen.paperabove11} kernel--target pairs whose published speedups exceeded 1.1$\times$ against LLVM~10, \pn{pub.vegen.caughtup} reach at most 1.05$\times$ against Clang~21.
The published gains for both VeGen and goSLP, therefore, do not persist against the tested Clang~21 baseline.

\subsection{Cross-System Performance and Packing Strategies}\label{sec:res-packing}

LLVM SLP greedily selects trees from individual seeds, whereas Autovesk evaluates complete vector graphs within its restricted configuration space. These systems also differ in candidate instructions, operand arrangements, and cost models. Their measured performance, therefore, reflects the overall impact of the implemented approaches, without isolating the effect of their composing stages.

\paragraph{Effect of full unrolling.}
The Autovesk paper compared its performance against compilers given the original loop source without unrolling. To examine the effect of full unrolling, we compare Clang~21 on the original loops with Clang~21 on the fully unrolled loop used by Autovesk. The unrolled loop is also provided to the other vectorizers to compare their packing strategies under the same conditions as Autovesk.

Across the four hosts, Clang~21 on the original loops reaches only \pn{rel.avset.gold512.llvm-slp-loopsrc}$\times$ to \pn{rel.avset.zen2.llvm-slp-loopsrc}$\times$ the performance of Clang~21 on the unrolled source. Autovesk achieves \pn{ref.loopsrc.avset.zen2.autovesk}$\times$ to \pn{ref.loopsrc.avset.gold512.autovesk}$\times$ over Clang~21 on the original loops, but only \pn{rel.avset.zen5.autovesk}$\times$ to \pn{rel.avset.gold2.autovesk}$\times$ over Clang~21 on the unrolled source. Thus, most of Autovesk's advantage over Clang~21 comes from full unrolling, rather than global packing alone.

\begin{figure*}[t]
\centering
\tikzset{
  avecbar/.style={
    fill=blue!30,
    draw=blue!80!black,
    line width=0.4pt,
    pattern=north east lines,
    pattern color=blue!85!black
  },
  goslpbar/.style={
    fill=orange!35,
    draw=orange!75!black,
    line width=0.4pt,
    pattern=dots,
    pattern color=orange!85!black
  },
  vegenbar/.style={
    fill=teal!30,
    draw=teal!80!black,
    line width=0.4pt,
    pattern=horizontal lines,
    pattern color=teal!85!black
  }
}
\begin{tikzpicture}
\begin{groupplot}[
  group style={group size=2 by 2,horizontal sep=1.12cm,vertical sep=1.25cm},
  width=0.45\textwidth,height=3.5cm,
  ybar,/pgf/bar width=5pt,ymajorgrids,grid style={draw=black!9},
  xmin=-0.56,xmax=3.56,xtick={0,1,2,3},
  xticklabels={Xeon A2,Xeon A512,Zen 2,Zen 5},
  tick label style={font=\scriptsize},ylabel style={font=\scriptsize},
  title style={font=\small\bfseries},
  axis line style={draw=black!60},tick style={draw=black!55},
  scaled y ticks=false,yticklabel={\pgfmathprintnumber[fixed,fixed zerofill,precision=2]{\tick}},
  enlarge x limits=false,
]
\nextgroupplot[title={(a) Autovesk reductions ($n=257$)},ymin=0,ymax=1.14,ytick={0,0.2,0.4,0.6,0.8,1.0},ylabel={Speedup vs LLVM SLP}]
  \addplot+[avecbar,bar shift=-6.1pt] coordinates {(0,1.03) (1,1.07) (2,1.01) (3,1.01)};
  \addplot+[goslpbar,bar shift=0pt] coordinates {(0,0.24) (1,0.22) (2,0.23) (3,0.31)};
  \addplot+[vegenbar,bar shift=6.1pt] coordinates {(0,0.24) (1,0.22) (2,0.21) (3,0.27)};
  \addplot+[sharp plot,no marks,draw=gray!75,densely dashed,line width=0.6pt,forget plot] coordinates {(-0.55,1) (3.55,1)};
\nextgroupplot[title={(b) Other Autovesk kernels ($n=390$)},ymin=0.85,ymax=1.07,ytick={0.85,0.9,0.95,1.0,1.05}]
  \addplot+[avecbar,bar shift=-6.1pt] coordinates {(0,1.01) (1,0.99) (2,1.02) (3,1.00)};
  \addplot+[goslpbar,bar shift=0pt] coordinates {(0,0.99) (1,1.00) (2,1.01) (3,0.98)};
  \addplot+[vegenbar,bar shift=6.1pt] coordinates {(0,0.92) (1,0.90) (2,0.93) (3,0.89)};
  \addplot+[sharp plot,no marks,draw=gray!75,densely dashed,line width=0.6pt,forget plot] coordinates {(-0.55,1) (3.55,1)};
\nextgroupplot[title={(c) VeGen set ($n=37$)},ymin=0.55,ymax=1.07,ytick={0.6,0.7,0.8,0.9,1.0},ylabel={Speedup vs LLVM SLP}]
  \addplot+[avecbar,bar shift=-6.1pt] coordinates {(0,0.89) (1,0.95) (2,0.90) (3,0.94)};
  \addplot+[goslpbar,bar shift=0pt] coordinates {(0,0.69) (1,0.71) (2,0.63) (3,0.67)};
  \addplot+[vegenbar,bar shift=6.1pt] coordinates {(0,0.81) (1,0.96) (2,0.83) (3,0.84)};
  \addplot+[sharp plot,no marks,draw=gray!75,densely dashed,line width=0.6pt,forget plot] coordinates {(-0.55,1) (3.55,1)};
\nextgroupplot[title={(d) NAS programs ($n=7$)},ymin=0.94,ymax=1.075,ytick={0.95,1.0,1.05}]
  \addplot+[avecbar,bar shift=-6.1pt] coordinates {(0,0.99) (1,0.99) (2,1.00) (3,1.03)};
  \addplot+[goslpbar,bar shift=0pt] coordinates {(0,0.98) (1,1.01) (2,1.01) (3,1.00)};
  \addplot+[vegenbar,bar shift=6.1pt] coordinates {(0,0.99) (1,1.00) (2,0.98) (3,0.99)};
  \addplot+[sharp plot,no marks,draw=gray!75,densely dashed,line width=0.6pt,forget plot] coordinates {(-0.55,1) (3.55,1)};
\end{groupplot}
\end{tikzpicture}\par\vspace{1.5mm}
{\scriptsize
\tikz[baseline=-0.35ex]
  \path[avecbar] (0,0) rectangle (0.28,0.15);
\ A: Autovesk \qquad
\tikz[baseline=-0.35ex]
  \path[goslpbar] (0,0) rectangle (0.28,0.15);
\ G: goSLP \qquad
\tikz[baseline=-0.35ex]
  \path[vegenbar] (0,0) rectangle (0.28,0.15);
\ V: VeGen
\par}
\caption{Cross-system geometric-mean performance ratios relative to default LLVM SLP for four hosts. A, G, and V represent Autovesk, goSLP, and VeGen. $n$ is the original set size.}
\label{fig:cross-system-bars}
\end{figure*}
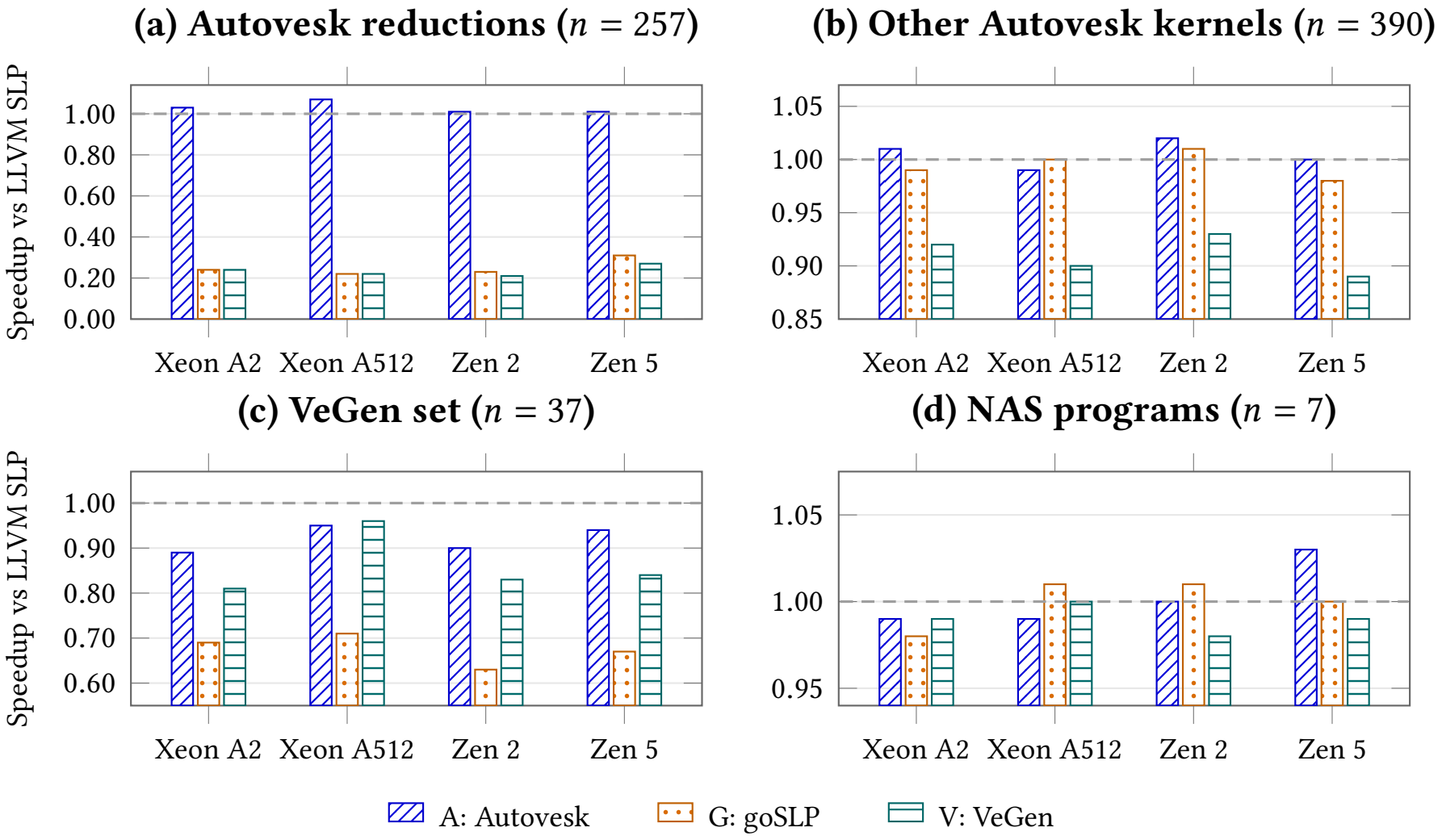
\begin{figure*}[t]
\centering
\tikzset{
  xeonav2/.style={
    fill=blue!30,
    draw=blue!80!black,
    line width=0.4pt,
    pattern=north east lines,
    pattern color=blue!85!black
  },
  xeonav512/.style={
    fill=orange!35,
    draw=orange!75!black,
    line width=0.4pt,
    pattern=dots,
    pattern color=orange!85!black
  },
  zen2/.style={
    fill=teal!30,
    draw=teal!80!black,
    line width=0.4pt,
    pattern=horizontal lines,
    pattern color=teal!85!black
  },
  zen5/.style={
    fill=teal!30,
    draw=teal!80!black,
    line width=0.4pt,
    pattern=north west lines,
    pattern color=teal!85!black
  }
}
\begin{tikzpicture}
\begin{axis}[
  width=0.91\textwidth,height=3.5cm,
  ybar,/pgf/bar width=9pt,ymin=0,ymax=7,
  xmin=-0.62,xmax=3.62,
  xtick={0,1,2,3},xticklabels={{Autovesk reductions},{Other Autovesk},{VeGen set},{NAS programs}},
  tick label style={font=\scriptsize}, ylabel={Speedup over scalar code},
  ylabel style={font=\scriptsize},
  ymajorgrids,grid style={draw=black!10},
  axis line style={draw=black!60},scaled y ticks=false,
  nodes near coords,point meta=explicit symbolic,
  nodes near coords style={font=\tiny,rotate=90,anchor=west,yshift=2pt},
]
\addplot+[xeonav2,bar shift=-15pt] coordinates {(0,4.48) [4.48] (1,2.19) [2.19] (2,2.05) [2.05] (3,1.11) [1.11]};
\addplot+[xeonav512,bar shift=-5pt] coordinates {(0,5.02) [5.02] (1,2.47) [2.47] (2,2.01) [2.01] (3,1.00) [1.00]};
\addplot+[zen2,bar shift=5pt] coordinates {(0,4.85) [4.85] (1,2.16) [2.16] (2,2.48) [2.48] (3,1.18) [1.18]};
\addplot+[zen5,bar shift=15pt] coordinates {(0,3.69) [3.69] (1,2.62) [2.62] (2,2.33) [2.33] (3,1.23) [1.23]};
\end{axis}
\end{tikzpicture}\par\vspace{1.5mm}
{\scriptsize \tikz[baseline=-0.35ex]\path[xeonav2] (0,0) rectangle (0.23,0.12);\ Xeon AVX2 \qquad \tikz[baseline=-0.35ex]\path[xeonav512] (0,0) rectangle (0.23,0.12);\ Xeon AVX-512 \qquad \tikz[baseline=-0.35ex]\path[zen2] (0,0) rectangle (0.23,0.12);\ Zen 2 \qquad \tikz[baseline=-0.35ex]\path[zen5] (0,0) rectangle (0.23,0.12);\ Zen 5\par}
\caption{Geometric-mean speedup of Clang~21 at \texttt{-O3} relative to scalar code, by benchmark set and host.}
\label{fig:cross-scalar-bars}
\end{figure*}
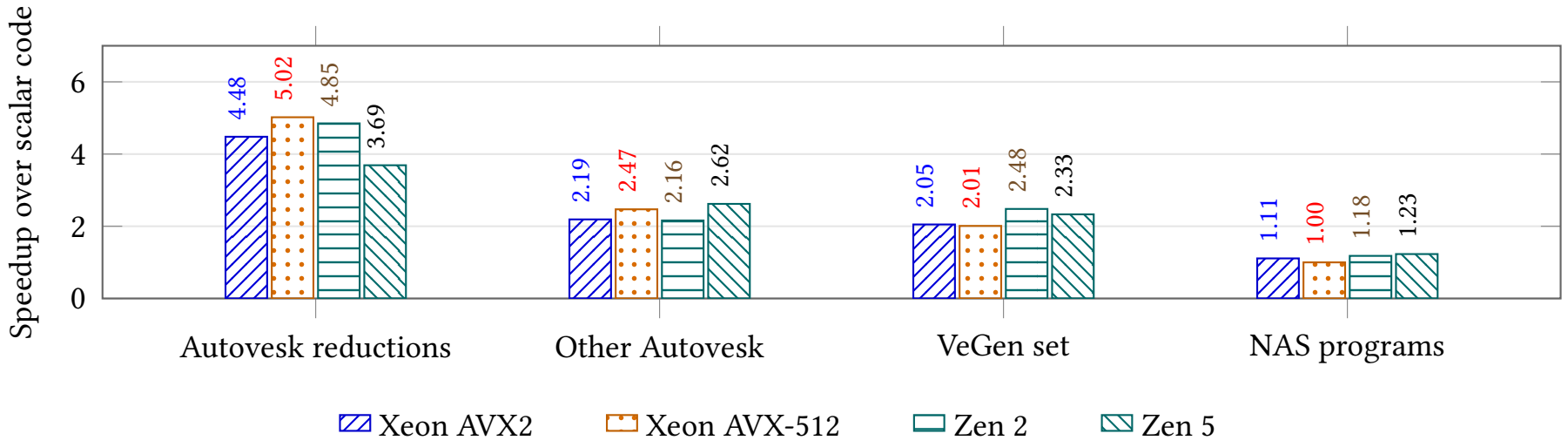

\paragraph{Cross-system results.}
\cref{fig:cross-system-bars,fig:cross-scalar-bars} compare the four vectorizers on the three benchmark sets. On scalar-output reductions in the Autovesk set, VeGen and goSLP remain scalar, reaching \pn{rel.red.zen2.vegen}$\times$ to \pn{rel.red.zen5.goslp}$\times$ relative to LLVM SLP. VeGen has no selected vector consumer from which to build packs for a scalar result, while goSLP neither models reductions nor retains LLVM's reductions. However, Autovesk meets the study's 5\% equality criterion for these reductions, except on Xeon AVX-512, where it reaches \pn{rel.red.gold512.autovesk}$\times$ [\pn{rel.red.gold512.autovesk.lo}, \pn{rel.red.gold512.autovesk.hi}].
The reason is that Autovesk's reduction transformation sorts fast-math summands by array and offset, removing the irregular read order from the resulting reduction. This demonstrates that Autovesk can handle reductions, unlike goSLP and VeGen.

On the remaining Autovesk-set kernels, Autovesk and goSLP lie within the 5\% equality range on every host. VeGen is slower, with geometric means of \pn{rel.rest.zen5.vegen}$\times$ to \pn{rel.rest.zen2.vegen}$\times$. VeGen assigns a single cost to any shuffled operand and does not search for lane orders.
On the VeGen set, goSLP reaches \pn{rel.vegen.zen2.goslp}$\times$ to \pn{rel.vegen.gold512.goslp}$\times$, VeGen \pn{rel.vegen.gold2.vegen}$\times$ to \pn{rel.vegen.gold512.vegen}$\times$, and Autovesk \pn{rel.vegen.gold2.autovesk}$\times$ to \pn{rel.vegen.gold512.autovesk}$\times$ relative to LLVM SLP. On NAS, all three systems remain within the 5\% equality range. We conclude that across the sets and hosts, the only research-system geometric mean above 1.05 is Autovesk on reductions with Xeon AVX-512.

\paragraph{Per-kernel differences and candidate coverage.}
On the full Autovesk set, Autovesk reaches \pn{rel.avset.zen5.autovesk}$\times$ to \pn{rel.avset.gold2.autovesk}$\times$ in geometric mean, but individual kernels differ. On Zen~2, \pn{v3.thr.avset.zen2.autovesk.faster} kernels are faster than LLVM SLP, \pn{v3.thr.avset.zen2.autovesk.within} lie within noise, and \pn{v3.thr.avset.zen2.autovesk.slower} are slower. The corresponding faster/within-noise/slower counts are \pn{v3.thr.avset.zen5.autovesk.faster}/\pn{v3.thr.avset.zen5.autovesk.within}/\pn{v3.thr.avset.zen5.autovesk.slower} on Zen~5, \pn{v3.thr.avset.gold2.autovesk.faster}/\pn{v3.thr.avset.gold2.autovesk.within}/\pn{v3.thr.avset.gold2.autovesk.slower} on Xeon AVX2, and \pn{v3.thr.avset.gold512.autovesk.faster}/\pn{v3.thr.avset.gold512.autovesk.within}/\pn{v3.thr.avset.gold512.autovesk.slower} on Xeon AVX-512. This provides finer granularity that isolates per-kernel performance from similar geometric means.

The limitation is clearer on the VeGen set, where Autovesk is slower than LLVM SLP on \pn{v3.thr.vegen.zen5.autovesk.slower} kernels on Zen~5 to \pn{v3.thr.vegen.gold512.autovesk.slower} on Xeon AVX-512, among the \pn{cov.vegen.autovesk.gold2.ok} it compiles. On \texttt{pmaddwd}, Autovesk reaches \pn{kv.pmaddwd.gold2.autovesk}$\times$ to \pn{kv.pmaddwd.zen5.autovesk}$\times$ relative to LLVM SLP. It does not generate \texttt{vpmaddwd}; on EPYC AVX2 it uses \texttt{vphaddd} and \texttt{vpermq} to combine widened products, as in K . The \texttt{idct4} and \texttt{idct8} kernels expose a different missing candidate: LLVM SLP combines alternating additions and subtractions into an alternate-opcode pack, while Autovesk uses separate isomorphic packs and shuffles. On \texttt{idct4}, the AVX2-host ratios range from \pn{kv.idct4.zen2.autovesk}$\times$ to \pn{kv.idct4.zen5.autovesk}$\times$. Neither pattern occurs in Autovesk's candidate space, so ranking its complete configurations cannot recover these instructions.

\paragraph{Sensitivity to selection.}
We examine how changes to packing selection affect performance without extending the candidate space. Increasing VeGen's beam width from $k=1$ to $k=128$ retains more competing partial selections, improving its geometric means from \pn{vgv.vegen-k1.gold2}$\times$--\pn{vgv.vegen-k1.gold512}$\times$ to \pn{vgv.vegen.gold2}$\times$--\pn{vgv.vegen.gold512}$\times$ relative to LLVM SLP, with gains of up to 11\%. Relaxing LLVM SLP's profitability threshold to $-4$ has a smaller effect, reaching at most \pn{knob.thrm4.vegen.zen5}$\times$ relative to its default configuration on the VeGen set, within the study's 5\% equality range on every host.

These improvements are smaller than the losses observed when vectorizers lack useful candidates. VeGen and goSLP leave scalar-output reductions unvectorized, while Autovesk cannot generate \texttt{vpmaddwd} for \texttt{pmaddwd}. In these cases, changing the selection strategy cannot recover instructions absent from the candidate space. The results therefore suggest that extending candidate coverage can have a greater effect than improving selection alone.

\subsection{Extensions to Global Packing}\label{sec:res-extensions}

Having identified the limitations of existing packing strategies, we investigate whether techniques from other vectorizers can improve Autovesk's global packing. Thus, we evaluate three extensions independently: Autovesk+ILP for operation-group division, Autovesk+DP for lane ordering, and Autovesk+TTI for cost evaluation. These experiments assess which improvements are worth including in our proposed approach.

\paragraph{Operation-group division.}
On Set-NK, Autovesk is faster than LLVM SLP on \texttt{bcucof}, \texttt{bcucofx2f}, and \texttt{weight} on every host, but slower on \texttt{convolution8}, at \pn{nk.convolution8.gold512.autovesk}$\times$ to \pn{nk.convolution8.zen2.autovesk}$\times$. Autovesk+ILP generates divisions absent from the four original strategies. For \texttt{convolution8}, it finds a lower-cost configuration and reaches \pn{nk.convolution8.gold2.autovesk-ilp}$\times$ to \pn{nk.convolution8.zen5.autovesk-ilp}$\times$ relative to LLVM SLP. This shows a limitation of the configurations available to Autovesk, despite their global comparison.

\paragraph{Lane ordering and cost evaluation.}
Across the benchmark sets and hosts, the geometric means of Autovesk+ILP, Autovesk+DP, and Autovesk+TTI are between \pn{abl.autovesk-dp.vegen.zen2}$\times$ and \pn{abl.autovesk-dp.vegen.gold512}$\times$ of Autovesk, apart from one case. The extensions can change modeled costs and selected graphs without consistently improving execution time. In particular, the lower modeled lane-order costs of Autovesk+DP improve Xeon results but are neutral or slower on Zen~2 and Zen~5. Changing the model with TTI likewise does not produce a consistent aggregate advantage.

The exception is Autovesk+ILP on the VeGen set, which reaches \pn{abl.autovesk-ilp.vegen.zen2}$\times$ on Zen~2 while the same object code reaches \pn{abl.autovesk-ilp.vegen.zen5}$\times$ on Zen~5.
Overall, the individual extensions show that different packing divisions or lower estimated costs do not necessarily translate into faster code. These results lead us to use ILP as an additional configuration choice, while excluding DP and TTI from the final design. Together with the missing instruction patterns identified in~\cref{sec:res-packing}, they motivate our proposed Autovesk+idiom.

\subsection{Proposed Autovesk+idiom and Ablations}\label{sec:res-idiom}

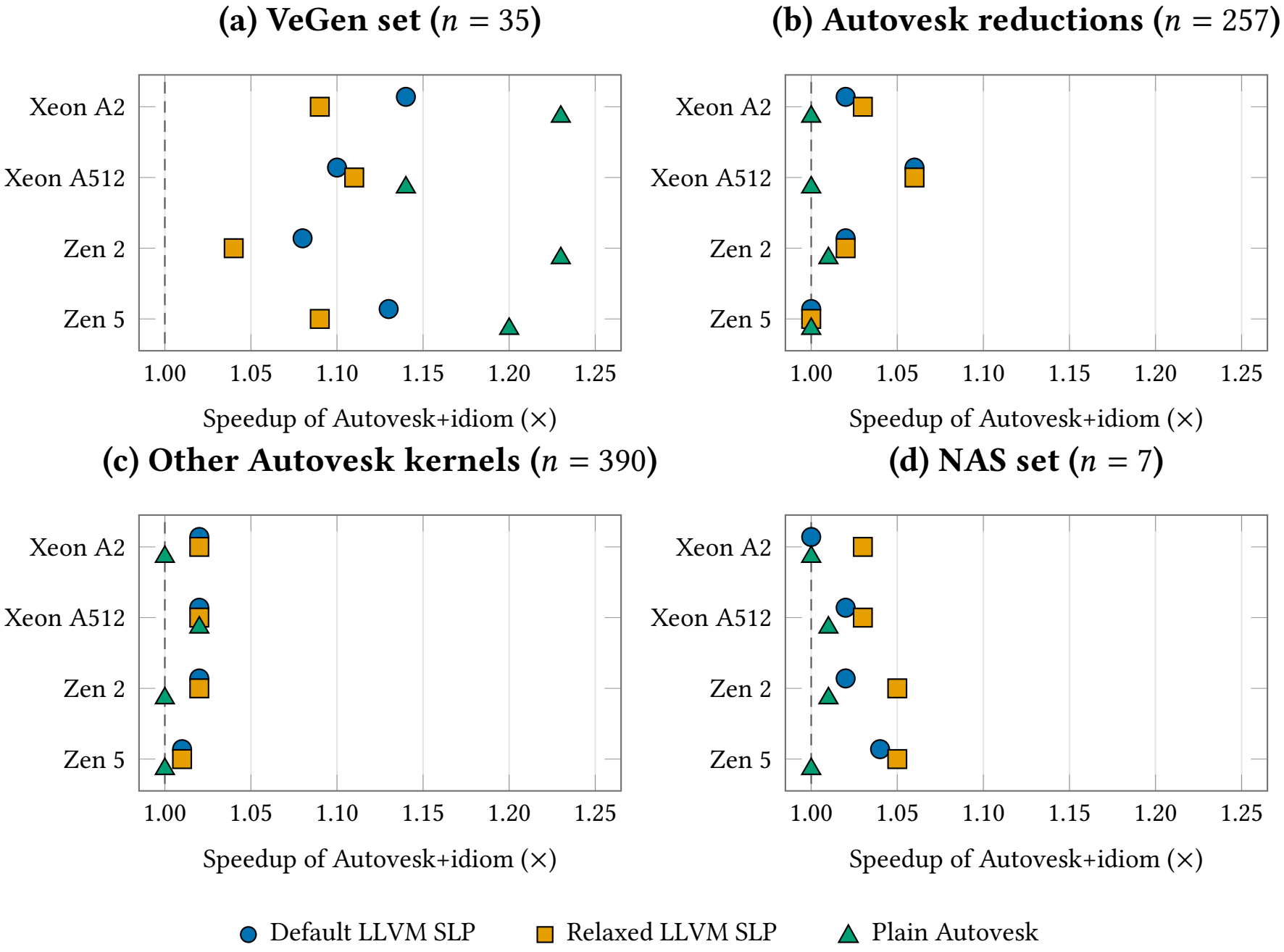
\begin{figure*}[t]
\centering

\definecolor{cmpBlue}{RGB}{0,114,178}
\definecolor{cmpOrange}{RGB}{230,159,0}
\definecolor{cmpGreen}{RGB}{0,158,115}

\pgfplotsset{
  idiomS/.style={
    only marks, mark=*, mark size=2.4pt,
    mark options={solid, fill=cmpBlue, draw=black}
  },
  idiomT/.style={
    only marks, mark=square*, mark size=2.4pt,
    mark options={solid, fill=cmpOrange, draw=black}
  },
  idiomP/.style={
    only marks, mark=triangle*, mark size=2.8pt,
    mark options={solid, fill=cmpGreen, draw=black}
  }
}

\begin{tikzpicture}
\begin{groupplot}[
  group style={
    group size=2 by 2,
    horizontal sep=1.5cm,
    vertical sep=1.5cm
  },
  width=0.43\textwidth,
  height=4.1cm,
  xmin=0.985, xmax=1.265,
  ymin=0.55, ymax=4.45,
  xtick={1,1.05,1.10,1.15,1.20,1.25},
  xticklabels={1.00,1.05,1.10,1.15,1.20,1.25},
  ytick={1,2,3,4},
  yticklabels={Zen 5,Zen 2,Xeon A512,Xeon A2},
  tick label style={font=\scriptsize},
  title style={font=\small\bfseries},
  xmajorgrids,
  grid style={draw=black!10},
  axis line style={draw=black!55},
  tick style={draw=black!40},
  scaled ticks=false,
  enlarge x limits=false,
  xlabel={Speedup of Autovesk+idiom ($\times$)},
  xlabel style={font=\scriptsize},
]

\nextgroupplot[title={(a) VeGen set ($n=35$)}]
\draw[black!65, densely dashed]
  (axis cs:1,0.65) -- (axis cs:1,4.35);

\addplot+[idiomS] coordinates {
  (1.14,4.14) (1.10,3.14)
  (1.08,2.14) (1.13,1.14)
};
\addplot+[idiomT] coordinates {
  (1.09,4) (1.11,3)
  (1.04,2) (1.09,1)
};
\addplot+[idiomP] coordinates {
  (1.23,3.86) (1.14,2.86)
  (1.23,1.86) (1.20,0.86)
};

\nextgroupplot[title={(b) Autovesk reductions ($n=257$)}]
\draw[black!65, densely dashed]
  (axis cs:1,0.65) -- (axis cs:1,4.35);

\addplot+[idiomS] coordinates {
  (1.02,4.14) (1.06,3.14)
  (1.02,2.14) (1.00,1.14)
};
\addplot+[idiomT] coordinates {
  (1.03,4) (1.06,3)
  (1.02,2) (1.00,1)
};
\addplot+[idiomP] coordinates {
  (1.00,3.86) (1.00,2.86)
  (1.01,1.86) (1.00,0.86)
};

\nextgroupplot[title={(c) Other Autovesk kernels ($n=390$)}]
\draw[black!65, densely dashed]
  (axis cs:1,0.65) -- (axis cs:1,4.35);

\addplot+[idiomS] coordinates {
  (1.02,4.14) (1.02,3.14)
  (1.02,2.14) (1.01,1.14)
};
\addplot+[idiomT] coordinates {
  (1.02,4) (1.02,3)
  (1.02,2) (1.01,1)
};
\addplot+[idiomP] coordinates {
  (1.00,3.86) (1.02,2.86)
  (1.00,1.86) (1.00,0.86)
};

\nextgroupplot[title={(d) NAS set ($n=7$)}]
\draw[black!65, densely dashed]
  (axis cs:1,0.65) -- (axis cs:1,4.35);

\addplot+[idiomS] coordinates {
  (1.00,4.14) (1.02,3.14)
  (1.02,2.14) (1.04,1.14)
};
\addplot+[idiomT] coordinates {
  (1.03,4) (1.03,3)
  (1.05,2) (1.05,1)
};
\addplot+[idiomP] coordinates {
  (1.00,3.86) (1.01,2.86)
  (1.01,1.86) (1.00,0.86)
};

\end{groupplot}
\end{tikzpicture}

\par\smallskip
{\scriptsize
\tikz[baseline=-0.5ex]
  \filldraw[fill=cmpBlue,draw=black]
  (0,0) circle (2pt);
\ Default LLVM SLP
\qquad
\tikz[baseline=-0.5ex]
  \filldraw[fill=cmpOrange,draw=black]
  (-2pt,-2pt) rectangle (2pt,2pt);
\ Relaxed LLVM SLP
\qquad
\tikz[baseline=-0.5ex]
  \filldraw[fill=cmpGreen,draw=black]
  (0,2.5pt) -- (-2.5pt,-2pt) -- (2.5pt,-2pt) -- cycle;
\ Plain Autovesk
}

\caption{Geometric-mean speedup of Autovesk+idiom over baselines (Autovesk+idiom / baseline).}
\label{fig:idiom-bars}
\end{figure*}

Building on these findings, we propose Autovesk+idiom, which extends Autovesk with idiom patterns recognition, ILP-based group division, and cache-line-aware costs. Our earlier comparison (\cref{sec:res-packing}) showed that plain Autovesk achieves performance comparable to LLVM SLP across the other benchmark sets, with its main performance gap appearing on the VeGen set. Since neither VeGen nor goSLP provides a stronger aggregate baseline, we focus this evaluation on default LLVM SLP, its relaxed-profitability variant, and plain Autovesk. The results are given in \cref{fig:idiom-bars}.

\paragraph{Performance across benchmark sets.}
On the VeGen set, Autovesk+idiom is 1.14--1.23$\times$ faster than Autovesk and 1.08--1.14$\times$ faster than default LLVM SLP in geometric mean across the four hosts.
Thus, Autovesk+idiom improves average performance on the VeGen set, which is the only set on which Autovesk does not perform comparably or better than LLVM SLP, as discussed in~\cref{sec:res-packing}.

The other sets show little change relative to Autovesk. Their geometric-mean speedups remain between 1.00 and 1.02. This includes the scalar-output reductions, the remaining Autovesk kernels, and the split NAS programs. Thus, Autovesk+idiom keeps Autovesk's performance on these sets.

\paragraph{Where the gains come from.}
The 64-output \texttt{pmaddwd} kernel, from which K (\cref{lst:k}) was derived, illustrates the benefit of recognizing an instruction that Autovesk cannot represent. With this kernel, Autovesk+idiom runs \pn{kv.pmaddwd.zen5.autovesk-idiom.vs-autovesk}$\times$ to \pn{kv.pmaddwd.gold2.autovesk-idiom.vs-autovesk}$\times$ faster than Autovesk, while remaining close to LLVM SLP (\pn{kv.pmaddwd.zen5.autovesk-idiom}$\times$ to \pn{kv.pmaddwd.zen2.autovesk-idiom}$\times$).

We next examine which design choices contribute to these results by disabling cost-based idiom selection, LLVM SLP during subsequent compilation, and replacing the built-in cost model with LLVM's TTI.

\paragraph{Ablation of configuration selection and costs.}
We evaluate the importance of selecting recongnized idioms without comparing their cost against configurations where those idioms are selected based on the cost. On the VeGen set, this reduces performance to \pn{exp.nocost.vegen.gold2.vs-idiom}$\times$--\pn{exp.nocost.vegen.gold512.vs-idiom}$\times$ relative to Autovesk+idiom. The largest loss occurs on \texttt{idct8\_partial}, where this approach reaches \pn{kv.idct8-partial.gold2.nocost-vs-autovesk}$\times$--\pn{kv.idct8-partial.gold512.nocost-vs-autovesk}$\times$ relative to Autovesk. On the Autovesk set, the geometric means remain close to 1. These results show that recognizing additional instructions is not sufficient and comparing their configurations by cost is necessary to avoid large regressions.

Moreover, disabling LLVM SLP during compilation of the Autovesk+idiom generated code leaves it unchanged for all benchmarks except one VeGen kernel. Besides, the VeGen-set geometric means remain between \pn{exp.noslp.vegen.gold2.vs-idiom}$\times$ and \pn{exp.noslp.vegen.zen2.vs-idiom}$\times$ relative to the default build. This means that LLVM SLP vectorization, when applied later on Autovesk+idiom, does not interfere with the aggregate gains.

We also evaluate LLVM's TTI as an alternative to the built-in idiom cost model. On the VeGen set, it achieves \pn{exp.tti.vegen.gold2.vs-idiom}$\times$--\pn{exp.tti.vegen.zen2.vs-idiom}$\times$ relative to Autovesk+idiom. On Zen~2, TTI assigns a higher cost to the masked store in \texttt{g722\_apply\_qmf}, leading the search to select a configuration that retains the multiply-add idioms but avoids that store. However, TTI also leads to selecting slower configurations on other kernels, with performance falling to \pn{exp.tti.vsidiom.losers.zen5.min}$\times$ relative to the built-in model on Zen~5. Thus, neither Autovesk+idiom's built-in cost model nor LLVM's TTI consistently selects the faster configuration.

\paragraph{Remaining performance gaps.}

Improvements from multiply-add idiom patterns recognition show that extending Autovesk's instruction coverage can enhance global packing. Other instruction patterns offer further opportunities. For instance, LLVM SLP supports alternate-opcode packs that combine additions and subtractions, which Autovesk+idiom does not yet recognize. Consequently, \texttt{idct4} and \texttt{idct8} remain at \pn{reg.idct4.gold2.vs-llvm-slp}$\times$ and \pn{reg.idct8.gold2.vs-llvm-slp}$\times$ relative to LLVM SLP on Xeon AVX2. These results suggest that recognizing additional instruction patterns could further improve Autovesk's global packing. As our implementation of Autovesk and Autovesk+idiom are based on MLIR and made modular, these further extensions can be added and evaluated in the future without requiring a complete reimplementation.

\paragraph{Compilation cost.}
Across the Autovesk set, the vectorizer pass takes 6.5\,ms for Autovesk+idiom against 1.9\,ms for plain Autovesk on AVX2, and 33\,ms against 7\,ms on AVX-512 on average. This makes the compilation time overhead of the Autovesk+idiom extension acceptable acceptable.

\subsection{Limitations}\label{sec:threats}

\paragraph{Reimplementation and port.}
No public implementation of goSLP was available to us, so its results depend on our reimplementation. VeGen depends on a port of the authors' code, and some patterns fail to match LLVM~21's canonical IR. On \texttt{idct4}, for instance, the port emits no \texttt{vpmaddwd} and reaches \pn{pub.vegen.idct4.gold2.vsscalar}$\times$ relative to scalar code on Xeon AVX2.

\paragraph{Design and benchmark coverage.}
On EPYC AVX2, Clang~21 emits an AMD-only SSE4a instruction under Autovesk+ILP. This can be costly when mixed with AVX2 instructions and contributes to the unusual Zen~2 result for this extension, despite identical target flags across systems.

Beyond the missing instruction patterns, the built-in idiom costs depend only on the ISA and vector width, not on the differing costs of identical AVX2 instructions on Zen~2 and Zen~5.

\section{Related Work}\label{sec:related}

\paragraph{Greedy packing and its refinements.}
\citet{larsen2000slp} introduced SLP vectorization by greedily packing independent instructions, starting from memory operations. Subsequent work improved how candidate packs are constructed and selected. Holistic SLP~\citep{liu2012holistic} enumerates feasible instruction pairs across a basic block but selects them greedily, updating the remaining candidates after each selection. TSLP~\citep{porpodas2015tslp} searches for a profitable cut of an SLP tree while retaining greedy seed selection. Other approaches focus on operand ordering. LSLP~\citep{porpodas2018lslp} uses look-ahead to reorder operands of commutative operations, an approach also used by LLVM's SLP vectorizer in Clang~21~\citep{llvm-slp-source}. SN-SLP~\citep{porpodas2019snslp} extends operand reordering to inverse operations such as subtraction. These refinements improve candidate construction, selection, or lane ordering, but their packing decisions remain greedy. In particular, enumerating candidates across a basic block does not imply that their final selection accounts for the cost of a complete packing.

\paragraph{Joint pack selection and lane ordering.}
Other approaches consider packing decisions jointly over larger regions. \citet{barik2010dp} use dynamic programming (DP) to select vector instructions, although goSLP reports suboptimal results when a scalar value has multiple users~\citep{mendis2018goslp}. goSLP instead uses integer linear programming (ILP) to select instruction pairs across a function, progressively constructing wider packs. Lane ordering is performed afterward by a separate DP algorithm. \citet{kudriavtsev2005permutations} also formulate lane ordering as an ILP over candidate permutations generated by propagation, which goSLP reports as more computationally expensive than its DP approach~\citep{mendis2018goslp}. Autovesk differs from these approaches by comparing complete vector graphs constructed from heuristic configurations (\cref{sec:packers-goslp,sec:autovesk}). However, neither goSLP's pair selection nor Autovesk's global configurations directly construct non-SIMD instruction patterns such as \texttt{vpmaddwd}. Their search methods therefore differ in scope without necessarily covering the same candidate instructions.

\paragraph{Instruction semantics and idioms.}
The instructions available for packing also determine which vectorizations can be generated. VeGen extends conventional SLP beyond independent, isomorphic instructions by deriving matchers from instruction semantics, allowing it to recognize vector instructions whose output lanes combine several scalar operations (\cref{sec:packers-vegen}). For example, LLVM's SLP vectorizer generates IR from K that Clang~21 combines into \texttt{vpmaddwd}, whereas Autovesk's separate product and addition packs do not lead to this instruction. Autovesk+idiom incorporates multiply-add recognition before grouping, allowing these instructions to participate in global configuration selection (\cref{sec:idiom}). Other approaches explore instruction alternatives through different mechanisms. Diospyros~\citep{vanhattum2021diospyros} and Isaria~\citep{thomas2024isaria} use equality saturation for vectorization on digital signal processors, while \citet{ahmad2022rake} and \citet{kothari2024hydride} use program synthesis for instruction selection. These works also address the instructions available to the compiler, although through representations and search methods different from Autovesk's global packing.

\paragraph{Generators for static kernels.}
Static computation also allows vectorization decisions to exploit information known at compile time. genfft~\citep{frigo1999genfft,frigo2005fftw3} and SPIRAL~\citep{puschel2005spiral} generate specialized implementations of Fourier transforms and signal-processing computations, while \citet{horro2022macveth} generate vector code for fixed sparsity patterns. These approaches exploit the structure of particular computational families or memory-access patterns. Autovesk instead considers fully unrolled static kernels containing different operations and compile-time-known irregular accesses. Our implementation retains this scope but requires constant subscripts after unrolling.

\paragraph{Previous evaluations.}
Previous studies have also revisited the effectiveness of vectorization approaches against compiler baselines. \citet{mendis2019vemal} evaluated goSLP restricted to instruction pairs against LLVM's SLP vectorizer in Clang~6.0. The VeGen thesis~\citep{chen2021vegenthesis} revisited x265 and FFmpeg kernels using LLVM~12.0.0 and additional heuristics. Autovesk was evaluated against the auto-vectorizers of GCC, Clang~15.0.1, and icpx~\citep{tayeb2023autovesk}. However, these studies use different compiler versions and benchmark collections, limiting direct comparisons between their packing approaches. To our knowledge, no previous study has evaluated these approaches on each other's benchmark sets under a common modern compiler baseline or investigated transferring their pack selection, lane ordering, and cost estimation techniques into a global packing framework. Our evaluation addresses both aspects, allowing us to compare the implemented approaches and examine which techniques benefit global packing.

\section{Conclusion}\label{sec:conclusion}

We investigated the differences between greedy and global packing for static kernels with compile-time-known memory accesses, including irregular patterns. While global packing can account for interactions between packs by comparing complete vector graphs, its effectiveness depends on the instructions and configurations available to the search. In particular, global ranking cannot recover vectorization opportunities excluded by its candidate construction.

Our re-evaluation of VeGen, goSLP, and Autovesk against Clang~21 shows that the published improvements of VeGen and goSLP do not persist for our port and reimplementation. We also found that full loop unrolling accounts for most of Autovesk's advantage over Clang~21 given the original loop source. On the same fully unrolled inputs, plain Autovesk performs similarly to LLVM's SLP vectorizer in geometric mean on its own benchmark set, although individual kernels exhibit substantial differences. The larger losses on multiply-add kernels expose limitations in Autovesk's instruction coverage that global configuration selection alone cannot overcome.

We addressed some of these limitations with Autovesk+idiom, which adds idiom patterns recognition, ILP-based group division, and cache-line-aware cost estimation. On the VeGen set, it reaches \pn{idm.vegen.zen2.llvm-slp}$\times$ to \pn{idm.vegen.gold2.llvm-slp}$\times$ relative to LLVM's SLP vectorizer while preserving plain Autovesk's performance on the other sets. The ablations further show that comparing configurations by modeled cost avoids regressions from the added instructions, and inaccurate cost estimates could lead to slower selections.

These results show that techniques developed for other packing strategies can benefit global packing by expanding the candidate space and improving their selection. Further improvements may come from recognizing additional instruction patterns, including alternate-opcode packs, refining microarchitecture-specific costs, and evaluating more extensions. Those are differed for future-work and will be as plugged extensions to the modular Autovesk+idiom MLIR flow.

\section*{AI Use}\label{sec:ai}

We used AI coding agents in this project, including Claude Code. Under our direction, Claude wrote parts of the study's code
and the scripts that derive reported numbers from raw results.
ChatGPT subsequently helped revise and enhance the manuscript's clarity and created the figures.

\label{text-end}%

\bibliographystyle{ACM-Reference-Format}
\bibliography{refs,refs-v3}

\end{document}